\pdfoutput=1
\documentclass[11pt,letterpaper]{article}
\usepackage[margin=1in]{geometry}
\usepackage[T1]{fontenc}
\usepackage{lmodern,microtype}
\usepackage{amsmath,amssymb,amsthm,mathtools}
\usepackage{enumitem,booktabs,array}
\usepackage{graphicx,xcolor}
\usepackage{tikz,multirow,needspace}
\usetikzlibrary{arrows.meta}
\usepackage{algorithm}
\usepackage[noend]{algpseudocode}
\usepackage[numbers,sort&compress]{natbib}
\usepackage{xurl}
\usepackage[colorlinks=true,linkcolor=blue!45!black,citecolor=blue!45!black,
  urlcolor=blue!45!black]{hyperref}
\hypersetup{pdftitle={Settling the Approximability of k-Set Packing, k-Dimensional Matching, and k-Matroid Intersection},
  pdfauthor={MohammadTaghi Hajiaghayi and Danny Mittal}}
\setlist{itemsep=2pt,topsep=4pt}

\newtheorem{theorem}{Theorem}[section]
\newtheorem{lemma}[theorem]{Lemma}
\newtheorem{proposition}[theorem]{Proposition}
\newtheorem{corollary}[theorem]{Corollary}
\newtheorem{claim}[theorem]{Claim}
\newtheorem{fact}[theorem]{Fact}
\theoremstyle{definition}
\newtheorem{definition}[theorem]{Definition}
\theoremstyle{remark}
\newtheorem{remark}[theorem]{Remark}

\newcommand{\E}{\mathbb E}
\newcommand{\F}{\mathbb F}
\newcommand{\Z}{\mathbb Z}

\newcommand{\OPT}{\operatorname{OPT}}
\newcommand{\poly}{\operatorname{poly}}
\newcommand{\supp}{\operatorname{supp}}
\newcommand{\cl}{\operatorname{cl}}
\newcommand{\val}{\operatorname{val}}

\newcommand{\prob}[1]{\textup{\textsc{#1}}}
\newcommand{\kSP}{$k$-\prob{Set Packing}}
\newcommand{\kDM}{$k$-\prob{Dimensional Matching}}
\newcommand{\NP}{\mathsf{NP}}
\newcommand{\BPP}{\mathsf{BPP}}
\newcommand{\eps}{\varepsilon}
\newcommand{\Stabilize}{\textup{\textsc{Stabilize}}}
\newcommand{\Round}{\textup{\textsc{Round}}}
\newcommand{\Descend}{\textup{\textsc{Descend}}}

\title{\vspace{-1.0em}Settling the Approximability of $k$-Set Packing, $k$-Dimensional Matching, and $k$-Matroid Intersection\thanks{The results for $k$-Set Packing and $k$-Dimensional Matching were written in full on December~3, 2026, submitted to arXiv on December~4, 2026, and appeared on December~7, 2026, as the first version of this paper. The present revision adds the results for matroid intersection, $k$-matchoids, and matroid parity (Sections~\ref{sec:matroids}, \ref{sec:parity}, \ref{sec:parity-ptas}, and~\ref{sec:oracle-lower}).}}
\author{MohammadTaghi Hajiaghayi\thanks{University of Maryland, College Park. Email: \texttt{hajiaghayi@gmail.com}.}
\and Danny Mittal\thanks{University of Maryland, College Park. Email: \texttt{dannymittal@gmail.com}.}}
\date{}

\begin{document}
\maketitle

\begin{abstract}
In \kSP{}, we are given a family of sets, each of size at most $k$ and possibly weighted,
and seek a maximum-weight subfamily of pairwise disjoint sets. \kDM{} is the special case in
which the ground set is split into $k$ parts and every set has exactly one element in each part.
\kDM{} is also a special case of $k$-\prob{Matroid Intersection}, and all three
problems are special cases of $k$-\prob{Matchoid}, in which every item lies in the ground sets
of at most $k$ matroids given by independence oracles, and, more generally, of
\prob{Matroid $k$-Parity}, in which the ground set of
a single matroid is partitioned into blocks of size $k$ and we seek a maximum-weight family of
blocks whose union is independent. We show that for all five problems, weighted and unweighted,
the best approximation ratio achievable in polynomial time is $(1/4+o(1))\,k$, unless
$\NP\subseteq\BPP$.

Our main result is a randomized algorithm for weighted $k$-\prob{Matchoid}, and hence for the
first four problems, with approximation ratio $k/4+O(k/\log k)$. It runs in time $f(k)\cdot N$ on
inputs of length $N$ in the dynamic oracle model of Blikstad, Mukhopadhyay, Nanongkai, and Tu
(STOC 2023), which is optimal. The previous best ratios were $k/2+\eps$ for unit weights, due to
Lee, Sviridenko, and Vondr\'ak (STOC 2010, SICOMP 2013), and $k/2+o(k)$ for general weights,
due to Singer and Thiery (SODA 2027); for \kSP{}, they were $(k+1)/3+\eps$ for unit weights,
due to Cygan (FOCS 2013) and F\"urer and Yu (ISCO 2014), and
$(1-1/\sqrt3)k+O(\log k)\approx0.4226k$ for general weights, due to Taziki and Zenklusen (2026),
following a line of work that includes Berman (SWAT 2000), Neuwohner (SODA 2023), and Thiery
and Ward (SODA 2023). For \kSP{}, we also give deterministic algorithms that run in time
$F(k)\cdot n^7\log^2n$ on a family of $n$ sets and achieve ratio $k/4+O(\sqrt k)$ for unit
weights, a smaller lower-order term, and $k/4+O(k\log\log k/\log k)$ for general weights.
They extend, with running time $n^{F(k)}$, to \prob{Maximum Weight Independent Set} in
$K_{1,k+1}$-free graphs, where they match the hardness results of Lee and Manurangsi (ITCS 2024)
and of Minzer and Zheng (STOC 2024) for this class. For weighted
\prob{Matroid $k$-Parity}, we obtain ratio $(1/4+\eps)k$ for every $\eps>0$ in
time $N^{g(\eps)}$, with no dependence on $k$.

On the hardness side, we prove that unweighted \kDM{} is NP-hard to approximate within
$k/(4+\eps)$ under randomized reductions, improving the bounds $k/(12+\eps)$ of Lee, Svensson,
and Thiery (STOC 2025) and $k/(8+\eps)$ of Minzer and Zheng (STOC 2026). In the oracle model,
the constant $1/4$ is optimal even without any complexity assumption: for $k$-\prob{Matroid
Intersection}, $k$-\prob{Matchoid}, and \prob{Matroid $k$-Parity}, no randomized algorithm
making polynomially many independence queries achieves ratio $k/(4+\eps)$, even with
unbounded computation.

Finally, for weighted \prob{Matroid Parity} ($k=2$), we give the first polynomial-time approximation scheme with an
independence oracle, answering a question of Lee, Sviridenko, and Vondr\'ak. It is
deterministic and makes $n^{O(1/\eps)}$ independence queries on $n$ pairs; classical query lower
bounds show that this degree is optimal up to a constant factor, even with unit weights.

\end{abstract}

\thispagestyle{empty}
\newpage
\setcounter{page}{1}

\section{Introduction}\label{sec:intro}

In the \kSP{} problem, we are given a family of sets, each of size at most $k$, with
nonnegative weights, and we seek a subfamily of pairwise disjoint sets of maximum total
weight. In \kDM{}, the ground set is partitioned into $k$ parts and every set contains exactly
one element of each part; equivalently, we seek a maximum matching in a $k$-partite
$k$-uniform hypergraph. For $k=2$, these are the matching problems in general and in bipartite
graphs, and \prob{3-Dimensional Matching} is one of Karp's 21 NP-complete
problems~\cite{Karp72}. For every fixed $k\ge3$, both problems are APX-hard~\cite{Kann91},
and the central question is how the best achievable approximation ratio grows with $k$. Since
\kDM{} is a special case of \kSP, an algorithm for the latter applies to the former and
hardness for the former applies to the latter. \kSP{} is also a special case of
\prob{Maximum Weight Independent Set} in graphs without an induced $K_{1,k+1}$.

For unit weights, the folklore greedy algorithm has ratio $k$. Hurkens and
Schrijver~\cite{HurkensS89} showed that local search with constant-size swaps achieves
$k/2+\eps$. Halldórsson~\cite{Halldorsson95} obtained $(k+2)/3$ in quasi-polynomial time
using swaps of logarithmic size, and Cygan, Grandoni, and Mastrolilli~\cite{CyganGM13}
improved this to $(k+1)/3+\eps$, again in quasi-polynomial time. Sviridenko and
Ward~\cite{SviridenkoW13} gave a polynomial-time $(k+2)/3$-approximation, and Cygan~\cite{Cygan13}
and F\"urer and Yu~\cite{FurerY14} obtained $(k+1)/3+\eps$ in polynomial time. This has
remained the best ratio for unit weights; local search with swaps of size $O(n^{1/5})$ cannot
do better than $(k+1)/3$~\cite{FurerY14}.

With weights, Chandra and Halldórsson~\cite{ChandraH01} achieved $2(k+1)/3$, and
Berman~\cite{Berman00} achieved $(k+1)/2+\eps$ by local search on squared weights.
Neuwohner~\cite{Neuwohner21,Neuwohner24MP} showed that pure local search of this kind cannot
beat $k/2$ and gave the first improvements below $(k+1)/2$; Thiery and Ward~\cite{ThieryW23}
reached $k/2+1/6+o(1)$, and Neuwohner~\cite{Neuwohner23} reached $0.4986k+O(1)$ by combining
local search with an unweighted algorithm. Recently, Singer and Thiery~\cite{SingerT26}
obtained $\frac{\ln 4}{3}k+o(k)\approx0.4621k$ in a paper on submodular maximization over
many matroids, and Taziki and Zenklusen~\cite{TazikiZ26} obtained
$(1-1/\sqrt3)\,k+O(\log k)\approx0.4226k$ with a two-phase algorithm.

Both problems are also special cases of maximizing a linear function subject to several
matroid constraints. Matroids were introduced by Whitney~\cite{Whitney35} as an abstraction
of linear independence, and they are exactly the structures on which the greedy algorithm is
optimal: a nonempty family of \emph{independent} sets that is closed under taking subsets is
a matroid if and only if, for every nonnegative weight function, scanning the elements in
order of nonincreasing weight and keeping each element that preserves independence yields a
maximum-weight independent set~\cite{Rado57,Edmonds71}. Matroids model linearly independent
sets of vectors, forests in graphs, and capacity constraints on the parts of a partition,
among many other constraints. The intersection of two matroids is still tractable: a
maximum-weight common independent set can be found in polynomial time~\cite{Edmonds70,Lawler75},
which covers bipartite matching and branchings. Three matroids already express much harder
problems. Besides \prob{3-Dimensional Matching}, the edge sets of Hamiltonian paths in a
directed graph are the common independent sets of size $|V|-1$ of the graphic matroid and
of two partition matroids, which bound the in-degree and the out-degree of every vertex by
$1$. The intersection of $k$ matroids has thus become the standard model for combining $k$
such constraints; the greedy algorithm, which is optimal for one matroid, is a
$k$-approximation for the intersection of $k$ of
them~\cite{Jenkyns76,KorteH78,FisherNW78}.

In $k$-\prob{Matroid Intersection}, we are given $k$ matroids on a common ground set of
weighted \emph{items}, each by an oracle that decides independence, and seek a
maximum-weight set that is independent in all of them. More generally, in
$k$-\prob{Matchoid} every matroid has its own ground set, a subset of the items, and every
item lies in the ground sets of at most $k$ of the matroids; a set is feasible if its
intersection with every ground set is independent in the corresponding matroid. Matchoids
were introduced by Jenkyns~\cite{Jenkyns74} as a common generalization of matchings and
matroids (Section~\ref{sec:prelim} gives formal definitions and further references).
\kDM{} is the intersection of $k$ partition matroids, one for each part, and \kSP{} is a
$k$-matchoid with a matroid of rank $1$ for every element; thus all three problems above are
special cases of $k$-\prob{Matchoid}. Unlike in \kSP, feasibility in a $k$-matchoid is not
determined by pairwise conflicts: three items can be dependent in a matroid although every
two of them are independent. Access through independence oracles is a real restriction:
already the matroid matching problem, whose exact solution is equivalent to that of
$2$-\prob{Matchoid}~\cite{LovaszP86}, requires
exponentially many independence queries~\cite{Lovasz80,JensenK82}.

\begin{figure}[t]
\centering
\begin{tikzpicture}[x=1cm,y=1cm,
  box/.style={draw,rounded corners=2pt,inner sep=4pt,font=\small},
  red/.style={-{Stealth[length=2.2mm]},thick}]
\node[box] (a) at (1.6,1.4) {\kDM};
\node[box] (b) at (3.4,0) {\kSP};
\node[box] (c) at (7.2,1.4) {$k$-\prob{Matroid Intersection}};
\node[box] (d) at (9.0,0) {$k$-\prob{Matchoid}};
\node[box] (e) at (13.4,0) {\prob{Matroid $k$-Parity}};
\draw[red] (a) -- (b);
\draw[red] (a) -- (c);
\draw[red] (b) -- (d);
\draw[red] (c) -- (d);
\draw[red] (d) -- (e);
\end{tikzpicture}
\caption{The problems considered in this paper. An arrow from one problem to another means
that the first is a special case of the second, with or without weights. For $k=2$, the
first three problems are bipartite matching, general matching, and matroid intersection.}
\label{fig:problems}
\end{figure}
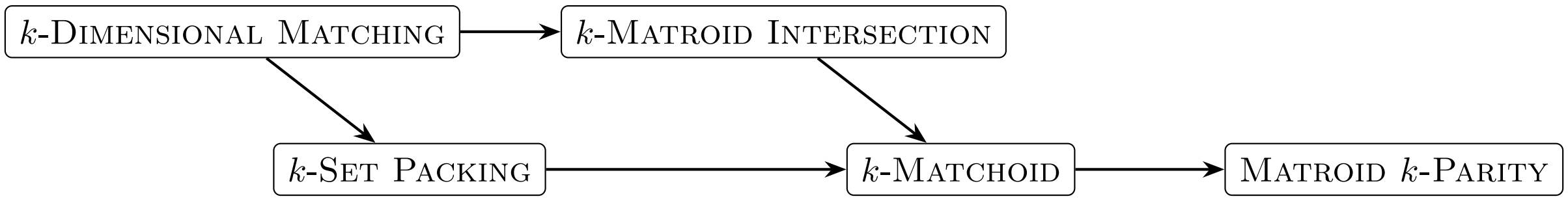

For $k$-\prob{Matroid Intersection} and $k$-\prob{Matchoid} with unit weights, Lee,
Sviridenko, and Vondr\'ak~\cite{LeeSV10} showed that local search achieves $k/2+\eps$,
matching the bound of Hurkens and Schrijver for \kSP. Feldman, Naor, Schwartz, and
Ward~\cite{FeldmanNSW11} and Ward~\cite{Ward12} extended Berman's local search to
$k$-exchange systems, which include \kSP{} and the intersection of $k$ strongly base
orderable matroids, but not general matroid intersection. For general weights, local search
gives $k-1+\eps$~\cite{LeeSV09}, and linear programming methods give comparable
guarantees~\cite{LauRS11,LinharesOSZ20}; recently Cong and Zhao~\cite{CongZ26} showed that
the natural linear relaxation has integrality gap at most $k-1+1/k$. Singer and
Thiery~\cite{SingerT25} obtained the first ratio substantially better than $k-1$, namely
$(k+1)/(2\ln2)\approx0.72k$, and Feldman and Ward~\cite{FeldmanW26} obtained
$(k+1)\ln2\approx0.69k$; both results extend to monotone submodular objectives. Singer and
Thiery~\cite{SingerT26} then reached $k/2+o(k)$ for monotone submodular objectives over
$k$-\prob{Matroid Intersection} and over the more general \prob{Matroid $k$-Parity}, which
contains $k$-\prob{Matchoid}~\cite{LeeSV10}. In \prob{Matroid $k$-Parity}, the ground set of a
single matroid is partitioned into blocks of size $k$, and we seek a maximum-weight family of
blocks whose union is independent. Figure~\ref{fig:problems} shows how the five problems
are related.

On the hardness side, Hazan, Safra, and Schwartz~\cite{HazanSS06} proved that \kDM{} is
NP-hard to approximate within $\Omega(k/\log k)$. Lee, Svensson, and Thiery~\cite{LeeST25}
gave the first hardness with a linear dependence on $k$: unless $\NP\subseteq\BPP$, \kDM{}
cannot be approximated within $k/(12+\eps)$ for large $k$. Minzer and Zheng~\cite{MinzerZ26}
improved the underlying CSP hardness and thereby the factor to $k/(8+\eps)$. These bounds
apply to all problems above, since they contain unweighted \kDM. Thus, writing $\rho(k)$
for the best ratio achievable by randomized algorithms that run in polynomial time and, for
the matroid problems, make polynomially many oracle calls, and assuming
$\NP\not\subseteq\BPP$, the ratio $\rho(k)/k$ was known to lie asymptotically between $1/8$
and $1/3$ for \kSP{} and \kDM{} with unit weights, between $1/8$ and $0.4226$ for them with
general weights, and between $1/8$ and $1/2$ for $k$-\prob{Matroid Intersection} and
$k$-\prob{Matchoid}, with or without weights.

\Needspace{8\baselineskip}
\subsection{Our results}

Table~\ref{tab:results} summarizes our results.

\begin{table}[t]
\centering
\footnotesize
\newcommand{\two}[2]{\begin{tabular}[c]{@{}l@{}}#1\\#2\end{tabular}}
\newcommand{\mr}[1]{\multirow{2}{*}{#1}}
\renewcommand{\arraystretch}{1.3}
\setlength{\tabcolsep}{2.5pt}
\newcommand{\T}[1]{Thm~\ref{#1}}
\newcommand{\mrr}[1]{\multirow{3}{*}{#1}}
\newcommand{\U}{($\NP\not\subseteq\BPP$)}
\newcommand{\three}[3]{\begin{tabular}[c]{@{}l@{}}#1\\#2\\#3\end{tabular}}
\begin{tabular}{@{}l l l l l l@{}}
\toprule
& & \multicolumn{2}{l}{Approximation ratio} & \multicolumn{2}{l}{Hardness} \\
\cmidrule(lr){3-4}\cmidrule(l){5-6}
Problem & Weights & Previous & This paper & Previous & This paper \\
\midrule
\multirow{3}{*}{\three{\kSP{} and}{$k$-\prob{Dimensional}}{\prob{Matching}}} & unit & $\frac{k+1}3+\eps$~\cite{Cygan13,FurerY14} &
  $\frac k4+O(\sqrt k)$, \T{thm:main-alg} & \mr{\two{$\frac k{8+\eps}$~\cite{MinzerZ26}}{\U}} & \mr{\two{$\frac k{4+\eps}$ \U,}{\T{thm:main-hard}}} \\
 & general & $0.4226k$~\cite{TazikiZ26} & $\frac k4+O(\frac k{\log k})$, \T{thm:matchoid} & & \\
 & & & & & \\
\midrule
\multirow{3}{*}{\three{$k$-\prob{Matroid}}{\prob{Intersection} and}{$k$-\prob{Matchoid}}} & unit &
  $\frac k2+\eps$~\cite{LeeSV10} & \mrr{$\frac k4+O(\frac k{\log k})$, \T{thm:matchoid}} &
  \mrr{\two{$\frac k{8+\eps}$~\cite{MinzerZ26}}{\U}} & \mrr{\three{$\frac k{4+\eps}$ \U,}{\T{thm:main-hard};}{$\frac k{4+\eps}$ (oracle), \T{thm:intro-oracle}}} \\
 & general & $\frac k2+o(k)$~\cite{SingerT26} & & & \\
 & & & & & \\
\midrule
\multirow{3}{*}{\prob{Matroid $k$-Parity}} & unit & $\frac k2+\eps$~\cite{LeeSV10} &
  \mrr{$(\frac14+\eps)k$, \T{thm:parity}} & \mrr{\two{$\frac k{8+\eps}$~\cite{MinzerZ26}}{\U}} &
  \mrr{\three{$\frac k{4+\eps}$ \U,}{\T{thm:main-hard};}{$\frac k{4+\eps}$ (oracle), \T{thm:intro-oracle}}} \\
 & general & $\frac k2+o(k)$~\cite{SingerT26} & & & \\
 & & & & & \\
\midrule
\mrr{\two{\prob{Matroid Parity} and}{$2$-\prob{Matchoid}}} & unit & PTAS~\cite{LeeSV10} &
  \mrr{\two{PTAS, degree}{$O(1/\eps)$, \T{thm:parity-ptas-intro}}} & \mrr{\two{no FPTAS~\cite{Lovasz80,JensenK82}}{(oracle)}} &
  \mrr{$\ast$} \\
 & general & PTAS only for & & & \\
 & & special cases~\cite{Soto14} & & & \\
\midrule
\mr{$K_{1,k+1}$-free graphs} & unit & \two{$(\frac13+o(1))k$,}{quasi-poly.~\cite{CyganGM13}} &
  $\frac k4+O(\sqrt k)$, \T{thm:clawfree} & \mr{\two{$\frac k{4+\eps}$~\cite{LeeM24,MinzerZ24}}{\U}} & \mr{---} \\
 & general & $\frac{k+1}2$~\cite{Berman00} & \two{$\frac k4+O(\frac{k\log\log k}{\log k})$,}{\T{thm:clawfree}} & & \\
\bottomrule
\end{tabular}
\caption{Summary of results. Entries ``Thm'' refer to our theorems. Lower bounds marked
($\NP\not\subseteq\BPP$) hold unless $\NP\subseteq\BPP$, and lower bounds marked (oracle) hold
unconditionally for algorithms that make polynomially many independence queries.\newline $^*$For \prob{Matroid Parity} (but not for $2$-\prob{Matchoid}), degree $\Omega(1/\eps)$ is
necessary with an independence oracle; in particular, there is no EPTAS. This is a straightforward consequence of known query lower
bounds~\cite{Lovasz80,JensenK82,HuangW23}, and we do not claim it as new; we prove it explicitly in Theorem~\ref{thm:parity-unit-intro} for completeness.}
\label{tab:results}
\end{table}

We show that $\rho(k)/k$ tends to $1/4$ for all ten versions: weighted and unweighted
\kSP, \kDM, $k$-\prob{Matroid Intersection}, $k$-\prob{Matchoid}, and \prob{Matroid $k$-Parity}. Our first result is
an algorithm for \kSP.

\begin{theorem}\label{thm:main-alg}
For every $k\ge3$, there is a deterministic algorithm for weighted \kSP{} with approximation
ratio
\[
  \frac k4+O\Big(\frac{k\log\log k}{\log k}\Big),
\]
and one for unweighted \kSP{} with approximation ratio $k/4+O(\sqrt k)$. On a family of $n$
sets, both run in time $F(k)\cdot n^7\log^2n$ for a computable function $F$. In particular,
the same guarantees hold for \kDM.
\end{theorem}

The degree of the polynomial does not depend on $k$, while the factor $F(k)$ is doubly
exponential: $F(k)=2^{2^{O(\sqrt k\log^2k)}}$. We count arithmetic operations on numbers
of $O(\log n)$ bits (Section~\ref{sec:prelim}).

Our second result extends the leading constant $1/4$ to $k$-\prob{Matchoid}, where the
matroids are accessed only through independence queries, and achieves it in linear time.

\begin{theorem}\label{thm:matchoid}
There is a randomized algorithm for weighted $k$-\prob{Matchoid} in the dynamic oracle model
that always returns a feasible set and, on an input of length $N$, runs in time
$f(k)\cdot N$ for a computable function $f$. With probability at least $1-2^{-k}$, it returns
a set of weight at least $\OPT/\rho$, where
\[
  \rho=\frac k4+O\Big(\frac k{\log k}\Big).
\]
In particular, the same holds for unweighted $k$-\prob{Matchoid} and for weighted and
unweighted $k$-\prob{Matroid Intersection}.
\end{theorem}

In the \emph{dynamic oracle model} (Definition~\ref{def:dynamic}), studied for matroid
intersection by Blikstad, Mukhopadhyay, Nanongkai, and Tu~\cite{BlikstadMNT23}, the algorithm
keeps stored subsets of the ground set of each matroid, creates new ones by inserting or
deleting a single element, and tests stored sets for independence; each such operation
costs one unit, in addition to all bit operations. Linear time is optimal: already finding a
nonempty feasible set requires time $\Omega(N)$ (Theorem~\ref{thm:matchoid-linear-lower}).

\begin{remark}\label{rem:matchoid-factor}
The factor $f(k)$ in Theorem~\ref{thm:matchoid} can be taken to be $2^{O(k^{1+\gamma})}$ for
every fixed $\gamma>0$. More generally, the algorithm trades the factor for accuracy
(Theorem~\ref{thm:matchoid-linear}): for every integer $1\le T\le k$, it achieves ratio
$(1/4+O(1/\log(2+T)))k$ with $f(k)=2^{O(kT^3\log k)}$. In particular, ratio $(1/4+o(1))k$ is
achieved with $f(k)=2^{O(k\log k\log\log k)}$.
\end{remark}

Since \kSP{} is the special case of $k$-\prob{Matchoid} in which every matroid has rank one,
this gives a randomized algorithm for weighted \kSP{} with ratio $k/4+O(k/\log k)$, whose
lower-order term is smaller than that of Theorem~\ref{thm:main-alg}.

Our third result extends the leading constant to \prob{Matroid $k$-Parity}. Here the ground
set of a single matroid, given by an independence oracle, is partitioned into blocks of size
$k$ with nonnegative weights, and we seek a maximum-weight family of blocks whose union is
independent. This problem contains $k$-\prob{Matchoid}~\cite{LeeSV10}.

\begin{theorem}\label{thm:parity}
For every $\eps>0$, there is $k_0$ such that for every $k\ge k_0$, there is a randomized
algorithm for weighted \prob{Matroid $k$-Parity} that always returns a feasible family and,
with probability at least $2/3$, returns one of weight at least $\OPT/((1/4+\eps)k)$. Its
running time in the dynamic oracle model is $f(\eps)\cdot N^{g(\eps)}$ for computable
functions $f$ and $g$.
\end{theorem}

We prove Theorem~\ref{thm:parity} in Section~\ref{sec:parity} with degree $g(\eps)$
polynomial in $1/\eps$, independent of $k$. The degree can be reduced to
$\tilde O(\log^2(1/\eps))$; we defer the details to a companion paper.
Repeating either algorithm $O(t)$ times and returning the best feasible set raises the
success probability to $1-2^{-t}$. Our fourth result shows that the leading constant cannot be
improved, even by algorithms whose running time is polynomial with a degree that depends
on $k$.

\begin{theorem}\label{thm:main-hard}
For every $\eps>0$ and every sufficiently large $k$, it is NP-hard under randomized
polynomial-time reductions to approximate unweighted \kDM{} within a factor of
$k/(4+\eps)$.
\end{theorem}

Theorem~\ref{thm:main-hard} improves the factor $k/(8+\eps)$ of Minzer and
Zheng~\cite{MinzerZ26}. It also applies to $k$-\prob{Matroid Intersection} and the other
problems considered in~\cite{LeeST25} (Corollary~\ref{cor:hardness}), and to
$k$-\prob{Matchoid} and \prob{Matroid $k$-Parity} (see the remark after
Corollary~\ref{cor:hardness}). Together these theorems determine the leading constant.

\begin{corollary}\label{cor:constant}
Unless $\NP\subseteq\BPP$, the best approximation ratio achievable by randomized
polynomial-time algorithms is $(1/4+o(1))\,k$ for each of \kSP, \kDM,
$k$-\prob{Matroid Intersection}, $k$-\prob{Matchoid}, and \prob{Matroid $k$-Parity}, with or
without weights. For \kSP{} and \kDM{}, it is achieved by a deterministic algorithm.
\end{corollary}

For the three matroid problems, with or without weights, Corollary~\ref{cor:constant} halves the best ratio known before, from $k/2$ to $k/4$.

For the matroid problems, the constant $1/4$ is also optimal in the \emph{oracle model},
without any complexity assumption. Our fifth result shows this for algorithms that access
the matroids only through independence queries and have unbounded computation.

\begin{theorem}\label{thm:intro-oracle}
For every $\eps>0$ and every sufficiently large $k$, the following holds for each of
$k$-\prob{Matroid Intersection}, $k$-\prob{Matchoid}, and \prob{Matroid $k$-Parity}, already
with unit weights. For every randomized algorithm whose expected number of independence
queries is polynomial in the number of items on every instance, there are instances with
arbitrarily many items on which the probability that the algorithm returns a feasible set of
size at least $(4+\eps)\OPT/k$ tends to $0$.
\end{theorem}

The degree of the polynomial may depend on $k$ and $\eps$. Theorem~\ref{thm:intro-oracle} is
proved in Section~\ref{sec:oracle-lower}. Together with Theorems~\ref{thm:matchoid}
and~\ref{thm:parity}, it determines the leading constant $1/4$ for all three matroid problems
in the oracle model, unconditionally. The
instances of Theorem~\ref{thm:main-hard} can be solved by exhaustive search; here, a single
hidden matroid conceals the information needed to beat the constant.

Our last result concerns the case $k=2$. For this case, \prob{Matroid $k$-Parity} is the
classical \prob{Matroid Parity} problem, also known as matroid matching; solving it exactly is
equivalent to solving $2$-\prob{Matchoid} exactly~\cite{LovaszP86}, and it contains matroid intersection and
graph matching. With unit weights, it can be solved exactly for linear
matroids~\cite{Lovasz81}, but with an independence oracle exact solution requires
exponentially many queries~\cite{Lovasz80,JensenK82}, and the best one can hope for is an
approximation scheme. Lee, Sviridenko, and Vondr\'ak~\cite{LeeSV10} showed that local search
with exchanges of $5^{\lceil1/(2\eps)\rceil}$ pairs gives a PTAS for unit weights, with
running time $n^{O(5^{1/(2\eps)})}$, and asked whether the same holds with weights; for weights, a
PTAS was known only for strongly base orderable matroids~\cite{Soto14}. For linear matroids,
Hamada and Iwata~\cite{HamadaI26} showed that exchanges of $\lceil1/\eps\rceil$ pairs suffice.

In the following, $n$ is the number of pairs and $N$ is the input length.

\begin{theorem}\label{thm:parity-ptas-intro}
For every integer $t\ge1$, there is a deterministic algorithm for weighted \prob{Matroid
Parity} with an independence oracle that returns a feasible family of weight at least
$\OPT/(1+1/t)$ using at most $(n+2)^{2t}$ independence queries and $(N+2)^{2t+O(1)}$
additional time.
\end{theorem}

With $t=\lceil1/\eps\rceil$, this is a PTAS whose degree is linear in $1/\eps$. The
algorithm starts from the empty family and makes at most $n$ exchanges, each inserting at
most $t$ pairs and deleting one fewer, as in the local search of Lee, Sviridenko, and
Vondr\'ak. It decides when to exchange by lowering a common price on all pairs while
granting the selected pairs a small bonus, so that at the end the returned family is an
exact optimum for weights within a factor $1+1/t$ of the given ones. The analysis rests on an
interpolation property: for feasible families $A$ and $B$ with $|A|<|B|$, there is a random
feasible family of size $|A|+1$ whose marginals are $(1-1/g)\mathbf 1_A+(1/g)\mathbf 1_B$,
where $g=|B|-|A|$. We prove it with the aggregation theorem for M-convex functions on jump
systems of Kobayashi, Murota, and Tanaka~\cite{KobayashiMT07}
(Section~\ref{sec:parity-ptas}). With unit weights, the same property shows that every local
optimum of the local search of Lee, Sviridenko, and Vondr\'ak with exchanges inserting at most
$t$ pairs has ratio $1+1/t$, which is tight even for partition matroids; this extends the
bound of Hamada and Iwata~\cite{HamadaI26} from linear matroids to all matroids.

The degree is optimal up to a constant factor, even with unit weights. This is a
straightforward consequence of the classical constructions of Lov\'asz~\cite{Lovasz80} and
of Jensen and Korte~\cite{JensenK82}, in the form recorded by Huang and
Ward~\cite{HuangW23}: for every fixed $r$, there are instances whose optimum is $r$ and on
which finding an optimal family requires $\Omega(n^r)$ queries as $n\to\infty$. We do not
claim the following bound as new and include its proof for completeness
(Section~\ref{sec:parity-unit}).

\begin{theorem}\label{thm:parity-unit-intro}
For every $\eps>0$ and every $n\ge\lceil1/\eps\rceil$, every randomized algorithm for
unweighted \prob{Matroid Parity} with an independence oracle that, on every instance with
$n$ pairs, returns a feasible family of size at least $\OPT/(1+\eps)$ with probability at
least $2/3$ makes at least $\frac23\binom n{\lceil1/\eps\rceil}-1$ independence queries on
some instance with $n$ pairs, for some outcome of its random bits.
\end{theorem}

Thus, for fixed $\eps$, Theorem~\ref{thm:parity-ptas-intro} with $t=\lceil1/\eps\rceil$ uses
$O(n^{2\lceil1/\eps\rceil})$ queries, and every algorithm needs $\Omega(n^{\lceil1/\eps\rceil})$
queries as $n\to\infty$.

The algorithm of Theorem~\ref{thm:parity-ptas-intro} applies equally to $2$-\prob{Matchoid}, which is a special case, with at most $2t$ times as many queries (Section~\ref{sec:parity-ptas}). For the other three problems, the
case $k=2$ is solvable exactly in polynomial time, also with weights: \prob{2-Dimensional
Matching} and \prob{2-Set Packing} are bipartite and general matching~\cite{Edmonds65}, and
$2$-\prob{Matroid Intersection} is weighted matroid intersection~\cite{Edmonds70,Lawler75}.
Thus, for $k=2$, the limiting approximation ratio is $1$ for all five problems, with or
without weights. For $2$-\prob{Matchoid} and \prob{Matroid Parity}, an approximation
scheme is the best possible: exact solution of either requires exponentially many queries,
and neither admits an FPTAS, since with unit weights the optimum is at most the number $n$
of items, so an FPTAS run with $\eps<1/n$ would solve the problem exactly. For
\prob{Matroid Parity}, there is not even an EPTAS, that is, an approximation scheme with
running time $f(\eps)\cdot n^{O(1)}$: since a $(1+\eps)$-approximation with $\eps<1/r$ finds
an optimal family on the instances above, it requires $\Omega(n^r)$
queries~\cite{Lovasz80,JensenK82,HuangW23}. This argument does not apply to
$2$-\prob{Matchoid}, which is fixed-parameter tractable in the rank with an independence
oracle~\cite{HuangW23}.

Apart from a subroutine that finds a maximum-weight matching among sets that meet a given
small matching, our algorithm uses the input only through the intersection pattern of the
sets and through the fact that a set meets at most $k$ pairwise disjoint sets. It therefore
applies to
\prob{Maximum Weight Independent Set} in graphs with no induced $K_{1,k+1}$, a class that
contains the conflict graphs of \kSP{} instances and in which Berman's algorithm and several of
its successors were originally formulated. For this class, hardness of approximation within
$(1/4-\eps)k$ was already known, first under the Unique Games Conjecture~\cite{LeeM24} and then
unconditionally~\cite{MinzerZ24}, but the best polynomial-time algorithms for weights had
ratio about $k/2$. Our algorithm
matches the hardness (Theorem~\ref{thm:clawfree} in Section~\ref{sec:clawfree}), with a
running time whose degree depends on $k$.

\subsection{Overview of the algorithm}

\paragraph{A neighborhood relaxation.} The standard linear relaxation of \kSP{} has
integrality gap at most $k-1+1/k$, with equality whenever a projective plane of order $k-1$
exists~\cite{FurediKS93,ChanL12}, and Chan and Lau~\cite{ChanL12} showed
that the gap remains at least $k-2$ even after $\Omega(m/k^3)$ rounds of the
Sherali--Adams hierarchy on instances whose ground set has $m$ elements.

We use a different strengthening. We call the sets of a \kSP{} instance \emph{edges}, as in
Section~\ref{sec:prelim}. For a set of edges $P$, let $N[P]$ be the set of
edges that intersect an edge of $P$. Our relaxation requires, for every matching $P$ of size
at most a constant $b=b(k)$, that the fractional solution restricted to $N[P]$ is the
vector of marginals of a probability distribution over matchings contained in $N[P]$. A matching inside $N[P]$ has at most $k|P|$ edges, even though $N[P]$ itself may be
large, so these constraints have polynomial size for fixed $k$ and $b$. Already the
constraints for single edges force every family of pairwise intersecting edges to have total
value at most $1$, which rules out the projective-plane instances behind the integrality-gap
lower bounds of~\cite{FurediKS93,ChanL12}. For unit weights and $b=k^{2\lceil\sqrt k\rceil}$,
our rounding procedure shows that the integrality gap is at most $k/4+O(\sqrt k)$
(Corollary~\ref{cor:gap}), and by Theorem~\ref{thm:main-hard} no $b$ that depends only on $k$
improves the leading constant unless $\NP\subseteq\BPP$. To our knowledge, the best
integrality gap previously known for unit weights and a relaxation of polynomial size was
$(k+1)/2$~\cite{ChanL12}.

\paragraph{A quadratic potential.} For unit weights the algorithm maintains a fractional
vector $z$, initially a fractional solution $x$ scaled down by a factor of about $k$,
and the potential
\[
  \Phi(z)=2\sum_ez_e-\sum_{e,f:\,e\cap f\ne\emptyset}z_ez_f-\ell\sum_e z_e^2/x_e,
\]
where the middle sum is over ordered pairs (including $e=f$),
and $\ell\approx\sqrt k$. Initially $\Phi\ge X/(k+\ell)$, where $X=\sum_ex_e$ is close to the
optimum. The penalty term keeps $z\le x/\ell$, so that the analysis can use local
matchings with marginals $\ell z$ rather than $z$. This makes a certain correction for
overcounting, of order $z(N[P])$, small compared with the expected size $\ell z(N[P])$ of
such a matching. The price is the initial value $X/(k+\ell)$ instead of about $X/k$, and
$\ell\approx\sqrt k$ balances the two losses.

The algorithm alternates between two steps. It first improves $\Phi$ by coordinate ascent
until $z$ is nearly stationary, and then it commits to a small matching $P$: it adds $P$ to
the output and sets $z$ to zero on $N[P]$. We call the resulting decrease of $\Phi$ the
\emph{deletion cost} $D(P)$. If every commitment costs at most $A|P|$, then the output
has size at least $\Phi_{\mathrm{init}}/A$, so the main step is to show that at a nearly
stationary point some matching has $D(P)\le(1/4+o(1))|P|$. Up to lower-order terms, $D(P)$
is the interaction $\sum_{e,f\in N[P],\,e\cap f\ne\emptyset}z_ez_f$ inside the neighborhood
plus $\sum_{e\in N[P]}z_e(1-d_e)$, where $d_e=z(N[e])$ is the \emph{load} of $e$.

\paragraph{A descent through local matchings.} To find a cheap commitment, the algorithm
starts from a single edge and moves through a sequence of matchings $P_0,P_1,\dots$ (with
weights, these become \emph{groups} of edges of equal weight). Given $P_j$, it takes the
local distribution in $N[P_j]$, thinned to marginals $\ell z$, and lets $P_{j+1}$ be the
nonempty matching in its support whose neighborhood has the smallest $z$-mass per edge,
$t_{j+1}=z(N[P_{j+1}])/|P_{j+1}|$. To analyze this step, let $Q$ be drawn from the local
distribution. Summing the loads of the edges of $Q$ counts the mass of $N[Q]$ with
multiplicity; subtracting the overlaps inside $N[P_j]$ leaves an overcount of at most
$z(N[P_j])$. In expectation, the loads sum to $\ell\sum_{e\in N[P_j]}z_ed_e$, and the overlaps
to $\ell$ times the interaction inside $N[P_j]$. By the description of $D(P_j)$ above, with
one more copy of $z(N[P_j])$ from the approximate stationarity,
\[
  \E\,z(N[Q])\ \le\ (\ell+2)\,z(N[P_j])-\ell D(P_j).
\]
Some $Q$ in the support has $z(N[Q])/|Q|\le\E z(N[Q])/\E|Q|$, and $\E|Q|=\ell z(N[P_j])$.
Writing $D(P_j)=\beta_j|P_j|$ and dividing, we obtain
\[
  \frac{\beta_j}{t_j}+t_{j+1}\ \le\ 1+\frac2\ell .
\]
Suppose that $\beta_j>(1+2/\ell)^2(1+1/\ell)^2/4$ for every visited matching. Then the
arithmetic--geometric mean inequality gives $t_{j+1}\le t_j/(1+1/\ell)^2$ for every $j$,
and the same inequality gives $t_j>\beta_j/(1+2/\ell)>1/4$. Since $t_0\le1+1/\ell$ by
stationarity, within $O(\ell)$ steps the descent reaches a matching with $D(P_j)\le
(1/4+O(1/\ell))|P_j|$, and the constant $1/4$ is the threshold of the arithmetic--geometric
mean step. The descent visits $O(\ell)$ matchings, each of size at most $k^{O(\ell)}$, and
needs local distributions only at these.

\paragraph{Round or cut.} The relaxation has size $n^{k^{O(\ell)}}$, so the algorithm does
not solve it. It keeps a candidate vector $y$, guesses the optimum, and runs the rounding on
a slightly smaller vector. Each requested local distribution is built by maximum-weight
matching inside the neighborhood, in time $F(k)\cdot n\log n$ by color
coding~\cite{AlonYZ95}; if this fails, it yields a hyperplane separating $y$ from every
optimal matching, and a step toward it decreases the distance to an optimal matching by a
fixed amount. This round-or-cut scheme~\cite{CarrFLP00} keeps the degree of the running time
independent of $k$.

\paragraph{Weights.} With weights, the potential charges a conflicting pair $e,f$ by
$(w_e+w_f)/2$, and the inequality above breaks down when consecutive matchings have very
different weights. We split each local matching into parts of equal weight and track two
rates, one for the $z$-mass and one for the weighted mass of neighborhoods. The descent moves
to the part that minimizes a score combining the logarithm of the weighted rate with the
average logarithm of the weights in the neighborhood. Weighting the parts by their weight,
an arithmetic--geometric mean argument shows that this score decreases by a fixed amount
at every expensive step, which recovers the threshold $1/4$. The loss depends on the
ratio between the largest and smallest weight and on the number of distinct weights; we
control both by rounding the weights and splitting them into geometric classes separated by
gaps.

\paragraph{Matroids in linear time.} For $k$-\prob{Matchoid}, the algorithm of
Theorem~\ref{thm:matchoid} keeps the potential, with the graph that joins two items if they
are parallel in some matroid in place of the conflict graph, and adds a repair step for the
dependencies that this graph does not see: it draws a second, denser random process of
offers and contracts the items at which these offers depend on each other, after which the
selected offers rarely interact. To reach linear time, the computation is organized as a
multiplicative-weights scheme over the items. Each attempt processes only a sample of
bounded size and either finds a verified packing or a direction that separates the scaled
optimum from the current trial vector; scores are updated lazily and screened by sampling, so
that only few items are evaluated in full. Two tools make the sampled computation cheap in
the dynamic oracle model. First, we price small groups and the pairs inside them by packing
dense subgraphs, stars, and edges into independent sets that only grow, so that every
intermediate set is a stored set and no prefix is rebuilt. Second, an independent list sends
a bit to every element it spans by splitting into two sublists; with random tags this
gives short messages between parallel items at a constant number of tests per item.
Section~\ref{sec:matroid-overview} gives a more detailed overview.

\paragraph{Matroid parity.} In \prob{Matroid $k$-Parity}, a block can lose rank in the
presence of several earlier blocks even if every pair of blocks is feasible, so conflicts are
no longer pairwise. The algorithm learns directed predictions of such losses: an arrow from
one type of block to another warns against placing the first before the second. For weights,
every type receives a menu of priorities, and two choices conflict if an arrow runs from the
earlier to the later one. Distributing the priorities of a type at a rate proportional to its
weight makes the expected charge of an arrow symmetric, and the quadratic potential and the
descent of the matchoid algorithm then apply. Section~\ref{sec:parity} gives the details.

\subsection{Overview of the hardness result}

The reduction of Lee, Svensson, and Thiery~\cite{LeeST25}, which Minzer and
Zheng~\cite{MinzerZ26} use as well, starts from a $k'$-CSP with alphabet size $R$ in which every
variable appears in at most $R$ constraints, and produces an instance of $k'R$-dimensional
matching. The number of parts is proportional to the alphabet size. Our reduction starts from a
bipartite $2$-CSP, whose hardness with near-optimal soundness is due to Minzer and
Zheng~\cite{MinzerZ24,MinzerZ26}, and separates the two roles of $R$: the degree is chosen much
smaller than the alphabet, and the number of parts depends only on the degree.

We first sample a subinstance in which every variable has degree at most $d$, where the
alphabet size is a large power of $d$. In the completeness case, a single labeling satisfies
almost all of the sampled tests, of which there are about $d/2$ per variable, so about
$d|Y|/2$ in total, where $Y$ is the set of variables. In the soundness case, the hardness of Minzer
and Zheng~\cite{MinzerZ26} bounds the value by $R^{-(1-\eps)}$, and a union bound over all labelings shows that no labeling satisfies more than
$(1+O(\eps))|Y|$ tests. This gives a gap of about $d/2$. We then encode the sampled instance into a hypergraph in which the two
variables of each test use about $d$ parts each, so the rank is about $2d$. The encoding has
to make two edges from different tests intersect exactly when they assign different labels to
a common variable. To do this with about $d$ parts per variable regardless of the
alphabet size, the labels are $\F_p$-affine maps $\F_q\to\F_q$, and we use about $d$ linear maps from
labels to $\F_q^2$ whose values at the difference of any two distinct labels include every
nonzero element of $\F_q^2$
(Lemma~\ref{lem:covering}). The two factors of $2$, one from the gap and one from the rank,
give the constant $4$.

The hardness for independent sets in $K_{1,k+1}$-free graphs~\cite{LeeM24,MinzerZ24} also starts
from $2$-CSPs of degree $d$, which are hard to approximate within about $d/2$. There, a conflict
between two labels can be encoded by an edge of the graph; in an instance of \kDM{} it has to be
encoded by a shared vertex, and Lemma~\ref{lem:covering} does this with about $d$
parts per variable, $2d$ in total.

\subsection{Further related work}

For small $k$, the best ratios are better than the asymptotic bounds above; for example, for
weighted $3$-\prob{Set Packing} the ratio was recently improved to
$3/2+\eps$~\cite{WangYY26}, see also~\cite{TongX26}. Hazan, Safra, and
Schwartz~\cite{HazanSS03,HazanSS06} also proved hardness results for small fixed $k$, and
Trevisan~\cite{Trevisan01} showed hardness of $k/2^{O(\sqrt{\log k})}$ for bounded-degree
independent set and \kSP. Chan and Lau~\cite{ChanL12} studied linear and semidefinite
relaxations; among other results they gave, for unit weights, a polynomial-size linear
program with integrality gap at most $(k+1)/2$ for constant $k$, and showed that the Lovász
$\vartheta$-function has gap at most $(k+1)/2$. \prob{Maximum Weight Independent Set} in claw-free graphs (that is, $K_{1,3}$-free graphs, the case $k=2$) is solvable in polynomial time~\cite{Minty80,Sbihi80}; Faenza, Oriolo, and
Stauffer~\cite{FaenzaOS14} gave an $O(n^3)$ algorithm.

\paragraph{Organization.} Section~\ref{sec:prelim} fixes notation.
Section~\ref{sec:framework} defines the relaxation, the potential, and the algorithm, and
reduces the analysis to showing that the descent finds a cheap commitment, which we prove
for unit weights in Section~\ref{sec:unweighted} and for general weights in
Section~\ref{sec:weighted}.
Section~\ref{sec:clawfree} treats $K_{1,k+1}$-free graphs,
Section~\ref{sec:matroids} treats matroid intersection and $k$-matchoids,
Section~\ref{sec:parity} treats matroid $k$-parity, Section~\ref{sec:parity-ptas} gives the
approximation scheme for weighted matroid parity, Section~\ref{sec:hardness} proves the
hardness result, and Section~\ref{sec:oracle-lower} proves the lower bound in the oracle
model.

\section{Preliminaries}\label{sec:prelim}

\paragraph{Problems.}
We use the language of hypergraphs. A hypergraph $H=(V,E)$ has a finite vertex set $V$
and a finite list $E$ of subsets of $V$, called edges; the list may contain the same subset
more than once. It has \emph{rank} $k$ if every edge has at most $k$ vertices. A
\emph{matching} is a set of pairwise disjoint edges. Given weights $w\colon E\to\mathbb
Q_{\ge0}$, we write $w(P)=\sum_{e\in P}w_e$ for a set $P$ of edges and $\OPT(H)$ for the
maximum weight of a matching. In \kSP{}, the input is a hypergraph of rank $k$ with
weights, given by listing its edges, and the goal is a matching of maximum weight; the
input sets are the edges. \kDM{} is the special case in which $V$ is partitioned into $k$
parts $V_1,\dots,V_k$ and every edge contains exactly one vertex of each part. In the
unweighted versions, every weight is $1$, and we write $\nu(H)$ for the maximum size of a
matching.

Edges of weight zero can be discarded. Empty edges are disjoint from every edge, so we may
remove them and add them back to the output at the end. Hence, we assume throughout that all
edges are nonempty and have positive weight, and that $E\ne\emptyset$; otherwise the output
consists of the empty edges alone. We
write $n=|E|$. An algorithm has \emph{approximation ratio} $\rho\ge1$ if it always returns
a matching $P$ with $w(P)\ge\OPT(H)/\rho$.

\paragraph{Matroids and matchoids.} A \emph{matroid} $M$ on a finite ground set $F$ is
given by a nonempty family of \emph{independent} subsets of $F$ that is closed under taking
subsets and satisfies the \emph{exchange property}: if $I$ and $J$ are independent and
$|I|<|J|$, then $I\cup\{e\}$ is independent for some $e\in J\setminus I$. Equivalently, a
nonempty family closed under subsets is a matroid if and only if, for every nonnegative weight
function on $F$, the greedy algorithm, which scans the elements in order of nonincreasing weight and
keeps each element whose addition preserves independence, returns a maximum-weight
independent set~\cite{Rado57,Edmonds71}. The \emph{rank} $r(A)$ of a set $A\subseteq F$ is
the largest size of an independent subset of $A$; all maximal independent subsets of $A$
have this size, and the greedy algorithm finds one. A \emph{loop} is an element $e$ with
$r(\{e\})=0$, and two non-loops are \emph{parallel} if they form a dependent pair. The
\emph{contraction} $M/A$ is the matroid on $F$ with rank function $B\mapsto r(A\cup B)-r(A)$; the
elements of $A$ are loops of it. A matroid is
accessed through an \emph{independence oracle}, which decides whether a given subset of $F$
is independent; ranks, in $M$ and in its contractions, are then computed by the greedy
algorithm with $O(|F|)$ oracle calls.

A \emph{$k$-matchoid} on a finite set $E$ of \emph{items} is a family of matroids
$M_1,\dots,M_s$, where $M_i$ has ground set $E_i\subseteq E$ and every item lies in at most
$k$ of the sets $E_i$. A set $I\subseteq E$ is \emph{feasible} if $I\cap E_i$ is independent
in $M_i$ for every $i$. In weighted $k$-\prob{Matchoid}, the input consists of the items, their
weights $w\in\mathbb Q_{\ge0}^E$, the sets $E_i$ listed explicitly, and an independence oracle
for each $M_i$; the goal is a feasible set of maximum weight. Matchoids go back to
Jenkyns~\cite{Jenkyns74}; $k$-matchoids appear, for example, in local search~\cite{LeeSV10}, in linear programming
relaxations~\cite{CongZ26}, in streaming~\cite{ChekuriGQ15,FeldmanKK18} and in online
selection~\cite{MacRuryNV26}. The case $s=k$ and $E_1=\dots=E_k=E$ is weighted
$k$-\prob{Matroid Intersection}. \kSP{} is the $k$-matchoid whose items are the edges of
the hypergraph and which has, for every vertex $v$, the matroid of rank $1$ on the edges
containing $v$, in which a set is independent if it has at most one element; feasible sets
are exactly the matchings, and an edge lies in at most $k$ of the ground sets. For \kDM,
grouping these matroids by part gives $k$ partition matroids on all edges, so \kDM{} is a
special case of $k$-\prob{Matroid Intersection}. Unweighted
versions have unit weights. The \emph{input length} $N$ of an instance of
$k$-\prob{Matchoid} is the total encoding length of the weights and of the lists $E_i$,
and each oracle call counts as one step. A randomized algorithm has approximation ratio
$\rho$ with probability $2/3$ if it always returns a feasible set and, with probability at
least $2/3$, one of weight at least $\OPT/\rho$. Only Sections~\ref{sec:matroids}, \ref{sec:parity}, \ref{sec:parity-ptas}, and~\ref{sec:oracle-lower}
use matroids.

\paragraph{Running time.} We discard the vertices that lie in no edge and number the rest
$1,\dots,|V|$, so that $|V|\le kn$; this can be arranged by sorting. We count arithmetic
operations and comparisons on rational numbers, and the evaluation of $\lfloor\log_2
w\rfloor$ for a weight $w$. Exponentials and logarithms are approximated by series, with
$O(\log n)$ operations each (Section~\ref{sec:roc}). Apart from $O(n\log n)$ operations on
the input weights and one comparison of sums of input weights in Section~\ref{sec:weighted},
every number that our algorithms for \kSP{} and claw-free graphs use has
$O(\log n)$ bits, where the constant in the $O$-term depends only on $k$. Thus, in the word
RAM with words of $\Theta(\log n)$ bits and weights that fit into a constant number of
words, our operation counts bound the running time up to a factor that depends only on $k$. In
Sections~\ref{sec:matroids} and~\ref{sec:parity}, we count bit operations together with the
operations of the dynamic oracle model (Definition~\ref{def:dynamic}), and in
Section~\ref{sec:parity-ptas} bit operations and independence queries.

\paragraph{Conflicts.}
Two edges $e,f$ \emph{conflict} if $e\cap f\ne\emptyset$; in particular every edge
conflicts with itself. We encode this relation by the symmetric $0/1$ matrix $C$ indexed by
$E$, with $C_{ef}=1$ if and only if $e$ and $f$ conflict. For a set $P\subseteq E$, we write
\[
  N[P]=\{f\in E:\ f \text{ conflicts with some } e\in P\}
\]
for its closed neighborhood; note that $P\subseteq N[P]$. For a single edge, we write
$N[e]=N[\{e\}]$. Apart from the local solver of Lemma~\ref{lem:solver}, the following simple fact is
the only property of rank-$k$ hypergraphs that our algorithm uses
(see Section~\ref{sec:clawfree}).

\begin{fact}\label{fact:local}
Let $P\subseteq E$. Every matching $Q\subseteq N[P]$ has at most $k|P|$ edges.
\end{fact}
\begin{proof}
Every edge of $Q$ contains a vertex of $\bigcup_{e\in P}e$, and distinct edges of $Q$ are
disjoint, so they contain distinct such vertices. There are at most $k|P|$ of them.
\end{proof}

The case $|P|=1$ of Fact~\ref{fact:local} gives the classical guarantee of the greedy
algorithm, which we use for small $k$ in Section~\ref{sec:weighted}: if edges are
scanned in order of nonincreasing weight and each edge is added when it is disjoint from
all edges added before, the result has weight at least $\OPT(H)/k$. Indeed, each edge $o$
of an optimal matching is either added or meets an edge added before it, of weight at least
$w_o$, and each added edge meets at most $k$ edges of the optimal matching.

\paragraph{Vectors.}
For a vector $z\in\mathbb R^{E'}$ on a set $E'\subseteq E$ and for $U\subseteq E'$, we
write $z(U)=\sum_{e\in U}z_e$ and $\supp(z)=\{e:z_e\ne0\}$. For $W\subseteq E'$, the
vector $z|_W$ agrees with $z$ on $W$ and is zero elsewhere.

\section{The relaxation, the potential, and the algorithm}\label{sec:framework}

Throughout this section, $H=(V,E)$ is a hypergraph of rank $k\ge2$ whose weights lie in
$[1,B]$ for an integer $B\ge1$ and are integer multiples of $1/J$ for an integer $J\ge1$; for
unit weights $B=J=1$. Section~\ref{sec:weighted} reduces arbitrary weights to this case. The
algorithm has three parameters: an integer $\ell\ge2$, which will be about $\sqrt k$; a
rational $A>0$; and an integer $h\ge0$. The algorithm repeatedly adds a small matching to its
output and discards the edges that conflict with it; $A$ is the cost per unit of weight
that it accepts for such a commitment, and $h$ bounds the number of steps of the search for
one.
Sections~\ref{sec:unweighted} and~\ref{sec:weighted} choose $A$ and $h$.

\subsection{The neighborhood relaxation}

The relaxation asks for a fractional matching $y$ that, in the closed neighborhood of
every small matching, is the vector of marginals of a probability distribution over
matchings. Formally, $\mathrm{LP}(b)$ has a variable $y_e$ for each edge and maximizes
$\sum_{e\in E}w_ey_e$ subject to the following constraints: for every matching $P$ with
$1\le|P|\le b$ there is a probability distribution $\mu_P$ on the matchings contained in
$N[P]$ such that
\[
  \Pr_{Q\sim\mu_P}[e\in Q]=y_e\qquad\text{for every }e\in N[P].
\]
These constraints are linear once the probabilities $\mu_P(Q)$ are introduced as
variables. By Fact~\ref{fact:local}, every matching contained in $N[P]$ has at most
$k|P|\le kb$ edges, so $\mathrm{LP}(b)$ has at most $(n+1)^{(k+1)b+1}$ variables and
constraints.

The edges through a given vertex of an edge $e$ lie in $N[e]$, and a matching contains
at most one of them. Hence, the constraint for $P=\{e\}$ implies the degree constraint of the
standard relaxation of \kSP{} at every vertex of $e$, so $\mathrm{LP}(b)$ is at least as
strong as that relaxation. More generally, if $\mathcal K$ is a family of pairwise intersecting edges
and $e\in\mathcal K$, then $\mathcal K\subseteq N[e]$ and every matching contains at most one
edge of $\mathcal K$, so $y(\mathcal K)\le1$. This rules out the projective-plane instances
on which the standard relaxation and its Sherali--Adams lifts have large integrality
gaps~\cite{FurediKS93,ChanL12}.

Our algorithm does not solve $\mathrm{LP}(b)$, whose size is $n^{\Theta(kb)}$ for the values
of $b$ that we need. It needs local distributions only in the neighborhoods of the few
matchings that its rounding procedure visits, and it computes them when they are needed
(Section~\ref{sec:roc}). We analyze the rounding against this relaxation, and
Corollary~\ref{cor:gap} bounds its integrality gap. We record its two relevant
properties.

\begin{lemma}\label{lem:lp}
The optimum of $\mathrm{LP}(b)$ is at least $\OPT(H)$. Moreover, every feasible solution $y$
has the following properties.
\begin{enumerate}[label=(\alph*)]
\item $\sum_{f\in N[e]}y_f\le k$ for every edge $e$.
\item Let $P$ be a matching with $|P|\le b$, let $U\subseteq N[P]$, and let $q\in\mathbb
R^U$ satisfy $0\le q_e\le y_e$ for all $e\in U$. There is a probability distribution on
matchings $Q\subseteq U$ with $\Pr[e\in Q]=q_e$ for every $e\in U$.
\end{enumerate}
\end{lemma}
\begin{proof}
Let $P^*$ be a maximum-weight matching. Setting $y$ to the indicator vector of $P^*$ and
letting $\mu_P$ be the point mass on $P^*\cap N[P]$ gives a feasible solution of value
$w(P^*)$. For (a), draw $Q\sim\mu_{\{e\}}$. Then $\sum_{f\in N[e]}y_f=\E|Q|\le k$ by
Fact~\ref{fact:local}. For (b), draw $Q'\sim\mu_P$ and keep each edge $e\in Q'\cap U$
independently with probability $q_e/y_e$; edges with $y_e=0$ never occur in $Q'$. The kept
edges form a matching $Q\subseteq U$, and $\Pr[e\in Q]=y_e\cdot q_e/y_e=q_e$.
\end{proof}

\subsection{The potential}

The rounding procedure receives a vector $x\in[0,1]^E$. Let $E_x=\supp(x)$ and
$X=\sum_ew_ex_e$. We assume the analogue of Lemma~\ref{lem:lp}(a):
\begin{equation}\label{eq:cap}
  \sum_{f\in N[e]\cap E_x}x_f\ \le\ k\qquad\text{for every }e\in E_x .
\end{equation}
The procedure maintains a vector $z\ge0$ on $E_x$ and the potential
\[
  \Phi(z)\;=\;2\sum_{e}w_ez_e\;-\;\sum_{e,f}K_{ef}\,z_ez_f\;-\;\ell\sum_{e}\frac{w_ez_e^2}{x_e},
  \qquad K_{ef}=C_{ef}\,\frac{w_e+w_f}{2},
\]
where all sums range over $E_x$ and the middle sum is over ordered pairs, including
$e=f$. For unit weights $K=C$, and on the indicator vector of a matching $P$ the first two
terms equal $2|P|-|P|=|P|$. On a fractional vector, the middle term charges every ordered
pair of conflicting edges, weighted by the average of the two weights
(Section~\ref{sec:weighted} uses this symmetry). The analysis considers local matchings
whose marginals are $\ell z$, and these are available only when $\ell z\le x$. We therefore
keep $z\le x/\ell$. The last term of $\Phi$ is a penalty that makes this cap harmless: when
$z_e=x_e/\ell$, the penalty alone makes the derivative in $z_e$ nonpositive, so increasing
$\Phi$ never pushes against the cap.

We call $d_e(z)=\sum_fK_{ef}z_f$ the \emph{load} of $e$ and set
$g_e(z)=d_e(z)+\ell w_ez_e/x_e$, so that
\[
  \frac{\partial\Phi}{\partial z_e}=2\big(w_e-g_e(z)\big).
\]
We omit the argument $z$ when it is clear. The procedure starts at $z=x/(k+\ell)$.

\begin{lemma}\label{lem:init}
$\Phi\big(x/(k+\ell)\big)\ge X/(k+\ell)$.
\end{lemma}
\begin{proof}
Since $C$ is symmetric, $\sum_{e,f}K_{ef}x_ex_f=\sum_{e,f}C_{ef}w_ex_ex_f=\sum_e w_ex_e
\sum_{f\in N[e]}x_f\le kX$ by~\eqref{eq:cap}. Also
$\ell\sum_ew_ex_e^2/x_e=\ell X$. Therefore
$\Phi(x/(k+\ell))\ge 2X/(k+\ell)-(k+\ell)X/(k+\ell)^2=X/(k+\ell)$.
\end{proof}

\paragraph{Stable vectors.} The \emph{grid} consists of the vectors $z$ on
$E_x$ with $z_e\in\{x_ej/(\ell(k+\ell)):j=0,1,\dots,k+\ell\}$ for every $e$. Every grid vector
satisfies $0\le z\le x/\ell$, and the starting vector $x/(k+\ell)$ is on the grid (take
$j=\ell$). A grid vector $z$ is \emph{stable} if
\begin{equation}\label{eq:stable}
  |w_e-g_e(z)|\le \frac{w_e}{\ell}\qquad\text{for every }e\in\supp(z).
\end{equation}
A stable vector is an approximate stationary point of $\Phi$ on its support. The procedure
\Stabilize{} (Algorithm~\ref{alg:stabilize}) finds one by coordinate ascent: while some
$e\in\supp(z)$ violates \eqref{eq:stable}, it moves $z_e$ by one grid step,
$x_e/(\ell(k+\ell))$, in the direction of the sign of $w_e-g_e(z)$.

\begin{lemma}\label{lem:stabilize}
Let $x_{\min}$ be the smallest positive coordinate of $x$. Started at a grid vector,
\Stabilize{} stays on the grid, increases $\Phi$ at every step, never enlarges the support,
and stops after a number of steps polynomial in $n$, $k$, $B$, $\ell$, and $1/x_{\min}$. It
returns a stable vector.
\end{lemma}
\begin{proof}
Suppose $e\in\supp(z)$ violates \eqref{eq:stable} and let $\theta=x_e/(\ell(k+\ell))$. If
$w_e-g_e>w_e/\ell$, then $z_e<x_e/\ell$, because $z_e=x_e/\ell$ would give $g_e\ge\ell
w_ez_e/x_e=w_e$. So an increase by $\theta$ stays on the grid. A decrease stays on the grid
because $z_e>0$. Expanding the quadratic, a step of $\pm\theta$ changes $\Phi$ by
\[
  2\theta\,|w_e-g_e|-\theta^2\big(K_{ee}+\ell w_e/x_e\big)
  \;=\;2\theta\,|w_e-g_e|-\theta\,w_e\cdot \theta(1+\ell/x_e).
\]
Since $x_e\le1$ and $k+\ell\ge\ell+1$, we have
$\theta(1+\ell/x_e)=x_e/(\ell(k+\ell))+1/(k+\ell)\le (\ell+1)/(\ell(k+\ell))\le1/\ell$.
Together with $|w_e-g_e|>w_e/\ell$, this shows that $\Phi$ increases by more than $\theta
w_e/\ell\ge x_{\min}/(\ell^2(k+\ell))$. A coordinate that reaches zero is never moved again,
so the support does not grow. On the grid $|\Phi|\le 2nB+n^2B+\ell nB$, so the number of
steps is polynomial.
\end{proof}

\subsection{The cost of a commitment}

When the algorithm commits to a matching $S$, it discards every edge that conflicts with
$S$ by setting its coordinate to zero. For a vector $z$ with support $Z$ and for $U\subseteq
Z$, we call
\[
  D_z(U)=\Phi(z)-\Phi(z|_{Z\setminus U})
\]
the \emph{deletion cost} of $U$. The next lemma expresses it through the interaction
$\mathcal I_z(U)=\sum_{e,f\in U}K_{ef}z_ez_f$ inside $U$ (again over ordered pairs).

\begin{lemma}\label{lem:deletion}
Let $z\ge0$ have support $Z$ and let $U\subseteq Z$. Then
\[
  D_z(U)=\mathcal I_z(U)+\sum_{e\in U}z_e\big(w_e-d_e\big)+\sum_{e\in U}z_e\big(w_e-g_e\big).
\]
In particular, if $z$ is stable, then $D_z(U)\le \mathcal I_z(U)+\sum_{e\in
U}z_e(w_e-d_e)+\frac1\ell\sum_{e\in U}w_ez_e$.
\end{lemma}
\begin{proof}
Write $u=z|_U$ and $u'=z|_{Z\setminus U}$, so that $z=u+u'$. Then
\[
  \Phi(z)-\Phi(u')=2\sum_{e\in U}w_ez_e-2u^{\top}Ku'-u^{\top}Ku-\ell\sum_{e\in
  U}\frac{w_ez_e^2}{x_e}.
\]
Since $\sum_{e\in U}z_ed_e=u^{\top}Kz=u^{\top}Ku'+\mathcal I_z(U)$, the right-hand side equals
$\mathcal I_z(U)+\sum_{e\in U}z_e(2w_e-2d_e-\ell w_ez_e/x_e)$, which is the claimed expression. The
inequality follows from \eqref{eq:stable}.
\end{proof}

The interaction enters with a positive sign: $\Phi(z)-\Phi(z|_{\supp(z)\setminus U})$
contains $\mathcal I_z(U)$ once with a negative sign, while each of the sums $\sum_{e\in
U}z_ed_e$ and $\sum_{e\in U}z_eg_e$ in the lemma contains it once, so one copy is added
back.

\subsection{Rounding by descent}\label{sec:descent}

Fix a stable vector $z\ne0$. A \emph{group} is a nonempty matching $S\subseteq\supp(z)$
whose edges all have the same weight, which we denote by $a_S$; for unit weights every
nonempty matching in $\supp(z)$ is a group. We write $U_S=N[S]\cap\supp(z)$ and call
$S$ \emph{cheap} if $D_z(U_S)\le A\,w(S)$ and \emph{expensive} otherwise. The rounding
procedure looks for a cheap group by a descent. At an expensive group $S$, it
\emph{requests} a local distribution, that is, a probability distribution on matchings
$Q\subseteq U_S$, given as a finite list of matchings with probabilities, such that
\begin{equation}\label{eq:request}
  \Pr[e\in Q]=\ell z_e\qquad\text{for every }e\in U_S .
\end{equation}
Since $\ell z\le x$, Lemma~\ref{lem:lp}(b) shows that such a distribution exists whenever
$x$ lies below a feasible solution of $\mathrm{LP}(b)$ and $|S|\le b$. The \emph{children}
of $S$ are the groups $\{e\in Q:w_e=a\}$, over all matchings $Q$ in the list with positive
probability and all weights $a$ for which this set is nonempty. The descent moves to a
child whose \emph{score}
\[
  \psi(S)=\frac12\ln t(S)-\frac14\,m(S),\qquad\text{where}\quad
  t(S)=\frac{\sum_{f\in U_S}w_fz_f}{a_S\,|S|}\quad\text{and}\quad
  m(S)=\frac{\sum_{f\in U_S}w_fz_f\ln w_f}{\sum_{f\in U_S}w_fz_f},
\]
is smallest up to an additive error $\eps_\psi$: it chooses a child $S'$ with
$\psi(S')\le\psi(T)+\eps_\psi$ for every child $T$. We set $\eps_\psi=0$ for unit weights,
where $\psi(T)=\frac12\ln t(T)$ is compared through the rational number $t(T)$, and
$\eps_\psi=1/(4\ell)$ otherwise, so that the scores can be computed approximately; this
error is half the decrease of the score guaranteed in each step of the descent
(Section~\ref{sec:weighted}).
Here $t(S)$, the \emph{weight rate} of $S$, is the weighted mass of the neighborhood of $S$
per unit of weight of $S$, and $m(S)$ is the average of $\ln w_f$ over $f\in U_S$, weighted
by $w_fz_f$. For unit weights
$m(S)=0$, and the descent moves to the child with the smallest neighborhood mass per edge. Section~\ref{sec:unweighted} explains why this choice leads to a cheap group, and
Section~\ref{sec:weighted} why the term $m(S)$ is needed for general weights. The
coefficients come from that analysis: an arithmetic--geometric mean step with weights
$\frac12,\frac14,\frac14$ produces the term $\frac12\ln t(S)$ and two terms with coefficient
$\frac14$, and $-\frac14m(S)$ cancels, in expectation over the children, the logarithms of
the weights that one of them contributes.
Algorithms~\ref{alg:main}--\ref{alg:stabilize} state the procedure.

\begin{algorithm}[ht]
\caption{$\Round{}(x)$: rounding a vector $x\in[0,1]^E$ that
satisfies~\eqref{eq:cap}}\label{alg:main}
\begin{algorithmic}[1]
\State $z\gets x/(k+\ell)$; \ $\mathcal P\gets\emptyset$
\Loop
  \State $z\gets\Stabilize(z)$ \label{line:stab}
  \If{$z=0$} \Return $\mathcal P$ \EndIf
  \State $S\gets\Descend{}(z)$ \label{line:descend}
  \State $\mathcal P\gets\mathcal P\cup S$; \ $z\gets z|_{\supp(z)\setminus N[S]}$
  \label{line:commit}
\EndLoop
\end{algorithmic}
\end{algorithm}

\begin{algorithm}[ht]
\caption{$\Descend{}(z)$: search for a cheap group at a stable vector
$z\ne0$}\label{alg:descend}
\begin{algorithmic}[1]
\State $S\gets\{e\}$ for an arbitrary $e\in\supp(z)$
\For{$i=0,1,\dots,h$}
  \If{$D_z(U_S)\le A\,w(S)$} \Return $S$ \EndIf
  \State request a distribution on matchings $Q\subseteq U_S$
  satisfying~\eqref{eq:request} \label{line:request}
  \State $S\gets$ a child of $S$ whose score is smallest up to $\eps_\psi$ \label{line:child}
\EndFor
\State \textbf{fail}
\end{algorithmic}
\end{algorithm}

\begin{algorithm}[ht]
\caption{$\Stabilize(z)$: coordinate ascent on the grid}\label{alg:stabilize}
\begin{algorithmic}[1]
\While{some $e\in\supp(z)$ has $|w_e-g_e(z)|>w_e/\ell$}
  \State $z_e\gets z_e+\operatorname{sgn}\big(w_e-g_e(z)\big)\cdot x_e/(\ell(k+\ell))$
\EndWhile
\State \Return $z$
\end{algorithmic}
\end{algorithm}

By Fact~\ref{fact:local}, the group visited in iteration $i$ of \Descend{} has at most
$k^i\le k^h$ edges. For given $k$ and $\ell$, we say that the pair $(A,h)$ is \emph{valid} for a class
of weighted hypergraphs of rank $k$ if, for every hypergraph in the class, every $x$ satisfying~\eqref{eq:cap},
every stable vector $z\ne0$, and all distributions satisfying~\eqref{eq:request} supplied
to the requests, \Descend{} returns before reaching the \textbf{fail} line.
Sections~\ref{sec:unweighted} and~\ref{sec:weighted} exhibit valid pairs with
$A=1/4+o(1)$. The request in iteration $h$ serves only the analysis, which needs the
distribution at the last group to bound $t(S)$ from below; in the algorithm of
Section~\ref{sec:roc}, a request that it fails to answer yields a cut.

\begin{lemma}\label{lem:framework}
Let $(A,h)$ be valid for a class containing $H$, and suppose that $x$ satisfies~\eqref{eq:cap} and that every request
is answered by a distribution satisfying~\eqref{eq:request}. Then \Round{} returns a
matching $\mathcal P$ with $w(\mathcal P)\ge X/(A(k+\ell))$.
\end{lemma}
\begin{proof}
The support of $z$ only shrinks. When $S$ is committed, all edges conflicting with $S$
leave the support, and every group committed later lies in the support. Hence, the edges
of $\mathcal P$ are pairwise disjoint. Each commitment removes at least one edge from the
support, so there are at most $n$ iterations.

By Lemma~\ref{lem:stabilize}, $\Phi$ does not decrease in line~\ref{line:stab}. In
line~\ref{line:commit}, $\Phi$ decreases by exactly $D_z(U_S)$, since the coordinates of
$N[S]$ outside $U_S$ are already zero, and this is at most $A\,w(S)$ because
\Descend{} returns only cheap groups. The procedure ends at $z=0$, where $\Phi=0$.
Summing over all iterations and applying Lemma~\ref{lem:init} gives
$A\,w(\mathcal P)\ge\Phi(x/(k+\ell))\ge X/(k+\ell)$.
\end{proof}

\subsection{Round or cut}\label{sec:roc}

It remains to supply a vector $x$ that satisfies~\eqref{eq:cap} and has value close to
$\OPT(H)$, together with the distributions requested by \Descend{}. We use the
round-or-cut approach~\cite{CarrFLP00}: the algorithm keeps a candidate vector $y$, and
whenever it fails to answer a request, it obtains a linear inequality that separates $y$ from an
optimal matching and moves $y$ closer to that matching. We first show how to answer a
single request.

\paragraph{A local solver.} The requests are answered with the help of an exact algorithm
for maximum-weight matching inside a neighborhood, where every matching is small.

\begin{lemma}\label{lem:solver}
Let $\Delta\ge1$ be an integer. After a preprocessing step with $2^{O(\Delta)}\,n\log n$
operations, the following holds. For every matching $S$ with $k^2|S|\le\Delta$, every
$U\subseteq N[S]$, and every $w'\in\mathbb Q_{\ge0}^U$, a matching $Q\subseteq U$ maximizing
$w'(Q)$ can be found deterministically with $2^{O(\Delta)}\,k|U|\log n$ operations.
\end{lemma}
\begin{proof}
We use color coding~\cite{AlonYZ95}. By Fact~\ref{fact:local}, every matching in $U$ has at
most $k|S|$ edges, and hence covers at most $k^2|S|\le\Delta$ vertices. A family $\mathcal
C$ of functions from $\{1,\dots,|V|\}$ to $\{1,\dots,\Delta\}$ is \emph{$\Delta$-perfect} if
for every set of at most $\Delta$ vertices some function in $\mathcal C$ is injective on it.
Naor, Schulman, and Srinivasan~\cite{NaorSS95} construct a $\Delta$-perfect family of size
$\mathrm e^\Delta\Delta^{O(\log\Delta)}\log|V|$ in time
$\mathrm e^\Delta\Delta^{O(\log\Delta)}|V|\log|V|$, where $\mathrm e$ is Euler's number;
this is the preprocessing step, and $|V|\le kn$.

For each $\chi\in\mathcal C$, discard the edges of $U$ that contain two vertices of the
same color under $\chi$, and compute, by dynamic programming over the remaining edges with
a table indexed by the subsets of $\{1,\dots,\Delta\}$, a family of edges with maximum value
of $w'$ among those whose color sets are pairwise disjoint. Such a family is a matching. If
$\chi$ is injective on the vertices covered by a matching $Q^*\subseteq U$ that maximizes
$w'$, then $Q^*$ is one of the families considered, so the best family over all
$\chi\in\mathcal C$ maximizes $w'$. The dynamic program for one $\chi$ takes
$O(2^\Delta k|U|)$ operations.
\end{proof}

\paragraph{Answering a request.} The following lemma answers a request at a group $S$ with
targets $q=\ell z|_{U_S}$, or finds a separating vector. Here $y$ is the candidate vector
maintained by the algorithm below, and $x$ is obtained from $y$ by rounding down; the slack
$y_e\ge x_e+\tau$ gives the separating inequality a margin of $\tau/2$.

\begin{lemma}\label{lem:request}
Let $\tau\in(0,1)$, let $x,y\in[0,1]^E$ satisfy $y_e\ge x_e+\tau$ for every $e\in E_x$, let
$S$ be a matching, let $U\subseteq N[S]\cap E_x$ be nonempty, and let $q\in\mathbb Q^U$
satisfy $0\le q_e\le x_e$. Suppose that the preprocessing of Lemma~\ref{lem:solver} has
been done for some $\Delta\ge k^2|S|$, and let $M=\lceil64\ln(2n)/\tau^2\rceil$. There is a
deterministic algorithm that, using at most $M$ calls to the local solver of
Lemma~\ref{lem:solver} and $O(Mn\log(n/\tau))$ further operations, returns one of the
following:
\begin{enumerate}[label=(\roman*)]
\item a list of at most $M(k|S|+1)$ matchings contained in $U$ with probabilities, under
which $\Pr[e\in Q]=q_e$ for every $e\in U$;
\item a vector $v\in\mathbb R^E$ with $\|v\|_2\le1$ such that $v\cdot(y-\mathbf 1_O)\ge
\tau/2$ for every matching $O$, where $\mathbf 1_O$ is the indicator vector of $O$.
\end{enumerate}
\end{lemma}
The procedure is the multiplicative-weights method~\cite{AroraHK12}. It keeps a probability
distribution on $U$ that concentrates on the edges where the matchings found so far fall
short of a target $\alpha$ slightly above $x$. If no matching in $U$ does better than
$\alpha$ on average over this distribution, the distribution gives a separating inequality.
Otherwise, after $M$ rounds every shortfall is at most a small fraction of $M$, so the
average of the matchings found nearly dominates $\alpha$. The gap $\tau/2$ between $\alpha$
and $x$ pays for three errors of $\tau/8$ each: the step size of the method, the
approximate computation of the distribution, and the regret term, which is where the
choice of $M$ enters. The remaining $\tau/8$ makes the average strictly larger than $x$.

\begin{proof}
Let $\alpha_e=x_e+\tau/2$ for $e\in U$, so that $0\le\alpha_e\le y_e-\tau/2\le1$, and let
$\lambda=\tau/8$. The algorithm maintains a list of matchings in $U$ and, for every $e\in
U$, the \emph{shortfall} $\Gamma_e=s\alpha_e-c_e$, where $s$ is the length of the list and
$c_e$ is the number of matchings in the list that contain $e$; initially the list is empty
and $\Gamma=0$. Let $p$ be the probability vector on $U$ with $p_e$ proportional to
$\exp(\lambda\Gamma_e)$. In each of $M$ rounds, the algorithm computes a probability vector
$\tilde p$ on $U$ with $\|\tilde p-p\|_1\le\tau/8$, as described at the end of the proof,
and uses the local solver to find a matching $P\subseteq U$ maximizing $\tilde
p\cdot\mathbf 1_P$. If $\tilde p\cdot\mathbf 1_P<\tilde p\cdot\alpha$, it stops and returns
$v=\tilde p$, extended by zeros. Otherwise, it appends $P$ to the list, which adds the vector
$\alpha-\mathbf 1_P$ to $\Gamma$.

Suppose that the algorithm returns $v$ in some round. Then $\|v\|_2\le\|v\|_1=1$. For every
matching $O$, the set $O\cap U$ is a matching in $U$, so $\tilde p\cdot\mathbf 1_O\le\tilde
p\cdot\mathbf 1_P<\tilde p\cdot\alpha$, and since $y_e\ge\alpha_e+\tau/2$ on $U$ and $\tilde
p$ sums to $1$,
\[
  v\cdot(y-\mathbf 1_O)\ >\ \tilde p\cdot(\alpha+\tau/2)-\tilde p\cdot\alpha=\frac\tau2 .
\]

Suppose now that all $M$ rounds are completed, and let $W=\sum_{e\in
U}\exp(\lambda\Gamma_e)$. Consider a round with matching $P$ and write $\varphi=\alpha-\mathbf
1_P$. Then $|\varphi_e|\le1$, because $\alpha_e\in[0,1]$, and $\tilde p\cdot\varphi\le0$; hence
$p\cdot\varphi\le\|p-\tilde p\|_1\le\tau/8$. Since $|\lambda\varphi_e|\le1$, we have
$\exp(\lambda\varphi_e)\le1+\lambda\varphi_e+\lambda^2\varphi_e^2\le1+\lambda\varphi_e+\lambda^2$,
so the round replaces $W$ by
\[
  \sum_{e\in U}\exp(\lambda\Gamma_e+\lambda\varphi_e)\ \le\ W\big(1+\lambda\,p\cdot\varphi+\lambda^2\big)\
  \le\ W\exp\big(\lambda\tau/8+\lambda^2\big)=W\exp\big(\lambda\tau/4\big).
\]
Initially $W=|U|\le n$. Hence, at the end, for every $e\in U$, $\exp(\lambda\Gamma_e)\le
W\le n\exp(M\lambda\tau/4)$, that is, $\Gamma_e\le8\ln n/\tau+M\tau/4$. Since
$\Gamma_e=M\alpha_e-c_e$ and $8\ln n/(\tau M)\le\tau/8$ by the choice of $M$, the uniform
distribution on the list has marginals
\[
  \hat q_e=\frac{c_e}M\ \ge\ \alpha_e-\frac\tau4-\frac{8\ln n}{\tau M}\ \ge\
  \alpha_e-\frac{3\tau}8\ >\ x_e\ \ge\ q_e .
\]
To lower the marginals to $q$, draw a matching $P$ from the list and a number $\xi$
uniformly from $[0,1]$, and keep the edges $e\in P$ with $\xi\le q_e/\hat q_e$. Then
$\Pr[e\in Q]=\hat q_e\cdot q_e/\hat q_e=q_e$. For a fixed $P$, the kept set changes only at
the at most $|P|\le k|S|$ thresholds $q_e/\hat q_e$, so it takes at most $k|S|+1$ values.
If the edges of $P$ are ordered by decreasing threshold, these sets are the prefixes of
$P$. The algorithm therefore outputs each $P$ once, with its edges in this order, together
with the probabilities of its at most $k|S|+1$ prefixes, namely $1/M$ times the lengths of
the corresponding intervals of $\xi$.

It remains to compute $\tilde p$. Let $\Gamma^*=\max_e\Gamma_e$ and
$\eta_e=\lambda(\Gamma^*-\Gamma_e)\ge0$, so that $p$ is proportional to the vector $\zeta^*$
with $\zeta^*_e=\exp(-\eta_e)$. The algorithm computes numbers $\zeta_e\in[0,1]$ with
$|\zeta_e-\zeta^*_e|\le\tau/(32n)$ in fixed point, as follows. Let $L_0=\lceil\ln(32n/\tau)\rceil$,
let $R_0$ be the least integer with $R_0!\ge256nL_0/\tau$, and let $\beta$ be the least integer with
$L_0(R_0+2)^22^{-\beta}\le\tau/(256n)$; all three are $O(\log(n/\tau))$. If $\eta_e\ge L_0$, it sets
$\zeta_e=0$, which is correct since $\exp(-L_0)\le\tau/(32n)$. Otherwise, it writes
$\eta_e=\lfloor\eta_e\rfloor+\sigma$ with $\sigma\in[0,1)$, computes $\exp(-\sigma)$ and $\exp(-1)$
by the first $R_0$ terms of their Taylor series, and multiplies the results to obtain
$\exp(-1)^{\lfloor\eta_e\rfloor}\exp(-\sigma)$, rounding the result of every operation down to a
multiple of $2^{-\beta}$. All intermediate values lie in $[0,1]$: the terms decrease, so the partial
sums of the alternating series lie between $0$ and $1$. Each Taylor term is obtained from
the previous one by a multiplication by $\sigma$ or $1$ and a division by an integer, which does
not increase earlier errors, so each of the $\lfloor\eta_e\rfloor+1\le L_0$ factors is computed
with error at most $1/R_0!+(R_0+1)^22^{-\beta}$. Replacing factors in $[0,1]$ by approximations in
$[0,1]$ changes their product by at most the sum of the errors, so the
total error is at most $L_0/R_0!+L_0(R_0+2)^22^{-\beta}\le\tau/(128n)$. This takes $O(\log(n/\tau))$
operations on numbers of $O(\log(n/\tau))$ bits. It sets $\tilde p=\zeta/\sum_e\zeta_e$. The
exact values $\zeta^*_e$ sum to at least $1$, and
$\big\|\zeta/\|\zeta\|_1-\zeta^*/\|\zeta^*\|_1\big\|_1\le2\|\zeta-\zeta^*\|_1/\|\zeta^*\|_1$, as for
any two nonzero nonnegative vectors, so $\|\tilde p-p\|_1\le2n\cdot\tau/(32n)=\tau/16$, within the
required $\tau/8$.
\end{proof}

\paragraph{The algorithm.} Let $\tau=1/(32knB)$, so that $3\tau nB<1/(2k)$, and let
$\gamma=\tau^2/(32n)$, so that rounding $y$ to multiples of $\gamma$ costs less than a third of
the progress of a cut. For a vector $y\in[0,1]^E$, define $x(y)$ by
\[
  x(y)_e=\tau\cdot\max\big\{0,\ \lfloor y_e/\tau\rfloor-1\big\}.
\]
Then $x(y)\le y$, every positive coordinate of $x(y)$ is at least $\tau$, $y_e\ge
x(y)_e+\tau$ whenever $x(y)_e>0$, and $y_e-x(y)_e<2\tau$ for every $e$. Let $P_{\mathrm g}$ be
the matching found by the greedy algorithm of Section~\ref{sec:prelim}, so that
$w(P_{\mathrm g})\le\OPT(H)\le k\,w(P_{\mathrm g})$. The algorithm tries the guesses
$\omega_i=w(P_{\mathrm g})(1+1/(2k))^i$ for $i=0,1,\dots,\lceil(2k+1)\ln k\rceil$. Since
$\ln(1+1/(2k))\ge1/(2k+1)$, the last guess is at least $k\,w(P_{\mathrm g})$, so one of them
satisfies $\omega_i\le\OPT(H)<(1+1/(2k))\,\omega_i$. For each guess $\omega$, it starts from
$y=0$ and makes at most $\lfloor8n/\tau^2\rfloor+1$ \emph{attempts}, one more than the
number of cuts that the proof below allows. An attempt either produces a matching, which
the algorithm records before moving to the next guess, or a vector $v$ with $\|v\|_2\le1$,
called a \emph{cut}. An attempt proceeds as follows.
\begin{enumerate}[label=(\arabic*)]
\item If $w\cdot y<\omega-\tau nB$, the cut is $v=-w/(nB)$.
\item Otherwise, let $x=x(y)$. For every $e\in E_x$, apply Lemma~\ref{lem:request} with
$S=\{e\}$, $U=N[e]\cap E_x$, and $q=x|_U$. If one of these applications returns a vector,
it is the cut.
\item Otherwise, run $\Round{}(x)$, answering every request at a group $S$ by
Lemma~\ref{lem:request} with $U=U_S$ and $q=\ell z|_{U_S}$. If an application returns a
vector, abort; it is the cut. Otherwise, the attempt produces the matching returned by
\Round{}.
\end{enumerate}
After a cut $v$, the algorithm replaces $y$ by $y-(\tau/2)v$, clips every coordinate to
$[0,1]$, and rounds every coordinate down to a multiple of $\gamma$ (to keep bit lengths
bounded). At the end, it returns the heaviest recorded matching.

\begin{theorem}\label{thm:framework}
Let $(A,h)$ be valid for the class of hypergraphs of rank $k$ with weights in $[1,B]$ that
are multiples of $1/J$. On such hypergraphs, the algorithm above returns a matching of weight
at least $(1-1/k)\OPT(H)/(A(k+\ell))$. Its running time is $F(k,B,J,\ell,h,A)\cdot
n^7\log^2n$ for a computable function $F$.
\end{theorem}
\begin{proof}
We first show that every attempt ends with a matching or a cut. Consider an attempt that
reaches step (3). The applications in step (2) all returned distributions, and a
distribution on matchings in $N[e]\cap E_x$ with marginals $x$ shows that $\sum_{f\in N[e]\cap
E_x}x_f=\E|Q|\le k$ by Fact~\ref{fact:local}; so $x$ satisfies~\eqref{eq:cap}. In step (3),
every request is at a group $S\subseteq\supp(z)\subseteq E_x$, with $U_S\subseteq E_x$ and
targets $\ell z\le x$, so Lemma~\ref{lem:request} applies, and every request that does not
produce a cut is answered as in~\eqref{eq:request}. By validity, \Descend{} never fails.
By Lemma~\ref{lem:framework}, every recorded set of edges is a matching, of weight at least
$X/(A(k+\ell))$, where $X=w\cdot x$.

Now consider a guess $\omega$ with $\omega\le\OPT(H)<(1+1/(2k))\,\omega$, and let $O$ be a
maximum-weight matching. We claim that every cut $v$ satisfies $v\cdot(y-\mathbf
1_O)\ge\tau/2$. For a cut from step (1), $\|v\|_2\le\|w\|_2/(nB)\le1$ and $v\cdot(y-\mathbf
1_O)=(\OPT(H)-w\cdot y)/(nB)\ge(\omega-w\cdot y)/(nB)>\tau$. For cuts from steps (2)
and (3), the claim is Lemma~\ref{lem:request}(ii). Consequently, each cut decreases
$\|y-\mathbf 1_O\|_2^2$. Moving to $y-(\tau/2)v$ changes it by $-\tau\,v\cdot(y-\mathbf
1_O)+(\tau^2/4)\|v\|_2^2\le-\tau^2/4$; clipping to $[0,1]$ does not increase the distance to
the $0/1$ vector $\mathbf 1_O$; and rounding a coordinate down by less than $\gamma$ increases
its contribution by at most $2\gamma+\gamma^2\le3\gamma$, for a total of at most $3n\gamma<\tau^2/8$.
Since $\|y-\mathbf 1_O\|_2^2\le n$ initially, there are at most $8n/\tau^2$ cuts, so some
attempt for the guess $\omega$ produces a matching. In that attempt, step (1) did not apply,
so $w\cdot y\ge\omega-\tau nB$, and
\[
  X=w\cdot x\ \ge\ w\cdot y-2\tau nB\ \ge\ \omega-3\tau nB\ \ge\
  \Big(1-\frac1{2k}\Big)\OPT(H)-\frac3{32k}\ \ge\ \Big(1-\frac1k\Big)\OPT(H),
\]
using $\OPT(H)\ge1$. Hence, the recorded matching has weight at least
$(1-1/k)\OPT(H)/(A(k+\ell))$.

It remains to count operations. Below, $O(\cdot)$ hides factors that depend only on
$k,B,J,\ell$ and $h$. We precompute the lists $N[e]$ for all $e$ with $O(n^2)$ operations and
run the preprocessing of Lemma~\ref{lem:solver} once with $\Delta=k^{h+2}$; every group
visited by \Descend{} has at most $k^h$ edges, so this $\Delta$ suffices. There are $O(1)$
guesses, and since $1/\tau=O(n)$, at most $8n/\tau^2+1=O(n^3)$ attempts per guess. We show
that an attempt takes $O(n^4\log^2n)$ operations.
\begin{itemize}
\item An application of Lemma~\ref{lem:request} runs at most $M=O(n^2\log n)$ rounds, each
consisting of one call to the local solver, which takes $O(n\log n)$ operations, and
$O(n\log n)$ further operations. Hence, it takes $O(n^3\log^2n)$ operations. Step (2) makes
at most $n$ applications, and step (3) makes at most $h+1$ for each of the at most $n$
commitments of \Round{}.
\item By Lemma~\ref{lem:stabilize}, applied with $x_{\min}\ge\tau$, each step of
\Stabilize{} increases $\Phi$ by at least $\tau/(\ell^2(k+\ell))$. Since
$2w_ez_e-\ell w_ez_e^2/x_e\le w_ex_e/\ell$ for every $e$, we always have $\Phi\le nB/\ell$.
Over an attempt, $\Phi$ starts nonnegative and decreases only at commitments, by at most
$A\,w(\mathcal P)\le AnB$ in total, so there are $O(n^2)$ steps. A step changes only the
loads of the edges in $N[e]$, so the loads and a list of the coordinates
violating~\eqref{eq:stable} are updated with $O(n)$ operations.
\item At each iteration of \Descend{}, computing $D_z(U_S)$ through
Lemma~\ref{lem:deletion} takes $O(n^2)$ operations. The answer to a request contains at most
$M(k^{h+1}+1)=O(n^2\log n)$ matchings, so $S$ has $O(n^2\log n)$ children, and the score of
a child $T$ is computed from the sums over $U_T$ with $O(n)$ operations. For general
weights, the numbers $\ln w_f$, which take at most $(B-1)J+1$ values, and $\ln t(T)$ are
computed to within $\eps_\psi/3$; the logarithm of a rational number with $O(\log n)$ bits is
obtained to this precision with $O(\log n)$ operations, by extracting the power of two and
summing a series. The chosen child then satisfies the rule in Section~\ref{sec:descent}.
This takes $O(n^3\log n)$ operations per request.
\end{itemize}
Altogether, there are $O(n^7\log^2n)$ operations. All numbers have $O(\log n)$ bits: the
coordinates of $y$, $x$, and $z$ lie on grids with step $\gamma$, $\tau$, and $\tau/(\ell(k+\ell))$;
since $x$ is a multiple of $\tau$, the shortfalls in Lemma~\ref{lem:request} are multiples of
$\tau/2$ bounded by $M$ in absolute value, and $\tilde p$ is a ratio of multiples of $2^{-\beta}$ bounded by $n$, where
$\beta=O(\log n)$; the probabilities in a list are differences of ratios of such
numbers, divided by $M$; and the weights and the guesses are multiples of $1/J$ bounded by
$nB$, times powers of $1+1/(2k)$ with exponents that depend only on $k$.
\end{proof}

\section{Unit weights}\label{sec:unweighted}

In this section, all weights equal $1$. Thus, $B=J=1$, $K=C$, the load of an edge is
$d_e=z(N[e]\cap\supp(z))$, every nonempty matching in $\supp(z)$ is a group, and the score
of a group is $\psi(S)=\frac12\ln t(S)$ with $t(S)=z(U_S)/|S|$. For $\ell\ge2$, let
\[
  A_1(\ell)=\frac{(1+2/\ell)^2(1+1/\ell)^2}{4}.
\]

\begin{theorem}\label{thm:unweighted}
Let $k\ge2$ and $\ell=\lceil\sqrt k\,\rceil$. There is a deterministic algorithm for
unweighted \kSP{} with approximation ratio
\[
  \frac{A_1(\ell)\,(k+\ell)}{1-1/k}\;=\;\frac k4+O(\sqrt k\,),
\]
whose running time on a family of $n$ sets is $F(k)\cdot n^7\log^2n$ for a computable function
$F$.
\end{theorem}

Since $A_1(\ell)=1/4+O(1/\ell)$, we have $A_1(\ell)(k+\ell)=k/4+O(k/\ell+\ell)=k/4+O(\sqrt
k)$, and dividing by $1-1/k$ adds $O(1)$. By Theorem~\ref{thm:framework}, it therefore
suffices to prove the following lemma.

\begin{lemma}\label{lem:descent-unweighted}
For unit weights and every $\ell\ge2$, the pair $(A_1(\ell),2\ell)$ is valid.
\end{lemma}

The proof rests on the next claim, which bounds the neighborhood mass of a local matching
in terms of the mass and the deletion cost of the neighborhood in which it was drawn. For a
set $Q$ of edges and an edge $f$, let $\deg_Q(f)$ be the number of edges of $Q$ that conflict
with $f$.

\begin{claim}\label{cl:step-unweighted}
Let $z$ be stable, let $S$ be a group, and let $Q\subseteq U_S$ be a random matching with
$\Pr[e\in Q]=\ell z_e$ for every $e\in U_S$. Then $\E|Q|=\ell\,z(U_S)$ and
\[
  \E\big[z(N[Q]\cap\supp(z))\big]\ \le\ (\ell+2)\,z(U_S)-\ell\,D_z(U_S).
\]
\end{claim}
\begin{proof}
Write $U=U_S$ and $Z=\supp(z)$. The identity $\E|Q|=\ell z(U)$ is linearity of
expectation. For the inequality, we compare $z(N[Q]\cap Z)=\sum_{f\in Z:\deg_Q(f)\ge1}z_f$
with $\sum_{f\in Z}\deg_Q(f)z_f$, which counts every $f$ with multiplicity. For every edge
$f$,
\[
  \mathbf 1[\deg_Q(f)\ge1]\ \le\ \deg_Q(f)-\big(\deg_Q(f)-1\big)\mathbf 1[f\in U],
\]
as one checks separately for $\deg_Q(f)=0$ and $\deg_Q(f)\ge1$. Multiplying by $z_f$ and
summing over $f\in Z$,
\[
  z(N[Q]\cap Z)\ \le\ \sum_{e\in Q}d_e-\sum_{e\in Q}\sum_{f\in U}C_{ef}z_f+z(U).
\]
Taking expectations, $\E[z(N[Q]\cap Z)]\le\ell\sum_{e\in U}z_ed_e-\ell \mathcal I_z(U)+z(U)$. We
rewrite the first two terms as $\ell z(U)-\ell\big(\mathcal I_z(U)+\sum_{e\in U}z_e(1-d_e)\big)$,
and Lemma~\ref{lem:deletion} bounds the expression in parentheses from below by
$D_z(U)-z(U)/\ell$.
\end{proof}

Dividing the claim by $\E|Q|$ turns it into a statement about the children of $S$. Let
$c=1+2/\ell$ and suppose that $D_z(U_S)=\beta|S|$. Since $\E|Q|=\ell z(U_S)>0$, the list contains a nonempty matching, so $S$ has
children; for unit weights the children are the nonempty matchings in the list, and the one
with the smallest score is the one with the smallest value of
$t(Q)=z(N[Q]\cap\supp(z))/|Q|$. Consider the distribution that picks $Q$ with probability
$|Q|\Pr[Q]/\E|Q|$. Its average of $t(Q)$ is $\E[z(N[Q]\cap\supp(z))]/\E|Q|$, and the
minimum is at most the average. Since $D_z(U_S)/z(U_S)=\beta/t(S)$, the claim gives
\begin{equation}\label{eq:child-unweighted}
  \frac{\beta}{t(S)}+t(S')\ \le\ c\qquad\text{for the child $S'$ of $S$ with the smallest
  score}.
\end{equation}

\begin{proof}[Proof of Lemma~\ref{lem:descent-unweighted}]
Write $A=A_1(\ell)$ and $h=2\ell$. Suppose that \Descend{} visits the groups
$S_0,S_1,\dots,S_h$ and that all of them are expensive, so that each $S_i$ satisfies
$D_z(U_{S_i})=\beta_i|S_i|$ with $\beta_i>A$, and $S_{i+1}$ is the child of $S_i$ with the
smallest score. Write $t_i=t(S_i)$. Inequality~\eqref{eq:child-unweighted} gives
$\beta_i/t_i<c$, and hence $t_i>A/c>1/4$ for every $i\le h$. Moreover, by the
arithmetic--geometric mean inequality,
\[
  c\ \ge\ \frac{\beta_i}{t_i}+t_{i+1}\ \ge\ 2\sqrt{\beta_i\,t_{i+1}/t_i},
  \qquad\text{so}\qquad \frac{t_{i+1}}{t_i}\ \le\ \frac{c^2}{4\beta_i}\ <\
  \frac{c^2}{4A}=\Big(1+\frac1\ell\Big)^{-2}.
\]
At the start, $t_0=z(U_{\{e\}})=d_e\le g_e\le1+1/\ell$ by~\eqref{eq:stable}. Therefore
\[
  \frac14\ <\ t_h\ <\ \Big(1+\frac1\ell\Big)^{1-2h}=\Big(1+\frac1\ell\Big)^{1-4\ell}
  \ \le\ \Big(1+\frac1\ell\Big)^{-3\ell}\ \le\ \frac18,
\]
where the last step uses $(1+1/\ell)^\ell\ge2$. This contradiction shows that
\Descend{} returns a cheap group by iteration $h$.
\end{proof}

\begin{remark}[The threshold $1/4$]\label{rem:quarter}
The only relation between the cost $\beta$ of a group and the growth of $t$ along the descent
is~\eqref{eq:child-unweighted}, $\beta/t(S)+t(S')\le c$. If $\beta\le c^2/4$, it is
satisfied with $t(S)=t(S')=c/2$, so the descent could continue forever at constant mass. Only
for $\beta>c^2/4$ does it force $t$ to shrink geometrically, which is impossible for long
because $t$ is bounded above at the start and below at expensive groups. Since
$c^2/4\to1/4$ as $\ell\to\infty$, this gives the leading constant. The factor $(1+1/\ell)^2$ in
$A_1(\ell)$ is slack that keeps the descent short.
\end{remark}

The descent only uses local distributions at matchings of size at most $k^{2\ell}$. If $x$
lies below a feasible solution $y$ of $\mathrm{LP}(k^{2\ell})$, then $x$
satisfies~\eqref{eq:cap} by Lemma~\ref{lem:lp}(a), and Lemma~\ref{lem:lp}(b) answers every
request. By Lemmas~\ref{lem:framework} and~\ref{lem:descent-unweighted}, \Round{}
then returns a matching of size at least $X/(A_1(\ell)(k+\ell))$. Applying this to $x=y$
bounds the integrality gap of the relaxation.

\begin{corollary}\label{cor:gap}
For unit weights, $k\ge2$, and $\ell=\lceil\sqrt k\,\rceil$, the optimum of
$\mathrm{LP}(k^{2\ell})$ is at most $(k/4+O(\sqrt k))\,\OPT(H)$.
\end{corollary}

The leading constant cannot be improved for any $b$ that depends only on $k$, unless
$\NP\subseteq\BPP$: for fixed $k$ and $b$, $\mathrm{LP}(b)$ has polynomial size and can be
solved in polynomial time, so a gap below $k/(4+\eps)$ would yield an estimate of
$\OPT(H)$ that contradicts Theorem~\ref{thm:hardness}.

\section{Arbitrary weights}\label{sec:weighted}

\begin{theorem}\label{thm:weighted}
For every $k\ge3$, there is a deterministic algorithm for weighted \kSP{} with
approximation ratio
\[
  \frac k4+O\Big(\frac{k\log\log k}{\log k}\Big),
\]
where the constant in the $O$-term is absolute. Its running time on a family of $n$ sets is
$F(k)\cdot n^7\log^2n$ for a computable function $F$.
\end{theorem}

With weights, the cost of a group $S$ is compared with $w(S)=a_S|S|$, and the deletion cost
charges a conflicting pair by the average of its two weights. If the children of a group
have weights very different from its own, then neither the mass nor the weighted mass of
neighborhoods obeys an inequality like~\eqref{eq:child-unweighted}. We therefore track
both, and the score $\psi$ is designed so that it decreases along the descent. The resulting
bound degrades with the ratio $B$ between the largest and the smallest weight and with the
number of distinct weights; Section~\ref{sec:shifting} removes this dependence.

\subsection{Weights in a bounded range}

In this subsection, the weights lie in $[1,B]$ and are multiples of $1/J$, so they take at
most $\kappa=(B-1)J+1$ distinct values. Let $\ell\ge2$ and set
\[
  c=1+\frac{1+\kappa B}{\ell},\qquad
  A_w=\frac{c^2(1+1/\ell)^2}{4},\qquad h_w=\ell\,\big(6+\lceil\log_2B\rceil\big).
\]
For unit weights, $c=1+2/\ell$ and $A_w=A_1(\ell)$. The depth $h_w$ is chosen so that
$h_w/(4\ell)\ge\frac32+\frac14\log_2B$, which the proof of Lemma~\ref{lem:descent-weighted}
uses.

\begin{lemma}\label{lem:descent-weighted}
The pair $(A_w,h_w)$ is valid for the class of hypergraphs of rank $k$ whose weights lie in
$[1,B]$ and are multiples of $1/J$.
\end{lemma}

Fix a stable vector $z\ne0$ and write $Z=\supp(z)$. In addition to the \emph{weight rate}
$t(S)$ of a group $S$, defined in Section~\ref{sec:descent}, we use its \emph{mass rate}
\[
  r(S)=\frac{z(U_S)}{|S|}.
\]
Both are positive, and for unit weights they coincide. The quantity that replaces the neighborhood mass of Section~\ref{sec:unweighted} is
\[
  \sum_{f\in U_S}\frac{a_S+w_f}{2}\,z_f\;=\;a_S|S|\cdot\frac{r(S)+t(S)}{2},
\]
the mass of $U_S$ in which every $f\in U_S$ is counted once, with the coefficient
$K_{ef}=(a_S+w_f)/2$ of any edge $e\in S$ that conflicts with $f$; Claim~\ref{cl:step-weighted}
bounds it for the parts of a local matching.

\begin{claim}\label{cl:rates}
For every group $S$, $t(S)\le2(1+1/\ell)$ and $\ln r(S)\ge\ln t(S)+\ln a_S-m(S)$.
\end{claim}
\begin{proof}
For $e\in S$, we have $\sum_fC_{ef}w_fz_f\le2\sum_fC_{ef}\frac{w_e+w_f}2z_f=2d_e\le2g_e\le
2(1+1/\ell)w_e$ by~\eqref{eq:stable}. Every $f\in U_S$ conflicts with some $e\in S$, so
summing over $e\in S$ gives $\sum_{f\in U_S}w_fz_f\le2(1+1/\ell)a_S|S|$. For the second
inequality, consider the probability distribution on $U_S$ that gives $f$ probability
proportional to $w_fz_f$. The mean of $1/w_f$ under it is $z(U_S)/\sum_{f\in U_S}w_fz_f=
r(S)/(a_St(S))$, and the mean of $\ln(1/w_f)$ is $-m(S)$. By concavity of the logarithm,
$\ln\big(r(S)/(a_St(S))\big)\ge-m(S)$.
\end{proof}

\begin{claim}\label{cl:step-weighted}
Let $S$ be a group and let $Q\subseteq U_S$ be a random matching with $\Pr[e\in Q]=\ell z_e$
for $e\in U_S$. Call the nonempty sets $Q\cap\{e:w_e=a\}$, for the weights $a$, the
\emph{parts} of $Q$; they are groups. Then
\[
  \E\Big[\sum_{T}a_T|T|\cdot\frac{r(T)+t(T)}{2}\Big]
  \ \le\ \ell\Big(c\sum_{e\in U_S}w_ez_e-D_z(U_S)\Big),
\]
where the sum is over the parts $T$ of $Q$.
\end{claim}
\begin{proof}
Write $U=U_S$. Fix a part $T$ and write $a=a_T$. The pointwise inequality in the proof of
Claim~\ref{cl:step-unweighted}, applied to $T$ and multiplied by $\frac{a+w_f}2z_f$, gives
\[
  \sum_{f\in U_T}\frac{a+w_f}2z_f\ \le\ \sum_{f\in Z}\deg_T(f)\frac{a+w_f}2z_f
  -\sum_{f\in U}\big(\deg_T(f)-1\big)\frac{a+w_f}2z_f .
\]
Every edge $e\in T$ has weight $a$, so $\sum_{f\in Z}\deg_T(f)\frac{a+w_f}2z_f=\sum_{e\in
T}d_e$ and $\sum_{f\in U}\deg_T(f)\frac{a+w_f}2z_f=\sum_{e\in T}\sum_{f\in U}K_{ef}z_f$;
here we use that $K_{ef}$ is the average of the two weights. The remaining term,
$\sum_{f\in U}\frac{a+w_f}2z_f$, is at most $B\,z(U)$. Summing over the at most $\kappa$
parts,
\[
  \sum_Ta_T|T|\cdot\frac{r(T)+t(T)}{2}\ \le\ \sum_{e\in Q}d_e
  -\sum_{e\in Q}\sum_{f\in U}K_{ef}z_f+\kappa B\,z(U).
\]
The last term comes from splitting $Q$: each part is corrected for overcounting
separately, so up to $\kappa$ copies of the mass of $U$ remain, one for each part.
In expectation, the first two terms give $\ell\sum_{e\in U}z_ed_e-\ell \mathcal I_z(U)$, which by
Lemma~\ref{lem:deletion} is at most $(\ell+1)\sum_{e\in U}w_ez_e-\ell D_z(U)$. Finally
$z(U)\le\sum_{e\in U}w_ez_e$ because all weights are at least $1$.
\end{proof}

\paragraph{Weighting the children.}
Let $S$ be a group and let $Q$ be drawn from the distribution returned by a request at $S$.
Every child of $S$ is a part of $Q$ for some $Q$ in the list. We define a probability
distribution $\pi_S$ on the children by
\[
  \pi_S(T)=\frac{a_T\,|T|\cdot\Pr[T\text{ is a part of }Q]}{\ell\,a_S|S|\,t(S)}.
\]
The normalization is correct because $\E\sum_Ta_T|T|=\E\,w(Q)=\ell\sum_{e\in
U_S}w_ez_e=\ell a_S|S|t(S)$. Thus, $\pi_S$ draws $Q$ with probability proportional to
$\Pr[Q]\,w(Q)$ and then one of its parts with probability proportional to its weight. First, dividing
Claim~\ref{cl:step-weighted} by $\ell a_S|S|t(S)$ shows that if $D_z(U_S)=\beta\,a_S|S|$, then
\begin{equation}\label{eq:walk-cost}
  \frac{\beta}{t(S)}+\E_{T\sim\pi_S}\Big[\frac{r(T)+t(T)}2\Big]\ \le\ c .
\end{equation}
Second, every edge $e\in Q$ lies in the part of weight $w_e$, so
\begin{equation}\label{eq:walk-rates}
  \E_{T\sim\pi_S}[\ln a_T]=\frac{\E\sum_{e\in Q}w_e\ln w_e}{\ell\,a_S|S|\,t(S)}
  =\frac{\sum_{e\in U_S}w_ez_e\ln w_e}{\sum_{e\in U_S}w_ez_e}=m(S).
\end{equation}

For unit weights $r=t$, and~\eqref{eq:walk-cost} reduces to~\eqref{eq:child-unweighted}
after averaging. With weights, \eqref{eq:walk-cost} bounds the arithmetic mean of $r$ and
$t$, which is at least their geometric mean, and Claim~\ref{cl:rates} bounds $\ln r$ from
below by $\ln t$ plus a term that involves the logarithms of the weights. By~\eqref{eq:walk-rates}, the
choice of $\pi_S$ makes this term cancel in expectation against the term $m(S)$ in the
score.

\begin{claim}\label{cl:descent-step}
Let $S$ be a group with $D_z(U_S)=\beta\,a_S|S|$ for some $\beta>0$, at which a request has
been answered. Then $t(S)>\beta/c$, and the child $S'$ of $S$ chosen by \Descend{}
satisfies
\[
  \psi(S')\ \le\ \psi(S)-\ln\frac{2\sqrt\beta}{c}+\eps_\psi .
\]
\end{claim}
\begin{proof}
The first assertion follows from~\eqref{eq:walk-cost}, since its expectation is positive.
For every child $T$, the weighted arithmetic--geometric mean inequality with weights
$\frac12,\frac14,\frac14$ gives
\[
  \frac{\beta}{t(S)}+\frac{r(T)+t(T)}2
  =\frac12\cdot\frac{2\beta}{t(S)}+\frac14\cdot2r(T)+\frac14\cdot2t(T)
  \ \ge\ 2\sqrt\beta\;t(S)^{-1/2}\,r(T)^{1/4}\,t(T)^{1/4}.
\]
Taking expectations over $T\sim\pi_S$, applying~\eqref{eq:walk-cost}, and using Jensen's
inequality $\E[\exp Y]\ge\exp(\E Y)$, we obtain
\[
  \ln c\ \ge\ \ln(2\sqrt\beta)-\tfrac12\ln t(S)+\tfrac14\E\ln r(T)+\tfrac14\E\ln t(T).
\]
By Claim~\ref{cl:rates} and~\eqref{eq:walk-rates},
$\frac14\E\ln r(T)+\frac14\E\ln t(T)\ge\E\big[\frac12\ln t(T)-\frac14m(T)\big]+\frac14m(S)
=\E\psi(T)+\frac14m(S)$, and $-\frac12\ln t(S)=-\psi(S)-\frac14m(S)$. Hence
$\E_{T\sim\pi_S}\psi(T)\le\psi(S)-\ln(2\sqrt\beta/c)$. Some child has score at most this
average, and the chosen child exceeds the smallest score by at most $\eps_\psi$.
\end{proof}

\begin{proof}[Proof of Lemma~\ref{lem:descent-weighted}]
Write $A=A_w$ and $h=h_w$. Suppose that \Descend{} visits the groups
$S_0,S_1,\dots,S_h$ and that all of them are expensive, so that
$D_z(U_{S_i})=\beta_i\,a_{S_i}|S_i|$ with $\beta_i>A$. Since $2\sqrt{\beta_i}/c>
2\sqrt A/c=1+1/\ell$ and $\eps_\psi=1/(4\ell)$, Claim~\ref{cl:descent-step} gives
$\psi(S_{i+1})<\psi(S_i)-\ln(1+1/\ell)+1/(4\ell)\le\psi(S_i)-1/(4\ell)$ for $i<h$, where we
used $\ln(1+1/\ell)\ge1/(2\ell)$. At the start, Claim~\ref{cl:rates} and $m\ge0$ give $\psi(S_0)\le\frac12\ln
(2(1+1/\ell))\le\frac12\ln3$. At the end, Claim~\ref{cl:descent-step} gives
$t(S_h)>A/c\ge1/4$, and $m(S_h)\le\ln B$, so $\psi(S_h)>-\ln2-\frac14\ln B$. Therefore
\[
  -\ln2-\tfrac14\ln B\ <\ \psi(S_h)\ <\ \tfrac12\ln3-\frac{h}{4\ell}
  \ \le\ \tfrac12\ln3-\tfrac32-\tfrac14\log_2B,
\]
which is false because $\frac12\ln3-\frac32<-\ln2$ and $\log_2B\ge\ln B$.
\end{proof}

Theorem~\ref{thm:framework} and Lemma~\ref{lem:descent-weighted} give the following.

\begin{corollary}\label{cor:bounded}
For weights in $[1,B]$ that are multiples of $1/J$, there is a deterministic algorithm for weighted \kSP{} with approximation ratio $A_w(k+\ell)/(1-1/k)$
and running time $F(k,B,J,\ell)\cdot n^7\log^2n$.
\end{corollary}

\subsection{Removing the dependence on the weights}\label{sec:shifting}

The bound of Corollary~\ref{cor:bounded} is close to $k/4$ only if $\kappa B$ is much
smaller than $\ell\approx\sqrt k$. The following reduction, a variant of the shifting technique~\cite{HochbaumM85,Baker94},
applies such an algorithm to classes of weights spanning a factor of at most $B$, and
separates consecutive classes by a gap so that edges in different classes barely interact.

\begin{lemma}\label{lem:shifting}
Let $L>\delta\ge1$ be integers and $B=2^L$. Suppose that an algorithm has approximation
ratio $\rho$ on rank-$k$ hypergraphs whose weights lie in $[1,B]$ and are multiples of
$1/L$. Then there is an algorithm with approximation ratio
\[
  \frac{\rho/(1-1/L)+k\,2^{-\delta}}{1-\delta/L}
\]
for arbitrary weights. It runs the given algorithm on at most $nL$ subinstances.
\end{lemma}
\begin{proof}
Let $\iota(e)=\lfloor\log_2w_e\rfloor$. For each shift $s\in\{0,\dots,L-1\}$, discard the
edges $e$ with $(\iota(e)-s)\bmod L\in\{0,\dots,\delta-1\}$. The remaining indices form blocks
of $L-\delta$ consecutive integers, and consecutive blocks are separated by $\delta$ discarded
indices. Process the blocks in decreasing order. For a block $\mathcal L$, let $E_{\mathcal L}$ be the
remaining edges with index in $\mathcal L$ that are disjoint from all edges selected so far, and run
the given algorithm on $E_{\mathcal L}$ with the weights $\tilde w_e=\lfloor
Lw_e/2^{\min\mathcal L}\rfloor/L$. These weights are multiples of $1/L$ in $[1,2^{L-\delta}]$, so they
take at most $LB$ values in $[1,B]$, and they satisfy $(1-1/L)w_e/2^{\min\mathcal L}\le\tilde
w_e\le w_e/2^{\min\mathcal L}$. Select the returned matching. Let $S_s$ be the union of all
selected matchings; it is a matching.

Fix a maximum-weight matching $O$ and a shift $s$, and let $O_s$ be the edges of
$O$ that are not discarded. An edge $o\in O_s$ in block $\mathcal L$ either belongs to $E_{\mathcal L}$
or meets an edge $p$ selected in an earlier block. In the second case $\iota(p)\ge \iota(o)+\delta+1$,
so $w_o<2^{\iota(o)+1}\le2^{-\delta}w_p$; moreover $p$ meets at most $k$ edges of $O$. The edges
of $O$ in $E_{\mathcal L}$ form a matching in $E_{\mathcal L}$, so by the guarantee for the call on block $\mathcal L$
their weight is at most $\rho/(1-1/L)$ times the weight of the matching selected in $\mathcal L$.
Therefore, $w(O_s)\le(\rho/(1-1/L)+k2^{-\delta})\,w(S_s)$. Every edge of $O$ is
discarded for exactly $\delta$ of the $L$ shifts, so $\sum_s w(O_s)=(L-\delta)\,w(O)$.
Returning the heaviest $S_s$ proves the lemma.
\end{proof}

\begin{proof}[Proof of Theorem~\ref{thm:weighted}]
For $k$ below a suitable absolute constant, the greedy algorithm of
Section~\ref{sec:prelim} has ratio $k$, which is within the claimed bound. For larger $k$,
let
\[
  L=\lfloor(\log_2k)/8\rfloor,\quad \delta=\lceil\log_2L\rceil,\quad B=2^L,\quad J=L,\quad \ell=\lceil\sqrt k\,\rceil .
\]
Then $\kappa=(B-1)L+1\le LB$. We need $\kappa B\le L\,2^{2L}$ to be small compared with
$\ell\approx k^{1/2}$; any exponent below $1/4$ in place of $1/8$ would do. With $1/8$, we
have $\kappa B\le Lk^{1/4}$, so
$c=1+O(k^{-1/4}\log k)$ and $A_w=1/4+O(k^{-1/4}\log k)$. By Corollary~\ref{cor:bounded},
the ratio on the subinstances of Lemma~\ref{lem:shifting} is
$\rho=A_w(k+\ell)/(1-1/k)=k/4+O(k^{3/4}\log k)$. Lemma~\ref{lem:shifting} with
$2^{-\delta}\le1/L$ yields the ratio
\[
  \Big(\frac k4+O\Big(\frac k{\log k}\Big)\Big)\Big(1+O\Big(\frac{\log\log k}{\log
  k}\Big)\Big)=\frac k4+O\Big(\frac{k\log\log k}{\log k}\Big).
\]
All parameters depend only on $k$, and the shifting algorithm calls the algorithm of
Corollary~\ref{cor:bounded} on the nonempty subinstances, at most $nL$ times, on
subinstances whose sizes add up to at most $n$ for each shift. It computes the rounded
weights with $O(n)$ operations on the input weights and finally compares the weights of the
$L$ candidate matchings; each is a sum of at most $n$ input weights, so if every weight fits
into a constant number of words, the comparison takes $O(n^2)$ word operations by schoolbook
arithmetic. Hence, the running time is $F(k)\cdot n^7\log^2n$. The function $F$ is
determined by the depth $h_w=\ell(6+L)=O(\sqrt k\log k)$: the local solver is preprocessed
with $\Delta=k^{h_w+2}=2^{O(\sqrt k\log^2k)}$, and its factor $2^{O(\Delta)}$ dominates the
other factors that depend on $k$, all of which are at most $k^{O(h_w)}$. This gives
$F(k)=2^{2^{O(\sqrt k\log^2k)}}$.
\end{proof}

The error term comes from the shifting step: a fraction $\delta/L$ of the optimum is
discarded on average over the shifts, and $L$ cannot exceed about $\frac14\log_2k$ because $\kappa B$ must stay below
$\ell$.

\section{Independent sets in \texorpdfstring{$K_{1,k+1}$}{K(1,k+1)}-free graphs}\label{sec:clawfree}

A graph is \emph{$K_{1,k+1}$-free} if no vertex has $k+1$ pairwise nonadjacent
neighbors; such graphs are also called $(k+1)$-claw-free. In \prob{Maximum Weight
Independent Set}, we are given a graph with nonnegative vertex weights and seek an
independent set of maximum weight. The \emph{conflict graph} of a hypergraph has the
edges of the hypergraph as vertices, two of them adjacent when they intersect. By
Fact~\ref{fact:local} with $|P|=1$, the conflict graph of a hypergraph of rank $k$ is
$K_{1,k+1}$-free, and its independent sets are exactly the matchings of the hypergraph.
Weighted \kSP{} is therefore the special case of \prob{Maximum Weight Independent Set} in
$K_{1,k+1}$-free graphs in which the graph comes with a representation as a conflict graph.
The class is substantially larger: already for $k=2$, the conflict graphs of rank-$2$
hypergraphs are the line graphs of multigraphs (with loops), while claw-free graphs include,
for example, all complements of triangle-free graphs.

Much of the work on weighted \kSP{} was carried out in this generality. Berman's
$(k+1)/2+\eps$ approximation~\cite{Berman00,Berman00NJC} is stated for $(k+1)$-claw-free
graphs, and so are the improvements of Neuwohner~\cite{Neuwohner21,Neuwohner24MP}; the
algorithm of Thiery and Ward~\cite{ThieryW23} also applies and gives $k/2+1/6+o(1)$ on
$(k+1)$-claw-free graphs. For $k=2$, the problem is solvable in polynomial
time~\cite{Minty80,Sbihi80,FaenzaOS14}. In each of these papers, the leading constant for
$k\ge3$ is $1/2$. For unit weights, Cygan, Grandoni, and Mastrolilli~\cite{CyganGM13} obtain
$(1/3+o(1))k$ in quasi-polynomial time.

For this class, hardness with leading constant $1/4$ was already known. Lee and Manurangsi~\cite{LeeM24}
showed, assuming the Unique Games Conjecture, that unless $\NP\subseteq\BPP$ the maximum
independent set in $K_{1,k}$-free graphs cannot be approximated within $(1/4-\eps)k$ for
large $k$, and Minzer and Zheng~\cite{MinzerZ24} removed the Unique Games
Conjecture from this statement.\footnote{In~\cite[Section~1.1.3]{MinzerZ24} the factor is
printed as $(1/4+\eta)k$. We read it as $(1/4-\eta)k$, consistent with its description
there as removing the Unique Games Conjecture from the bound $(1/4-\eps)k$
of~\cite{LeeM24}.} Shifting $k$ by one
does not change the leading constant. To our knowledge, no polynomial-time algorithm with
leading constant below $1/2$ was known for weighted $K_{1,k+1}$-free graphs; the recent
improvements for weighted \kSP{}~\cite{Neuwohner23,SingerT26,TazikiZ26} are formulated for set
systems. Theorem~\ref{thm:clawfree} below matches the lower bound, for weights and for unit
weights. The algorithm uses only the adjacency structure of the graph, so it applies when no
representation by sets of size $k$ is known. The price is the running time: the degree of
the polynomial now depends on $k$.

\begin{theorem}\label{thm:clawfree}
For every $k\ge3$, there is a deterministic algorithm for \prob{Maximum Weight Independent
Set} in $K_{1,k+1}$-free graphs, given by adjacency lists, with approximation ratio
$k/4+O(k\log\log k/\log k)$, and one for unit weights with ratio $k/4+O(\sqrt k)$. Both run
in time $n^{F(k)}$ on graphs with $n$ vertices, for a computable function $F$. Consequently, for both versions the best
polynomial-time approximation ratio is $(1/4+o(1))k$ unless $\NP\subseteq\BPP$.
\end{theorem}
\begin{proof}
Let $G$ be a $K_{1,k+1}$-free graph with vertex set $E$; we keep the letter $E$ so that the
earlier sections apply verbatim. Read ``independent set'' for ``matching'', let $C$ be the
adjacency matrix of $G$ with ones on the diagonal, and let $N[P]$ be the closed neighborhood
of $P$ in $G$. The analogue of Fact~\ref{fact:local} holds: if $Q$ is an independent set
contained in $N[e]$, then either $e\in Q$, and then $Q=\{e\}$, or $Q$ consists of pairwise
nonadjacent neighbors of $e$, and then $|Q|\le k$. Hence, every independent set contained in
$N[P]$ has at most $k|P|$ vertices.

Sections~\ref{sec:framework}--\ref{sec:weighted} use the hypergraph only through $C$,
through Fact~\ref{fact:local}, through the local solver of Lemma~\ref{lem:solver}, and in two
arguments that rely on the case $|P|=1$ of Fact~\ref{fact:local}: the analysis of the greedy
algorithm and the bound ``$p$ meets at most $k$ edges of $O$'' in Lemma~\ref{lem:shifting}.
(The comparison with the standard relaxation after the definition of $\mathrm{LP}(b)$ is not
used. The capacity constraint~\eqref{eq:cap} is obtained from the applications of Lemma~\ref{lem:request} with
$S=\{e\}$ in step~(2), without using the vertices of the hypergraph.) All of these except the
local solver hold for $G$. We replace the local solver by exhaustive search: by the analogue
of Fact~\ref{fact:local}, a maximum-weight independent set in $U\subseteq N[S]$ is found among
the at most $(n+1)^{k|S|}$ subsets of $U$ of size at most $k|S|$. Since the groups visited by
\Descend{} have at most $k^h$ vertices, and $h$ depends only on $k$, the running time
becomes $n^{F(k)}$, and the approximation ratios of Theorems~\ref{thm:unweighted}
and~\ref{thm:weighted} hold for $K_{1,k+1}$-free graphs. The
lower bound follows from Theorem~\ref{thm:hardness} below, since the conflict graph of an
instance of \kDM{} is $K_{1,k+1}$-free; for unit weights it also follows
from~\cite{MinzerZ24}.
\end{proof}

The exhaustive search is the only reason why the degree depends on $k$. An algorithm that
finds a maximum-weight independent set in a $K_{1,k+1}$-free graph whose independent sets
have at most $\sigma$ vertices, in time $F(k,\sigma)\cdot n^{O(1)}$, would give running time
$F(k)\cdot n^{O(1)}$ for Theorem~\ref{thm:clawfree} as well. Such an algorithm would,
however, imply $\mathsf{FPT}=\mathsf W[1]$, since it would decide in time $F(k,s)\cdot
n^{O(1)}$ whether a $K_{1,k+1}$-free graph has an independent set of size $s$, which is
$\mathsf W[1]$-hard already for $k=3$~\cite{BonnetBCTW18}. Indeed, a greedily computed
maximal independent set $I$ either has at least $s$ vertices, or it dominates the graph; in
the latter case every independent set has at most $k|I|<ks$ vertices, because the closed
neighborhood of a vertex contains at most $k$ pairwise nonadjacent vertices, and the
algorithm with $\sigma=ks$ answers the question.

\section{Matroid intersection and matchoids in linear time}\label{sec:matroids}
\providecommand{\rk}{\operatorname{rk}}
\providecommand{\one}{\mathbf 1}

In this section, we prove Theorems~\ref{thm:matchoid-linear}
and~\ref{thm:matchoid-linear-lower} below. The notation of this section is independent of
Sections~\ref{sec:framework}--\ref{sec:clawfree}. We use the definitions of $k$-matchoids
and feasible sets from Section~\ref{sec:prelim}, but we call a feasible set a
\emph{packing}, and we call the matroids the \emph{domains}, or
\emph{constituents}; we index domains by $\nu$ and write $E_\nu$ for the ground set of
domain $\nu$. Since the letter $r$ is used for many indices below, we write $\rk$ for
the rank function of a matroid. For a matroid with rank function $\rk$ and sets $A,H$ of
elements, the \emph{contraction} by $A$ has rank function
$\rk_{/A}(H)=\rk(A\cup H)-\rk(A)$, and
\[
  d_A(H)=|H|-\rk_{/A}(H)
\]
is the \emph{nullity of $H$ modulo $A$}: the least number of elements of $H$ whose removal
leaves a set that is independent after contracting $A$.

\subsection{Model and results}\label{sec:matroid-model}

\paragraph{Input.} An instance of weighted $k$-\prob{Matchoid} is given explicitly in binary
as follows. There is a table of item weights, each a nonnegative rational given by a binary
numerator and a positive binary denominator, and for every domain $\nu$ the list of the
indices of the items of its ground set $E_\nu$; this includes \emph{full} domains, with
$E_\nu=E$. Items and domains are numbered from one by their position in the input. Integers
are written in binary without leading zeros, or with a fixed width for indices, and fields
and lists are separated by delimiters over a fixed alphabet, each symbol encoded by a fixed
number of bits. We write $N$ for the length of this encoding in bits, and $n_0$ for the
number of items that lie in at least one of the sets $E_\nu$. Items in no $E_\nu$ can be added to every
packing; we call the others \emph{constrained}. The output is an indicator vector.

\begin{definition}[Dynamic independence oracle]\label{def:dynamic}
Each domain $\nu$ is regarded as a matroid on the whole item set $E$, in which the items
outside $E_\nu$ are loops, and is accessed through a store of subsets of $E$, called
\emph{stored sets}, which initially contains only the empty set. A \emph{dynamic operation} on
domain $\nu$ either creates a new stored set $\mathcal S\cup\{i\}$ or $\mathcal S\setminus\{i\}$
from a stored set $\mathcal S$ and an item $i\in E\setminus\mathcal S$, respectively
$i\in\mathcal S$, or asks whether a stored set is independent in domain $\nu$. Stored sets are named by the serial number of the operation that created
them. The \emph{total time} of an algorithm is the number of dynamic
operations plus its bit work on a random access machine: every bit read, written, or copied,
all arithmetic, and all addresses, where an access to a contiguous word costs the length of
its address plus its number of bits.
\end{definition}

This is the dynamic-oracle model of Blikstad, Mukhopadhyay, Nanongkai, and
Tu~\cite{BlikstadMNT23}, with the time for the bit work of the algorithm added. Feasibility of a packing still refers to its intersections with the sets $E_\nu$; the
loops outside $E_\nu$ only ensure that every operation is meaningful on every instance, and the
algorithm of Theorem~\ref{thm:matchoid-linear} stores only subsets of the sets $E_\nu$. A
stored set is identified only through the sequence of operations that created it; in
particular an algorithm cannot pass a prefix of an existing set to the oracle by changing a
length field. The oracle returns no information about membership, and the algorithm never
inserts an element that is already present. A static independence query on a fresh set
costs one insertion per element and one independence test, plus the bit work for its arguments, so every algorithm in the static model of
Section~\ref{sec:prelim} can be simulated with an overhead of a factor equal to the size of
its queries; the point of Theorem~\ref{thm:matchoid-linear} is that the total time is linear
even though every independence test is paid for by the history of its set.

\begin{theorem}\label{thm:matchoid-linear}
Let $k\ge1$ and $\ell=\lceil\log_2(2k)\rceil$. There is a randomized algorithm for weighted
$k$-\prob{Matchoid} in the dynamic oracle model that always returns a packing, has worst-case
total time
\[
  2^{O(k\ell\log(2+\ell))}\cdot(N+2),
\]
and performs at most $2^{O(k\ell\log(2+\ell))}\cdot(n_0+1)$ dynamic operations, all of them
insertions and independence tests. For every $\eps>0$, there is $k_0(\eps)$ such that for all
$k\ge k_0(\eps)$, the weight of its output is at least $\OPT/((1/4+\eps)k)$ with probability
at least $1-2^{-k}$, and its expected weight is at least $\OPT/((1/4+\eps)k)$.

More generally, for every integer $1\le T_*\le k$ there is such an algorithm in which the
factor $2^{O(k\ell\log(2+\ell))}$ in both cost bounds is replaced by $2^{O(k\ell T_*^3)}$
and, for all $T_*$ larger than an absolute constant, the approximation ratio, both with
probability at least $1-2^{-k}$ and in expectation, is at most
\[
  \Big(\frac14+O\Big(\frac1{\log(2+T_*)}\Big)\Big)k.
\]
In particular, a fixed accuracy $\eps$ is achieved with the factor $2^{O_\eps(k\ell)}$, and
for every fixed $\rho>0$ the ratio $k/4+O_\rho(k/\log k)$ is achieved with the factor
$2^{O_\rho(k^{1+\rho})}$.
\end{theorem}

The theorem includes weighted and unweighted $k$-\prob{Matroid Intersection}, given by $k$
full domains. Its exponent of $N$ cannot be lowered, even for finding any nonempty packing
and even when the parameter factor may be arbitrary.

\begin{theorem}\label{thm:matchoid-linear-lower}
Fix $k\ge3$ and $0<p_0\le1$, and consider unit weights. Let $\mathcal A$ be a randomized
algorithm in the dynamic oracle model that, on every instance that has a nonempty packing,
returns a nonempty packing with probability at least $p_0$.
\begin{enumerate}[label=(\roman*)]
\item There are $k$-matchoids of optimum one and arbitrarily large length $N$ on which the
expected total time of $\mathcal A$ is $\Omega_{k,p_0}(N)$.
\item There are instances of $k$-\prob{Matroid Intersection} of optimum one with arbitrarily
large $n_0$ and $N=O_k(n_0\log(2+n_0))$ on which the expected number of independence tests of
$\mathcal A$ is $\Omega_{p_0}(n_0)$.
\end{enumerate}
\end{theorem}

On instances of optimum one with unit weights, an output of expected weight at least
$\OPT/\rho_{\mathcal A}$ is nonempty with probability at least $1/\rho_{\mathcal A}$, and an output that has weight at
least $\OPT/\rho_{\mathcal A}$ with probability at least $p_1$ is nonempty with probability at least $p_1$.
Hence, Theorem~\ref{thm:matchoid-linear-lower}, applied with $p_0=1/\rho_{\mathcal A}$, respectively
$p_0=p_1$, shows that no algorithm with a finite approximation ratio $\rho_{\mathcal A}(k)$, whether with a
fixed success probability or in expectation, has total time $f(k)N^{a}$ or makes $f(k)N^a$
independence tests for any $a<1$ and any function $f$; for part~(ii) note that
$n_0$ is not $O((n_0\log(2+n_0))^a)$.

\subsection{Overview}\label{sec:matroid-overview}

The algorithm keeps the graph potential of Section~\ref{sec:framework}, applied to the
graph in which two items are adjacent if they are parallel in some current domain, and adds
a repair step for the dependencies that this graph does not see. To obtain the coefficient
$1/4$ in linear time, we organize the computation as a multiplicative-weights scheme over
the items. Weights are split into windows of bounded ratio, and in a window we guess the
optimum up to a factor $1+\delta$. For a correct guess $m$, the algorithm maintains a
distribution on items and, in each \emph{attempt}, either finds a verified packing of
weight about $4m/k$ or finds a \emph{direction}: a bounded vector $g$ that separates the
scaled optimum from the current trial vector by a margin. Directions update integer scores,
and an entropy argument bounds the number of attempts.

An attempt works on a sample of $O_k(mR^4)$ draws from the current distribution, where $n$ is
the number of items and $R=\lceil\log_2(4V^2n/m)\rceil$, and only this sample is processed
explicitly. A direction found on the sample must be extended to all items, and it must be
stored in a form that can be evaluated on any single item with a number of record operations
that depends only on $k$; the bit cost of such an evaluation also depends on the lengths of
addresses and identifiers. The main difficulties are the following.

\begin{enumerate}
\item \emph{Pricing pairs.} After rounding, the algorithm selects bounded random subsets,
called \emph{offers}, of small feasible groups in the neighborhoods of sampled items, and the
repair must control dependencies between offers. Certificates for whole groups suffice
for triples and larger sets, but for pairs inside a group of size $t$ a direct certificate
costs a factor $t$, which cancels the gain of sampling $c$ out of $t$ positions. We price
pairs by packing dense subgraphs, stars, and edges into growing independent sets, at a loss
of $O(\sqrt t\log(2t))$ (Section~\ref{sec:matroid-price}). All sets involved only grow, so
every snapshot is a stored set and no prefix ever needs to be rebuilt.
\item \emph{Messages along parallel classes.} Even identifying, for each item, one parallel
neighbor by binary search would cost logarithmically many tests per item. Instead, an
independent list sends a bit to every element it spans by splitting into the two sublists
of members with that bit: a receiver parallel to a list member is spanned by exactly one of
them (Section~\ref{sec:matroid-signals}). With random tags, this gives reliable short
messages between parallel items, except near a small set of marked items. On top of this, we
implement greedy packing of proposed groups and tests of the rank of short tuples
(Section~\ref{sec:matroid-batch}).
\item \emph{Extending prices.} The pricing is a zero-sum game between local distributions
on columns at sampled centers and prices on items, groups, and pairs
(Section~\ref{sec:matroid-game}). A violated price inequality must be extended to items
outside the sample. We record a tree of thresholds at every center. Since a receiving item
can only test eligibility against blockers pooled from many trees, we contract random
parts of the pools first, and a telescoping bound on the best attainable saving controls
the error (Section~\ref{sec:matroid-extension}).
\item \emph{Rounding and repair.} The graph rounding follows Section~\ref{sec:framework}
with Poisson offers (Section~\ref{sec:matroid-graph}). For the repair, we contract the items
at which a denser independent \emph{red} process of offers depends on itself; after this
contraction, the offers rarely interact, even when the graph computation selects arbitrary
subsets of them after inspecting them (Section~\ref{sec:matroid-repair}). The algorithm
detects most of this contraction by a bounded number of random greedy scans, and random
\emph{probes} control the parallel pairs that the missed part could create.
\item \emph{Linear work over all attempts.} Scores are updated lazily: an item's score is
the sum of the stored directions evaluated at it. At the end of an epoch, the scores are
screened by sampling a few attempts per item, so that only items with large scores are
evaluated in full (Section~\ref{sec:matroid-epochs}). Implementation details, including
finite-precision sampling, hashing, and arithmetic in linear bit work, are in
Section~\ref{sec:matroid-cost}.
\end{enumerate}

\paragraph{Control flow.} In a window of bounded weights and for one guess $m$, an epoch
starts with a base distribution on the items of the window, and consists of a fixed number
of attempts.
\begin{enumerate}
\item An attempt samples the current distribution and scales the empirical vector to weight
$m$. It clips this vector and tries to dominate its incidence masses in each domain by
averages of independent sets (Section~\ref{sec:matroid-setup}). If this fails, the attempt
ends with a direction; otherwise it retains a reduced vector $x$ and the independent sets.
\item The attempt then runs a bounded number of \emph{phases}. A phase works in the minors
obtained from the \emph{training contractions} of the previous phases, reduces $x$ to a
vector $y$ that is dominated by the repaired independent sets, sets up tags for
communication, and samples \emph{centers}. Each center seeks a distribution on feasible
subsets of at most $t$ of its neighbors, called \emph{columns}.
\item The pricing rounds of Section~\ref{sec:matroid-game} either find a violation, which
ends the attempt with an extended direction (Section~\ref{sec:matroid-extension}), or
produce laws on columns.
\item From these laws, the phase generates offers, solves the graph problem on the parallel
graph (Section~\ref{sec:matroid-graph}), and scans the selected items greedily for
feasibility. A verified packing of sufficient weight ends the guess with success. Training
offers and probes give the contractions of the \emph{next} phase
(Section~\ref{sec:matroid-repair}). In the analysis, the training data of every phase that
reaches rounding are drawn independently of its offers, even when the phase ends the guess with
success, and the contractions that they define form a \emph{virtual} final update; the
accounting of the class potentials charges this update at the last executed phase, and it is
never conditioned on the failure of the packing, so the unconditional training estimates
apply.
\item Directions update the scores. An attempt without a direction or packing changes no
score. Between epochs, the base distribution changes by screening the score histories
(Section~\ref{sec:matroid-epochs}).
\end{enumerate}

\paragraph{Three uses of contraction.} Earlier selections, in other windows, are contracted
throughout a window. Training contractions within an attempt determine the parallel graph
of the next phase. Further contractions in tuple tests and in price extensions affect only
those computations. In every case, a contraction by a set is implemented by extending a stored
independent set to a basis of that set, so that independence in the contraction is tested by
adjoining the basis. The algorithm uses no rank oracle. The analysis also uses an ideal
training contraction that the algorithm never computes.

\subsection{Conventions and tools}\label{sec:matroid-conventions}

\paragraph{Lists and contractions.} A contraction by a list of elements means contraction
by its underlying set, with repeated entries treated as labeled parallel copies; an unused
copy of a contracted element is a loop. A \emph{basis modulo} a list $A$ is a maximal
subset that is independent in the contraction by $A$. In a matroid, adding the elements of a
list greedily whenever the rank increases gives a basis that spans the whole scanned prefix
at every step. Scanning in order of nonincreasing nonnegative price therefore maximizes the
total price of an independent set, since the total price equals the integral, over all
thresholds, of the size of the selection among elements of price at least the threshold. The
nullity modulo $A$ of a subset of an independent set is at most the number of its elements
outside any fixed basis of that independent set modulo $A$, and there are at most $\rk(A)$
such elements.

\paragraph{Randomness.} Every random choice uses fresh coins unless sharing is specified.
Ties and scan orders use fixed orders of the available records. All prices and states on
which a fresh sample depends are fixed before the sample is drawn; variables of steps that
are not executed may be generated in the analysis. A bound that holds conditionally on the
past is applied only while its stated conditions hold; the tests of such conditions are
used only in the analysis and need not be computable.

We use Hoeffding's inequality~\cite{Hoeffding63}: for $N_{\rm H}$ independent random variables with
values in a common interval of length $L_{\rm H}>0$, the probability that their average exceeds its
mean by at least $r_{\rm H}>0$ is at most $\exp(-2N_{\rm H}r_{\rm H}^2/L_{\rm H}^2)$, and the same holds for the lower tail.

\paragraph{Poisson processes.} A \emph{measure} on a finite set of types is a nonnegative
vector. A Poisson process with intensity $\mu$ has independent Poisson counts of the types,
with means $\mu$. If $\mathcal X$ is such a process and $\phi\ge0$, the \emph{insertion
identity}
\[
  \E\sum_{X\in\mathcal X}\phi(X,\mathcal X-X)=\sum_X\mu_X\,\E \phi(X,\mathcal X)
\]
holds, where the sum on the left runs over occurrences with multiplicity; it follows from
the identity $j\,e^{-\mu_0}\mu_0^j/j!=\mu_0\,e^{-\mu_0}\mu_0^{j-1}/(j-1)!$ for the Poisson
probabilities of a mean $\mu_0$. Applied twice it
bounds sums over ordered pairs of distinct occurrences by integrals against $\mu\otimes\mu$.
Independent marks of the occurrences of a Poisson process give independent Poisson
processes of the marked types.

\paragraph{Projected gradient steps.} Let $\vartheta^1=0$ lie in a box $\mathcal Q$ of a
Euclidean space, let $\psi^1,\psi^2,\dots$ be vectors, and let $\vartheta^{r+1}$ be the
projection of $\vartheta^r+\lambda\psi^r$ onto $\mathcal Q$ (coordinatewise clipping), for some
$\lambda>0$. Then for every $\vartheta^*\in\mathcal Q$ and every $T_\circ\ge1$,
\begin{equation}\label{eq:box}
  \sum_{r=1}^{T_\circ}(\vartheta^*-\vartheta^r)\cdot\psi^r\le\frac{\|\vartheta^*\|_2^2}{2\lambda}+\frac\lambda2\sum_{r=1}^{T_\circ}\|\psi^r\|_2^2.
\end{equation}
Indeed, $\|\vartheta^*-\vartheta^{r+1}\|_2^2\le\|\vartheta^*-\vartheta^r-\lambda\psi^r\|_2^2$ since clipping does not increase the
distance to a point of the box; expanding the right side and summing over $r$ gives the
claim.

\subsection{Pricing a list of independent groups}\label{sec:matroid-price}

This subsection concerns a single matroid. Let $D\ge4$ be an integer, $t=D^2$, and
$\iota=\lceil\log_2(8(D+1))\rceil$. Let $\mathcal H$ be an indexed list of nonempty independent
\emph{groups} of size at most $t$; repeated groups are allowed and have distinct indices.
Every index $H$ has a \emph{group price} $f_H\in[0,1]$ and a \emph{pair price}
$f_{H,e}\in[0,1]$ for every unordered pair $e\in\binom H2$. A \emph{full bin} is a family of
disjoint groups whose union is independent. A \emph{pair bin} is an independent set together
with a list of pairs of its members, each \emph{citing} a group index that supplies its
price; the pairs listed in a bin are distinct, and every member lies in at most $t$ of them
(the \emph{list degree}). The \emph{value} of a bin is the sum of the prices of its groups,
respectively of its listed pairs. Different bins may overlap.

\paragraph{Scans.} Let $L\ge1$, let $\mathcal Z=\{2^{-i}:0\le i\le L\}$ be the set of
\emph{levels}. We maintain five independent sets $I^{\rm full},I^{\rm dense},I^{\rm ctr},I^{\rm leaf},I^{\rm edge}$, initially
empty, scan the levels in decreasing order, and only ever append elements. A subscript $z$
denotes the state after level $z$ has been processed. A \emph{proposal} has one part for
each of the sets that it uses; it is \emph{appendable} if each part is disjoint from the
corresponding set and can be appended to it with independence retained. There is no
requirement between different sets. Write $\mathcal P_z(H)$ for the set of pairs of $H$ of price at
least $z$. At each level, there are four scans, in which every group $H$ makes the following
proposals; an appendable proposal is \emph{accepted} by appending its parts.
\begin{enumerate}
\item \emph{Full scan.} If $f_H\ge z$, propose $H$ for $I^{\rm full}$. Each acceptance is recorded in
a single full bin.
\item \emph{Dense scan.} For $I^{\rm dense}$, propose every nonempty $\Sigma\subseteq H$ that spans at least
$D|\Sigma|$ pairs of $\mathcal P_z(H)$. The pairs of each acceptance are listed in the first pair bin.
\item \emph{Star scan.} Propose every star with center $i\in H$ and $D$ distinct leaves in
$H$, joined to $i$ by pairs of $\mathcal P_z(H)$: the center for $I^{\rm ctr}$ and the leaves for $I^{\rm leaf}$, accepted
jointly. Accepted stars are recorded with their level.
\item \emph{Edge scan.} For $I^{\rm edge}$, propose both endpoints of every pair of $\mathcal P_z(H)$. Each
acceptance is listed in the second pair bin.
\end{enumerate}
Finally, the accepted stars are assembled into $\iota$ pair bins, one for each residue modulo $\iota$
of the index $i$ of their level $2^{-i}$. Within a residue class, we process the levels in
decreasing order; at each level, we greedily append as many centers of the stars of that
level as possible to the bin, and then as many leaves of the appended centers as possible,
always requiring a new element and independence of the bin. The pairs from appended
centers to their appended leaves are listed.

The implementation in Section~\ref{sec:matroid-batch} will not realize these rules exactly,
and the lemma allows two imperfections. First, a scan may end while some proposals are
still appendable; the indices of their groups are called \emph{missed}, with the union taken
over all scans and levels. Second, arbitrary \emph{extra} elements may be appended to any of
the sets during the scans or the assembly, subject only to disjointness and independence;
they give no value. Let $g'$ be the total number of extra insertions. Sequential greedy scans
achieve $g'=0$ and no missed groups.

\begin{lemma}\label{lem:pricing}
These rules give a full bin of value $W_F$ and $\iota+2$ pair bins of total value $W_2$, all of
list degree at most $t$, where $W_F$ and $W_2$ count only the accepted groups and pairs that are
not extra. For a group $H$ and a level $z$, let
\[
  C_z(H)=d_{I^{\rm full}_z}(H)+t\,d_{I^{\rm dense}_z}(H)+t\,d_{I^{\rm ctr}_z}(H)+2D\,d_{I^{\rm leaf}_z}(H)+3D\,d_{I^{\rm edge}_z}(H).
\]
For every group index $H$ that is not missed,
\begin{equation}\label{eq:domination}
  f_H+\sum_{e\in\binom H2}f_{H,e}\le\Big(1+\binom t2\Big)2^{-L}+2\sum_{z\in\mathcal Z}zC_z(H),
\end{equation}
and
\begin{equation}\label{eq:sizes}
  \sum_{z\in\mathcal Z}z\big(|I^{\rm full}_z|+t|I^{\rm dense}_z|+t|I^{\rm ctr}_z|+2D|I^{\rm leaf}_z|+3D|I^{\rm edge}_z|\big)\le2tW_F+12DW_2+100t^2g'.
\end{equation}
\end{lemma}

\begin{proof}
Groups accepted at one level are disjoint from the current set, so the first two pair bins
have list degree at most $t$, and all bins are independent. An accepted proposal is not
appendable afterwards, by overlap.

Fix a group index $H$ that is not missed and a level $z$, and write $\mathcal P_z=\mathcal P_z(H)$. If
$f_H\ge z$, then $d_{I^{\rm full}_z}(H)\ge1$, since otherwise $H$ would be disjoint from $I^{\rm full}_z$ and
independent modulo $I^{\rm full}_z$, hence appendable at the end of the full scan. We now show
\begin{equation}\label{eq:pointwise-pairs}
  |\mathcal P_z|\le t\,d_{I^{\rm dense}_z}(H)+t\,d_{I^{\rm ctr}_z}(H)+2D\,d_{I^{\rm leaf}_z}(H)+3D\,d_{I^{\rm edge}_z}(H).
\end{equation}
Delete $d_{I^{\rm dense}_z}(H)$ elements of $H$ so that the remainder $H'$ is independent modulo $I^{\rm dense}_z$;
this loses at most $t\,d_{I^{\rm dense}_z}(H)$ pairs. No element of $H'$ lies in $I^{\rm dense}_z$, since such an
element is a loop modulo $I^{\rm dense}_z$. Hence, every nonempty $\Sigma\subseteq H'$ is appendable to $I^{\rm dense}_z$,
and since $H$ is not missed, $\Sigma$ spans fewer than $D|\Sigma|$ pairs of $\mathcal P_z$. Thus, every subgraph
of $(H',\mathcal P_z)$ has a vertex of degree less than $2D$. Repeatedly removing such a vertex and
orienting its remaining edges towards it orients $\mathcal P_z\cap\binom{H'}2$ so that every vertex
has indegree less than $2D$; we call the tail of an edge its \emph{center} and the head its
\emph{leaf}.

Next, remove the edges whose center lies in $\cl(I^{\rm ctr}_z)$. Such centers are loops modulo $I^{\rm ctr}_z$,
so there are at most $d_{I^{\rm ctr}_z}(H)$ of them, and the cost is at most $t\,d_{I^{\rm ctr}_z}(H)$ edges. Fix
a basis $B^\circ$ of $H$ modulo $I^{\rm leaf}_z$ and remove the edges whose leaf is outside $B^\circ$; there are at
most $d_{I^{\rm leaf}_z}(H)$ such leaves, each of indegree less than $2D$, so this costs at most
$2D\,d_{I^{\rm leaf}_z}(H)$ edges. Now every center has outdegree less than $D$: otherwise the center,
which is not spanned by $I^{\rm ctr}_z$, and $D$ of its leaves, which form an independent set modulo
$I^{\rm leaf}_z$ disjoint from $I^{\rm leaf}_z$, would form an appendable star at the end of the star scan. The
remaining graph has maximum degree less than $3D$. Each of its edges has an endpoint outside
a fixed basis of $H$ modulo $I^{\rm edge}_z$, since otherwise the edge would be appendable at the end of
the edge scan. There are $d_{I^{\rm edge}_z}(H)$ elements outside this basis, so at most
$3D\,d_{I^{\rm edge}_z}(H)$ edges remain, proving~\eqref{eq:pointwise-pairs}.

Every $\varrho\in[0,1]$ satisfies $\varrho\le2^{-L}+2\sum_{z\in\mathcal Z,\,z\le\varrho}z$: if $\varrho\ge2^{-L}$ the
largest level $z_0\le\varrho$ satisfies $2z_0>\varrho$. Applying this to $f_H$ and to each $f_{H,e}$,
and using $\mathbf 1[f_H\ge z]\le d_{I^{\rm full}_z}(H)$ and~\eqref{eq:pointwise-pairs},
gives~\eqref{eq:domination}.

For~\eqref{eq:sizes}, an element appended at level $z_0$ belongs to the sets of all levels
$z\le z_0$ and contributes at most $2z_0$ times its coefficient. The extra insertions
therefore contribute at most $2tg'$, since every coefficient is at most $t$, and we set them
aside. A group
accepted in the full scan at level $z_0$ has $f_H\ge z_0$ and at most $t$ elements, so the
full bin pays for $\sum_zz|I^{\rm full}_z|$ at factor $2t$. A set $\Sigma$ accepted in the dense scan at
level $z_0$ lists at least $D|\Sigma|$ pairs of price at least $z_0$, so the first pair bin pays
for $\sum_zzt|I^{\rm dense}_z|$ at factor $2t/D=2D$. An edge accepted at level $z_0$ has price at least
$z_0$ and contributes at most $2\cdot2z_0\cdot3D$, so the second pair bin pays for
$\sum_zz\,3D|I^{\rm edge}_z|$ at factor $12D$.

It remains to treat the stars. Consider a level $z$ at which $N_z$ stars were accepted, and let
$N'_z$ be the number of elements already in the bin of its residue class, together with the
extra insertions into that bin at this level. When the centers are appended, every rejected
center is spanned by the bin at the end of the step; the centers are independent, so at most
$N'_z$ of them are rejected. Likewise, the leaves of all stars of the level are independent,
so at most $N'_z+N_z$ leaves of appended centers are rejected. (Both bounds hold even with
interspersed extra insertions, since all candidates of a greedy step lie in the span of the
set at the end of the step.) Hence at least $(D-1)N_z-(D+1)N'_z$ pairs are listed at this
level, each of price at least $z$. Listed pairs share an endpoint only at a common center, so
the list degree is at most $D$. Let $S_*=\sum_zzN_z$, and note $2^{-\iota}\le1/(8(D+1))$. A star
contributes at most $D+1$ elements to the counts $N'$ at the later levels $z2^{-\iota j}$,
$j\ge1$, of its residue class, and an extra insertion at level $z$ contributes to the same levels. Thus
\[
  \sum_zzN'_z\le(D+1)\frac{2^{-\iota}}{1-2^{-\iota}}S_*+\frac{g'}{1-2^{-\iota}},
\]
and the star bins have total value at least
\[
  \Big(D-1-(D+1)^2\frac{2^{-\iota}}{1-2^{-\iota}}\Big)S_*-2(D+1)g'\ge\frac D2S_*-2(D+1)g'.
\]
The stars contribute at most $2(t+2D^2)S_*=6D^2S_*$ to the left side of~\eqref{eq:sizes},
through $I^{\rm ctr}$ and $I^{\rm leaf}$, and this is at most $12D$ times the value of the star bins plus
$24D(D+1)g'$. Summing up and using $2t+24D(D+1)\le100t^2$ proves~\eqref{eq:sizes}.
\end{proof}

The separate sets for centers and leaves are necessary. Take two stars with $D$ leaves each
in a partition matroid of capacity one, where the center of each star is parallel to one
leaf of the other and all other elements are in separate classes. Each star is independent,
both centers are independent together, and so are all $2D$ leaves, but the union needs two
deletions. The assembly keeps $2(D-1)$ pairs, and the rank bound in the proof allows exactly
this kind of loss.

\subsection{Windows, trial vectors, and centers}\label{sec:matroid-setup}

\paragraph{Parameters.} Fix an integer $q\ge10^7$, the \emph{accuracy parameter}, and let
\[
  \delta=1/q,\quad V=2^q,\quad K=2^{4q},\quad\alpha=\frac14+100\delta,\quad
  a_i=4-(4000-1000i)\delta\quad(i=0,1,2).
\]
Let $s_0=100q$, $r_{\max}=1024\lceil\log_2q\rceil$, $c_0=s_02^{r_{\max}}$, and $c=2KVc_0$. Offers will
have at most $c$ items. The integer $D$ of Lemma~\ref{lem:pricing} is chosen sufficiently
large in terms of $q$, with $t=D^2\ge2c^2$, and further integers $J$ (phases per attempt) and
$B_0$ (graph batches) and a rational $\gamma>0$ (intensity per batch) are chosen in terms of
$q$ in Sections~\ref{sec:matroid-graph} and~\ref{sec:matroid-repair}. After these choices, we
take $k$ sufficiently large. Let $\ell=\lceil\log_2(2k)\rceil$ and
\[
  s=t/k,\quad p=c/k,\quad\theta=c/t,\quad\xi=1/\lceil k^{1/100}\rceil,\quad
  \zeta=\xi/(1000tV^2),\quad\sigma=\zeta/(8k).
\]
Then $p=s\theta$, $c\theta\le1/2$, and $c_0KV/t\le\delta$. All asymptotic estimates below hold
uniformly over instances; they should first be read for fixed $q$ and fixed parameters
chosen in terms of $q$, as $k$ grows. Section~\ref{sec:matroid-quant} checks that $k\ge2^{C_{\rm abs}q}$
suffices for an absolute constant $C_{\rm abs}$, and Section~\ref{sec:matroid-cost} gives the finite
algorithm that searches over these parameters. Table~\ref{tab:matchoid-params} lists the main
quantities.

\begin{table}[t]
\centering\small
\renewcommand{\arraystretch}{1.15}
\begin{tabular}{@{}p{.2\linewidth}p{.74\linewidth}@{}}
\toprule
\textbf{Design} & \\
$q,\ \delta=1/q$ & accuracy parameter; the final coefficient is $1/4+O(\delta)$\\
$V,\ K$ & bound on square roots of window weights; growth factor of graph masses\\
$c,\ \gamma,\ B_0$ & offer size bound; intensity per batch; number of graph batches\\
$D,\ t=D^2,\ J$ & leaves of a pricing star; column size bound; phases per attempt\\
$s,\ \theta,\ p$ & $s=t/k$ for inclusion in a column, $\theta=c/t$ for retention in an offer,
$p=s\theta=c/k$\\
\midrule
\textbf{Window} & \\
$n,\ m,\ R$ & padded number of items; weight guess; attempts per epoch\\
$n_{\rm ep},\ n_{\rm at}$ & number of epochs; number of attempts $n_{\rm ep}R$\\
$\xi,\ \zeta,\ \sigma$ & tolerances of the pricing game, of the mass repair, and of the margin\\
$F_*,\ A_*,\ B_*$ & scales for evaluation per item, for the sample, and for local work; only
$B_*$ depends on $R$\\
$u,\ Z,\ x,\ y$ & trial vector; empirical vector; vector after the rank pass; vector of the
current phase\\
$o^*,\ o$ & scaled optimum before and after repair (analysis only)\\
$B,\ T_0$ & total rank cap of global tests; number of independent lists per domain\\
\midrule
\textbf{Phase} & \\
$Y,\ P,\ b,\ \beta$ & $Y=w\cdot y$, $P=\sum_iy_i/k$, number of center draws, $\beta=P/b$\\
$U_j,\ \pi_i,\ B_c$ & closed neighborhood of $j$; sampling mass $y_i/k$; number of lists for
center messages per domain\\
$L,\ T,\ L_F,\ L_2$ & number of price levels; rounds of the game; supply budgets for groups
and for pairs\\
$b_i,\ m_i,\ D_i$ & initial, current, and neighborhood graph masses; $F$ is the graph
objective\\
$C,\ \widehat C,\ C'$ & ideal red core; detected core; training contraction including probes\\
\bottomrule
\end{tabular}
\caption{The main quantities of the algorithm of Theorem~\ref{thm:matchoid-linear}.}
\label{tab:matchoid-params}
\end{table}

\paragraph{Windows.} Section~\ref{sec:matroid-weights} reduces general weights to
\emph{windows}. In a window, every item lies in at least one domain and is a nonloop in all its
domains, and its weight is $w_i=v_i^2$ with $1\le v_i\le V$ from a fixed list of rationals
that depends only on $q$. The items selected in earlier windows have been contracted. We make $k^3$ disjoint copies of the window with separate domains, and let $n$ be
the resulting number of items; until we return to general weights, $\OPT$ refers to this
padded window. Empty windows are skipped. Let $g_0$ be the size of a maximal packing,
built greedily. Then
\[
  g_0\le\OPT\le kV^2g_0.
\]
Indeed, by maximality every item of an optimal packing $O$ is spanned by the greedy packing
in one of its domains, and in a domain at most as many items of $O$ as the greedy packing has
there can be spanned; summing over domains gives $|O|\le kg_0$. As guesses $m$, we try the
integer powers of $1+\delta$ between $g_0/(1+\delta)$ and $\min(nV^2,kV^2g_0)$. The largest
such power that is at most $\OPT$ lies in this range; we analyze this \emph{correct guess}, for which $m\le\OPT\le(1+\delta)m$. Since every padded
window contains at least $k^3$ items of weight at least one in disjoint copies, $m/k\to\infty$
uniformly. Fix an optimal packing $O$ and let $o^*=(m/\OPT)\one_O$, so that $w\cdot o^*=m$.

\paragraph{Epochs of score updates.} Let
\[
  \Lambda=\lceil100/\sigma\rceil,\qquad z_*=1+\frac1{64\Lambda^2},\qquad\kappa=\ln z_*,
  \qquad n_{\rm ep}=10^4\Lambda^2.
\]
We use $n_{\rm ep}$ \emph{epochs} of $R=\lceil\log_2(4V^2n/m)\rceil$ attempts each, $n_{\rm at}=n_{\rm ep}R$
attempts in total. Each epoch has a \emph{base distribution} $r^\flat$ on the items, uniform
in the first epoch, and integer \emph{labels} $\mathcal L_i$, zero at the start of the epoch.
At each attempt, the \emph{trial distribution} $r^0$ and the \emph{trial vector} $u$ are
\[
  r_i^0=\frac{r_i^\flat z_*^{\mathcal L_i}}{\sum_jr_j^\flat z_*^{\mathcal L_j}},\qquad
  u_i=mr_i^0/w_i,
\]
so that $w\cdot u=m$. An attempt seeks either a verified packing of weight at least $a_0m/k$,
which ends the guess, or a \emph{direction} $g$ with
\begin{equation}\label{eq:direction}
  \|g\|_\infty\le1,\qquad g\cdot(o^*-u)\ge\sigma m.
\end{equation}
Only the norm bound is guaranteed deterministically; the margin may fail with small
probability, which we account for. An attempt with neither outcome changes no label.

\paragraph{Sampling an attempt.} Let
\begin{equation}\label{eq:scales}
  F_*=2^{1000k\ell t^2},\qquad A_*=F_*^{1000},\qquad B_*=(A_*(R+2))^{1000t}.
\end{equation}
Take $S=\lceil A_*mR^4\rceil$ independent draws from $r^0$, each draw of $i$ adding
$m/(Sw_i)$ to $Z_i$. Then $w\cdot Z=m$ and $\E Z=u$. We shall need, for certain \emph{tests}
$\tau$ with $\|\tau\|_\infty\le4V^2$, the estimate
\begin{equation}\label{eq:sample}
  |\tau\cdot(Z-u)|\le\sigma m/4.
\end{equation}
For a fixed $\tau$, each draw contributes $\tau_im/w_i\in[-4V^2m,4V^2m]$, and Hoeffding's inequality
bounds the failure probability by $2\exp(-S\sigma^2/(512V^4))$. The tests and the union bound
are specified in Section~\ref{sec:matroid-extension}; they guarantee~\eqref{eq:sample} also
for $\tau=g$, whether or not the margin holds. The sample is fresh conditionally on the history
before the attempt; in particular the tables used by a price extension in this attempt are
independent of it.

\paragraph{One update.} For a returned direction $g$ let
\[
  g^\Lambda_i=\lfloor\Lambda g_i/w_i\rfloor,\qquad\widehat\mu=\frac1m\sum_iw_iZ_ig^\Lambda_i,\qquad
  \Delta_i=g^\Lambda_i-\lceil\widehat\mu\rceil-32,
\]
and add $\Delta_i$ to $\mathcal L_i$. Since $|g^\Lambda_i|\le\Lambda$ and $|\widehat\mu|\le\Lambda$, we
have $|\Delta_i|\le3\Lambda$. Let $\omega_i=w_io^*_i/m$, a probability distribution. Using
$\Lambda g_i-w_i<w_ig^\Lambda_i\le\Lambda g_i$, \eqref{eq:sample} for $\tau=g$
and $\sum_iw_iZ_i=\sum_iw_iu_i=m$, we get $|\widehat\mu-\sum_ir^0_ig^\Lambda_i|\le\Lambda\sigma/4+1\le27$.
Hence
\begin{equation}\label{eq:update}
  \sum_ir^0_iz_*^{\Delta_i}\le1,\qquad\text{and}\qquad\sum_i\omega_i\Delta_i\ge38\quad
  \text{if $g$ also satisfies the margin in~\eqref{eq:direction}}.
\end{equation}
For the first bound, the mean of $\Delta$ under $r^0$ is at most $-5$, and
$e^{\kappa\Delta_i}\le1+\kappa\Delta_i+(\kappa\Delta_i)^2$, since $|\kappa\Delta_i|\le1$ and $9\Lambda^2\kappa\le9/64$. For the
second, the means of $g^\Lambda$ under $\omega$ and under $r^0$ differ by at least
$\Lambda g\cdot(o^*-u)/m-1\ge\Lambda\sigma-1\ge99$. The first bound uses only the sample
estimate; it implies that the total mass $\sum_ir_i^\flat z_*^{\mathcal L_i}$ is at most one as
long as the samples of the epoch satisfy~\eqref{eq:sample}.

Updates are implemented lazily: each direction is stored so that it can be evaluated later
on any single item, and the shift $\lceil\widehat\mu\rceil$ only needs the values on the
sample. Section~\ref{sec:matroid-epochs} specifies the change of base between epochs and
proves the overall success bound.

\paragraph{Rank pass.} An \emph{incidence} is an item together with one of its domains. We
work in the direct sum of the domains on incidences, truncated to total rank
$B=\lceil2km\rceil$; we call it the \emph{truncated sum}. At a correct guess, the set of
incidences of $O$ is independent in it, since $|O|\le\OPT\le(1+\delta)m$. Let $Z'$ be $Z$
clipped to one. If $\|Z-Z'\|_1>\zeta m/4$, the attempt returns the negative indicator of the
clipped items as a direction; since $o^*\le1$ it has margin greater than $\zeta m/4$ against
$Z$, and we include it among the tests of~\eqref{eq:sample}.

Let $z'$ be the vector on the incidences of the support of $Z$ that repeats $Z'$. Start with
prices zero in $[0,1]$ on these incidences. In each of
\[
  T_0=\lceil10^4k^2S/(m\zeta^2)\rceil
\]
rounds, let $\one^{\rm gr}$ be the indicator of a maximum-price independent set of the truncated sum
on these incidences, found greedily, add $\eta_0(z'-\one^{\rm gr})$ to the prices, with
$\eta_0=\zeta/(100k)$, and clip to $[0,1]$. The dimension is at most $kS$ and
$\|z'-\one^{\rm gr}\|_2^2\le8km$, so by~\eqref{eq:box} the average regret against any point of the box is
less than $\zeta m/4$.

Let $x_i$ be the minimum of $Z'_i$ and of the average of $\one^{\rm gr}$ over the rounds on all
incidences of $i$, and zero off the support. Suppose $\|x-Z'\|_1>\zeta m/2$. The indicator
$\one^+$ of the incidences with positive average deficit $z'-\bar\one^{\rm gr}$ satisfies
$\one^+\cdot(z'-\bar\one^{\rm gr})>\zeta m/2$, so in some round the inner product of the prices with $z'-\one^{\rm gr}$ exceeds $\zeta m/4$.
Writing both the inner product of these prices with $z'$ and the greedy value, their inner
product with $\one^{\rm gr}$, as integrals over the superlevel sets of the prices, of $z'$, and of the
rank respectively, some superlevel set
$S'$ satisfies $z'(S')>\rk(S')+\zeta m/4$. Return the direction
$g_i=-|\{\text{incidences of $i$ in }\cl(S')\}|/k$, with the closure taken in the full truncated sum. Since
$Z\ge Z'$ and the incidences of $O$ are independent, $g\cdot(o^*-Z)>\zeta m/(4k)=2\sigma m$.
We include this test in~\eqref{eq:sample}, so both rank directions
satisfy~\eqref{eq:direction}. Otherwise, $\|x-Z\|_1\le\zeta m$, and in every domain $x$ is
dominated by a uniform mixture of $T_0$ independent sets.

\paragraph{Phases.} With $x$ fixed, an attempt executes up to $J$ phases with fresh
randomness, and stops before a phase if the total rank of the training contractions, summed
over the domains, exceeds $\zeta m$. Training is specified in
Section~\ref{sec:matroid-repair}; a phase works in the minors of the domains obtained by
contracting all earlier training contractions. In every domain, we \emph{repair} each of the
$T_0$ independent sets by retaining a basis of it modulo the contractions. Let $y$ be the
minimum of $x$ and the repaired average supplies, with entries below $\zeta m/S$ set to zero.
For the analysis, repair $O$ by basis retention in every domain, remove all items lost in
some domain, call the result $O'$, and let $o=(m/\OPT)\one_{O'}$. Since a basis retention
loses at most the contracted rank,
\[
  0\le y\le x,\qquad\|y-Z\|_1\le3\zeta m,\qquad\|o-o^*\|_1\le\zeta m,\qquad
  Y:=w\cdot y\ge(1-3V^2\zeta)m.
\]
An item is \emph{live} if it is a nonloop in every current domain. For live items, let $i\sim
j$ mean that $i=j$ or that $i$ and $j$ are parallel in some current domain; this is the
\emph{parallel graph}. Let $U_j=\{i:i\sim j\}$, $\pi_i=y_i/k$, and $P=\sum_i\pi_i$. Then
\begin{equation}\label{eq:cover}
  \frac m{2kV^2}\le P\le\frac mk,\qquad\pi(U_j)\le1,\qquad|O'\cap U_j|\le k.
\end{equation}
Indeed, $U_j$ is covered by at most $k$ parallel classes, one in each domain of $j$, and each
has $y$-mass at most one since $y$ is dominated by a mixture of independent sets of the
current minor. Every item with $y_i>0$ lies in one of the repaired sets, which meet each
class at most once, so each class has at most $T_0$ such items, and every live item has at
most $kT_0$ neighbors $i$ with $y_i>0$.

\paragraph{Centers.} After the tags of Section~\ref{sec:matroid-signals} have been fixed, we
draw $b=\lceil k^{12}(1+P)\rceil$ \emph{centers} independently with law $\pi/P$. A draw is
replaced by a \emph{dummy} if, in some domain of the item, its parallel class contains more
than $2b/(kP)$ of the draws, counted before any replacement; we call this the \emph{class
rule}. Section~\ref{sec:matroid-signals}
allows these counts to be overestimates.

A second filter makes evaluation of the final direction cheap. Process the draws in order. In
every domain of the drawn item, assign the draw to the first of
\[
  B_c=\lceil k^4b/P\rceil
\]
independent lists of that domain to which it can be appended, and mark the draw for
replacement by a dummy if this fails in some domain; such a draw is still processed in all
its domains, and the successful assignments are kept during this filter. Given the earlier
draws, failure in a domain requires the new draw to lie in the span of every list of that
domain, and the probability of this is at most the length of the shortest list divided by
$kP$, since $y$ is dominated by a mixture of independent sets. Summing the shortest lengths
over the domains gives at most $kb/B_c$, so the expected fraction of draws discarded by this
filter is at most $b/(PB_c)\le k^{-4}$. The filter records, for every incidence of a draw with a domain, the
number of the list to which the draw was assigned. After both filters, every list is rebuilt
from the stored set that represents the phase minor by inserting its surviving draws in
order, so that the stored lists contain exactly the survivors; a sublist of an independent
list is independent, so every insertion is legal, and the rebuilding costs at most $kb$
insertions and $O(kb)$ record operations. In particular, the filter never deletes elements
from stored sets. Thus, the remaining center occurrences in each domain are covered by at most
$B_c$ independent lists, and $B_c\le\poly(k,V)$ by~\eqref{eq:cover} and $m\ge1$.

A dummy has empty neighborhood. We index the $b$ center occurrences by $j$ and write $U_j$
also for the neighborhood of the occurrence $j$. Let $\beta=P/b$. For every live item $i$,
whether sampled or not,
\begin{equation}\label{eq:coverage}
  \beta\cdot|\{j:i\in U_j\}|\le2,\qquad\sum_j|U_j|\le2n/\beta,
\end{equation}
since the occurrences $j$ with $i\in U_j$ lie in the at most $k$ parallel classes of $i$,
each of which retains at most $2b/(kP)$ of them. These bounds are deterministic. The
probabilistic property of the draws needed for the graph gain is proved in
Section~\ref{sec:matroid-graph}.

\subsection{Communication by independence tests}\label{sec:matroid-signals}

We now describe the operations used inside a phase. We work conditionally on all data
through the choice of $y$, and for now we assume exact random draws; an array of random
choices prepared in advance can equally be generated when needed.
Section~\ref{sec:matroid-cost} bounds the work and handles finite sampling.

\paragraph{Sizes.} An item is \emph{positive} if $y_i>0$. On positive items, we use the
parallel graph with closed neighborhoods, and we call a positive item a \emph{site} when we
discuss its stored data and messages; all of this is ordinary computation of the algorithm
on the input and the oracle answers. There are at most $S$ sites, each with at most $kT_0$
neighbors. For the cost analysis, we impose $t\le k$, $c,K,V\le k$ and $J,B_0\le k$, which hold
for large $k$ since these are fixed in terms of $q$. Let
\[
  L=8\ell,\qquad d'=k(1+5t);
\]
$d'$ will bound the number of constraints on a variant in Section~\ref{sec:matroid-extension}.
For all sufficiently large $k$, and uniformly in $R\ge1$, each of the following quantities
is at most $B_*$:
\begin{itemize}
\item $S/m$, $kT_0$, $b/m$, $B_c$, $2/\beta$, and $n_{\rm at}$;
\item per center, the number of ordered tuples of at most $t$ incidences of positive
neighbors, with repetitions, even with a choice among $1+5(L+1)$ labels for each position;
also, for all subsets of at most $t$ neighbors, the number of their projections to domains,
pairs, and proposals in Section~\ref{sec:matroid-price}, over all levels;
\item the sums of the last counts over all center occurrences at a single item after the
filters, and over all occurrences divided by $m$.
\end{itemize}
Indeed, let $B_\sharp=A_*(R+2)$, so that $B_*=B_\sharp^{1000t}$. Every fixed polynomial in $k$ is at most $A_*$ for large $k$, and
$T_0\le\poly(k)A_*R^4$, so the quantities of the first item are at most $B_\sharp^6$. The number of
tuples is at most $\sum_{i=1}^t(k^2T_0(1+5(L+1)))^i\le B_\sharp^{10t}$. The number of subsets is no
larger, and within a subset even enumerating all subsets, stars, and pairs again costs at most
$2^{O(t)}\poly(k)\le B_\sharp^2$ choices including projections and levels. The multiplicities in
the last item cost at most another factor $B_\sharp^6$: a retained multiplicity is at most
$2/(k\beta)$ by the class rule of Section~\ref{sec:matroid-setup}, and every item has an incidence. All estimates remain valid
for arbitrary neighbor data cut off at $kT_0$ entries of at most $k$ incidences each. In
contrast, fixed powers of $F_*$ are reserved for bounds independent of $R$, including the
work to evaluate a stored direction on one item.

\paragraph{A broadcast.} In each domain assign every positive item to one repaired list
containing it, and restrict the lists to the items assigned to them. This gives at most $T_0$
disjoint lists per domain, independent in the current minor. A receiving positive item $i$
has one \emph{incoming channel} per list $\mathcal I$ in each of its domains. For such a list, test
whether $\mathcal I$ spans $i$ in the minor: this uses a membership lookup and, if $i\notin\mathcal I$, one
insertion into the stored version of $\mathcal I$ and one independence test. If $\mathcal I$ spans $i$, there is
a unique minimal subset $\mathcal I_i\subseteq\mathcal I$ spanning $i$, since by submodularity and
independence of $\mathcal I$ the subsets of $\mathcal I$ spanning $i$ are closed under intersection. The set
$\mathcal I_i$ is a singleton if and only if $i$ is equal or parallel to a member of $\mathcal I$; the channel
is then called \emph{true}.

The members of $\mathcal I$ send a string to all receivers at once as follows. For each bit position
and each bit value, build the sublist of the members of $\mathcal I$ with that value, and test whether
it spans $i$. A sublist spans $i$ if and only if it contains $\mathcal I_i$. Hence, if the members of
$\mathcal I_i$ agree on a bit, exactly one of the two sublists spans $i$, and it gives the value;
otherwise neither does. In particular, a true channel always transmits correctly. Strings can
be sent one after the other in this way, even adaptively. Every sublist is built from the
stored version of the minor by individual insertions, and only sites with a sending or
receiving incidence are processed.

To see why the receiver cannot simply trust a channel, let $i_1,i_2$ be independent members of
$\mathcal I$ and let $i$ be spanned by $\{i_1,i_2\}$ but parallel to neither. If $i_1$ and $i_2$ send different
bits, neither sublist spans $i$; if they send the same bit, $i$ receives it. Thus, $i$
receives a coherent string only when $i_1$ and $i_2$ agree on every bit, and this is what random
tags exclude.

\paragraph{Tags.} Before the centers are drawn, choose independent uniform \emph{tags} from a
set of $B_*^{100000}$ symbols for the positive items and for their distinct domains. Every
item broadcasts its tag, and a receiver keeps the channels that give a unanimous tag. Every
true channel is kept. For the analysis, if a kept channel has $|\mathcal I_i|\ge2$, mark $i$ and
all members of $\mathcal I_i$; before the tag test the expected number of items marked by such a
channel is at most $(1+|\mathcal I_i|)B_*^{-100000(|\mathcal I_i|-1)}$. Also mark every site that sees a collision
between the tags of two distinct items, or of two distinct domains, in its ball of radius
$20$ in the actual parallel graph, including the incident domains of that ball. Let
$\mathcal E$ be the set of marked sites, and $\mathcal E_r$ its closed distance-$r$
neighborhood, $\mathcal E_0=\mathcal E$. There are at most $B_*^2m$ incoming channels, a ball
of radius $20$ with its incidences has at most $B_*^{22}$ objects, and $\mathcal E_{100}$ is
at most $B_*^{100}$ times larger than $\mathcal E$. By a union bound and Markov's inequality,
\begin{equation}\label{eq:topo}
  |\mathcal E_{100}|\le B_*^{-5000}m\qquad\text{except with probability at most }B_*^{-1000}.
\end{equation}
A kept false channel can only carry bits sent by marked sites, since every spanning test on a
sublist reads only the unanimity of the bits of the members of $\mathcal I_i$. Missing or inconsistent
fields have fixed default interpretations.

Each item now broadcasts its domain tags, its assigned list numbers, and its local data. In
particular, $v_i$ and $y_i$ have short codes: $v_i$ is given by an index into the fixed list of
weights, and a positive $y_i$ is either one, a list count divided by $T_0$, or $m$ times an
integer of size at most $SV^2/m$ divided by $Sw_i$. The scalars common to the phase are known
to the algorithm. The raw multiplicities of the center draws are sent clipped at
$\lfloor2/(k\beta)\rfloor+1$, and for the class rule of Section~\ref{sec:matroid-setup} the reports are summed separately per
domain over all kept channels, before any merging. Since every actual class member reports
exactly once in each of its domains, this can only cause additional replacements, and these
occur only at $\mathcal E$; they concern at most $2|\mathcal E|/(k\beta)$ draws that would
survive the exact rule. The list filter with $B_c$ lists is performed directly on the raw
draws as in Section~\ref{sec:matroid-setup}.

Tags are used to merge duplicate reports on the same neighbor and to match the domains of
different neighbors. At an unmarked site, the resulting information about its neighborhood is
exact. At a site outside $\mathcal E_r$, for $r\le10$, the same holds for $r$ steps of
truthful relaying, since the tags in the relevant ball are distinct. We use relaying only for
operations of bounded radius; longer computations use fresh one-step messages based on local
states, which may be arbitrary near marked sites.

\paragraph{Proposed slots.} The communication is used to place \emph{slots}: instructions to
use a given incidence of a given item in an oracle computation. An \emph{origin} is a center
occurrence or another local unit of computation at a site; it is \emph{honest} if its site is
outside $\mathcal E_5$. This notion is used only in the analysis. Dummies are ignored, or
regarded as honest with empty data.

An origin at a site can propose a slot at a positive neighbor $i$ of the site on an incidence of $i$. Each
site has a common range of local instruction indices, including those of its repeated
origins. An instruction specifies the tag of the recipient, the tag of one connecting domain,
the receiving incidence by its domain tag, and its data, for example the index of a proposed
group, a position in the group, and a color; an unused index sends no instruction. The
instructions are broadcast through the assigned lists, and each kept channel and index is
interpreted separately. A slot is \emph{materialized} at the recipient if its tag and the tag
of the actual connecting domain match the instruction, using a local incidence with the
requested tag if one exists; ties are broken by fixed local rules. Self-instructions are
allowed. The slot can reply along the same domain through the assigned list of the recipient,
with separate fields per connecting domain for the incoming list number and the
instruction index. The origin knows the tag of the neighbor and its assigned list in that
domain, which suffices to read the reply.

Consequently, every instruction from an honest origin materializes exactly its intended slot
and receives a faithful reply: a second recipient through a true channel would need a local
tag collision, and a false channel carrying the instruction would mark its sender. This holds
regardless of the instructions of other origins. Conversely, every other slot occurs in
$\mathcal E_6$. In particular, in one transmission in which the instructions are functions of
the fixed history and of private fresh choices at their origins, the slots not from honest
origins are independent of the fresh choices at honest origins. This uses the separate
processing of every channel and index, without arbitration between incoming instructions.
Transmissions are separated whenever replies are used in between.

\paragraph{Bounds on fields.} Local tables obey the size limits above; faulty data are
clipped to the prescribed ranges, malformed instructions are ignored, and empty choices are
the default. A full input address is never transmitted. The instructions for one scan or one
set of tuple tests below have at most $B_*^3$ positions per site, including unused positions
and copies for the members of groups, and at most $B_*^4$ slots are received per site; for
instance every local proposal and every tuple test can have its own $t$ positions.
Under~\eqref{eq:topo}, the number of slots in one transmission that do not come from honest
origins, including false receptions, is therefore at most $B_*^{-4996}m$. The same bounds,
with larger fixed powers, apply to the capped random lists in rounding. Fields are bounded
tuples of tags, small indices, bits, or numerical codes as above. Transmitting arrays of
fields and their replies by separate bit tests takes at most $B_*^{O(1)}m$ record and oracle
operations per transmission, by charging every bit to one scan of the lists and their
receivers; no search for the address of a parallel item is needed.

\subsection{Two operations on proposed slots}\label{sec:matroid-batch}

Throughout this subsection, we assume~\eqref{eq:topo} and condition on the history before
each operation. A proposal is \emph{honest} if its origin is honest. Physical slots that do
not come from honest proposals may take part in every greedy scan; the argument does not
require them to form coherent proposals.

\paragraph{Packing proposals.} Consider one scan of Section~\ref{sec:matroid-price} at one
level. There are at most $B_*m$ honest proposals, counting repetitions. We maintain actual
independent sets in the truncated sum (two in the star scan, for centers and leaves), and
the slots of each part of a proposal are put in a fixed order. Let
\[
  \lambda_b=B_*^{-50},\qquad J_s=B_*^{120},
\]
and choose a uniformly random \emph{stopping iteration} in $\{1,\dots,J_s\}$. Every
iteration, up to and including the stopping iteration, performs the following test.

Give every proposal a fresh uniform color among $\lambda_b^{-1}$ colors, common to all its
slots, and transmit all colored slots. For each maintained set $I$, color, and position $l$,
extend $I$ greedily, in a separate stored version, to span all slots of that color destined
for $I$ in positions less than $l$, and test every slot in position $l$ for a positive rank
increment against this extension. A proposal \emph{passes} if all its slots have positive
increments. An honest passing proposal is appendable: its own earlier slots are spanned in
each test, so by submodularity each slot increases the rank of $I$ together with its own
earlier slots. We use one global truncated sum with one total count per stored version, and a
repeated incidence is implemented as a parallel copy.

At a nonterminal iteration, the replies are used to mark every passing proposal
independently with probability $\lambda_b$. The marked proposals are transmitted in a
separate step, and all possible slots of this transmission are greedily appended to their
sets in a fixed physical order, with the insertions reported back. An honest proposal is
\emph{accepted} if it is marked and all its slots are inserted; all other inserted slots are
extra insertions. A proposal can be offered again in later iterations, which is harmless
since an accepted proposal never passes again. At the stopping iteration, we instead choose a
fresh uniform color and greedily append all possible slots of that color from the tests;
these insertions are all extra.

\begin{lemma}\label{lem:scan}
The expected number of honest proposals that are still appendable at the end of the scan,
plus the expected number of extra insertions, is at most $B_*^{-47}m$.
\end{lemma}

\begin{proof}
First consider the process with $J_s$ nonterminal iterations, and let $n_{\rm hon}\le B_*m$ be the
number of honest proposals. A marked passing proposal becomes unappendable, since each of
its slots is then inserted or spanned and the sets only grow. As each passing proposal is
marked with probability $\lambda_b$, the expected total number of passes of honest proposals
over all iterations is at most $n_{\rm hon}/\lambda_b$.

Now condition on the history through the pass tests of an iteration and fix an honest passing
proposal. The slots submitted by the others, including all extraneous slots, are independent
of its marking coin, by the separate transmission. If it is marked and not accepted, then
adding the other submissions to the respective spans makes it unappendable, since otherwise
each of its slots increases the rank even after all other submissions and its own preceding
slots. When this happens, it becomes unappendable whatever its coin, since every final set
spans all submissions. Hence, its probability of failure is at most $\lambda_b$ times its
probability of becoming unappendable at this iteration. Summing over the iterations, the
failures of honest proposals cause at most $t\lambda_bn_{\rm hon}$ extra insertions in expectation.

Now stop as prescribed. Given the history before the stopping test, an honest proposal can
remain appendable only if it passes the test against the other slots of the stopping color,
with its own predecessors in each position, since all other slots of that color are spanned
at the end. The other slots of the transmission are independent of the color of this
proposal. Hence, replacing the stopping color by the color of the proposal in this necessary
condition gives exactly its ordinary probability of passing. Averaging over the uniform
stopping iteration, the expected number of appendable honest proposals is at most
$n_{\rm hon}/(\lambda_bJ_s)$. The terminal extra insertions from honest proposals have expectation at
most $\lambda_btn_{\rm hon}$. All other extra insertions number at most $J_sB_*^{-4996}m$ by the bounds
on fields. Summing these bounds proves the lemma.
\end{proof}

Star assembly uses one transmission for the accepted centers of a level, with greedy
appending and replies, and then one for the leaves of the centers just inserted. Again only
successful honest records count, and all other insertions are added to $g'$. This realizes
the rules of Section~\ref{sec:matroid-price} on the honest proposals. Even if some slots of an
unsuccessful proposal were inserted early, the slots of successful proposals and the extra
elements of a maintained set are jointly independent and disjoint, so they may be ordered by
whole successful proposals and extras within each iteration.

\paragraph{Short tuple tests.} The second operation concerns a family of matroids indexed by
a domain $\nu$ and a \emph{role}. The \emph{ordinary} role uses the current minor of the
domain. Further roles correspond to individual price sets $I$: such a role uses the
restriction to $\nu$ of the truncated sum contracted by $I$, which is the minor of $\nu$
contracted by the part of $I$ in $\nu$, with rank cap $B-|I|$. Subsequent contractions for a
role are local to the domain and use this remaining cap. Different roles are always kept
separate, even if their sets agree.

A call takes a list of ordered tuples of length one through $t$ at each center, each tuple
in a single domain and role, and asks for the \emph{bit} of each tuple $(i_1,\dots,i_l)$:
whether $i_l$ increases the rank over $i_1,\dots,i_{l-1}$. There are at most $B_*m$ tuples of
honest origins, all on positive neighbors. The input matroids may already include extra
contractions. The operation adds a little further contraction in each domain and role,
which persists within the specified computation; these contractions are separate from
training and change neither the parallel graph nor the packing constraints.

\begin{lemma}\label{lem:tuple}
There is an implementation with $B_*^{O(1)}m$ record and oracle operations such that, for
honest tuples, every positive answer is correct in the further contractions, the expected
number of wrong answers is at most $B_*^{-69}m$, and the expected total rank of the further
contractions is at most $B_*^{-87}m$.
\end{lemma}

\begin{proof}
Give the tuples distinct local numbers at each occurrence, and use $B_*^{160}$ colors. At
each \emph{step}, every tuple receives a fresh uniform color, transmitted with its slots. For
each domain, role, local number, and color, take a basis, relative to the current
contractions, of the union of all predecessor slots received with these keys, and test the
last slots with the same keys for a positive rank increment against this basis; the results
are sent back. The test of an honest tuple includes its own predecessors, together with
slots from elsewhere, so it can only turn a true bit from one to zero.

For the transition to the next step, choose one fresh uniform color and, in each domain and
role, contract all received slots of that color, across all local numbers, by adjoining a
basis. The answers are taken from a uniformly random step among $B_*^{70}$, with the
contractions in force just before its transition. We analyze the full process including all
transitions. Its expected total added rank is at most
$B_*^{70}B_*^{-160}(B_*^2+B_*^{-4996})m$, by counting slots.

Fix an honest tuple. Its true bit, with respect to the current contractions, can only
decrease along the process. Given the past, the probability of a false zero at a step is at
most the expected decrease of the true bit at the next transition. To see this, let $\chi$ be the
color of this tuple at the step, and for a color $\chi_1$ let $\nabla(\chi_1)$ be the decrease of
its true bit when all received slots of color $\chi_1$ of the \emph{other} tuples, and the
extraneous slots of that color, are contracted. A false zero at color $\chi$ means that the last
slots are spanned by the own predecessors together with such slots of color $\chi$; after
contracting the latter, the true bit is zero, so $\Pr[\text{false zero}]\le\E\nabla(\chi)$.
The other tuples' transmissions and the extraneous slots are independent of $\chi$, and the
transition color $\chi^*$ is uniform and independent of them as well, so
$\E\nabla(\chi)=\E\nabla(\chi^*)$. The actual transition contracts these slots and possibly
also the tuple's own slots of color $\chi^*$. Contracting further sets can only decrease the
true bit, so the actual decrease is at least $\nabla(\chi^*)$. The decreases over all steps
sum to at most one per tuple, and averaging over the uniform answer step proves the error
bound. All loops, colors, local numbers, transmissions, and scans use fixed powers of $B_*$
per site or per tuple, and a basis with its queries uses one insertion and one test per slot,
with membership checks and rank counters.
\end{proof}

All tuples of a call are submitted together, before any adaptive use of the answers.
Summing the bits of the successive prefixes of a tuple gives an underestimate of its rank,
so an independence certificate is always valid for an honest occurrence. An occurrence
with some wrong bit in a call is counted only once, however often that answer is used.

\subsection{Simultaneous pricing of the neighborhoods}\label{sec:matroid-game}

Every center occurrence $j$ is to receive a distribution on feasible \emph{columns}
$Q\subseteq U_j$ of size at most $t$. We construct \emph{parent} columns on positive
neighbors, which are then occasionally \emph{blanked} (replaced by the empty column) and
finally \emph{thinned} (individual items deleted). In the analysis, we use the actual
distributions at honest centers and empty columns at all others, and we write $a_{ji}$ for
the resulting probability of item $i$ in the column at $j$. We want
\begin{equation}\label{eq:marginal}
  a_{ji}\le sy_i,\qquad\beta\sum_j\sum_{i\in U_j}(sy_i-a_{ji})\le3(t+1)\xi P.
\end{equation}
There is an additional requirement on the parents after blanking and before thinning. Give
each center mass $\beta$ times its distribution. The \emph{projection} of a parent to a
domain is its intersection with the ground set of the domain, with the items tagged by the
domain. Every nonempty projection creates one \emph{group demand}, for the exact group, and
one \emph{pair demand} for each of its unordered pairs. The indices of these demands
include the center occurrence, the column, and the domain, so equal projections of different
columns have separate indices. Demands are summed with their masses.

We use the truncated sum of the current minors on tagged incidences, with rank cap $B$ as
before. We want the group demands to be dominated coordinatewise by a measure on full bins
in this matroid, and the pair demands by a measure on pair bins of list degree at most $t$,
where a full bin supplies its mass to each group index it stores and a pair bin supplies its
mass to each listed pair with its cited index. The total masses of the two measures are to be
at most
\begin{equation}\label{eq:capacities}
  L_F=8st,\qquad L_2=48sD(\iota+2),
\end{equation}
respectively. Using one truncated sum keeps the size of every bin bounded even when many
domains are involved. We obtain these certificates or a direction.

\paragraph{Columns.} First make one call to Lemma~\ref{lem:tuple} for the ordinary roles,
testing at each center all ordered tuples, in each domain, of its positive neighbors up to
length $t$, and keep the ordinary contractions of the call. At each center list, in a fixed
order, all columns of at most $t$ positive neighbors that pass the resulting independence
tests in every domain, including the empty column. At honest centers, these columns are
feasible in the current minors, and every nonempty projection $Q|_\nu$ of a listed column $Q$
to a domain $\nu$ is independent in the truncated sum, since $|Q|_\nu|\le t\le k\le B$. These
lists are used throughout the rounds.

\paragraph{Prices.} We introduce prices
\[
  h_{ji}\in[-1,1]\quad(i\in U_j,\ y_i>0),\qquad f_H\in[0,1],\qquad f_{H,e}\in[0,1]
\]
on center-neighbor pairs, on projection indices $H$ (nonempty projections of listed columns
with their identifying data), and on the pairs $e$ of these projections. The prices at a center and on all its
projections are local to the center. In every round, we run the scans of
Section~\ref{sec:matroid-price} at these prices with $L=8\ell$, implemented as in
Section~\ref{sec:matroid-batch}; restricted to honest indices, Lemma~\ref{lem:pricing} applies,
with the extra insertions and missed groups. We supply $8st$ on every group index stored in
the full bin and $48sD$ on every listed pair in each pair bin, adding up supplies when an
index occurs in several bins. Let $S_F,S_2$ be the supply vectors on honest coordinates.
These supplies are known from the local replies, including the successes of both endpoints
in the star assembly.

For a column $Q$ of live items, let
\[
  \mathcal C(Q)=2\sum_\nu\sum_{z\in\mathcal Z}zC_z(Q|_\nu),
\]
with zero for empty projections, where $C_z$ is computed with the actual maintained sets,
extra elements included. This is defined also for independent columns outside the lists.
Each of the five sets at each level is a separate \emph{price role} in the sense of
Section~\ref{sec:matroid-batch}, with coefficient $2z$, $2zt$, $2zt$, $4zD$, or $6zD$ in
$\mathcal C$. Make one new call to Lemma~\ref{lem:tuple} on all price roles with all tuples up
to length $t$ as before. The resulting price-role contractions are used for this round only,
including its extension if there is a violation; in particular the ordinary contractions
used to list columns are not imposed on the global pricing scans or on the price roles.

\paragraph{Estimating the cost by cutoffs.} Consider one of the five chains of nested sets,
index its levels by $r=0,\dots,L$ in the order of decreasing $z=2^{-r}$, and denote its sets
by $I_r$. For each incidence of a listed column $Q$, choose one \emph{cutoff}
$\upsilon\in\{-1,0,\dots,L\}$ per chain. The slot of the incidence is \emph{active} in that chain at
levels $r\le\upsilon$, and it pays the coefficient of $d_{I_r}$ in $\mathcal C$ at every level
$r>\upsilon$; the sum of these payments is the \emph{surcharge} of the assignment of cutoffs. For
every domain and chain, test the independence of the active slots at each nonnegative cutoff
that is attained in that domain and chain, using the tuple answers of the corresponding role
with the slots in a fixed order. Let $\widetilde{\mathcal C}_j(Q)$ be the least surcharge of
an assignment that passes these tests; all assignments are enumerated, and the assignment
with all cutoffs $-1$ passes. At an honest center,
\[
  \widetilde{\mathcal C}_j(Q)\ge\mathcal C(Q).
\]
Indeed, passing certifies independence in the tested roles even with their extra
contractions, hence also without them. A level that is not tested has either no active
slots or the same active slots as the next tested level, where independence holds; since
the sets $I_r$ are nested, independence modulo $I_{r'}$ implies independence modulo $I_r$ for
$r\le r'$. Thus, in every role the surcharge pays at least the nullity counted in $\mathcal C$.
This argument does not need any nesting of the extra contractions.

At each center, choose a listed column $Q_j$ attaining
\begin{equation}\label{eq:col}
  M_j=\min_{Q\text{ listed}}\Big(\sum_{i\in Q}h_{ji}+\widetilde{\mathcal C}_j(Q)\Big).
\end{equation}
At honest centers $-t\le M_j\le0$, the empty column giving zero.

\paragraph{A round.} Let $d_F,d_2$ be the group and pair demands of the chosen columns with
mass $\beta$, and let $\mathcal J$ be the set of honest occurrences. On their coordinates,
define
\[
  \psi=\Big(\big(\beta(\one[i\in Q_j]-sy_i)\big)_{j,i},\ d_F-S_F,\ d_2-S_2\Big),\qquad
  Z_{\rm rd}=(h,f)\cdot\psi,
\]
where the term $-sy_i$ is repeated at every relevant center. The algorithm uses all centers,
without recognizing errors, and we denote the corresponding scalar by $Z_{\rm all}$. With at
most one supply per coordinate and bin, prices kept in their boxes, reported $y_i$ in $[0,1]$
and local choices restricted to the local neighbor lists, even faulty local states have
increments of maximum norm at most $A_\infty=2+L_F+L_2$. Local prices are updated from their own
coordinates, and all sums over centers used by the algorithm, including $Z_{\rm all}$, are
computed by ordinary scans of the records.

\paragraph{Schedule and errors.} Start with zero prices, add $\lambda\psi$ on the honest
coordinates and the analogous increments on all others, and clip to the price boxes, where
\[
  A_{\rm dim}=\lceil B_*m\rceil,\qquad\lambda=\frac{\xi P}{2A_\infty^2A_{\rm dim}},\qquad
  T=\Big\lceil\frac{2A_\infty^2A_{\rm dim}^2}{(\xi P)^2}\Big\rceil.
\]
Here $A_{\rm dim}$ bounds the total dimension by Section~\ref{sec:matroid-signals}, and $T\le B_*^3$ for
large $k$ by~\eqref{eq:cover}. As soon as $Z_{\rm all}>\xi P$, the algorithm stops and performs
the extension of Section~\ref{sec:matroid-extension}, which ends the attempt; otherwise it
runs $T$ rounds.

Over a phase, there are at most $B_*^5$ calls to Lemmas~\ref{lem:scan} and~\ref{lem:tuple}
together, including at most $F_*^{10}+1$ tuple calls in the extension.
Under~\eqref{eq:topo}, except with probability at most $B_*^{-15}$, the following three
quantities sum to at most $B_*^{-23}m$: the missed honest proposals and extra insertions in
pricing, including star assembly; the erroneous tuple bits at honest centers; and the
additional rank contracted by tuple calls. Indeed, the conditional expectations in the two
lemmas sum to at most $2B_*^{-42}m$, with the extra insertions of the assembly bounded by
$B_*^5B_*^{-4996}m$, and we apply Markov's inequality. These bounds hold with early
termination, or for an analysis that continues through all extension steps, and need no
conditioning on future success. Under~\eqref{eq:topo}, there are at most $B_*^{-4999}m$
dishonest occurrences, with at most $B_*^{-4999}m$ coordinates at their sites, so
\begin{equation}\label{eq:scalar}
  |Z_{\rm rd}-Z_{\rm all}|\le A_\infty B_*^{-4999}m.
\end{equation}
Assuming these bounds, in every round
\begin{equation}\label{eq:round}
  Z_{\rm all}\le\beta\sum_{j\in\mathcal J}\Big(M_j-s\sum_ih_{ji}y_i\Big)-8stW_F-48sDW_2+\xi P/100,
\end{equation}
where a sum involving a center price runs over the neighbors where the price is defined.
This follows from~\eqref{eq:domination} together with $\widetilde{\mathcal C}_j\ge\mathcal C$,
paying at most $\beta(1+\binom t2)$ per missed group index and using at most $kt$ nonempty
projections per column; the term $kt(1+\binom t2)2^{-8\ell}$ is $o(\xi)$, and the missed groups
and~\eqref{eq:scalar} cost $o(\xi P)$ by~\eqref{eq:cover}.

\paragraph{Comparator.} For each honest $j$, choose $t$ positions uniformly without
replacement in $O'\cap U_j$ padded with blanks to $k$ positions, and blank the whole column
with probability $1-m/\OPT$. The resulting column $Q^*_j$ has marginals $so_i$ in the
neighborhood. For each price role with set $I$, mark the complement of a basis of the
incidences of $O'$ modulo $I$ in the global truncated sum; this set is independent, so there
are at most $|I|$ marks. The marks do not depend on the neighborhood. In each chain, the bases
are chosen nested backwards: start at $r=L$ and extend the basis at $r+1$ to one at $r$, which
is possible since the global sets are nested. Thus, each incidence of $O'$ has a fixed cutoff
in every chain, with exactly its unmarked slots active, and cutoff $-1$ if there are none. Let
the surcharge $c^*(Q^*_j)$ of a comparator column be the sum, over its marked incidences in all
roles, of their coefficients in $\mathcal C$. Every mark has total comparator mass at most
$2s$ by~\eqref{eq:coverage}, so by~\eqref{eq:sizes} and the error bounds,
\begin{equation}\label{eq:comp}
  \beta\sum_{j\in\mathcal J}\E c^*(Q^*_j)\le4s(2tW_F+12DW_2+100t^2g')\le8stW_F+48sDW_2+\xi P/100.
\end{equation}
The unmarked incidences of the comparator are jointly independent after contracting $I$,
even before restricting to single domains. This will allow us to pay for further local
contractions only once for the whole comparator.

\paragraph{Averaging when there is no violation.} If all $T$ rounds end with
$Z_{\rm all}\le\xi P$, then by~\eqref{eq:box}, applied on the honest coordinates with
$\|\psi\|_\infty\le A_\infty$, and by~\eqref{eq:scalar}, the average regret is at most $\xi P$.
Maximizing the inner product of a fixed price vector with the mean update gives
\begin{equation}\label{eq:mean}
  \beta\sum_{j,i}|\bar a_{ji}-sy_i|+\|(\bar d_F-\bar S_F)_+\|_1+\|(\bar d_2-\bar S_2)_+\|_1\le(2+o(1))\xi P
\end{equation}
on these coordinates, where $\bar a_{ji}$ is the frequency of $i$ at $j$ and the other bars
denote averages over the rounds.

Give each chosen column of the list of rounds at each occurrence mass $\beta/T$. For each
group or pair index with a positive deficit in turn, blank enough of the remaining mass of
the columns that carry this index to remove the deficit; partial blanking is allowed. Each
index occurs only once per column and blanking never increases a demand. Since indices are
local, errors elsewhere do not enter this step. Each such operation blanks at most the
original deficit of its index, so the total blanked mass at honest occurrences is at most
$(2+o(1))\xi P$, and the averaged supply measures now suffice, with total masses as
in~\eqref{eq:capacities}. The loss of incidence mass is at most $t$ times the blanked mass.
Finally, thin every item independently at its center to reduce an excess marginal to $sy_i$;
this preserves the deficits. Replacing the distributions at dishonest centers by empty
columns in the analysis adds at most $t\beta B_*^{-4999}m$ to the deficit, since
$y(U_j)\le k$. This proves~\eqref{eq:marginal}. The supply measures certify the unthinned
parents, which suffices since every later sample is a subset of its parent.

\subsection{Extending a price violation}\label{sec:matroid-extension}

Suppose that $Z_{\rm all}>\xi P$ in some round. The minima $M_j$ involve positive neighbors
only, while the comparator in~\eqref{eq:comp} may put all its mass on items outside the
sample. We need prices on these items, with a description that can be stored and evaluated
cheaply. We record a tree of scalar thresholds at every center. The difficulty specific to
our communication is that a receiving item can test its eligibility only against blockers
pooled from many trees; the main step is to contract random parts of these pools before the
thresholds are used.

\paragraph{Variants and tables.} We want to use the comparator cutoffs without giving every
item a constraint at each of the $L+1$ levels. Let
\[
  n_{\rm tab}=(L+2)^{5kt}.
\]
We use $n_{\rm tab}^2$ independent \emph{tables}. In each table, every domain has a list of $t$
five-tuples of cutoffs, one cutoff per chain, with all entries independent and uniform. A
\emph{variant} in a table consists of an item and a choice of a five-tuple from the list of
each of its domains; it pays the surcharge defined by these cutoffs as in
Section~\ref{sec:matroid-game}. A family of variants in one table is subject to the following
constraints.
\begin{itemize}
\item The ordinary role of each incidence is always active.
\item In each domain and chain, only the nonnegative levels that occur as cutoffs in the
table's list for the domain are \emph{retained}; at a retained level the active slots are
those given by the cutoffs of the variants.
\item In each domain and role, the specified active slots must be independent, using
parallel copies for repetitions, in the current contractions of the roles described below.
\end{itemize}
Thus, each variant has at most $d'=k(1+5t)$ \emph{active matroids}. Two variants of one item
cannot coexist, since they share an ordinary role. The retained levels include every
nonnegative cutoff of every family in the table.

The tables are fresh for the attempt and independent of its sample; they enter only at a
violation and can be revealed then, since an extension ends the attempt. For a fixed
comparator column $Q$, a given table allows its assigned cutoffs with probability at least
$1/n_{\rm tab}$: in each domain prescribe one list position for each incidence of $Q$ in that domain,
using at most $kt$ positions in all. The probability that no table allows the assignment is
at most $e^{-n_{\rm tab}}$. A column allowed by some table is \emph{covered}; for the analysis we fix the
first such table, breaking ties by position, and fix these variants of $Q$ for all stages.
Their surcharge is $c^*(Q)$. The cutoffs used by different comparator columns agree on shared
incidences, even if their tables differ, and in every role all their active incidences belong
to the same globally unmarked set.

All stages below use the same roles for all tables, with one common evolution of
contractions. The positive items broadcast the tables of their domains to their positive
neighbors by Section~\ref{sec:matroid-signals}, together with the domain tags; this adds at
most $F_*$ bits per sender for large $k$, since $n_{\rm tab}^2=2^{10kt\log_2(L+2)}$.

\paragraph{Stages and local trees.} We start from the ordinary and price roles of the round,
including their tuple contractions, and only strengthen these constraints by further
contraction. A \emph{stage} first performs one call to Lemma~\ref{lem:tuple} on all roles with
all ordered tuples of positive neighbors in each domain up to length $t$, and uses the
resulting matroids during the stage; the extra contractions are kept for later stages. We
describe the computation at an honest center $j$ with correct tuple answers. It works
separately in every table, with all positive variants at prices $h_{ji}$ plus surcharge. A
\emph{node} of the tree carries one \emph{blocker set} per domain and role, all initially empty.
A variant is \emph{eligible} at a node if its active slot increases the rank over the
corresponding blockers in every active matroid of the variant. At a node, choose a cheapest
eligible variant of negative price, if one exists, and record its price rounded up to the
grid of spacing $\zeta$ on $[-1,0]$ containing both endpoints. If none exists, record zero and
stop the branch.

On a choice, create one child for every active matroid of the chosen variant with fewer
than $t-1$ blockers, adding the chosen slot as a blocker there and leaving the other blockers
unchanged. Branching stops at depth $d't$, where the threshold is still recorded. Thus, each
blocker set is independent and the number of blockers at a node is its depth. Every
eligibility test involves at most $t$ slots and is covered by the tuple call of the stage.
Nodes are numbered by the table and the path of child indices in a complete tree of
branching $d'$, and absent nodes have a separate symbol. The number of nodes per center is
at most
\[
  n_{\rm tab}^2(d'+1)^{d't+1}\le F_*
\]
for large $k$, since $d'\le6kt$, $t\le k$, and $\log_2(d'+1)\le4\ell$. Trees built from faulty
replies obey the same depth, branching, slot, and threshold limits, with defaults for missing
data.

\paragraph{Shared tests.} Give every occurrence a fresh uniform color among $F_*^{40}$. For
every node, transmit all its blockers as slots labeled with the node number, color, and role,
by the one-step rule of Section~\ref{sec:matroid-signals}; at honest occurrences they
materialize in the intended domains. For each node number, color, domain, and role, take a
basis of all these slots together in the matroid of the stage. The eligibility of a variant
of a live neighbor at a node of the occurrence is tested against these pooled blockers of
the occurrence's color, in each active matroid of the variant. Even if the center has no
blocker in some domain, the test includes the blockers of other occurrences there; it uses
the actual domain of the receiving item.

Let $\widehat h_{ji}$ be the maximum of $-1$ and, over all present nodes and all variants of
$i$ in the table of the node that are eligible in these shared tests, of the recorded
threshold minus the surcharge of the variant. Then $\widehat h_{ji}\in[-1,0]$, and at an honest
occurrence with correct answers in the stage,
\begin{equation}\label{eq:positive}
  \widehat h_{ji}\le h_{ji}+\zeta\qquad(y_i>0,\ i\in U_j).
\end{equation}
Indeed, eligibility against the pooled blockers implies eligibility in the local tree, since
the pool contains the center's own blockers; at a node where a variant of $i$ is eligible,
the recorded threshold is at most its price plus $\zeta$ if that price is negative, and zero
otherwise.

\paragraph{Transitions.} After a stage, choose a fresh uniform color and contract, in each
domain and role, all received blocker slots of this color, across all nodes; then go to the
next stage. The output uses a uniformly random stage among $1,\dots,J_e=F_*^{10}$, before its
transition, and we analyze the process continued for one further stage. A transmission at one
stage has at most $F_*^2m$ actual slots under~\eqref{eq:topo}: honest occurrences produce at
most $bF_*d't$, and all other slots number at most $B_*^{-4996}m$. Hence, the expected total rank
added by these transitions is at most $F_*^{-28}m$. In addition, the $J_e+1$ tuple calls add
expected rank at most $(J_e+1)B_*^{-87}m$. Only the tuple calls, not the transitions, are
counted in the error estimates of Section~\ref{sec:matroid-game}.

\paragraph{Value comparison.} Fix an honest center $j$ and a covered comparator column with
its table and variants, and work in that table. For a subset $R'$ of the column, let $\mathcal O_l(R')$
be the largest \emph{saving}, the sum of the negated variant prices, of a family of variants of
positive neighbors, of size at most $t-|R'|$, that is jointly feasible with $R'$ at stage $l$;
the two lists are concatenated with multiplicity, so an item of $R'$ cannot be used again for
saving. Let $\mathcal O_l(R')=0$ if $R'$ itself is infeasible. These functions take values in $[0,t]$ and
are nonincreasing in $l$ for every fixed $R'$, since the prices are fixed and the matroids are
only contracted. If the center had correct answers in the two initial tuple calls, for
listing and for pricing, then
\begin{equation}\label{eq:empty}
  \mathcal O_l(\varnothing)\le-M_j,
\end{equation}
since every feasible family is a listed column, by ordinary feasibility in the earlier
contractions, and its assignment of cutoffs passes the earlier price tests, because all
attained nonnegative cutoffs are retained levels of the table and independence in these
roles implies independence in the earlier price contractions; so its surcharge is at least
its estimated cost.

\begin{lemma}\label{lem:opportunity}
At a stage $l$, condition on the history through the construction of the local trees,
before the colors. For an honest $j$ with correct answers at the stage and in the initial
calls, there is a coupling of its output prices with the matroids of the next stage, both
with their correct laws, such that for every covered comparator column $Q$, ordered in any
fixed way, with prefixes $Q^{(1)},\dots,Q^{(|Q|)}$ of its variants,
\[
  \Big(M_j-\sum_{i\in Q}\widehat h_{ji}-c^*(Q)\Big)_+\le
  \sum_{r=1}^{|Q|}\big(\mathcal O_l(Q^{(r)})-\mathcal O_{l+1}(Q^{(r)})\big)+t\cdot\one[Q\text{ is infeasible at }l+1].
\]
\end{lemma}

\begin{proof}
Generate the transmissions used to evaluate the prices. For the coupled transition, use the
color of $j$ as the color to contract, and resample the color of $j$ independently in the
transmission of the transition. All other received slots are independent of the color of $j$
by Section~\ref{sec:matroid-signals}, so this gives the correct law of the transition, also
when followed by a new tuple call. In the next matroids, all interfering blockers of the
shared tests of $j$ are contracted or spanned by the further contractions; the own blockers
of $j$ need not be.

If $Q$ is infeasible at $l+1$, the claim holds since $M_j\le0$, the prices are at least $-1$ and
surcharges are nonnegative. Otherwise, fix $R'=Q^{(r)}$ and its last variant $i$, which we also use
for its item. Let $\mathcal Y_0$ be a family of positive variants attaining $\mathcal O_{l+1}(R')$, and let
$\mathcal Y=\mathcal Y_0\cup(R'-i)$. Then $|\mathcal Y|\le t-1$ and $\mathcal Y+i$ is feasible at stage $l+1$. Follow the local
tree of stage $l$, keeping the invariant that all blockers on the path are spanned, in their
respective matroids, by the active slots of $\mathcal Y$ at stage $l$. Along this path, $i$ remains
eligible even in the shared tests, since in each role its active slot escapes the span of the
slots of $\mathcal Y$ together with all interfering blockers, by feasibility at the next stage, and the
own blockers add nothing to that span.

If the chosen variant at a node cannot be added to $\mathcal Y$ at stage $l$, then in some active
matroid of the choice its slot is spanned by $\mathcal Y$, and we follow that child. The child exists
below the depth limit, since the slot increases the rank of the blockers by local eligibility
and this rank after the addition is at most $|\mathcal Y|\le t-1$. By independence and the span
invariant, there are at most $d'|\mathcal Y|<d't$ such increases, so the path reaches a compatible choice
or an empty node. At a compatible choice of price $\tilde h<0$, adding it to $\mathcal Y_0$ shows
$\mathcal O_l(R'-i)\ge \mathcal O_{l+1}(R')-\tilde h$, and at an empty node the same holds with $\tilde h=0$. The recorded
threshold is at least $\tilde h$, and the eligibility of $i$ gives
\[
  \widehat h_{ji}+(\text{surcharge of }i)\ge \mathcal O_{l+1}(R')-\mathcal O_l(R'-i).
\]
Summing over the prefixes and using~\eqref{eq:empty} and $\mathcal O_{l+1}(Q)\ge0$ proves the lemma.
\end{proof}

\paragraph{Total loss.} Assume the error estimates through the start of the extension, and
condition on the history up to the violation, without revealing the tables and without
imposing the sampling event. At the selected stage, let
\[
  D_-=\beta\sum_{j\in\mathcal J}\E_{Q^*_j}\Big(M_j-\sum_{i\in Q^*_j}\widehat h_{ji}-c^*(Q^*_j)\Big)_+,
  \qquad
  D_+=s\beta\sum_{j\in\mathcal J}\sum_{i\in U_j:\,y_i>0}y_i(\widehat h_{ji}-h_{ji}-\zeta)_+.
\]
Both are small in expectation over the tables and the stages. A comparator assignment that
is not covered costs at most $t$ inside the expectation, hence at most $tPe^{-n_{\rm tab}}$ in total for
$D_-$. Now condition on the tables. The couplings of Lemma~\ref{lem:opportunity} may be used
separately for every covered column, since only expectations are summed. For the first term
of the lemma, we ignore all correctness conditions in bounding the nonnegative decreases; for
a fixed column and prefix, the expectations telescope over the stages, giving at most $t/J_e$
per prefix and $t^2P/J_e$ in total. For infeasibility at the next stage: in each role and
domain, the active projections of the entire comparator were independent before the tuple
and blocker contractions, by the global choice of marks and ordinary feasibility. A basis
after all extra contractions through the next stage omits at most their total added rank in
that role and domain; we use the entire unmarked projection for this accounting, regardless
of which tables retain the level, and pay $2s$ per omitted incidence across neighborhoods
by~\eqref{eq:coverage}. With the factor $t$ of the lemma, this costs in expectation at most
\[
  2st\big(B_*^{-23}+(J_e+1)B_*^{-87}+F_*^{-28}\big)m,
\]
using the common law of the next state for each summand, without a simultaneous coupling. A
center with some incorrect tuple answer costs at most $t\beta$ for $D_-$ and $2t\beta$ for
$D_+$, since $sy(U_j)\le t$; other centers contribute zero to $D_+$ by~\eqref{eq:positive}.
This adds at most $3t\beta(B_*^{-23}+(J_e+1)B_*^{-69})m$ in expectation. Hence,
by~\eqref{eq:cover} and Markov's inequality, except with probability $F_*^{-2}$,
\begin{equation}\label{eq:ext-error}
  D_-+D_+\le\xi P/100.
\end{equation}

\paragraph{Delivering the prices.} On live items let
$\Gamma^0_i=\beta\sum_{j\in\mathcal J:\,i\in U_j}\widehat h_{ji}$, and $\Gamma^0_i=0$ on other items. The
algorithm's version $\Gamma_i$ is evaluated on a single item as follows. Test whether the item is
live; if not, $\Gamma_i=0$. Otherwise, use, in each domain of the item, the $B_c$ independent lists
containing the retained center occurrences. Give every occurrence a new independent tag among
$F_*^{30}$ and broadcast these tags by the sublist rule of Section~\ref{sec:matroid-signals}. On
the channels that give unanimous tags, read in the same way the color of the occurrence and
its array of node thresholds, including absence symbols; these are the only data of the trees
that need to be sent. Malformed messages get fixed defaults. Merge equal tags, keeping one
message in a fixed order of channels, and keep at most $\lfloor2/\beta\rfloor$ messages, the
first ones in this order. For each message, compute a price by the shared eligibility tests in
the stored matroids of the selected stage; the receiver knows its own domains and can access
their tables, so it can perform every test with the stored node number, color, and role. Let
$\Gamma_i$ be $\beta$ times the sum of these prices. Always $\|\Gamma\|_\infty\le2$.

Conditionally on all information before the new tags, a fixed live item has at most $kB_c$
channels, and its reception is correct for all true occurrences except with probability at
most $(kB_c+(kB_c)^2)F_*^{-30}$, counting false unanimous tags and collisions between distinct
true occurrences. Repetitions of an occurrence across domains carry the same message, and the
limit on the number of messages does not interfere with correct reception
by~\eqref{eq:coverage}. A dishonest occurrence contributes to the total error weighted by
$y+o$ at most $2k\beta$ when the reception is correct, by~\eqref{eq:cover}. On items with a
failed reception, we pay four per unit of $y+o$, which has total mass at most $2m$. Markov's
inequality and the bound on the number of dishonest occurrences give
\begin{equation}\label{eq:deliver}
  s\sum_i(y_i+o_i)|\Gamma_i-\Gamma^0_i|\le\xi P/100
\end{equation}
except with probability at most $F_*^{-2}$.

\paragraph{Description size and uniform sampling.} The test used in~\eqref{eq:sample} is
$\tau^{\rm ext}=(m/(kP))\Gamma$; equivalently, the sum of the received prices is multiplied by
$m/(kb)$, which avoids encoding $P$ apart from the small integers for list and message
limits. Its norm is at most $4V^2$ by~\eqref{eq:cover}, and $\Gamma=(kP/m)\tau^{\rm ext}$ with
$kP/m\le1$.

We bound the number of all possible tests, including the clipping and rank tests. Fix the
data before the attempt, including all earlier directions with their latent random choices,
and condition on the whole array of independent domain tables reserved for the attempt; the
law of the sample is unchanged. (No such conditioning on the tables is imposed when we
analyze the coverage of the comparator.) Size and norm bounds are enforced by the
construction, with no outcome if a storage limit is exceeded; in particular, during the
extension at most $m$ extra rank is allowed for the tuple calls in the ordinary and current
price roles, and at most $F_*^2m$ materialized blocker slots per stage. These limits are met
under the error estimates, and in analyzing failure probabilities one may run without them
until an estimate fails. The following data determine $\tau^{\rm ext}$.
\begin{itemize}
\item The integers $b$, $B_c$, and $\lfloor2/\beta\rfloor$, where $b\le\poly(k)m$ and the others
are at most $\poly(k)$; bases of total size at most $\zeta m$ for the training contractions;
and the global price sets, of size at most $B$ each.
\item The further contractions of each role, as bases on tagged incidences, of total
additional size at most $m+J_eF_*^2m$; and, for each node number, color, and role, a set of
tagged incidences giving the pooled bases of that test, of total size at most $F_*^2m$. A
domain without recorded change uses its existing version. Rank caps are determined by the
sizes of the price sets and of the extending bases.
\item For each of the $B_c$ list positions, the independent lists over the domains, as one
set of tagged incidences, and the two sublists per bit used to broadcast the tags, colors, and
node arrays. Each such set has size at most $kb$, since a list within one domain has no
repeated item. Occurrences in different domains coming from the same draw are not identified;
all merging is determined by the transmitted strings.
\end{itemize}
These data suffice to reconstruct the function, since each receiver uses only membership,
spanning tests, and its own input data. They consist of at most $F_*^{50}$ subsets, each of size
at most $F_*^{15}m$, of universes of size at most $kn$, besides the integers: even with a
separate set for every combination of node, color, and role there are at most
$F_*\cdot F_*^{40}(1+5(L+1))$ sets, contractions can be combined by role, and the sublists for
all bits cost at most $\poly(k)F_*$ sets. The number of bits broadcast per true sender is
$F_*^{O(1)}$, independent of $R$. Clipping sets have size at most $m$, and rank flats are given by
bases of size at most $B$. For subsets of size at most $m'$ with $m'\ge m$, the logarithm of
their number is $O(m'(1+\log(2+kn/m)))$, and $1+\log(2+kn/m)=O(\ell+R)$. Hence, the logarithm
of the number of possible tests is at most
\begin{equation}\label{eq:descriptions}
  F_*^{70}mR.
\end{equation}
Since $\sigma^{-1}$ is polynomial in $k$ and $S\ge A_*mR^4$, a union bound
for~\eqref{eq:sample} over all these tests fails with probability at most $1/(10^4n_{\rm at})$ per
attempt, for large $k$, uniformly in $m\ge1$ and $R\ge1$. It applies to $\Gamma$ and to $g=\Gamma/2$ by
scaling, even though the description is chosen adaptively.

\paragraph{Margin.} By~\eqref{eq:round}, \eqref{eq:comp}, \eqref{eq:ext-error},
\eqref{eq:deliver} and the marginals of the comparator,
\[
  \begin{split}
  Z_{\rm all}&\le s\Gamma^0\cdot(o-y)+\zeta tP+3\xi P/100\\
  &\le s\Gamma\cdot(o-y)+\zeta tP+4\xi P/100\\
  &\le s\Gamma\cdot(o^*-u)+9s\zeta m+\zeta tP+4\xi P/100\le s\Gamma\cdot(o^*-u)+\xi P/10.
  \end{split}
\]
In the first line, the grid of spacing $\zeta$ costs at most $\zeta sk$ per unit of center
mass. The last line uses~\eqref{eq:sample}, the bounds on $y-Z$ and $o-o^*$ of
Section~\ref{sec:matroid-setup}, and $P\ge m/(2kV^2)$. Thus, when $Z_{\rm all}>\xi P$, the
algorithm returns the stored direction $g=\Gamma/2$, which has $\|g\|_\infty\le1$ and margin greater
than $0.45\,\xi P/s\ge\sigma m$.

The probability of returning a direction with an incorrect margin in an attempt at a correct
guess, conditionally on the history, is at most $1/(1000\Lambda)$ for large $k$. Indeed, the
sample costs $1/(10^4n_{\rm at})$, and the other error probabilities proved so far,
including~\eqref{eq:topo} and those of Section~\ref{sec:matroid-game}, are at most
$J(B_*^{-1000}+B_*^{-15}+2F_*^{-2})$. There is at most one extension per attempt, and the norm
of a direction is bounded even when errors occur.

\subsection{Profit on the parallel graph}\label{sec:matroid-graph}

We now round the laws of Section~\ref{sec:matroid-game} on the parallel graph, following the
potential of Section~\ref{sec:framework}, and account for inexact stationarity and for the
communication. We check that all batch parameters can be chosen before the star size $D$.
Condition on the history through the computation of the laws, with~\eqref{eq:topo} and the
estimates of Section~\ref{sec:matroid-game} in force. Constants in $O_q(\cdot)$ depend only on
$q$ and on the batch parameters chosen in this subsection, not on $D$.

\paragraph{State and loss.} On positive items start with $b_i=v_iy_i/k$ and \emph{masses}
$m_i=b_i$; these local masses are not to be confused with the guess $m$. Let
\[
  D_i=\sum_{i'\sim i}m_{i'},\qquad R_i(\tilde m)=\delta v_i\sum_{r=0}^{4q}(\tilde m-2^rb_i)_+,\qquad
  F=\sum_i\big(2v_im_i-R_i(m_i)\big)-\sum_im_iD_i.
\]
All sums over the graph include the diagonal and count ordered pairs. Initially $F\ge Y/k$,
since $2v_iv_j\le v_i^2+v_j^2$ and $y(U_i)\le k$. In the box $0\le m_i\le Kb_i$, we use
\emph{moves} of size $b_i/q$ in either direction, as long as the gain in $F$ exceeds
$\delta v_ib_i/q$. Vertices removed by commitments stay at zero, and off the support
$b_i=m_i=0$. Let $\mathcal W$ be the set of vertices with a profitable allowed move by this
rule, in the true graph. For $m_i>0$ outside $\mathcal W$,
\begin{equation}\label{eq:station}
  D_i\le(1+\delta)v_i,\qquad-2\delta m_iv_i\le e_i:=2m_i(v_i-D_i)-R_i(m_i)\le4\delta m_iv_i.
\end{equation}
Indeed, at the cap a downward move passes the gain test, since the left slope of the penalty
is at least $4v_i$ there. Otherwise, the two tests, after expanding the quadratic (with a term
$-(b_i/q)^2$ in both moves) and using that the breakpoints lie on the grid of moves, put
$2(v_i-D_i)$ within $b_i/q+\delta v_i\le2\delta v_i$ of the interval of slopes of the penalty at
$m_i$, and for any slope in that interval, $m_i$ times the slope minus $R_i(m_i)$ lies in
$[0,2\delta v_im_i]$ by the geometric sum. With $e_i=0$ at $m_i=0$, the exact loss of $F$ when a set $\Upsilon$ of vertices is set
to zero is
\[
  \mathcal D(\Upsilon)=\sum_{i\in\Upsilon}e_i+\sum_{i,i'\in\Upsilon:\,i\sim i'}m_im_{i'}.
\]
A nonempty set $\Xi$ with $m_i>0$ for all $i\in\Xi$ is \emph{cheap} if
$\mathcal D(U[\Xi])\le\alpha w(\Xi)$, where $U[\Xi]=\bigcup_{i\in\Xi}U_i$.

\paragraph{Parallel moves.} The actual masses and the permanent removal flags are kept at
their items, always on the box and the grid of moves. A mass is transmitted as a multiple of
$b_i/q$ between zero and $qK$, together with the code of $b_i$ from
Section~\ref{sec:matroid-signals}. The value $D_i$ is computed locally in one exchange and
clipped at $KV$, which is valid since $\pi(U_i)\le1$. Hence, the estimate of $F$ obtained by
summing the local terms differs from the true value by $O_q(|\mathcal E|)$, and any change
confined to $r$ items changes $F$ by $O_q(r)$.

In a \emph{sweep}, every vertex computes a profitable move if it has one; proposers are marked
independently with probability $1/(4B_*)$, the marks are transmitted, and marked moves with
no other marked neighbor are executed. A vertex outside $\mathcal E_2$ with a profitable move
executes it with probability at least $1/(8B_*)$, by the degree bound. Such executed moves are
pairwise nonadjacent, so their true gains add up, and each is at least
$\delta\zeta m/(qkS)\ge B_*^{-1}$ by the cutoff of $y$ at $\zeta m/S$. Moves at other sites cost
at most $O_q(|\mathcal E_2|)$ in total. This holds for one sweep from arbitrary masses in the
box.

The algorithm stops at the state before a uniformly random sweep among $B_*^{100}$ successive
sweeps. The range of $F$ is $O_q(m/k)$ throughout, since $\sum_im_i\le KVP$. Telescoping the
expected gains in the full process gives
\[
  \E|\mathcal W|\le|\mathcal E_2|+8B_*^2O_q\big(m/B_*^{100}+|\mathcal E_2|\big)\le B_*^{-95}m.
\]
Hence, $|\mathcal W|\le B_*^{-20}m$ except with probability $B_*^{-70}$. The total decrease of
$F$ over such a run of sweeps is at most $O_q(B_*^{100}|\mathcal E_2|)$ deterministically.

\paragraph{A bracket for each center.} For live vertices let
$m_{ii'}=\sum_{i''\sim i,\,i''\sim i'}m_{i''}$, $A_j=\sum_{i'\sim j}m_{i'}D_{i'}$, and
$\Phi=\sum_im_iD_iw_i$, and define
\[
  \begin{split}
  \Pi_j={}&\alpha(1-2\delta)\sum_{i\sim j}m_iw_i-4\delta\sum_{i\sim j}m_i\sum_{i'\sim i}m_{i'}v_{i'}
  -\frac2{s_0}(1+D_j)A_j\\
  &-\sum_{i\sim j}m_i\sum_{i'\sim i,\,i'\not\sim j}m_{i'}\max(m_{ii'},D_{i'}/64),
  \end{split}
\]
with $\Pi_j=0$ at a dummy. In the box,
\begin{equation}\label{eq:bracket}
  \sum_jm_j\Pi_j\ge90\delta\Phi-O_q(|\mathcal W|),
\end{equation}
where the sum runs over all vertices of the graph. Indeed, the positive part sums to
$\alpha(1-2\delta)\Phi$. The first subtracted term costs at most
$5\delta\Phi+O_q(|\mathcal W|)$, by $D_iv_{i'}\le(D_i^2+v_{i'}^2)/2$ on ordered edges
and~\eqref{eq:station}; here and below we use
$\sum_im_iD_i^r\le(1+\delta)^{r-1}\Phi+O_q(|\mathcal W|)$ for $r=2,3$, which follows
from~\eqref{eq:station} since $D_i\le KV$ everywhere and $v_i\ge1$. The second subtracted term
costs at most $5\Phi/s_0+O_q(|\mathcal W|)$, since $\sum_jm_jA_j=\sum_im_iD_i^2$ and
$\sum_jm_jD_jA_j\le\sum_im_iD_i^3$ by the same mean of squares. In the last term, summing
over $j$ gives the factor $D_i-m_{ii'}$ for each ordered edge $(i,i')$. Using only $m_{ii'}$ in
the maximum would give
\[
  \frac14\sum_im_iD_i^3-\sum_{i\sim i'}m_im_{i'}\Big(\frac{D_i}2-m_{ii'}\Big)^2.
\]
Where $m_{ii'}<D_{i'}/64$, the extra cost divided by $m_im_{i'}$ is at most $\max(D_i,D_{i'})^2/64$, and
one of the squares for the two orientations of the edge is at least
$(1/2-1/64)^2\max(D_i,D_{i'})^2$, which suffices for both. Thus, the last term costs at most
$(1+\delta)^2\Phi/4+O_q(|\mathcal W|)$, and~\eqref{eq:bracket} follows since
$\alpha(1-2\delta)-5\delta-5/s_0-(1+\delta)^2/4\ge90\delta$.

\paragraph{Uniformity of the center sample.} Simultaneously for all masses in the box we need
\begin{equation}\label{eq:center}
  \sum_i\pi_i(\Pi_i)_+-\beta\sum_{j\text{ drawn}}(\Pi_j)_+\le\xi P,
\end{equation}
with the draws after replacement. We prove this with failure probability $o_q(1)$,
conditionally on the history just before the draws and given~\eqref{eq:topo}; for this
estimate only we return to that conditioning. The assertion concerns the whole box and does
not require stationarity. Before replacement, symmetrization bounds the expected supremum
of the discrepancy, divided by $P$, by
\[
  \frac2b\E\sup_{(m_i)}\sum_{l=1}^b\varsigma_l(\Pi_{j_l})_+,
\]
where $j_1,\dots,j_b$ are the draws and $\varsigma_l$ are independent uniform signs: take a
second sample for the population mean, move its expectation outside the supremum, swap each
pair at random, and split the supremum. A common $1$-Lipschitz transformation of the terms can
be removed from such a signed supremum, by the contraction principle: conditioning on all
signs but one, twice the expectation over the last sign is a supremum over two states of the
other terms plus a difference of transformed values, which is at most the absolute
difference of the arguments, and the two states can be interchanged as needed; we repeat this
for every sign. We remove the positive part in this way, and split the supremum over the
terms of $\Pi_j$. For $D_jA_j$, we use $4D_jA_j=(D_j+A_j)^2-(D_j-A_j)^2$ and the same Lipschitz
argument, since $D_j\le KV$ and $A_j\le(KV)^2$. The remaining expressions are linear
combinations of indicators that $j\in U_i$ or $j\in U_i\setminus U_{i'}$, whose coefficient bounds
sum to $O_q(P)$ uniformly in the state: $m_i\le KV\pi_i$ bounds the terms with one index,
$m_iD_i\le(KV)^2\pi_i$ covers $A_j$, and the terms with two indices cost $O_q(\pi_i\pi_{i'})$ per
ordered adjacent pair, with $\pi(U_i)\le1$. The signed sum of each indicator has second moment
at most $b/P$, so grouping under each indicator and taking absolute values bounds the
expected normalized supremum by $O_q(\sqrt{P/b})$.

Conditionally on one draw, the number of other draws in any of its at most $k$ parallel
classes has mean at most $b/(kP)$, and the exponential moment at $\ln2$ bounds the
probability of crossing the replacement threshold in that class by
$2\exp(-(2\ln2-1)b/(kP))$. Together with the fraction $k^{-4}$ of the list filter and the
additional fraction $2|\mathcal E|/(kP)$ due to communication, the expected fraction of
replaced draws is $o(k^{-2})$, and each $(\Pi_j)_+$ is $O_q(1)$. Markov's inequality
gives~\eqref{eq:center}, since the supremum is nonnegative (the zero state is in the box) and
$b\ge k^{12}P$.

\paragraph{An offer at a center occurrence.} An \emph{offer} at $j$ is made as follows: draw the
thinned column, pad it with blanks to $t$ positions, choose $c$ positions uniformly without
replacement, and offer all real items in them. For the next estimate, take an honest
occurrence at distance more than two from $\mathcal W$. Let $\Pi^{\rm off}_j$ be the maximum of zero and
the values $\alpha w(\Xi)-\mathcal D(U[\Xi])$ over all nonempty subsets $\Xi$ of the offered items
with $m_i>0$ for all $i\in\Xi$. Then $\Pi^{\rm off}_j\le4cV^2$, since every covered vertex satisfies the
lower bound on $e_i$ in~\eqref{eq:station} and $m(U[\Xi])\le\sum_{i\in\Xi}D_i\le(1+\delta)cV$,
where $m(\Upsilon)=\sum_{i'\in\Upsilon}m_{i'}$. We claim that
\begin{equation}\label{eq:offer}
  2KV\,\E \Pi^{\rm off}_j\ge(\Pi_j)_+-\frac{\alpha V^2KV}t\sum_{i\sim j}(sy_i-a_{ji}).
\end{equation}

Condition on the thinned column $Q$. Let $\hat m_i=m_i/y_i$ if $y_i>0$ and $\hat m_i=0$
otherwise. In the formula for $\Pi_j$, replace the outer masses $m_i$, $i\sim j$, by
$\check m_i=\hat m_i\one[i\in Q]/s$, including in the factor $1+D_j$, and leave $A_j$ and all inner
sums unchanged. Let $T'=\max(1,\sum_i\check m_i )\le KV$, using $\check m_i \le KV/t$. In one auxiliary draw,
choose the label $i$ with probability $\check m_i /T'$, and a blank otherwise. At scale $r\ge0$, use
$l_r=s_02^r$ independent draws, give the scale weight $(1-b_*)b_*^r$ with $b_*=1023/1024$, and
multiply by $T'/l_r$. We keep the scales $r\le r_{\max}$ for the profit and take the set of distinct
nonblank labels. The discarded tail of scales has weight at most $\delta$, and a draw with
nonblank label $i$ repeats an earlier label with probability at most $c_0KV/t\le\delta$, by
independence and $\check m_i \le KV/t$. Thus, the integrated profit is at least
$(1-2\delta)\sum_i\check m_i w_i$.

For the integrated loss, we count all hits for the linear bound $e_{i'}\le4\delta m_{i'}v_{i'}$. Ordered
edges meeting $U_j$ cost at most $2T'A_j/s_0$. For other edges, let $p_{i'}$ be the probability that
one draw hits $U_{i'}$, and $p_{i'i''}$ the probability that it hits both $U_{i'}$ and $U_{i''}$. The
probability that $l_r$ draws hit both neighborhoods, divided by $l_r$, is at most
$\min(1/l_r,\,p_{i'i''}+l_rp_{i'}p_{i''})$. An edge with an endpoint that is \emph{high} at this scale
($l_rp_{i'}\ge1$) is charged to such an endpoint at $1/l_r$, with a factor two for the orientations,
and products at low endpoints are bounded by the mean of squares. Extending nonnegative terms
over all scales and all neighbors of a charged endpoint bounds the cost at one scale, before the
factor $T'$, by
\[
  \sum_{i'\not\sim j}m_{i'}\Big[\one_{\rm low}\sum_{i''\sim i'}m_{i''}p_{i'i''}
  +D_{i'}\big(\one_{\rm low}\,l_rp_{i'}^2+\one_{\rm high}\,2/l_r\big)\Big].
\]
For $p_{i'}>0$, let $\hat r_{i'}$ be the first high scale. The average of the
parenthesis after $D_{i'}$ over the scales is at most $b_*^{\hat r_{i'}} p_{i'}/64$: after division by
$b_*^{\hat r_{i'}} p_{i'}$, the low scales cost at most $2(1-b_*)\sum_{l\ge1}(2b_*)^{-l}$ and the high
scales at most $2(1-b_*)/(1-b_*/2)$, and the sum is less than $1/64$. Both costs vanish if
$p_{i'}=0$. The first term occurs only at the low scales, of total weight $1-b_*^{\hat r_{i'}}$. Since
\[
  T'p_{i'}=\sum_{i\sim i'}\check m_i ,\qquad T'\sum_{i''\sim i'}m_{i''}p_{i'i''}=\sum_{i\sim i'}\check m_i m_{ii'},
\]
after multiplication by $T'$ the averaged cost at $i'$ is at most
\[
  m_{i'}\sum_{i\sim i'}\check m_i \big[(1-b_*^{\hat r_{i'}})m_{ii'}+b_*^{\hat r_{i'}} D_{i'}/64\big]
  \le m_{i'}\sum_{i\sim i'}\check m_i \max(m_{ii'},D_{i'}/64),
\]
which is the last term of the modified bracket. The first two
losses are covered as well, since $T'\le1+\sum_i\check m_i $.

To compare with the actual offer, use $c=2KVc_0$ independent uniform trials on the $t$ padded
positions, with replacement. In each trial, accept a real label $i$ at its position with
probability $t\check m_i /(KV)$; of the remaining probability, assign $(T'-\sum_i\check m_i )/(KV)$ in total to
acceptance as a blank, and reject otherwise, which is possible since $T'\le KV$. The accepted
labels have the auxiliary law, independently of their number. The number of acceptances has
mean $2c_0T'\ge2c_0$ and variance at most its mean, so it is at least $c_0$ with probability
at least $1/2$. Complete the set of distinct trial positions to size $c$ uniformly from the
remaining positions; by symmetry of the positions before the acceptance tests, this gives a
uniform $c$-subset, and it contains all nonblank accepted labels. Hence, at every retained scale
the expected positive surplus on the first $l_r$ auxiliary draws is at most $2\E[\Pi^{\rm off}_j\mid Q]$, and
multiplying by $T'/l_r$ and averaging costs at most $2KV\E[\Pi^{\rm off}_j\mid Q]$. This proves the bracket
inequality for the modified masses. Averaging over $Q$, the outer masses become
$\hat m_ia_{ji}/s\le m_i$; only the positive profit term can decrease, and by at most the error
term of~\eqref{eq:offer}. Together with $\Pi^{\rm off}_j\ge0$, this proves~\eqref{eq:offer}.

\subsection{Rounding by batches}\label{sec:matroid-batches}

We first describe the ideal \emph{test offers} used in the analysis. In each of $B_0$
independent batches, generate Poisson \emph{singleton offers} with means $\gamma\pi_i/2$ and,
independently, Poisson numbers of \emph{roots} with mean $\gamma\beta/2$ at every occurrence,
each root making a full offer as described above. The honest laws of
Section~\ref{sec:matroid-game} are used, so dishonest centers offer nothing. All marks are
fresh and independent. Batches that are not used are also drawn, for the analysis; their laws
are fixed before any commitment. In a batch, the intensity of offers using an item $i$ is at
most $\gamma(1+2c)y_i/k$ by~\eqref{eq:coverage}, \eqref{eq:marginal} and $s\theta=p$; hence the
offers whose neighborhoods cover a given vertex have intensity at most $(1+2c)\gamma$.

\paragraph{Physical decisions.} The algorithm generates the same roots with the actual local
laws everywhere, coupled with the ideal draws at honest roots and for all singletons; dummies
are ignored. The number of physical roots per site and batch is capped at $B_*^5$, in a fixed
local order, and we denote by $\mathcal V$ the set of overflowing sites of the batch. Training
in Section~\ref{sec:matroid-repair} uses the same cap for its separate list of roots per site.
The uncapped mean at a site is at most $\poly(k)$ in either case, by the bound on retained
multiplicities and the training scale. With probability at least $1-B_*^{-100}$, the number of
overflowing sites, together with their uncapped roots, is at most $B_*^{-6000}m$ for each of
these lists: for a Poisson variable $N_\circ$ of mean $\mu_\circ$ we have
$\E[(1+N_\circ)2^{N_\circ}]=(1+2\mu_\circ)e^{\mu_\circ}$; multiply by $2^{-B_*^5}$, sum over at most $B_*m$
sites, and use Markov's inequality and a union bound. This is an unconditional error
allowance within the phase; fresh offers are never conditioned on the absence of overflow.

Before using the offers of each batch, the algorithm runs the parallel moves. It stops the
graph procedure if the computed $F$ is below $\delta Y/k$. Otherwise, it considers every
nonempty offer of the batch with no equal or adjacent item in any other offer of the batch;
this isolation test uses the entire offer. Within each isolated offer it finds, by
enumeration, a cheap subset $\Xi$ maximizing $\alpha w(\Xi)-\mathcal D(U[\Xi])$, if a cheap subset
exists, \emph{commits} it, and marks its items, keeping all marks for the final scan. The union
of the closed neighborhoods of the committed items is permanently set to zero.

These local rules are executed even on faulty data, with the bounds on list sizes and the
default conventions of Section~\ref{sec:matroid-signals}. An origin collects the graph, masses,
and offers needed for its decision by relaying local lists up to distance four: the items of
its offer are within one step, their closed neighborhoods within two, the edges and masses for
the losses within three, and a possibly conflicting origin within three. It suffices to
include the list of each originating site with its local indices, removing duplicate copies by
tags; distinct local roots at a site have distinct indices. An origin transmits its decision to
the members by direct instructions, and every marked member broadcasts its flag to its
neighbors. Removal flags are permanent and local. Each step uses a fixed power of $B_*$ fields
per site; for example, at most $B_*^5$ roots of length at most $c$ are sent per site, with
bounded neighbor lists, through at most four layers of at most $B_*$ channels each, and all
relayed data are clipped to these bounds.

A commitment is \emph{regular} if its origin is at distance more than $15$ from
$\mathcal E\cup\mathcal V$ in this batch. Regular commitments are exactly the decisions of the
stated rule with the ideal offers and the actual masses before the batch, since all inputs
and relays are truthful there; all their members are physically marked and their closed
neighborhoods permanently zeroed. All other marked items and extra zeroings lie within
distance $20$ of $\mathcal E\cup\mathcal V$, since a false reception occurs only in
$\mathcal E$. By~\eqref{eq:topo} and the overflow estimate, at most $B_*^{-4900}m$ additional
items per batch are affected. Within a batch, regular commitments are pairwise nonadjacent;
across batches they remain so, since a commitment uses items of positive current mass while
the earlier neighborhoods stay at zero. Each regular commitment is feasible by the law of its
column or singleton.

\paragraph{Profit.} Use~\eqref{eq:center}, and assume $|\mathcal W|\le B_*^{-20}m$ at an
active batch. Then $F\ge\delta Y/(2k)$ for large $k$, so $\sum_im_i\ge\delta Y/(4Vk)$. If half
of this mass lies at vertices with $D_i<1/(100V)$, consider such vertices at distance more than
$20$ from $\mathcal E$ and more than two from $\mathcal W$. They are cheap singletons, since
$\mathcal D(U_i)\le4\delta VD_i+D_i^2$ when $U_i$ avoids $\mathcal W$, and the excluded mass is
$O_q(B_*^{-18}m)$. Hence, these singletons have total ideal intensity $\Omega_q(\gamma Y/k)$.

Otherwise, $\Phi\ge\delta Y/(800V^2k)$. Use the occurrences at distance more than $20$ from
$\mathcal E$ and more than two from $\mathcal W$; besides dummies, at most $B_*^{-16}m$
occurrences are omitted, by the degree and multiplicity bounds, and each positive bracket is
$O_q(1)$. By~\eqref{eq:center}, \eqref{eq:offer} and~\eqref{eq:bracket}, and since
$m_i\le KV\pi_i$,
\[
  2KV\beta\sum_{j\text{ used}}\E \Pi^{\rm off}_j\ge90\delta\Phi/(KV)-O_q(\xi P),
\]
where $3(t+1)/t\le6$ in the error of~\eqref{eq:marginal}, and the discarded terms and the
stationarity error are $o_q(\xi P)$ by~\eqref{eq:cover}. Whenever $\Pi^{\rm off}_j>0$, the offer contains a
cheap subset. Since $P\le Y/k$ and $\Pi^{\rm off}_j\le4cV^2$, in both cases the intensity of ideal offers
from the indicated sites that contain a cheap subset is at least $\beta_0\gamma Y/k$, for some
$\beta_0>0$ depending only on $q$ and all large $k$; we call these offers \emph{cheap}.

Given the past, including the moves, the number of cheap ideal offers is Poisson, with
variance equal to its mean. The expected number of them spoiled by other offers is at most
$c(1+2c)\gamma$ times that mean, by the insertion identity; we take $c(1+2c)\gamma<0.01$. By
Chebyshev's and Markov's inequalities, with conditional probability at least $1/2$ at least
$\beta_0\gamma Y/(4k)$ of them are isolated, for $Y/k$ large, which holds uniformly by the
padding. We may require the overflow estimate within this probability as well, since the two
inequalities with thresholds a half and a quarter of the mean cost $o(1)$ and at most $0.04$.
The isolated cheap offers are regular commitments, except possibly within distance $15$ of an
overflow; the total number of ideal roots there is at most $B_*^{-5900}m$, by the cap away from
overflow, the degree bound, and the bound on the uncapped counts at overflowing sites. This gives
a regular profit of at least $\beta_0\gamma Y/(8k)$ in such a batch.

\paragraph{Charging the loss.} Consider the positive excess of the loss of the union of the
regular commitments over the sum of their individual losses. A missing quadratic term needs two
distinct offers covering its endpoints, and repeated negative linear terms cost at most
$(-e_i)_+$ per excess covering. By the insertion identity for ordered pairs over all ideal
offers, the conditional expected positive excess in a batch is at most
\[
  ((1+2c)\gamma)^2\Big(\sum_im_iD_i+\sum_i(-e_i)_+\Big)\le((1+2c)\gamma)^2\big((1+3\delta)KY/k+O_q(|\mathcal W|)\big),
\]
since~\eqref{eq:station} applies outside $\mathcal W$ and $\sum_im_iv_i\le KY/k$. Additional
zeroings change $F$ by at most $O_q(B_*^{-4900}m)$ on the overflow estimate.

Let $B_0=\lceil C_0/\gamma\rceil$, with $C_0$ large compared with $a_2/\beta_0$ and $\gamma>0$
rational and small, both depending only on $q$. Except with probability $0.01$, enough
profitable batches occur to gain $a_2Y/k$ if there is no stop and all stationarity estimates
hold: the batches dominate independent fair trials, extended by fair trials after a stop or
after the first failure of stationarity, and Chebyshev's inequality on the number of
successful fair trials applies with $C_0>32a_2/\beta_0$. The accumulated positive excess over
the active batches with the stationarity estimate is at most $\delta Y/k$ except with
probability $0.01$, by Markov's inequality, after reducing $\gamma$ if needed. On an early stop,
the true $F$ is at most $2\delta Y/k$. We telescope the losses from $F\ge Y/k$ at the start:
every regular individual loss is at most $\alpha$ times its profit, and the small errors from
extra zeroings and sweeps total at most $\delta Y/k$ for large $k$. Since
$1-\alpha a_2\ge100\delta$, this also gives a regular profit of at least $a_2Y/k$. Including
the stationarity and overflow errors, the probability of at least this much regular profit
before matroid repair is at least $0.97$, given the stated history and~\eqref{eq:center}.

\subsection{Training and matroid repair}\label{sec:matroid-repair}

We analyze all ideal test offers, including those that the graph algorithm never uses. In
this subsection, we condition on the laws obtained in Section~\ref{sec:matroid-game}, with its
error estimates and~\eqref{eq:topo} in force. The fresh training draws are independent of all
test offers and graph decisions; they can be prepared before the graph computation, which
keeps using the current minors.

Fix a domain and a phase, and omit empty projections. In rank expressions, repeated items
are labeled parallel copies. Let $x(E_\nu)$ be the total of the original vector $x$ on this domain $\nu$,
and let $p\mu_G$ be the intensity, over all batches, of offers whose projection to this
domain is $G$. The \emph{type} of an offer, for training, records only its projection; marks
chosen later from red data are not part of the type. We write $C_q$ for constants that depend
only on $q$ and the batch parameters. The total intensity of slots through an item is at most
$C_qpy_i$; in particular $L'=\sum_G\mu_G|G|\le C_qx(E_\nu)$. For every set $A$ in the current minor,
\begin{equation}\label{eq:cut}
  \sum_G\mu_Gd_A(G)\le C_{\rm cut}\rk(A),\qquad C_{\rm cut}=O_{q,D}(1).
\end{equation}
For singleton offers, this follows from $y(\cl(A))\le\rk(A)$, since $y$ is dominated by the
repaired independent sets. For offers from parents, match the group demand of each nonempty
unthinned projection to an equal mass of the same group in the full bins, which is possible
by~\eqref{eq:capacities}. In each bin, restricted to this domain, mark the complement of a
basis modulo $A$; there are at most $\rk(A)$ marks. The nullity modulo $A$ of the sampled part
of a group is at most the number of marks that survive in it, and each mark survives with
probability at most $\theta$. Hence, the left side, before division by $p$, is at most
$C_qL_F\theta\rk(A)$, and $L_F\theta=8tp$. All projected offers are independent and have at
most $c$ slots.

\paragraph{Training.} Let $b'=1/\lceil k^{2/3}\rceil$ and $J_b=\lfloor b'/p\rfloor$.
Independently of the test offers choose a \emph{time}
\[
  \varpi=b'+jp+lp/k^{50},\qquad0\le j<J_b,\quad0\le l<k^{50},
\]
with both indices uniform and independent, and generate independent \emph{red} offers with the
entire ideal test law scaled by $\varpi/p$, so that their intensity measure is $\varpi\mu$. The small
offset will allow averaging over a fine grid of times. The same time and red offers are used
in all domains. For a list $\mathcal U$ of projected occurrences, let $\operatorname{core}(\mathcal U)$, the \emph{core}, consist
of all slots of every group of $\mathcal U$ that has positive nullity modulo the union of the other
groups of $\mathcal U$. For the red list $\mathcal U_{\rm red}$, we use $C=\operatorname{core}(\mathcal U_{\rm red})$ as an analytical contraction of the
domain; the algorithm will use a different, computable contraction for the next phase.

In the restriction to $\mathcal U$, the slots outside $\operatorname{core}(\mathcal U)$ are coloops: a group has rank increment
equal to its size, when added last, exactly when all its slots are coloops. The core grows
when groups are added, and removing a group outside the core leaves the core unchanged. At
intensity $\varpi'\mu$, the insertion identity and~\eqref{eq:cut} give
\begin{equation}\label{eq:core}
  \E|\operatorname{core}(\mathcal U)|\le c\varpi'\,\E\sum_G\mu_Gd_{\mathcal U}(G)\le c\varpi'C_{\rm cut}\,\E\rk(\mathcal U)\le cC_{\rm cut}(\varpi')^2L'.
\end{equation}
A group is \emph{live} modulo a contraction if it remains independent. Two live groups are
\emph{compatible} if, after keeping only one copy of each parallel class in their union, the
remaining slots are independent; thus compatible groups may repeat parallel slots. This notion
is needed because the graph algorithm chooses subsets of its offers after inspecting them.

\begin{lemma}\label{lem:training}
There is a set of \emph{charged} test occurrences in this domain, of expected size
$o_{q,D}(p^2x(E_\nu))$ uniformly over phases and instances, with the following property. Take any
family of test occurrences that are live and pairwise compatible modulo $C$, and select
arbitrary subsets of their slots such that no two selected subsets contain parallel slots
modulo $C$. Then every circuit modulo $C$ of the union of the selected subsets meets only
charged occurrences.
\end{lemma}

\begin{proof}
For an external \emph{row} $G$ (a type) and a set $A$, let
\[
  \rho_G(A)=\sum_H\mu_Hd_{A+H}(G),\qquad\Psi(A)=\sum_G\mu_G\min\big(2C_{\rm cut}c,\rho_G(A)\big),
\]
where $A+H$ is the union of the slot lists. Both are nondecreasing under further contraction,
and $\Psi\le2C_{\rm cut}cL'$. Rows that are dead modulo $A$ have measure at most $C_{\rm cut}\rk(A)$
by~\eqref{eq:cut}. Live rows with $\rho_G(A)>2C_{\rm cut}c$, called \emph{heavy}, have measure at most
$2C_{\rm cut}\rk(A)$. Indeed, take a maximal family $G^{(1)},\dots,G^{(r)}$ of heavy rows that is jointly
independent modulo $A$, with union $G^\cup$. For every $H$,
\[
  \sum_id_{A+H}(G^{(i)})\le|G^\cup|-\rk_{/(A+H)}(G^\cup)=\rk_{/A}(H)-\rk_{/(A+G^\cup)}(H)\le d_{A+G^\cup}(H),
\]
and integrating over $H$ with~\eqref{eq:cut} gives $2C_{\rm cut}cr\le C_{\rm cut}(\rk(A)+cr)$, so $cr\le\rk(A)$.
All heavy rows have positive nullity modulo $A+G^\cup$, by maximality or membership, so another
application of~\eqref{eq:cut} proves the bound.

Call the test occurrences \emph{blue}. For a distinguished live blue group $G$, consider all
other blue groups $H$ that are individually compatible with $G$ modulo $C$, and shorten each to
$H^-=H\setminus\cl_{/C}(G)$. We charge $G$ if it is dependent modulo $C$ together with the union
of these shortened groups, that is, if it has positive nullity modulo $C$ plus this union.

This suffices for the lemma. Consider a circuit of selected slots that meets $G$. Every
selected slot of a partner $H$ that lies in $\cl_{/C}(G)$ is parallel to a slot of $G$, by
compatibility; replace it by that parallel copy. These copies are distinct, and they are not
otherwise used in the circuit, since selected subsets have no parallel slots in common. The
substitution yields a circuit, which is not contained in $G$ because $G$ is live. It meets $G$
and lies in $G$ together with the shortened partners. If $G$ were independent modulo $C$ plus
the shortened partners, no circuit of their union could meet $G$, since every element of such
a circuit is spanned by the others. Hence, $G$ is charged.

To bound the charge, by the insertion identity we analyze a fresh external row $G$ against the
blue process and multiply the integrated measure of charged rows by $p$. Let $\mathcal U_{\rm all}$ be the union
of the red and blue processes before this insertion. Discard the rows that are dead or heavy
modulo $\operatorname{core}(\mathcal U_{\rm all})$, which costs at most $3C_{\rm cut}\rk(\operatorname{core}(\mathcal U_{\rm all}))$ in measure. For another row, let $\mathcal U_{\rm free}$ be the
set of slots of $\mathcal U_{\rm all}$ outside $\operatorname{core}(\mathcal U_{\rm all})$; they are independent modulo $\operatorname{core}(\mathcal U_{\rm all})$. Let $\mathcal N$ be
the matroid on $\mathcal U_{\rm free}$ obtained from the domain by contracting $\operatorname{core}(\mathcal U_{\rm all})+G$ and restricting to $\mathcal U_{\rm free}$.
Its dual rank $|\mathcal U_{\rm free}|-\rk(\mathcal N)$ is the nullity of $\mathcal U_{\rm free}$ modulo $\operatorname{core}(\mathcal U_{\rm all})+G$, which is at most
$|G|\le c$, because $\mathcal U_{\rm free}$ is independent modulo $\operatorname{core}(\mathcal U_{\rm all})$.

If the row is charged, let $W'\subseteq \mathcal U_{\rm free}$ be the union of the shortened free blue groups that
are compatible with $G$ modulo $C$. All other witnesses are absorbed by $\operatorname{core}(\mathcal U_{\rm all})$, and $G$ is still
live there. Since $C\subseteq \operatorname{core}(\mathcal U_{\rm all})$, $G$ is dependent together with $W'$ modulo $\operatorname{core}(\mathcal U_{\rm all})$ by
monotonicity, while $G$ and $W'$ are each independent there. By symmetry of the nullity of a
union, $W'$ is dependent modulo $\operatorname{core}(\mathcal U_{\rm all})+G$, that is, $W'$ is dependent in $\mathcal N$. We
distinguish two cases.

\emph{Case 1: some single shortened group $H^-$ is dependent in $\mathcal N$.} Then
\[
  d_{\operatorname{core}(\mathcal U_{\rm all})+H}(G)>d_{C+H}(G).
\]
Indeed, $d_{C+H}(G)=|H\setminus H^-|$ by compatibility. Modulo $\operatorname{core}(\mathcal U_{\rm all})$ the group $H$ is free, the
removed slots $H\setminus H^-$ are still spanned by $G$, and $H^-$ is dependent after contracting
$G$; thus $d_{\operatorname{core}(\mathcal U_{\rm all})+G}(H)\ge|H\setminus H^-|+1$. Since $G$ and $H$ are both independent modulo
$\operatorname{core}(\mathcal U_{\rm all})$, their nullities modulo $\operatorname{core}(\mathcal U_{\rm all})$ plus the other agree, so
$d_{\operatorname{core}(\mathcal U_{\rm all})+H}(G)=d_{\operatorname{core}(\mathcal U_{\rm all})+G}(H)>d_{C+H}(G)$. Remove the
distinguished blue partner $H$; neither core changes. Applying the insertion identity to this
partner and then dropping the requirement that it be free bounds the expected measure of rows
in this case by
\[
  p\,\E\big(\Psi(\operatorname{core}(\mathcal U_{\rm all}))-\Psi(C)\big),
\]
since the differences of nullities are nonnegative integers and neither row sum is clipped on
the remaining light rows.

\emph{Case 2: every shortened group $H^-$ is independent in $\mathcal N$.} A slot of $H$ in
$\cl_{/C}(G)$ lies in $\cl_{/\operatorname{core}(\mathcal U_{\rm all})}(G)$, because $C\subseteq \operatorname{core}(\mathcal U_{\rm all})$, and is therefore a loop of
$\mathcal N$; and $H^-$ contains no loop of $\mathcal N$, being independent there. Hence, $H^-$ is
exactly the set $H^\circ$ of slots of $H$ that are not loops of $\mathcal N$, which is determined
by the uncolored union $\mathcal U_{\rm all}$ and the row $G$. Fix a cobasis $\mathcal B^*$ of $\mathcal N$, that is, the
complement of a basis; it has at most $c$ elements. For every group $H$ such that $H^\circ$ meets
$\mathcal B^*$ and is independent in $\mathcal N$, fix a basis of $\mathcal N$ containing $H^\circ$, and
let $\mathcal B^*_H$ be its complement, again a cobasis with at most $c$ elements, disjoint from
$H^\circ$. All these choices depend only on $\mathcal U_{\rm all}$ and $G$. A set disjoint from a cobasis lies in
a basis and is independent. Since $W'$ is dependent in $\mathcal N$, it meets $\mathcal B^*$, in some
$H_1^-=H_1^\circ$, and it meets $\mathcal B^*_{H_1}$, in some $H_2^-$ with $H_2\ne H_1$. Thus, two blue
groups occur among at most $c^2$ pairs $(H_1,H_2)$ fixed in advance. Given the union and the
time, the groups are colored independently, each blue with probability $p/(p+\varpi)\le p/b'$, by
Poisson splitting, with repeated occurrences ordered independently of their colors. Since $W'\subseteq \mathcal U_{\rm all}$ is
dependent in $\mathcal N$, $d_{\mathcal U_{\rm all}}(G)>0$, so the expected measure in this case is at most
$c^2(p/b')^2C_{\rm cut}\,\E\rk(\mathcal U_{\rm all})$. This uses only necessary conditions on the colors, so the selections
may depend on all colors.

For each fixed offset $lp/k^{50}$, averaging over $j$ telescopes the expected differences of the
potential, since the law of the union at one time is the law of the red process at the next.
Hence, by~\eqref{eq:core}, the expected external measure is
\[
  O_{q,D}\big((2b'+p)^2+p/J_b+p^2/b'\big)x(E_\nu)=o_{q,D}(px(E_\nu)),
\]
using $p/b'\to0$ and $(b')^2/p\to0$. The insertion identity for the distinguished occurrence
proves the lemma.
\end{proof}

\paragraph{Pair losses and the two supply bounds.} Condition on $C$. The following erasures are
used in the analysis only. Match every coordinate of the parent demands, now including the
pairs, to supply mass as in the proof of~\eqref{eq:cut}: for each index, split its demand among
the available supply entries without exceeding their masses, and, given a parent occurrence,
draw the locations of its indices with these proportions, before thinning and sampling
positions. These auxiliary marks are independent and preserve the Poisson structure. In every
bin, mark at most $\rk(C)$ slots outside a basis of the bin modulo $C$ on this domain, and
\emph{erase} a parent occurrence if one of its matched groups or listed pairs contains a mark.
Groups are disjoint in a full bin, and in a pair bin every slot has list degree at most $t$.
Also erase the singleton offers that are loops modulo $C$. The total erased intensity is at most
\begin{equation}\label{eq:erase}
  C_q(L_F+tL_2+p)\rk(C)=O_{q,D}(p)\rk(C),
\end{equation}
and all remaining projected groups are live.

For a fixed live test row $H$ of size at most $c$, consider the unerased partners $G$ for which
$G\setminus\cl_{/C}(H)$ is dependent modulo $C+H$. A minimal dependent subset witnessing this
is a circuit, of size $2\le r\le c$, of the matroid obtained by contracting $C+H$ and
restricting to the slots. In a set $\mathcal T$ independent modulo $C$, there are at most $c^r$ such
circuits of size $r$. Indeed, the restriction of the contraction to $\mathcal T$ has dual rank at most
$|H|\le c$, every circuit meets every cobasis, and for a circuit $\mathcal G$ and an element $i\in\mathcal G$
that is not a loop, $\mathcal G-i$ is a circuit after contracting $i$, which does not change the dual
rank. Fixing a cobasis at each stage and choosing a member of the circuit in it, $r$ times,
reaches every circuit of size $r$ along at most $c^r$ branches. For $r=2$, we count with the matched pair bins, on their unmarked
independent sets, where a pair is listed at most once per bin. For $r\ge3$, we use the full bins,
in which every witness is contained in at most one stored group. A specified set of $r$ slots
survives the sampling of positions with probability at most $\theta^r$. In each count, we may
ignore erasures at all other locations. Hence, the intensity of partners of every row is at most
\begin{equation}\label{eq:partners}
  C_q\Big(L_2c^2\theta^2+L_F\sum_{r=3}^cc^r\theta^r\Big)\le \widetilde C_qp\Big(\frac{\iota+2}D+\frac1t\Big),
\end{equation}
since $p=s\theta$, $t=D^2$, and $\theta=c/t$, and the sum from $r=3$ is at most $2(c\theta)^3$
because $c\theta\le1/2$; the constant $\widetilde C_q$ does not depend on $D$. Singleton offers cannot be
partners in this sense. This is where the sublinear loss of the pair prices is used: a factor
$t$ in place of $\sqrt t\log(2t)$ in $L_2$ would leave a constant in~\eqref{eq:partners}.

Let $H$ and $G$ be live unerased groups that are incompatible modulo $C$. If some slot of $G$ is
spanned by $H$ modulo $C$ but is parallel to no slot of $H$, then $H$ is counted against that
singleton: the singleton spans no slot of $H$, but contracting it makes $H$ dependent.
Otherwise, the slots of $G$ spanned by $H$ are parallel copies of slots of $H$, and the
remaining slots of $G$ are dependent modulo $C+H$ by incompatibility, so $G$ is counted against
$H$. By the insertion identity for ordered pairs and the total intensity of slots, the expected
number of endpoints that must be removed to destroy all incompatible pairs is
\begin{equation}\label{eq:nonparallel}
  O_q(p^2x(E_\nu))\Big(\frac{\iota+2}D+\frac1t\Big).
\end{equation}
We used all offers for the first row, or its single slots; restricting to commitments can only
decrease these counts.

\subsection{Detecting the red core}\label{sec:matroid-detect}

The ideal contraction $C$ is used only in the analysis. Finding every noncoloop by recursively
halving the red list would need a logarithmic number of scans. Instead, we use a number of scans
depending only on $k$ and estimate the rank of what is missed. Even a small gap in rank can make
many pairs parallel, which requires additional care.

\paragraph{Red scans.} We first work with the ideal red list in a domain. In each of $k^{40}$
scans, independently mark each projected group \emph{late} with probability $\lambda_r=k^{-30}$
and \emph{early} otherwise, and greedily scan the early slots and then the late slots, in any
order within the two parts. Let $\check C$ consist of all slots of every projected group that has a
rejected slot in at least one scan. A rejected slot is not a coloop, so $\check C\subseteq C$.

Let $\mathcal F(\varpi')=\E|\operatorname{core}(\mathcal U)|$ at intensity $\varpi'\mu$. This is nondecreasing, by coupling through
additional offers, and $\mathcal F(\varpi')=O_{q,D}((b')^2x(E_\nu))$ for $\varpi'\le2b'$ by~\eqref{eq:core}. For an
external group $G$ and fixed other red groups, let $w'$ be the probability that $G$ has positive
nullity modulo the early part of the others. If $G$ is late and this happens, some slot of $G$ is
rejected. Hence, the conditional probability of detection over all scans is at least
\[
  1-(1-\lambda_rw')^{k^{40}}\ge\big(1-(1-\lambda_r)^{k^{40}}\big)w'
\]
by concavity; this uses only the independent marks, even if ties are broken differently in
different scans. By the insertion identity, counting the detected slots of whole groups and
using the thinned Poisson law,
\[
  \E\big[|C\setminus \check C|\,\big|\,\varpi\big]\le \mathcal F(\varpi)-\frac{1-(1-\lambda_r)^{k^{40}}}{1-\lambda_r}\mathcal F((1-\lambda_r)\varpi),
\]
since the distinguished group is inserted at rate $\varpi\mu$ while the other early groups have rate
$(1-\lambda_r)\varpi\mu$. On the grid of possible times, with spacing $p/k^{50}$, the argument moves
back by at most $\lceil2\lambda_rb'k^{50}/p\rceil$ grid positions. Averaging
$\mathcal F(\varpi)-\mathcal F((1-\lambda_r)\varpi)$ over the times costs at most this number divided by $J_bk^{50}$ times
$\mathcal F(2b')$, by telescoping, with $\mathcal F=0$ below the grid. Since $J_bp\ge b'/2$ eventually and the
missing detection factor $(1-\lambda_r)^{k^{40}}$ is at most $e^{-k^{10}}$, we obtain
\begin{equation}\label{eq:gap0}
  \E|C\setminus \check C|=O_{q,D}\big(k^{-30}(b')^2x(E_\nu)\big).
\end{equation}

\paragraph{Physical scans.} The algorithm generates the actual red roots and slots with the per
site cap of Section~\ref{sec:matroid-batches}, coupled with the ideal roots as before. For each
scan, it transmits the slots by direct instructions, with the early or late bit of the projected
group; the recipients perform the greedy scan in their actual domains and return rejection
flags. The origin then transmits all slots of every projection with a rejection in some scan,
for contraction in the appropriate domain. Let $\widehat C$ be the set actually received in this
domain; extra or repeated slots may be present, and only a basis is contracted. All scans use the
minors of the phase, before this contraction. The errors of the physical scans satisfy
\begin{align}
  \E\sum_\nu\rk(\widehat C)&\le O_{q,D}\big((b')^2km\big)+B_*^{-100}m,\label{eq:physicalsize}\\
  \E\sum_\nu \mathrm{gap}_\nu&\le O_{q,D}\big(k^{-30}(b')^2km\big)+B_*^{-100}m,\label{eq:gap}
\end{align}
where $\mathrm{gap}_\nu=\rk(\widehat C+C)-\rk(\widehat C)$, with $C$ and $\widehat C$ in domain $\nu$. To prove these, let the
\emph{common} slots be those of the entire projected groups from honest, nonoverflowing
origins, including singletons; on them instructions and replies are exact. The relative order of
the common slots in the physical scans serves as the tie order of the ideal scans (for instance
the physical order by recipient, incoming channel, and instruction position), and unmatched ideal
slots are interleaved in their parts. The ideal early and late marks are generated independently
throughout and used also for the common groups. Ideal nonempty projections from dishonest sites
occur only for singletons, with expected number at most $\poly(k)|\mathcal E_5|$ over the
domains. By the exponential moment bound used for overflow, the expected number of ideal slots
at overflowing sites is at most $B_*^{-6000}m$ for large $k$, without conditioning away any
failure. Unmatched physical slots of a transmission come from these sites or lie in
$\mathcal E_6$, and there are at most $B_*^{12}$ slots per site, since there are at most $B_*^5$
roots per sender, at most $kc$ slots per root, and at most $B_*$ incoming channels. Hence, the
expected number of insertions and deletions of slots needed to turn one scan list into the
other is at most $B_*^{-4000}m$ per scan, including the analogous errors of the final
transmission.

A single insertion into an ordered greedy scan changes the status of at most one common slot:
the scanned basis spans the whole prefix at every step, so an insertion can only turn later
acceptances into rejections, and by comparing final ranks at most one of them. The same holds
for a deletion, by reversing the argument. Thus, each edit changes at most one common rejection
flag, which costs at most $c$ slots of a common projected group when we pass to whole detected
groups. Summing over the scans, including unmatched groups and the last transmission, the
expected total difference from $\check C$ is less than $B_*^{-100}m$. Now~\eqref{eq:core},
\eqref{eq:gap0} and $\sum_\nu x(E_\nu)\le km$ prove~\eqref{eq:physicalsize} and~\eqref{eq:gap}, since
each slot changes a rank by at most one.

\paragraph{Random probes.} Independently of the red and test offers, draw a Poisson number of
copies of each item $i$ with mean $2\eta y_i$, independently over the items, where $\eta=k^{-3}$,
and add them in each domain of the item as \emph{probes}; let $\mathcal X_{2\eta}$ be the list in a domain.
The training contraction for the \emph{next} phase is
\[
  C'=\widehat C+\mathcal X_{2\eta},
\]
implemented by extending bases from the minors of this phase. Its expected rank summed over the
domains is at most the bound~\eqref{eq:physicalsize} plus $2\eta km$.

The following example shows why probes are needed. Let $\mathbf f,\mathbf a_1,\dots,\mathbf a_{n'}$ be independent vectors
and $\mathbf b_i=\mathbf a_i+\mathbf f$. Each pair $\{\mathbf a_i,\mathbf b_i\}$ is independent, but contracting the single vector $\mathbf f$
makes all $n'$ pairs parallel. So a small gap in rank between $\widehat C$ and $C$ can create many
parallel pairs. Probes containing both members of any pair span $\mathbf f$, so when many pairs are
affected even sparse probes recover the missing direction.

\begin{lemma}\label{lem:probes}
Fix a domain and the red data, and consider the parallel classes modulo $C$ of nonloops with
$x$-mass at most two. Summing over ordered pairs of distinct items $i,j$ in a common such class,
\[
  \sum_{i,j}y_iy_j\Pr\big[\{i,j\}\text{ is independent modulo }C'\big]\le e^{4\eta}\mathrm{gap}_\nu/\eta^2.
\]
\end{lemma}

\begin{proof}
Let $\mathcal X_{u'}$ be a Poisson probe process with rates $u'y_i$, and let
\[
  \mathcal R(u')=\E\big[\rk(\widehat C+\mathcal X_{u'}+C)-\rk(\widehat C+\mathcal X_{u'})\big].
\]
Then $\mathcal R(0)=\mathrm{gap}_\nu$ and $\mathcal R\ge0$. Increasing $u'$ by $h'$ adds exactly one probe of
type $i$ with probability $h'y_i+O(h'^2)$ and at least two with probability $O(h'^2)$, so
\[
  -\mathcal R'(u')=\sum_iy_i\Pr\big[i\text{ is a loop modulo }\widehat C+\mathcal X_{u'}+C\text{ but not modulo }\widehat C+\mathcal X_{u'}\big];
\]
the expected ranks are continuously differentiable, since they depend only on the finitely many
probabilities of which types have appeared.

Let $i$ lie in one of the indicated classes, and write $[i]$ for its class. We count outcomes with a unique probe from $[i]$, of
a type $j\ne i$. By the insertion identity, the probability that $i$ is a loop modulo
$\widehat C+\mathcal X_{u'}+C$ but not modulo $\widehat C+\mathcal X_{u'}$ is at least
\[
  u'\sum_{j\in[i]-\{i\}}y_j\Pr\big[\mathcal X_{u'}\text{ avoids }[i]\text{ and }\{i,j\}\text{ is independent modulo }\widehat C+\mathcal X_{u'}\big]:
\]
the inserted probe $j$ leaves $i$ a nonloop by the independence of the pair, but $i$ becomes a loop
after the additional contraction by $C$, since $i$ and $j$ are parallel modulo $C$; uniqueness
prevents double counting. The avoidance event has probability at least $e^{-2u'}$, since
$y\le x$, and it is positively correlated with the independence event: deleting the probes in
$[i]$ gives the conditional law and preserves independence. The probability of independence
decreases with $u'$. Hence, for every $u'\in[\eta,2\eta]$, $-\mathcal R'(u')$ is at least
$\eta e^{-4\eta}$ times the claimed sum, evaluated with probes $\mathcal X_{2\eta}$. Integrating over
$[\eta,2\eta]$ proves the lemma.
\end{proof}

\paragraph{New parallel pairs.} Give each item of the domain the $x$-mass of its parallel class,
clipped at two, with value two on loops, and sum these values weighted by $x_i$. This
\emph{class potential} is nondecreasing under contraction, since classes only merge or become
loops, and it is at most $2x(E_\nu)$. We use its increase from the current minor to the contraction by
$C'$.

In the analysis, we remove the test groups that hit loops, or classes of $x$-mass above two,
modulo either $C$ or $C'$. For either choice, the removed intensity is at most $3C_qpR^+$, where
$R^+$ is the cumulative rank through that choice, including earlier actual training. Indeed, if
there are $n''$ such classes, their union with the loops has rank at most $R^++n''$ in the original
window and $x$-mass at least $2n''$; since $x$ is dominated by independent sets of the original
window, this mass is at most $R^++n''$, so $n''\le R^+$.

From now on, we count parallel hits only between the selected subsets of offers, charging them to
the originating offers. Every remaining pair of parallel items modulo $C$ in different regular
commitments is new, since the commitments are nonadjacent in the current graph. The pairs that
are also parallel modulo $C'$ have total $x_ix_j$ at most the increase of the class potential,
since the surviving classes are not clipped; by $y\le x$ and the insertion identity for two
occurrences, deleting their endpoints costs in expectation at most $2C_q^2p^2$ times this
increase, given the training data. The other pairs are independent modulo $C'$, and by
Lemma~\ref{lem:probes} their contribution given the red data costs at most
$2C_q^2p^2e^{4\eta}\mathrm{gap}_\nu/\eta^2$ in expectation. In both cases, the candidate endpoints are bounded
by all ideal test offers, which are independent of the training data.

\paragraph{Actual repair.} In each domain, delete analytically from the regular commitments those
from erased offers and from offers hitting heavy classes or loops, the endpoints of incompatible
pairs of whole offers, and the endpoints of parallel hits between selected subsets. The remaining
whole offers in this domain are live and pairwise compatible modulo $C$, with no parallel slots
across their selected subsets. Finally, delete the commitments from charged occurrences of
Lemma~\ref{lem:training}. Then the selected slots contain no circuit modulo $C$, so the remaining
projection is independent in the current minor.

The algorithm itself just scans all physically marked items and keeps each item that preserves
independence, together with the items kept so far, in all \emph{current} minors, without any of
the new contractions of this phase. A rejection increases the nullity of the projected prefix by
at least one in some domain, by diminishing rank increments. The final nullity in a domain on
the regular items is at most $c$ times the number of local deletions, since the remaining slots
are independent, and each additional marked item increases the sum of the nullities by at most
$k$. Hence, the loss relative to the regular profit is at most $cV^2$ times the total number of
local deletions, plus $kV^2B_0B_*^{-4900}m=o_q(m/k)$ on the overflow estimate. The scan always
gives a feasible packing.

\paragraph{A successful attempt.} For probability bounds at one attempt we ignore the execution
after the first failure of~\eqref{eq:topo}, \eqref{eq:center} or the error estimates of
Section~\ref{sec:matroid-game}, and charge these events separately by a union bound over the $J$
phases. In applying the training bounds, we stop just before fresh offers are drawn; the good
histories and the choice between rounding and extension are determined at that point, and there
is no conditioning on future offers.

The expected total rank of the actual training contractions is $O_{q,D}(J(b')^2km)$
by~\eqref{eq:physicalsize} and the rank of the probes, since $\eta=o((b')^2)$. Hence, the
probability that an attempt stops because this rank exceeds $\zeta m$ is $o_{q,D,J}(1)$, by the
definition of $\zeta$. Consider a uniformly random phase position among $1,\dots,J$, with zero
charges at unused positions. The expectation of the analytical upper bound on the repair loss
there, counting the bound for extra marked items and charging the overflow event separately, is
at most
\[
  o_{q,D}(m/k)+O_{q,D}\big(pJ(b')^2km\big)+O_q\Big(p^2km\Big(\frac{\iota+2}D+\frac1t+\frac1J\Big)\Big).
\]
The first term includes Lemma~\ref{lem:training}, summed over the domains, and the probe error
by~\eqref{eq:gap}, since $k^{-30}(b')^2/\eta^2=o(1)$. The middle term
uses~\eqref{eq:core}, \eqref{eq:erase} and the bound on the cumulative rank for heavy classes,
and it is $o_{q,D,J}(m/k)$. The last term uses~\eqref{eq:nonparallel} and the telescoping of the
actual class potentials for fixed $x$, whose total is at most $2km$; the increase is counted also
for a final executed phase, through the virtual final update of
Section~\ref{sec:matroid-overview}, whether or not its next minors are used.

We therefore choose $D$ and $J$ large depending only on $q$ and the batch parameters, and then $k$
large, so that the probability of losing more than $(a_1-a_0)m/k$ is below $0.05$, by Markov's
inequality on these charges; also $a_2Y\ge a_1m$ for large $k$. All phases are run unless the
attempt stops or returns a direction or a verified packing of weight at least $a_0m/k$. Failure
without either outcome requires a stop or a failure at the uniformly random phase position. At
an executed position, either the computation of the laws returns a direction, or the graph result
applies with failure probability at most $0.03$ on the stated histories. Union bounds on the
earlier errors over the $J$ phases, including a storage abort in the extension, cost
$o_{q,D,J}(1)$. Consequently, an attempt at a correct guess has probability at most $0.3$ of having
no outcome, for large $k$; we allow this to rise to $0.4$ with the total cap on roots of
Section~\ref{sec:matroid-cost}.

\subsection{Evaluating scores on demand}\label{sec:matroid-epochs}

Updating all scores explicitly after every attempt would require $n_{\rm at}$ full scans of the window.
We show how to use only a parameter-dependent multiple of $n$ evaluations of single directions
on single items in a window. The mass bound from~\eqref{eq:update} serves two purposes: it
controls the change of relative entropy, and it bounds the number of items that need accurate
scores at the end of an epoch. The analysis in this subsection uses exact draws, with the total
cap on roots of Section~\ref{sec:matroid-cost} already in force.

\paragraph{Within an epoch.} To sample $r^0$, propose an item from $r^\flat$ and accept it with
probability $z_*^{\mathcal L_i-3\Lambda R}$, computing $\mathcal L_i$ by evaluating at most $R$
stored directions at this item; repeat until an item is accepted. This gives the law $r^0$, and
by the deterministic bound $|\Delta_i|\le3\Lambda$ the expected number of proposals is at most
$z_*^{6\Lambda R}\le2^{R/4}$. The guess is abandoned if the number of proposals would exceed
\[
  1000n_{\rm at}S\,2^{\lceil R/4\rceil};
\]
by Markov's inequality this happens with probability at most $0.001$. In probability estimates,
we may first analyze the process without this limit and the screening limit below, and then
charge the probability of exceeding either.

\paragraph{Screening before a restart.} At the end of an epoch without success, if
$R\le256\Lambda^2$, the algorithm evaluates all labels and takes the next base proportional to
$r^\flat_iz_*^{\mathcal L_i}$. Otherwise, it uses the following rule, which we also apply to the
last epoch in the analysis.

For every item, test whether its mean increment over the epoch is large. In successive stages
with sample sizes $\Lambda_j=\Lambda^42^j$, $j=0,1,\dots$, as long as $\Lambda_j<R$, sample $\Lambda_j$ independent
uniform attempts of the epoch and evaluate the increments of the item there, with zero for an
attempt without direction; drop the item from further testing if the empirical mean is less
than two. Once the next sample size would be at least $R$, evaluate all $R$ increments of a
surviving item exactly. Let $\widetilde{\mathcal L}_i$ be the positive part of this exact sum for
surviving items and zero for the others, and take the next base proportional to
\begin{equation}\label{eq:restart}
  \frac1n+r^\flat_iz_*^{\widetilde{\mathcal L}_i}.
\end{equation}
If the samples of the epoch satisfy~\eqref{eq:sample}, the normalizer is at most three, since
$z_*^{\widetilde{\mathcal L}_i}\le1+z_*^{\mathcal L_i}$. In particular, $r^\flat_i\ge1/(3n)$ in every
epoch with large $R$ that starts after a good history.

Condition on the complete sequence of increments before the tests. If $\mathcal L_i\ge3R$, the
probability that the item is dropped is at most
\[
  \sum_{j\ge0}\exp\big(-\Lambda_j/(18\Lambda^2)\big)\le\frac1{3000\Lambda},
\]
by Hoeffding's inequality on $[-3\Lambda,3\Lambda]$, since the mean increment is at least three.
If $\mathcal L_i<R$, the mean increment is less than one and the same bounds apply to passing a
stage, so the expected number of evaluations for the item is at most
$\Lambda_0+\sum_{j\ge0}2\Lambda_j\exp(-\Lambda_j/(18\Lambda^2))\le2\Lambda^4$, since stage $j+1$, or the final
exact evaluation of at most $R\le2\Lambda_j$ increments, is reached only after passing stage $j$; both numerical estimates follow
by comparison with a geometric series, using $\Lambda\ge100$. There are at most $3nz_*^{-R}$ other
items when the samples of the epoch and before have been good, by the bound on the total mass,
and each costs at most $3R$ evaluations, where
\[
  9Rz_*^{-R}\le9/\kappa\le1152\Lambda^2\le\Lambda^4.
\]
Consequently, the expected screening work is at most $3n\Lambda^4$ evaluations per epoch reached
with good samples, which also covers the rule for small $R$. The guess is abandoned if more than
$10^4n_{\rm ep}n\Lambda^4$ evaluations are needed in total; by Markov's inequality this happens without an
earlier or current failure of the sample with probability at most $0.001$, counting only screens
preceded by good samples.

\paragraph{Guarantee.} Work at a correct guess. The fair-trial comparison and the entropy
argument below concern the process without the two guess-level limits of this subsection, on
proposals and on screening evaluations, while the attempt-level limits on roots and storage of
Section~\ref{sec:matroid-cost} remain in force; in this process all $n_{\rm at}$ positions of the
comparison are defined, positions after a success being filled as described below. The actual
run agrees with it unless one of the two guess-level limits is exceeded, and the probabilities
of these two events are charged once, at the end. The probability that some sample fails is at
most $0.0001$ by Section~\ref{sec:matroid-extension}, and the conditional probability that an
attempt returns a direction with an incorrect margin is at most $1/(1000\Lambda)$; hence, except
with probability $0.001$, there are at most $n_{\rm at}/\Lambda$ such directions. By
Section~\ref{sec:matroid-repair}, every attempt yields a valid direction or a verified success
with conditional probability at least $1/2$; we count the positions after a success as good.
The probability of fewer than $n_{\rm at}/3$ good positions is at most $\exp(-n_{\rm at}/18)<0.001$, by comparison
with independent fair coins: realize each conditional success as an initial interval of an
independent uniform variable, and use its first half.

Consider a run without success. Outside the errors above, the gain of the labels under the
comparator distribution, summed over all epochs, is at least
\[
  38n_{\rm at}/3-3\Lambda\cdot n_{\rm at}/\Lambda>9n_{\rm at},
\]
by~\eqref{eq:update}. For large $R$, screening reduces this gain by at most $3n_{\rm at}$ through the items
with $\mathcal L_i<3R$, which are set to at least zero, and in an executed screen the conditional
expected loss on the other items is at most $3\Lambda R/(3000\Lambda)$ under the fixed comparator
distribution, before conditioning on any future event. By Markov's inequality, the total of these
losses is at most $n_{\rm at}$ except with probability $0.001$, counting zero for screens that are not
executed. Hence, the gain retained in the exponents is at least $5n_{\rm at}$, also in the case of small
$R$.

The relative entropy $\sum_i\omega_i\ln(\omega_i/r^\flat_i)$, omitting zero terms, is at most
$\ln(nV^2/m)\le R$ at the start and is always nonnegative. Each restart reduces it by at least
$\kappa$ times the comparator mean of the retained exponent, minus the logarithm of the
normalizer; this follows directly from~\eqref{eq:restart}, or from the exact multiplication when
$R$ is small. The logarithm of the normalizer is at most $\ln3\le\kappa R$ for large $R$, and at
most zero for small $R$, using $\kappa\ge1/(128\Lambda^2)$ and~\eqref{eq:update}. The total
decrease would therefore be at least $4\kappa n_{\rm at}>R$, which is impossible. Including the two
limits above, the failure probability at a correct guess is below $0.01$, before finite-precision
sampling.

\subsection{Implementation and costs}\label{sec:matroid-cost}

The algorithm is a single finite procedure with an integer cap $1\le T_*\le k$; by default
$T_*$ is the largest integer at most $k$ with $T_*^3\le\lceil\log_2(2+\ell)\rceil$. It
enumerates positive integers $q,D,J,B_0$ up to $k$ and rationals $0<\gamma\le1$ with numerator
and denominator up to $k$, subject to $q\ge10^7$, $D\ge4$, $2c^2\le t=D^2\le T_*$, and $J_b\ge1$.
As $T_*$ tends to infinity, this schedule eventually includes every fixed choice that suffices
in the preceding analysis, and a sufficiently large fixed cap works for a given accuracy. Only
verified packings are output, and the empty packing of the constrained items is always
available. A violated storage limit of an attempt, such as the limits on extension storage in
Section~\ref{sec:matroid-extension} and the cap on Poisson roots below, ends only that attempt,
which then has no outcome. A guess is abandoned only when one of its guess-wide deterministic
bounds on a size or range, such as~\eqref{eq:cover} for $P$, is violated. In cost bounds, $\poly(k)$ has an absolute degree,
and $\mathcal K$ denotes bounds of the form $2^{O(k\ell T_*^3)}$, with absolute constants that may
change from line to line. Let
\[
  \ell_N=\lceil\log_2(2N+4)\rceil,\qquad\ell_n=\lceil\log_2(2n+4)\rceil.
\]
A \emph{record operation} is a bounded number of accesses to words of $\poly(k)\ell_N$ bits for
indexed access, integer arithmetic, or dictionary operations, or one dynamic operation; we allow
factors polynomial in $k$ in the numbers of record operations.

In a nonempty padded window, our bound is $\mathcal Kn$ record operations, plus the preparation
of short probability tables within $\mathcal KnU$ bit work. We give details both for the number
of operations and for their implementation in linear bit work. In addition to the caps per site,
the total number of Poisson roots in an attempt, over all phases and including singleton offers,
red draws, and probes, is capped at $k^3m$, with no outcome on overflow; this cap is justified
below.

\paragraph{Stored sets and records.} The contraction of a domain by the items selected in
earlier windows is a stored independent set. The copies of a padded window use the same
original versions, with distinct later versions. Every further contraction extends a stored
set to a basis, by attempted single insertions on branches that advance only on success, and
every test branches from the appropriate stored version. For a repeated label representing a
parallel copy, the increment is zero if the original is already present, and the same rule
counts an element that is already present as spanned in spanning tests; hence every insertion is
a legal single-element operation. A truncated sum uses one counter of its total size in
addition to the versions of the domains it touches, and its restriction to a single domain after
contraction uses the residual cap, as in Section~\ref{sec:matroid-batch}.

Membership and versions are found through sparse dictionaries keyed by a table number and the
necessary domain, item, and local indices. Each scan, or family of scans with a common base,
stores only its additions in each branch, with version pointers and counts for the touched
domains. Membership is tested by looking in the base and in the relevant tables of additions.
A chain that only grows keeps its cumulative additions in one mutable table; this applies to the
sequence of tuple transitions, to the training of blockers, and to each pricing set. A test
branch extends the current version temporarily with its own additions and need not survive a
change of its base once its tests are complete. Snapshots that must survive changes keep separate
tables of their accumulated extensions. In detail:
\begin{itemize}
\item In a rank pass, a violating prefix is saved or reconstructed in one scan. In the four
pricing scans, the five sets are saved at the boundaries of levels, each by copying at most $B$
records with version pointers. The oracle versions already exist; even rebuilding them from the
current minors would use only this many insertions per snapshot.
\item In tuple tests and shared tests, the contraction of a domain starts at the version of the
phase, possibly with a fixed price set, followed by a cumulative layer of further contractions
for the role. Each group of test keys has its own temporary basis on top. The additions of a
transition are made on the cumulative layer itself after the tests, by scanning the chosen
slots, so earlier steps are never traversed in a lookup. The pooled tests of the output stage,
its cumulative bases, and its broadcast sublists are frozen for use by the direction.
\item The contractions of the phases accumulate in a table separate from the base of the window,
which changes only between windows. An attempt ends as soon as it saves a direction, so this
table can be frozen while lookups for the direction are needed. A stored direction needs only
boundedly many layers of lookups per tested incidence.
\end{itemize}
All labels and oracle identifiers are actual input indices, translated from local item numbers
at the recipients of instructions. Empty domains and empty layers need no entries.

\paragraph{Work on the sample.} There are at most $\poly(k)$ guesses in the interval given by
the maximal packing. At one guess, $R=O(\ell_n+\ell)$ and $\ell_n=O(\ell_N+\ell)$. For every fixed exponent in the term
$B_*^{O(1)}$,
\begin{equation}\label{eq:absorb}
  2^{R/4}m\,B_*^{O(1)}\le\mathcal Kn.
\end{equation}
Indeed, $m\le8V^2n2^{-R}$, and $\sup_{r\ge1}(2+r)^{d''}2^{-3r/4}\le(4+2d'')^{d''}$ for $d''\ge0$, by
differentiation. With $d''$ equal to $1000t$ times that exponent, by~\eqref{eq:scales}, $A_*^{d''}=2^{O(k\ell t^3)}$ and
$(4+2d'')^{d''}=2^{O(t\ell)}$. The exponent $3r/4$ may be replaced by $r/2$ at the cost of
replacing $4+2d''$ by $4+4d''$.

The operations on sampled lists, apart from the draws from long lists treated below, cost
$B_*^{O(1)}m$ record operations per attempt, with absolute exponents on $B_*$:
\begin{itemize}
\item In a rank pass, there are at most $kS$ support incidences in each of the $T_0$ rounds. Prices
lie on a common integer grid described below, with keys of $\poly(k)\ell_n$ bits, and are sorted by
radix sort with digits of $\lceil \ell_n/2\rceil$ bits, in $\poly(k)$ passes of counting and
scattering, with an overhead of $O(\sqrt{n+2})$ records per pass beyond the list size. This
overhead is charged separately; over all attempts it costs at most
$B_*^{O(1)}\sqrt{n+2}\le\mathcal Kn$, by the calculation of~\eqref{eq:absorb} and
$n\ge2^R/(8V^2)$. Repairing the lists and assigning items takes $O(kST_0)$ records, and the
center filter uses at most $kB_c$ assignment tests per draw and the broadcasts on positive items;
rebuilding the center lists after the filters costs at most $kb$ insertions and $O(kb)$ records.
\item The bounds of Section~\ref{sec:matroid-signals} apply to the enumeration of every column,
proposal, and tuple, including repetitions of centers and choices of positions. Enumeration uses
nested loops of bounded depth over neighbors, at a cost of the stated number of ordered lists
times $\poly(k)$, and enumerating subsets and stars within a column costs $2^{O(t)}$ times a
polynomial. Enumerating the assignments of cutoffs of a positive column takes at most
$n_{\rm tab}\le F_*$ trials. Every local task may even scan its local tables for each lookup. The bit tests
and transmissions of messages, including all replies, use $B_*^{O(1)}m$ records per operation of
Section~\ref{sec:matroid-batch}: for a fixed broadcast field, each sender and channel uses a
bounded number of membership and version lookups and single-element operations. There are at
most $B_*^{120}$ iterations per scan and $B_*^{70}$ steps per tuple call. Slots are grouped by
their test keys in dictionaries, and each slot enters one basis scan and one query, or at most
$t$ scans of predecessors for the packing tests; no test key loops over the whole input. Local
prices, updates, and blanking use only local data, with one ordinary scan for each global sum, in
at most $B_*^3$ rounds.
\item There are at most $t^k$ variants per neighbor and table, and at most $F_*$ nodes per center.
The tables are generated on first use in each domain and saved with the direction, using
independent draws as if all had been prepared in advance; this includes first uses at receivers
outside the sample. Generating and broadcasting the tables on the positive items costs
$B_*^{O(1)}m$ records. All table sizes per domain and the number of stages are $F_*^{O(1)}$. Each
eligibility test at a center uses its tuple table, and building all blockers, transmitted sublists,
and pooled bases is within the stated cost by the bounds on fields. Testing all roles and all
received centers on a single item for a stored direction costs $F_*^{O(1)}$ record operations,
\emph{independently of $R$}: there are at most $kB_c$ lists, the tag and all threshold fields of a
message use $F_*^{O(1)}$ bits, and on each recovered tree we may try every node and every variant
in each active domain and role, with one single-slot test on a saved version per eligibility
condition. The clipping and rank directions need only a dictionary, or the stored basis of the
prefix for closure tests.
\item The $B_*^{100}$ sweeps per batch use bounded messages and scans of the positive sites. The
batches, red scans, probe additions, and the final greedy scan cost $B_*^{O(1)}m$ records by the
caps, including direct instructions, short relays, enumeration of the at most $2^c$ subsets of an
offer, greedy decisions, and replies; there are $k^{40}$ red scans. Items of the final packing are
checked against the original bases of the window, without scanning earlier choices. A full scan of
the $n$ items is used only to initialize a guess or an epoch.
\end{itemize}
The numbers of attempts and phases are at most $\poly(k)R$ per guess, so by~\eqref{eq:absorb}
these operations use at most $\mathcal Kn$ records.

\paragraph{Long lists and evaluations.} For a discrete distribution given by $n_{\rm al}$ nonnegative
masses with positive sum and a common denominator we use an alias table~\cite{Walker77,Vose91}.
Multiply the masses by $n_{\rm al}$ and use their original sum as the capacity of a bucket. While some mass
is below capacity, pair it with a mass above capacity and fill one bucket with the smaller mass and
the necessary part of the larger; the remaining total is still the number of remaining labels times
the capacity. When all remaining masses equal the capacity, each gets its own bucket. Stacks of
small and large entries, with zeros in the small stack, give linear preparation, and every bucket
has at most two labels. Sampling a uniform bucket and then a label in proportion to its contents
gives exactly the required law, with a bounded number of operations before accounting for
precision. This is used for epoch bases, center draws, the sources of Poisson roots, and the laws of
blanked columns, and all these tables are prepared within the above bounds or in $O(n)$ records
per epoch.

The shifts of the updates need $S$ evaluations of single directions per returned direction. The
cap on proposals in Section~\ref{sec:matroid-epochs}, with at most $R$ evaluations per proposal,
costs $O(n_{\rm at}SR\,2^{R/4})\le\mathcal Kn$ evaluations, and screening costs at most $10^4n_{\rm ep}n\Lambda^4$
evaluations, including the exact resets. For both, the successive directions, integer shifts, and
attempts without direction are stored in an indexed array, so that a screen can access a sampled
attempt directly. The bound independent of $R$ on the evaluation of a direction is needed here,
because screening can touch the whole window. Restarts and the greedy initialization also take
$\mathcal Kn$ records.

\paragraph{Lengths.} All counts of records and of oracle versions have logarithms
$O(k\ell T_*^3+\ell_N)$. We use words of $\poly(k)\ell_N$ bits, including addresses, and $\poly(k)\ell_n$ bits
suffice for the numerical data of a window, since the guesses have exponents $\poly(k)\ell_n$ and the
normalized weights have a common denominator of length polynomial in $k$. Local window parameters
have $\log B_*=O(k\ell T_*^3+T_*\log R)$, which is $O(k\ell T_*^3\ell_n)$. Neither original identifiers nor counts of earlier contractions
enter the probabilities of draws.

Powers of $z_*$ with exponents of absolute value at most $6\Lambda R$ are precomputed with a common
denominator, from powers of the numerator and denominator; their lengths are $\poly(k)\ell_n$. The base
of an epoch has a common denominator, and multiplying its entries by these powers, adding $1/n$ if
needed and normalizing increases the length of the denominator by at most $\poly(k)\ell_n$ per epoch,
since the sum of the cleared numerators serves as the new denominator; there are only
$n_{\rm ep}=\poly(k)$ epochs. Sample masses have common grids determined by $m$, $S$, and the list of
weights, using also the product of the polynomially many distinct numerators of the weights if
needed. Each rank price uses fixed increments on a common grid, and averages of supplies have
denominator $T_0$. Repairs, minima, and cutoffs preserve common grids. Consequently, $P$, $\beta$, the
graph masses, moves, and gains all lie on grids of the stated lengths. The local price updates use a
fixed step per phase and a bounded number of products of these denominators, and the same grids
are used for the allowed messages at unreliable sites. Clipping and summing on a grid create no
repeated products of denominators. The dyadic levels, coefficients, and grid thresholds of the
extension have short denominators. Blanking uses subtractions and minima on the common grid of the
averaged laws and supplies, with the extra denominator $T$. Each final thinning uses one ratio per
item and occurrence and is sampled separately, so no product of thinning probabilities is
computed. Numerators of even the largest totals have lengths within these bounds, by the counts of
records or by the local limits $B_*^{O(1)}m$ and the uniform bounds on each summand. Parameters,
guesses, integer roots, and tables of powers are prepared by elementary arithmetic in
$\poly(k)\ell_n^{O(1)}$ record operations per window, with a fixed exponent; this fits in
$\mathcal Kn$, since every fixed power of $\ell_n$ is $O(n)$.

\paragraph{Random draws.} In a test batch the algorithm generates one Poisson count of mean
$\gamma P$; each root then chooses, by a fair coin, between a singleton source drawn
proportionally to $\pi_i$ and an occurrence drawn uniformly among the $b$ occurrences. Red offers use
the same marking with total mean $B_0\gamma P\varpi/p$, and probes use the mean $2\eta\sum_iy_i$ with
labels proportional to $y_i$. The marking identity gives the required independent processes. The
total expected number of roots per attempt before the total cap, conditionally on reaching the
respective phases and summed over them, is $O_{q,D,J,\gamma,B_0}(m)$ for fixed design parameters,
by $P\le m/k$, $\varpi\le2b'$, and $p=c/k$; by Markov's inequality, the cap of $k^3m$ roots adds $o_k(1)$
to the probability of no outcome, which justifies the allowance of $0.4$ in
Section~\ref{sec:matroid-repair}.

Every elementary discrete draw, except the hash multipliers below, uses $\ell_{\rm fair}=k^{50}\ell_n$ fair bits, with cumulative thresholds rounded to
the grid $2^{-\ell_{\rm fair}}$. A uniform draw among $n_{\rm alt}$ alternatives uses a multiplication and a shift, with
total variation error at most $n_{\rm alt}2^{-\ell_{\rm fair}}$, and a Bernoulli decision needs only a comparison by
multiplication; the same error bound holds per bucket or Bernoulli choice with its own number of
alternatives. Subsets of positions are chosen by successive uniform choices without replacement.
The random bits and the arithmetic of each choice fit within the bounds on records.

A Poisson mean is split into unit means and at most one remainder; there are only $\poly(k)m$ such
variables per attempt and at most four distinct means in a phase. For each distinct mean
$\mu_1\le1$, we prepare a table up to count $\ell_{\rm fair}$: approximate $\exp(\mu_1)$ by its series up
to degree $4\ell_{\rm fair}$, invert, multiply by the cumulative partial sums for the counts, round the
thresholds to $\ell_{\rm fair}$ places, and put the remaining tail at $\ell_{\rm fair}$. The tail of the exponential series
after degree $r\ge2$ is at most $2/(r+1)!$, so the total variation error per count, including
rounding and cutoff, is $O(2^{-\ell_{\rm fair}/2})$. The partial sums use a common power denominator and
factorial, with $\poly(k)\ell_n^2$ bits and polynomially many elementary bit operations in $k$ and
$\ell_n$ per table. Even with $O(\poly(k)\ell_N)$ for addressing per bit operation, preparing the tables over
all attempts takes at most $\poly(k)\ell_n^{O(1)}\ell_N\le\mathcal KnU$ bit work. A count is drawn by
scanning its table from zero, stopping also when the total cap would be exceeded, which costs
linear work in the number of variables plus the total permitted count.

After the caps, the number of draws and all sizes of discrete ranges in a window are at most
$2^{O(k\ell T_*^3)}(n+2)^{O(1)}$, including the ranges of tags, since fixed powers of $B_*$ have this
bound by~\eqref{eq:scales} and $R=O(\ell_n+\ell)$. Coupling the exact and the rounded processes up to
their first difference, the total variation cost is below $0.01$ per guess for large $k$,
uniformly in $n$ and $N$, since $\ell_{\rm fair}$ dominates the logarithms of all these bounds. Thus, the failure
probability in a window in which the correct guess is tried is below $0.1$, before the time cutoff
for dictionaries below. Verification of a packing is exact.

\paragraph{Arithmetic.} We charge all bits accessed or written and every address. A contiguous word
of $\poly(k)\ell_N$ bits is read or written with $O(\poly(k)\ell_N)$ bit work including its address, and
addition, comparison, and shifts cost the same. Multiplication and division also cost this much, so
no superlinear arithmetic primitive is assumed. Once for the whole input, tabulate the products of
two pieces of $b_0=\lfloor \ell_N/8\rfloor$ bits; even with $\poly(k)\ell_N^{O(1)}$ bit work per entry this
fits in $\poly(k)(N+2)$, since there are $O((N+2)^{1/4})$ entries. For $\ell_N<32$, use schoolbook
arithmetic directly. Otherwise, a product of words of $\poly(k)\ell_N$ bits takes $\poly(k)$ lookups,
shifts, and additions, by splitting into pieces.

For a division of nonnegative integers of at most $\ell_{\rm div}=\poly(k)\ell_N$ bits with a positive divisor,
write the divisor as $2^{l'}y'$ with $1/2\le y'<1$. Tabulate the reciprocal of $y'$, with the
argument rounded up to $b_0$ fractional bits and the result rounded down to the same precision; this
table, and tables for leading bits and for counting in short strings, fit in the same
preprocessing. The initial reciprocal $r'$ satisfies $0\le1-y'r'\le3\cdot2^{-b_0}$, and the Newton
iteration $r'\gets r'(2-y'r')$, computed exactly on dyadic rationals, squares the relative error.
Let $j_{\rm N}$ be least with $2^{j_{\rm N}}(b_0-2)\ge \ell_{\rm div}+2$; then $2^{j_{\rm N}}=\poly(k)$, and even the exact
intermediate lengths are $O(2^{j_{\rm N}}(\ell_{\rm div}+b_0))=\poly(k)\ell_N$. Multiplying the dividend by $2^{-l'}r'$
gives an underestimate of the quotient by less than one, which one test of the next integer
corrects. These methods also give signed floors and the bit manipulations for the numerical
parameters.

\paragraph{Sparse tables.} All dictionaries are one chained hash table, with keys formed by
concatenating fields of specified lengths, including a serial table number; tables of different
windows use fresh numbers. Reading and iterating over records uses the logical insertion lists,
independently of the buckets, so the logical operations, keys, and returned data never depend on
the hashing coins when the cutoff below is ignored. For keys of $\ell_{\rm key}$ bits and $2^{\ell_{\rm b}}$ buckets,
padding keys with zeros so that $\ell_{\rm key}\ge\ell_{\rm b}$, we use the high $\ell_{\rm b}$ bits of the product modulo
$2^{\ell_{\rm key}}$ with a uniformly random odd multiplier~\cite{DietzfelbingerHKP97,Thorup15}, drawn exactly
from $\ell_{\rm key}-1$ fresh fair bits at each rebuild, at a cost of $O(\ell_{\rm key})$ bit work. Two distinct
keys collide with probability at most $2/2^{\ell_{\rm b}}$: their difference is $2^{v'}$ times an odd number,
its product with the multiplier is uniform among residues of this form, and a collision requires
circular distance less than $2^{\ell_{\rm key}-\ell_{\rm b}}$ from zero, which is impossible if $v'\ge \ell_{\rm key}-r$ and
otherwise happens for at most $2\cdot2^{\ell_{\rm key}-\ell_{\rm b}-v'-1}$ of the $2^{\ell_{\rm key}-v'-1}$ such residues.

All entries ever inserted are kept, and the table is doubled and rehashed when the load would
exceed one, with exact comparison of keys. Conditioning on the logical computation and charging
one extra record operation per collision gives expected constant work per lookup or insertion and
linear total expected work for rebuilding; the doubling points are fixed given the logical
computation, and fresh multipliers may be used at each doubling. The total number of logical
dictionary operations and insertions is bounded by $\mathcal K(n_0+1)$, summed over all windows and
parameters. We fix a deterministic, computable bound of this form from the bounds on loops,
including rebuilding scans by geometric summation; for instance the fixed powers of $B_*$ in the
counts of records are bounded by multiplying the displayed lengths of loops, limits on local fields,
and bounds on scans, and~\eqref{eq:absorb} is applied with the resulting fixed exponent. The run is
aborted, with the empty constrained packing as output, if the work in the dictionary would exceed
$10^4$ times this bound in bucket operations and inspections of entries, increased by an absolute
constant for fixed overheads. By Markov's inequality on the computation without this cutoff, the
cutoff is reached with probability below $0.01$, and it makes the time bound worst case. No key or
answer of the dictionary is approximate.

\subsection{Arbitrary weights}\label{sec:matroid-weights}

Unconstrained items are included for free, and items of weight zero are dropped. We use $q$ shifts
of a partition of the binary levels of positive weights into \emph{bands} of $q$ consecutive levels.
For each shift, we process the nonempty bands from high to low. In a band with bottom unit $w_\flat$, a
power of two, ignore the weights $w_i<8w_\flat$, and round $(w_i-4w_\flat)/w_\flat$ down to a power $(1+1/q)^{2j}$,
$j\ge0$; this gives the fixed list of squared weights in $[1,V^2]$. Contract the earlier choices of
the shift, remove loops, and run the padded algorithm of the window. Take the best restriction of
its output to one copy, losing at most the padding factor, which is also present in the padded
optimum. Each window calculation is repeated independently $10q$ times, and the results are compared
by normalized rounded profit. Conditionally on all previous choices, when the correct guess is
tried, the probability that all repetitions fail is at most $0.1^{10q}\le\delta^2$ for large $k$.

Let $R_0=k(1+\delta)/a_0$. For the analysis, we maintain a comparator, starting from an optimal
packing of the original instance, by ignoring the items dropped in this shift and repairing by basis
retention after each selection; the repair is used only for the bands not yet processed. The
remaining comparator in a window is feasible together with all earlier choices, so none of its items
is discarded as a loop. On success, the selected normalized weight in one copy is at least
$a_0m/(k\cdot k^3)$, while the normalized weight of the comparator is at most $(1+\delta)m/k^3$.
Hence, in original units, the rounded weight of the comparator is at most $R_0$ times the selected
rounded weight. An item selected at bottom unit $w_\flat$ costs at most $kw_\flat$
for the deletions it causes in the comparator later, since its contraction removes at most one
element per domain and lighter bands have weights below $w_\flat$; this is less than $4R_0w_\flat$. We give each selected item the \emph{credit} $w_\flat$ times its
normalized rounded weight plus $4w_\flat$, which is at most its actual weight.

For each item, the average bottom unit over the shifts is at most $2w_i/q$, and its retained rounded
contribution, including the possibility of being ignored, is at least $(w_i-8w_\flat)/(1+\delta)^2$. Fix a
best shift for the original rounded comparator. In the windows of this shift in which the correct
guess is tried, the expected total comparator weight lost to failures is at most
$\delta^2\OPT_{\rm orig}$, by conditioning on the past and bounding the loss of each window by its
original contribution, where $\OPT_{\rm orig}$ is the optimum of the original instance on the
constrained items. With probability at least $1-\delta$, the lost amount is at most
$\delta\OPT_{\rm orig}$. Summing the charges above, the largest total credit over the shifts then
gives the ratio
\[
  R_0\Big/\Big(\frac{1-16\delta}{(1+\delta)^2}-\delta\Big)\le\Big(\frac14+\frac{1000}q\Big)k.
\]
Unconstrained items are common to all solutions.

\subsection{Uniformity in the accuracy}\label{sec:matroid-quant}

We check the ranges of the parameters, including how fast the margin can vanish. Call a positive
quantity \emph{bounded in terms of $q$} if it is at most $2^{C_1q}$ for an absolute constant $C_1$,
which may change between estimates, and use the same convention for absolute values. Fixed powers,
sums, and products of a fixed number of such bounds are again of this form. In particular, such a
bound times a fixed negative power of $k$ is smaller than any prescribed $2^{-C_2q}$ once
$k\ge2^{C_{\rm abs}q}$ for a large absolute $C_{\rm abs}$. We claim that for each $q\ge10^7$ suitable $t,J,B_0$ and the
reciprocal of a suitable unit fraction $\gamma$ are bounded in terms of $q$, and that $k\ge2^{C_{\rm abs}q}$
suffices for the analysis with these choices.

\paragraph{Graph parameters.} The numbers $V,K,c_0,c$ are bounded in terms of $q$, since
$2^{r_{\max}}\le(2q)^{1024}$. The constants in the stationarity and bracket estimates use fixed powers of
$K,V,q$: every neighborhood has mass at most $KV$, the slope of the penalty is at most $5V$, and
$A_j\le(KV)^2$. The coefficient bounds in the symmetrization use the same quantities and the
Lipschitz constants of squares on intervals of these sizes. Hence, the failure probability
in~\eqref{eq:center} is at most a bound in terms of $q$ times $k^{-3}$, by the expectation estimates
and $\xi^{-1}\le2k^{1/100}$. The error $O_q(\xi P)$ in the profit argument can be made small compared
with $\delta^2Y/(KV^3k)$, since $P\le Y/k$. In the first case of that argument, the intensity uses
$\pi_i\ge m_i/(KV)$, and in the second the conversion from the bracket to an intensity divides only
by $2KV$, $4cV^2$, and constants. Thus, $\beta_0^{-1}$ is bounded in terms of $q$. This is the reason
for keeping the whole offer and choosing the subset later.

Hence, $C_0$ can be bounded in terms of $q$. The conditions on $\gamma$ are $c(1+2c)\gamma<0.01$,
enough batches for the count of fair trials, and that $(C_0+1)\gamma(1+2c)^2((1+3\delta)K+1)$ be
small compared with $0.01\delta$. So a unit fraction as claimed works, and $B_0$ is bounded in terms
of $q$. Concentration of the number of profitable batches requires $Y/k$ to be at least a large
constant times $(\beta_0\gamma)^{-1}$, which follows from $m\ge k^3/(1+\delta)$ at a correct guess.
None of these choices uses $D$ beyond the conditions on $t$.

\paragraph{Repair parameters.} The constants in the intensities of items use only $B_0$, $\gamma$,
and $c$, so the same bounds apply to $C_q$ in Section~\ref{sec:matroid-repair}. The constants
in~\eqref{eq:partners} and~\eqref{eq:nonparallel} are bounded in terms of $q$ by the geometric
estimate there; in particular no power $c^c$ is needed. Relative to $m/k$, the last term of the
expected repair loss is therefore at most
\[
  2^{O(q)}\Big(\frac{\iota+2}D+\frac1t+\frac1J\Big),
\]
where $p=c/k$ is used and the factor $cV^2$ of the greedy repair is absorbed. Since
$\iota=O(\log(2D))$, taking powers of two $D,J\le2^{O(q)}$ large enough makes this less than
$0.01(a_1-a_0)$ and ensures $t=D^2\ge2c^2$.

With these choices, $C_{\rm cut}$ in~\eqref{eq:cut} is bounded in terms of $q$, by the factor $8t$ for full
groups. All other coefficients in the bounds on training, red scans, probes, and erasures are fixed
polynomials in the parameters just bounded: the bound on the core has the factor $cC_{\rm cut}C_q$, the
potential of rows is at most $2C_{\rm cut}cC_qx(E_\nu)$, and the test on two groups uses at most $c^2$ pairs. The three
terms in the estimate of the external rows, divided by $px(E_\nu)$, are at most $2^{O(q)}k^{-1/3}$, using
$J_b\ge b'/(2p)$, and the case of zero mass is automatic. The stop because of training rank costs at
most $2^{O(q)}k^{-1/3+1/100}$ in probability, by $\zeta^{-1}\le2^{O(q)}k^{1/100}$. The probe error has
the additional small factor $k^{-30}(b')^2/\eta^2$, and the cumulative term for erasures relative to
$m/k$ is at most $2^{O(q)}k^{-1/3}$. Consequently, both the loss requirement and all probability
requirements of the training hold for $k\ge2^{C_{\rm abs}q}$.

\paragraph{Other errors and the cap.} The estimates using $F_*,A_*,B_*$ for messages, calls,
extensions, stationarity, and uniform samples hold uniformly for parameters in the stated ranges and
large $k$. Here $\sigma^{-1}$ and the reciprocals of all small tolerances in the pricing and the
epochs are polynomial in $k$, and the dyadic floor of the prices costs
$kt(1+\binom t2)2^{-8\ell}=O(k^{-4})$. The Poisson overflow estimates use the exponential tail beyond
$B_*^5$ even when the mean is a fixed polynomial in $k$. For the total cap on roots, the expected count
divided by $m$ is bounded in terms of $q$, by the formulas for the means and the bounds on $B_0,J,c$.
Union bounds over the $J$ phases of the other errors of a phase, the error of the total cap, and the
errors of finite sampling therefore fit the stated allowances after increasing $C_{\rm abs}$. This proves the
claim.

In particular, there is an absolute constant $C_3$ such that $T_*\ge2^{C_3q}$ and $k\ge T_*$ ensure that
the schedule includes a sufficient choice for $q$ and that the analysis applies. For large $T_*$, we
compare with $q=\lfloor(\log_2T_*)/C_3\rfloor$; the algorithm does not need to know $C_3$. The weight
bound of Section~\ref{sec:matroid-weights} then gives the ratio
\[
  \Big(\frac14+O\Big(\frac1{\log(2+T_*)}\Big)\Big)k.
\]

\subsection{Reading the input and summing the costs}\label{sec:matroid-input}

The input is encoded as described in Section~\ref{sec:matroid-model}. Explicit delimiters and binary
indices cost only a constant factor over the usual bit length of the fields, with at least one
symbol per list, and the conventions include instances with many empty domains or many
unconstrained items. There are at most $kn_0$ listed incidences, and the binary indices of $n_0$
distinct constrained items give
\[
  n_0\log(2+n_0)=O(N+1),\qquad n_0\ell_N=O(N+2),
\]
the second by distinguishing $n_0\le\sqrt{N+2}$ from $n_0>\sqrt{N+2}$. The input is parsed in chunks of
$\Theta(\ell_N)$ bits, counting delimiters with the tables for short strings above. In the lists, all
chunks containing incidences are processed individually, extracting the fields that meet each chunk
with $O(1)$ word operations per field and chunk, and runs of empty lists are skipped by counts: the
first and next delimiter in a short chunk are found by table lookup, and the number of pairs of a
nonempty field and a chunk meeting it is at most the number of fields plus the number of chunks.
The actual indices of domains and items are kept. The incidence records are sorted by item with
radix $2^{\lceil \ell_N/2\rceil}$ in a constant number of passes, which costs $O(\poly(k)(n_0+\sqrt{N+2})\ell_N)$
bit work including count arrays. In the table of weights, stretches of unconstrained items are
skipped by the same counts of delimiters, tracking the next constrained position in sorted order;
selecting the delimiter of a given ordinal within a chunk uses the same tables, with an overhead
polynomial in $\ell_N$ per entry in preprocessing. Thus, locating the relevant fields costs
$O(\poly(k)(N+2))$ bit work and $O(\poly(k)(n_0+1))$ dictionary operations. The indicator vector of
the output is filled in chunks, with unconstrained items set to one and constrained positions handled
individually.

For an original weight of bit length $\ell_w$ that needs processing, its binary level is obtained from
lengths and a shifted comparison. Each threshold test for discarding or rounding multiplies by
integers of $\poly(k)$ bits and shifts, which takes $O(\poly(k)(\ell_w+\ell_N))$ bit work by scanning in
pieces of $\ell_N$ bits with carries, including addresses; the shift has length $O(\ell_w+k)$, since the band
concerns this weight. The list of normalized weights for a parameter $q$ has $O(q^2+1)$ entries of
length $O((q^2+1)\log(2q))$, and a common denominator over all parameter trials still has length
polynomial in $k$, for example the product over their distinct lists. No product of input
denominators is used. Only nonempty bands are processed, sorting their indices with the same radix
method in $\poly(k)$ passes. One test of the loop extends a current version by one item; the bases
advance once per selected incidence and are kept across the bands of a shift. The total size of the
padded windows of a shift is at most $k^3n_0$.

Credits are compared after clearing the common denominator. The binary levels are shifted by a
common offset so that every required power has a nonnegative exponent; the range has length
$O(N+k+1)$. In an array of digits in base $2^\ell_N$, every shifted short numerator is added to the digits
it meets without propagating carries; each update touches at most $\poly(k)$ digits, and each digit
counter needs only $O(\poly(k)\ell_N)$ bits, including the growth from summation. Carries are propagated
once per total credit, and credits are compared by scanning the digits, with $\poly(k)$ further digits
for growth at the top. This uses $O(\poly(k)(N+2))$ bit work over all shifts and trials, so empty or
irrelevant parts of the input are never paid for by a word per unconstrained item or empty domain.

\begin{proof}[Proof of Theorem~\ref{thm:matchoid-linear}]
Combining the bounds for the windows, the $\poly(k)$ choices of parameters, shifts, and repetitions,
and $n_0\ell_N=O(N+2)$ gives both worst-case cost bounds, with the factor $\mathcal K$; for the default cap
this is $2^{O(k\ell\log(2+\ell))}$. All dynamic operations are insertions and independence tests, and
their number is $\mathcal K(n_0+1)$, since every operation is a record operation of a window and the
total padded size of the windows of a shift is at most $k^3n_0$. One run outputs a verified packing
of the constrained items of greatest credit, subject to the global time cutoff. With the choice of
Section~\ref{sec:matroid-quant}, the required credit is reached with probability at least $1-\delta$
before the cutoff of the dictionaries, hence with probability greater than $2/3$ including that
cutoff. Repeating the entire run $k$ times independently, within the same cost bounds, taking the
largest credit, and adding all unconstrained items reduces the failure probability to
$3^{-k}\le2^{-k}$. For the expected weight, multiplying the ratio by $(1-2^{-k})^{-1}$ preserves its
form, since $T_*\le k$.

The default $T_*$ tends to infinity with $k$, so the coefficient is at most $1/4+\eps$ for all large
$k$, for both guarantees, and a large fixed cap gives the result for a fixed accuracy with the
factor $2^{O_\eps(k\ell)}$. For a fixed $\rho>0$, the cap $T_*=\lfloor k^{r_0}\rfloor$ with a fixed
rational $0<r_0<\min(1,\rho/3)$ gives the coefficient $1/4+O_\rho(1/\log k)$ with the factor
$2^{O_\rho(k^{1+\rho})}$.
\end{proof}

\subsection{Lower bounds}\label{sec:matroid-lower}

\begin{proof}[Proof of Theorem~\ref{thm:matchoid-linear-lower}]
For part~(i), let $l\ge1$ and $n_1=2^{l+1}-1$, with items numbered $1,\dots,n_1$. The
\emph{base instance} has $k-2$ full domains carrying the free matroid, and $n_1$ further
domains of rank zero, the $j$th of which lists the single item $j$. Every item lies in $k-1$
domains and is a loop, so the base instance has no nonempty packing. For $2^l\le j<2^{l+1}$
and $0\le i<l$, the instance $\mathcal M_{j,i}$ is obtained by flipping bit $i$ of the index written in
the list of the $j$th rank-zero domain. The new index $j'=j\oplus2^i$ again lies in
$[2^l,2^{l+1})$, so it is a valid index of the same length; $j'$ now lies in $k$ domains, and
$j$ lies only in the free domains. Hence, $\{j\}$ is the unique nonempty packing of
$\mathcal M_{j,i}$, and its optimum is one. All these instances have the same length
$N=\Theta_k(n_1l)$. Each binary digit is written as one symbol of the fixed alphabet, which
occupies a block of a fixed number of bits; the $l2^l$ changed digits lie in pairwise disjoint
blocks.

The oracles of all these instances give identical answers to every sequence of operations:
the free domains do not change, and a rank-zero domain is, in the sense of
Definition~\ref{def:dynamic}, the matroid on $E$ in which every item is a loop, whatever its
list. Since stored sets are named by serial numbers, the same operations produce the same
names. Fix the coins of $\mathcal A$ and run it on the base instance. On $\mathcal M_{j,i}$, the run is
identical until it reads a bit of the block of the changed digit. Let
$T_1=\lfloor p_0l2^l/2\rfloor$. The first $T_1$ bits read on the base run meet at most $T_1$ of
the blocks, and a run that reads no bit of the block of $\mathcal M_{j,i}$ within its first $T_1$ bit
operations and stops returns the base output, which is $\{j\}$ for at most $l$
of the instances. Hence, for fixed coins, at most $T_1+l$ of the instances $\mathcal M_{j,i}$ are
solved within total time $T_1$. Averaging over the coins and over a uniformly random
instance $\mathcal M_{j,i}$, the probability of success within time $T_1$ is at most
$p_0/2+2^{-l}$. Since the success probability is at least $p_0$, with probability at least
$p_0/3$ (for $l$ large in terms of $p_0$) the run on a random $\mathcal M_{j,i}$ uses more than $T_1$
time, so some $\mathcal M_{j,i}$ has expected total time at least $p_0T_1/3=\Omega_{k,p_0}(N)$.

For part~(ii), take $n_1$ items, $k-1$ full free domains, and one full domain of rank
one whose only nonloop is the item $i_*$, for a uniformly random $i_*$. The unique nonempty
packing is $\{i_*\}$, so the optimum is one, and $N=O_k(n_1\log(2+n_1))$. Couple the run on
this instance with the run, with the same coins, on the instance in which the last domain has rank
zero. A stored set receives different answers in the two instances only if it equals
$\{i_*\}$, so the runs agree until $\{i_*\}$ is tested. Let $T_2=\lfloor p_0n_1/2\rfloor$. Within
its first $T_2$ tests, the run on the rank-zero instance tests at most $T_2$ singletons, and if
it stops before that, its output is correct for at most one $i_*$. Hence, the probability of
success within $T_2$ tests is at most $(T_2+1)/n_1\le p_0/2+1/n_1$, and as before the expected
number of tests is at least $p_0T_2/3=\Omega_{p_0}(n_1)$ for some $i_*$.
\end{proof}

\section{Matroid \texorpdfstring{$k$}{k}-parity}\label{sec:parity}

In weighted \prob{Matroid $k$-Parity}, the input is a matroid $M$ on a finite ground set,
partitioned into \emph{blocks} of size $k$ as in Section~\ref{sec:oracle-lower}, together
with a nonnegative binary rational weight $w_g$ for every block $g$. A family of blocks is
\emph{feasible} if its union is independent in $M$; we write
$w(\mathcal S)=\sum_{g\in\mathcal S}w_g$ and $\OPT$ for the largest weight of a feasible
family. Unit weights give the problem of Section~\ref{sec:oracle-lower}. The matroid is accessed in the dynamic oracle model of Definition~\ref{def:dynamic},
with the single domain $M$: starting from the stored empty set, one operation inserts or
deletes one element in a stored set, creating a new stored set, or tests a stored set for
independence, and the running time counts these operations together with all other bit
work, including the generation of random bits. Stored sets may contain parts of blocks. We
write $N$ for the bit length of the explicit part of the input, the partition into blocks,
and the weights.

\begin{theorem}\label{thm:parity-main}
Let $0<\eps\le1$ be rational, and put $\kappa=\lceil100/\eps\rceil$ and $q=10^{1000}\kappa$.
There is $k_0(\eps)$ such that for every $k\ge k_0(\eps)$ there is a randomized algorithm
for weighted \prob{Matroid $k$-Parity} that always returns a feasible family $\mathcal S$,
satisfies
\[
  \Pr\Big[w(\mathcal S)\ge\frac{\OPT}{(1/4+\eps)k}\Big]\ge\frac23,
\]
and runs in worst-case time $O_\eps\big((N+2)^{q^{10^{2000}}}\big)$ in the dynamic oracle model, where
the constant hidden in $O_\eps$ and the threshold $k_0(\eps)$ are computable functions of $\eps$.
\end{theorem}

The degree $q^{10^{2000}}$ is a polynomial in $1/\eps$, and it does not depend on $k$. Since the
output is always feasible, every further independent run, keeping the heaviest output,
divides the failure probability by three. A static independence query costs as many dynamic
operations as the size of the queried set, so the algorithm makes at most
$O_\eps\big((N+2)^{q^{10^{2000}}}\big)$ queries to an ordinary independence oracle. Together with Theorem~\ref{thm:oracle-lower},
this settles the leading constant for \prob{Matroid $k$-Parity} in the oracle model.

\paragraph{Matchoids.} Weighted $k$-\prob{Matchoid}, and hence $k$-\prob{Matroid
Intersection}, reduces to weighted \prob{Matroid $k'$-Parity} for every $k'\ge k$, as
in~\cite{LeeSV10}. Let $\mathcal K$ be the set of the given matroids, and write $V(M')$ for the
ground set of $M'\in\mathcal K$. The block of an item $g$ consists of the elements $(g,M')$ for the
matroids $M'$ with $g\in V(M')$, padded by $k'$ minus their number new elements, and has the weight
of $g$. The matroid is the direct sum of the copies of every $M'\in\mathcal K$ on
$\{(g,M'):g\in V(M')\}$ and the free matroid on the padding elements. A family of blocks
has an independent union if and only if the corresponding set of items is a packing, so feasible
families and their weights correspond. A stored set of the direct sum is represented by one
stored set of every $M'\in\mathcal K$ that it meets, kept in a persistent search tree indexed by $M'$,
together with the number of its components that are dependent: an insertion or deletion of
$(g,M')$ changes the component of $M'$ by one dynamic operation and one independence test, a
padding element changes nothing, and an independence test reads the counter. Each operation thus
costs $O(1)$ dynamic operations and $O(N\log(N+2))$ bit operations. Every item lies in at most
$\min(k,|\mathcal K|)$ domains, so the reduction with $k'=\max(k_0(\eps),\min(k,|\mathcal K|))$, which is at most $k$
when $k\ge k_0(\eps)$, has input length polynomial in $N$ for fixed $\eps$, and
Theorem~\ref{thm:parity-main} gives a ratio $(1/4+\eps)k'\le(1/4+\eps)k$ for
$k$-\prob{Matchoid} in time polynomial in $N$, with the same degree up to a constant factor.

\begin{corollary}\label{cor:parity-tight}
For every fixed $\eps>0$ and all sufficiently large $k$, randomized algorithms for
\prob{Matroid $k$-Parity}, with or without weights, that make polynomially many independence
queries can achieve ratio $(1/4+\eps)k$, but not ratio $k/(4+\eps)$. Thus, the leading constant
of the best ratio achievable with polynomially many independence queries is $1/4$.
\end{corollary}

\subsection{Overview}\label{sec:parity-overview}

The algorithm of Section~\ref{sec:framework} rounds a fractional solution by committing
small groups of edges drawn from local distributions in the neighborhoods of earlier
commitments, and it measures the cost of a commitment by the decrease of a quadratic
potential on a conflict graph; the constant $1/4$ is the ratio between the initial value of
the potential and the weight that the rounding collects. In a hypergraph, the conflict graph
is explicit. In \prob{Matroid $k$-Parity}, there is no such graph: whether two blocks can
coexist depends on the other chosen blocks, and a block can be spanned jointly by many blocks
without being spanned by any few of them. The algorithm
therefore \emph{learns} a conflict structure from rank experiments on random lists of
blocks, and it justifies every learned quantity by an affine test that is passed, in
expectation, by quantities defined from a hidden optimal family. We describe the five
ingredients.

\paragraph{Losses and labels.} Fix a maximum-profit feasible family $W$ and a random
subfamily $\mathcal R$ of $W$ of density $\rho$. For a member $f$ of $W$ and a list $X$ of blocks, the
number $C_f(X)$ is the loss of rank that $X$ causes to $f$ on top of the members of $\mathcal R$
that precede $f$. The expected total of $C_f(X)$ over $f$ is at most the rank of $X$, hence
at most $k|X|$: every block causes at most $k$ units of loss. This is the degree bound on
which the quadratic argument rests (Section~\ref{sec:parity-experiments}). A block $g$ is a
\emph{label} of $f$ if adding $g$ to a small random list makes $C_f$ positive with
probability close to one. The algorithm does not know $W$; it refines every block into
\emph{types} and keeps, for every type and every block, a \emph{prediction} of the
probability that the block is a label of a member of that type. A prediction near one
becomes an arrow, and random priorities, with a law depending on the profits, turn the
arrows into an undirected graph whose quadratic form is bounded by the outgoing label mass
alone (Section~\ref{sec:parity-tables}).

\paragraph{Panels and prices.} Labels describe conflicts with single blocks. Several blocks
that are harmless one by one can together cost another block rank. The rounding commits
lists of copies, called \emph{panels}, drawn from tables of local distributions, and
every slot of a panel carries a \emph{price} for its interference with a particular
receiver. Prices are certified by two passes of greedy rank accounting, the second pass
putting first the positions charged by the first. A list of slots whose total price is large
is \emph{red}; the certificate guarantees that the price stays large after the removal of
any single slot (Section~\ref{sec:parity-cert}). A red event therefore needs two
independent hits, and a rounding that dilutes each panel over logarithmically many sampling
scales makes red events rare.

\paragraph{Rounding.} The rounding is a randomized, discretized continuous-time process on
the graph. It maintains a vector near a stationary point of a potential that consists of the
quadratic potential of Section~\ref{sec:framework}, a penalty, and cubic interaction terms
indexed by a center, a slot of a panel of the center, and a receiver. Committing a receiver
first turns a cubic term into a quadratic charge on the center and the slot; committing a
source first leaves a linear charge on the receiver. The difficult case is a commitment that
removes several factors of one term at once; the analysis counts the commitments that hit
exactly one factor, skips expensive incidences between copies with nearly equal
neighborhoods, and uses the two orientations of every edge of the square-root profit kernel
to absorb the error terms (Section~\ref{sec:parity-round}).

\paragraph{Learning along the trajectory.} The analysis of the rounding requires that the
loss that is neither predicted by labels nor caught by a red event be small. This is a
property of the actual random trajectory of the rounding. The algorithm checks it by
simulating the rounding in short batches, recording at each batch whether a hidden trigger
occurred, and retrying a batch from the same state; when the conditional predictions stay
close to their initial values, advancing on a suitable fraction of the zero answers
reproduces the distribution of the trajectory, and otherwise the conditional predictions
supply a refinement of the types with a definite gain in a second moment
(Section~\ref{sec:parity-learn}).

\paragraph{Round or cut, and the degree.} All learned quantities live in a chain of
\emph{tables}, vectors of rationals subject to affine tests that a witness built from $W$
passes in expectation. A failed test separates the current trial from the witness, and the
algorithm searches each table by projected gradient steps, combining the inequalities
returned by its descendants into an inequality for the parent, as in the round-or-cut
approach of Section~\ref{sec:roc}. The second-moment gains bound the length of the chain by
a polynomial in $1/\eps$. A refined type is described by indices into sampled lists rather
than by a description of the simulation that produced it, so the number of input indices in a
type grows additively along the chain, and the degree of the running time is a polynomial in
$1/\eps$ (Section~\ref{sec:parity-impl}).

\paragraph{Organization.} Section~\ref{sec:parity-setup} fixes notation and reduces
Theorem~\ref{thm:parity-main} to integer profits in a bounded range
(Proposition~\ref{prop:parity-bounded}). Section~\ref{sec:parity-tables} describes the tables
that the rounding reads, and Section~\ref{sec:parity-round} proves the guarantee of the
rounding. Sections~\ref{sec:parity-experiments}--\ref{sec:parity-learn} construct the
witnesses and the tests, and Section~\ref{sec:parity-impl} bounds the running time and
proves Proposition~\ref{prop:parity-bounded}.

\subsection{Losses, Poisson lists, and the reduction to bounded profits}\label{sec:parity-setup}

Throughout Sections~\ref{sec:parity-setup}--\ref{sec:parity-impl}, $\mathrm{rk}$ is the rank function
of $M$. We call blocks \emph{items}. A \emph{list} is a finite sequence of items, possibly with
repetitions; the rank of a list is the rank of the union of its items, and $|X|$ is the
number of positions of a list $X$. For lists $A$ and $X$, we write $A+X$ for their
concatenation and define the \emph{loss}
\[
  d_A(X)=k|X|-\mathrm{rk}(A+X)+\mathrm{rk}(A),\qquad d=d_\emptyset .
\]
Thus, $d(X)=0$ if and only if $X$ is a feasible family without repetitions.

\begin{fact}\label{fact:parity-loss}
For a fixed list $A$, the loss $d_A$ is nonnegative and integer valued, vanishes at the empty
list, is nondecreasing and supermodular on sublists of a fixed list, and is nondecreasing in
$A$. Writing $X_{<g}$ for the list of the positions of $X$ before a position $g$, we have
$d_A(X)=\sum_{g\in X}d_{A+X_{<g}}(g)$, the sum over the positions of $X$, and each term is at
least the corresponding term for any sublist of $X$ that contains the position $g$, taken in
the same order. If $A$ is a feasible list, then $d_X(A)=d_A(X)-d(X)$.
\end{fact}

\begin{proof}
Adding an item raises the rank by at most $k$, and by at least as much over a smaller base
as over a larger one, by the submodularity of $\mathrm{rk}$; the chain formula is the telescoping of
$\mathrm{rk}(A+X)$. The last identity is $k|A|-\mathrm{rk}(A+X)+\mathrm{rk}(X)=d_A(X)-d(X)+d(A)$ with $d(A)=0$.
\end{proof}

The rank of a list is computed by greedy insertion: in the dynamic oracle model it costs one
insertion and one independence test per element. The experiments of the analysis use
\emph{Poisson lists}: for a measure $\bar\lambda$ on a finite set of lists, a Poisson list of
intensity $\bar\lambda$, written $\mathrm{Pois}(\bar\lambda)$, is the concatenation, in a fixed order, of
independent Poisson numbers of copies of the lists, with means given by $\bar\lambda$. We use the
insertion identity and the marking property of Section~\ref{sec:matroid-conventions}: a
distinguished occurrence of a Poisson list can be integrated out against $\bar\lambda$, the other
occurrences forming an independent copy of the list, and independent marks split a Poisson
list into independent Poisson lists. We also use Hoeffding's inequality and the projected
gradient bound~\eqref{eq:box} stated there.

\paragraph{Arbitrary weights.} Put $\ell=\lceil\log_2\kappa\rceil$ and
$P=\kappa2^{\kappa\ell}$. The core of the proof is the following statement for integer
profits in $[1,P]$; Section~\ref{sec:parity-impl} completes its proof.

\begin{proposition}\label{prop:parity-bounded}
For every rational $0<\eps\le1$, there is $k_0(\eps)$ such that for every $k\ge k_0(\eps)$,
there is a randomized algorithm that, given an instance of \prob{Matroid $k$-Parity} in which
every item has an integer profit in $[1,P]$, always returns a feasible family, returns one of
profit at least $(4-4/\kappa)\OPT/k$ with probability at least $2/3$, and runs in worst-case time
$O_\eps\big((N+2)^{q^{10^{415}}}\big)$ in the dynamic oracle model, with a computable constant.
\end{proposition}

\begin{lemma}\label{lem:parity-weights}
Proposition~\ref{prop:parity-bounded} implies Theorem~\ref{thm:parity-main}.
\end{lemma}

\begin{proof}
Items of weight zero are ignored. The \emph{order} of a positive weight
$w$ is $\lfloor\log_2w\rfloor$. For each \emph{offset} $o\in\{0,\dots,\kappa\ell-1\}$, delete the
items whose order is congruent modulo $\kappa\ell$ to one of $o,o+1,\dots,o+\ell-1$. The remaining
orders form \emph{intervals} of $\kappa\ell-\ell$ consecutive orders, separated by gaps of $\ell$
deleted orders. The algorithm processes the nonempty intervals of the offset from heavy to
light, maintaining a feasible family $\mathcal F$ of chosen items. In an interval whose bottom
order is $\hat o$, it gives every item of the interval with weight $w$ the profit
$\lfloor\kappa w/2^{\hat o}\rfloor\in[\kappa,P]$, restricts the matroid to these items and contracts
$\mathcal F$, and runs the algorithm of Proposition~\ref{prop:parity-bounded}
$\lceil10\log_2(2\kappa\ell(N+2))\rceil$ times independently. An operation of the contracted
oracle is simulated by working with stored sets that contain $\mathcal F$, which costs $k|\mathcal F|\le
N$ insertions to create the first of them. Among the outputs, the one of largest weight is
added to $\mathcal F$. The answer is the heaviest of the families $\mathcal F$ obtained for the $\kappa\ell$
offsets. Every output is independent in the contraction by $\mathcal F$, so the answer is always
feasible.

Every call is on an instance that contains no item of profit outside $[1,P]$, and its
guarantee holds conditionally on all earlier choices. There are at most $\kappa\ell N$ calls, and
each fails with probability at most $3^{-\lceil10\log_2(2\kappa\ell(N+2))\rceil}$, so with
probability at least $2/3$ all calls succeed in at least one repetition. Assume this. In
original units, the profit $\lfloor\kappa w/2^{\hat o}\rfloor$ lies between
$(1-1/\kappa)\kappa w/2^{\hat o}$ and $\kappa w/2^{\hat o}$, since $w\ge2^{\hat o}$.

Fix an offset and a feasible family $\mathcal O$ of maximum weight among the items that survive the
offset. We maintain a subfamily $\mathcal O'$ of $\mathcal O$, consisting of items of intervals not processed
yet, that is independent in the contraction by the current $\mathcal F$; initially $\mathcal O'=\mathcal O$. When an
interval of bottom order $\hat o$ is processed, the items of $\mathcal O'$ in it are feasible in the
current contraction, so the selection $\mathcal F'$ satisfies
$w(\mathcal O'\cap\text{interval})\le k\,w(\mathcal F')/[4(1-1/\kappa)^2]$, by the profit bounds above and
the choice of the heaviest repetition. After the contraction by $\mathcal F'$, the remaining part of
$\mathcal O'$ loses at most $k|\mathcal F'|$ units of rank; deleting from $\mathcal O'$ every item that contains an
element outside a maximal independent subset of its union in the new contraction removes at
most $k|\mathcal F'|$ items, each of weight less than $2^{\hat o-\ell}\le2^{-\ell}w_g$ for every $g\in\mathcal F'$.
Hence, the weight of $\mathcal O$ is at most
$k\big(1/[4(1-1/\kappa)^2]+2^{-\ell}\big)w(\mathcal F)$ at the end. Every order is deleted for
exactly $\ell$ of the $\kappa\ell$ offsets, so some offset keeps an optimal family of weight at least
$(1-1/\kappa)\OPT$. The ratio is therefore at most
\[
  k\,\frac{1/[4(1-1/\kappa)^2]+2^{-\ell}}{1-1/\kappa}
  =k\Big(\frac1{4(1-1/\kappa)^3}+\frac{2^{-\ell}}{1-1/\kappa}\Big)
  \le\Big(\frac14+\frac3\kappa\Big)k<\Big(\frac14+\eps\Big)k ,
\]
using $2^{-\ell}\le1/\kappa$ and $\kappa\ge100$. The number of calls, the repetitions, and the
simulation of the contraction multiply the time of Proposition~\ref{prop:parity-bounded} by
$O_\eps((N+2)^3)$. Computing the order $\lfloor\log_2w\rfloor$ of a weight $w$ given as a quotient
of binary integers below $2^N$, by comparing the numerator with the shifts of the denominator, and
the profit $\lfloor\kappa w/2^{\hat o}\rfloor$, by one integer division, uses $O_\eps(N^2)$ bit
operations per item. This is within $O_\eps\big((N+2)^{q^{10^{2000}}}\big)$.
\end{proof}

\paragraph{Bounded profits: guesses and parameters.} From now on every item $f$ has an
integer profit in $[1,P]$; items that are dependent on their own are discarded. The
algorithm tries every integer $m\le N$ and every $\Psi\ge0$ such that $k\Psi$ is an integer
at most $Pm$, as guesses for the cardinality $m$ and the profit $k\Psi$ of a feasible family $W$
of maximum profit, and keeps the most profitable feasible output of all guesses, the empty
family included. For the \emph{correct} guess, which we fix in the analysis, $m\ge1$ and
\[
  m/k\le\Psi\le Pm/k .
\]
Internally the profits are rounded down to squares $b_f=v_f^2$, where $v_f$ is a multiple of
$q^{-4}$; this loses at most a factor $1-2q^{-4}$, and the algorithm also guesses the rounded
profit $k\Psi$ of $W$, a multiple of $q^{-8}$ in $[0,Pm]$, for which we use the letter $\Psi$
from now on; the number of guesses is at most $N(q^8PN+1)$. We shall prove
that, on usable tables, the rounding returns a feasible family of expected rounded profit at
least $(4-2/\kappa)\Psi$; amplification gives profit $(4-4/\kappa)\Psi$
(Section~\ref{sec:parity-impl}). The parameters are
\[
  \delta=\frac1q,\quad l=\lceil\log_2q\rceil,\quad K=q^{10^{70}},\quad \bar B=q^{10^{75}},\quad
  L=\bar B\,2^{\lceil10^{400}l\rceil},\quad U=q^{10^{410}} .
\]
A quantity is \emph{negligible} if, for fixed $\eps$, it can be made smaller than any
prescribed positive multiple of $\Psi$, or of $m$, by choosing $k$ large. We first describe
the argument with exact tables; Section~\ref{sec:parity-impl} accounts for finite precision.

\subsection{The tables read by the rounding}\label{sec:parity-tables}

This section lists the quantities that the rounding reads and the conditions that they
satisfy when the search of Sections~\ref{sec:parity-cert}--\ref{sec:parity-impl} ends; we call
such quantities \emph{usable tables}. Their meaning at the witness is explained in those
sections.

\paragraph{Masses, types, and predictions.} The \emph{physical masses} are numbers
$x_g\in[0,1]$, one for each item $g$, with $\sum_gx_g=m$ and $\sum_gb_gx_g=k\Psi$; we write
$\lambda_g=x_g/k$. A \emph{type} $a$ lies over an item, whose profit we denote by $b_a$; the
types over an item $f$ have masses $y_a\ge0$ with sum $x_f$. For every type $a$ over $f$ and
every item $g$, there is a \emph{prediction} $p_{ag}\in[0,1]$, with $p_{ag}=0$ whenever
$b_g<b_f/q^4$, and
\begin{equation}\label{eq:parity-capacity}
  \sum_{a,g}b_g\lambda_gy_ap_{ag}/k\le(1+10\delta)\Psi .
\end{equation}
There is an \emph{arrow} from every type over $g$ to $a$ when $p_{ag}\ge1-\delta$, and between
any two types over the same item, in both directions and including loops. Put
\[
  \Lambda=(1+10\delta)\Psi-\sum_{a,g}y_ap_{ag}b_g\lambda_g/k,\qquad
  \Gamma=\sum_{(a,g)\text{ without arrow}}y_ap_{ag}b_g\lambda_g/k ;
\]
both are nonnegative.

\paragraph{Priorities.} For a profit $b$, let $\tilde n$ be the index of the
first success in independent trials of success probability $q^{-2}/b$, conditioned on
$1/(100q)\le\tilde n/(q^2b)\le100l$. Partition the positive integers into the intervals
$\mathcal I_t=[(1+\delta/100)^t,(1+\delta/100)^{t+1})$, $t\ge0$. The \emph{time} of the draw is the
index $t$ with $\tilde n\in\mathcal I_t$, and times are ordered in reverse, so that a larger $t$ is an
earlier time. Let $\pi_b(t)$ be the probability of time $t$, and let
$\omega_t=q^{-2}\,|\mathcal I_t\cap[1,\lceil100lPq^2\rceil]|$. Since
$\ln P=\ln\kappa+\kappa\ell\ln2\le\kappa^2\le q^2$, the conditioning allows only the indices
in $[1,\lceil100lPq^2\rceil]$, and $\ln(1+\delta/100)\ge\delta/200$, there are at most
$200q\ln(200lPq^2)\le200q(q^2+5\ln q)<q^6$ times.

\begin{lemma}\label{lem:parity-priority}
Let $t_b$ and $t_{b'}$ be independent times for the profits $b,b'\in[1,P]$. Then
\[
  \Pr[t_b\le t_{b'}]\le(1+2\delta)\frac b{b+b'},\qquad b\,\pi_b(t)\le2\omega_t,\qquad
  \E\sum_{t\ge t_b}\omega_t\le3b,
\]
where $t\ge t_b$ means that $t$ is not earlier than $t_b$. Moreover, $t_b\le t_{b'}$ implies
$b'\le q^4b$.
\end{lemma}

\begin{proof}
Write $\tilde n_b,\tilde n_{b'}$ for the underlying indices. The event $t_b\le t_{b'}$ requires
$\tilde n_{b'}\le(1+\delta/100)\tilde n_b$. Ignore the conditioning first. For a fixed $\tilde n_b$, the function
$\tilde n\mapsto1-(1-q^{-2}/b')^{\tilde n}$ of a real variable is concave and vanishes at zero, so
$\Pr[\tilde n_{b'}\le(1+\delta/100)\tilde n_b]\le(1+\delta/100)(1-(1-q^{-2}/b')^{\tilde n_b})$, and averaging over $\tilde n_b$
gives $(1+\delta/100)\,b/(b+b'-q^{-2})\le(1+\delta/100)(1+q^{-2})\,b/(b+b')$. The conditioning
removes probability less than $\delta/40$ from each draw, which costs a factor below
$(1+\delta/20)^2$; together this is at most $1+2\delta$. Each index has probability at most
$(q^{-2}/b)/(1-\delta/40)$, and all indices allowed by the conditioning lie in
$[1,\lceil100lPq^2\rceil]$, which gives $b\pi_b(t)\le2\omega_t$. The sum of $\omega_t$ over
the times not earlier than $t_b$ is at most $q^{-2}(1+\delta/100)\tilde n_b+q^{-2}$, whose mean is at
most $3b$. Finally, $t_b\le t_{b'}$ gives $b'q^2/(100q)\le\tilde n_{b'}\le(1+\delta/100)\tilde n_b\le
(1+\delta/100)100lbq^2$, so $b'\le q^4b$.
\end{proof}

\paragraph{Copies and the graph.} A \emph{copy} is a pair $i=(a,t)$ of a type and a time, with
mass $h_i=y_a\pi_{b_a}(t)/k$ and profit $b_i=v_i^2=b_a$. Two copies $(a,t)$ and $(a',t')$ are
\emph{adjacent} if there is an arrow from $a'$ to $a$ and $t'\le t$, or from $a$ to $a'$ and
$t\le t'$. Every copy is adjacent to itself, and neighborhoods are closed. Let $\Omega'$ be the
matrix with $\Omega'_{ij}=(b_i+b_j)/2$ for adjacent $i,j$ and zero otherwise.

\begin{lemma}\label{lem:parity-kernel}
$h^\top \Omega'h\le(1+100\delta)\Psi-\Lambda-\Gamma$.
\end{lemma}

\begin{proof}
The form is the sum over ordered adjacent pairs, so it is at most the sum over arrows from
$a'$ to $a$ of $\sum_{t'\le t}h_{(a',t')}h_{(a,t)}(b_{a'}+b_a)$. For an arrow between items
$g\ne f$, sum first over the types $a'$ over $g$; by Lemma~\ref{lem:parity-priority} the
contribution is at most $(1+2\delta)\lambda_g\,(y_a/k)\,b_g\le(1+4\delta)b_g\lambda_g
y_ap_{ag}/k$, since $p_{ag}\ge1-\delta$. Summing over arrows gives at most
$(1+4\delta)\big((1+10\delta)\Psi-\Lambda-\Gamma\big)\le(1+50\delta)\Psi-\Lambda-\Gamma$. The
arrows within one item $f$ contribute at most $2b_fx_f^2/k^2\le2b_fx_f/k^2$, and these sum to
$2\Psi/k\le\delta\Psi$ for large $k$.
\end{proof}

The algorithm now \emph{prunes}: while some copy with $h_i>0$ has $(\Omega'h)_i>2b_i$, it sets
$h_i=0$. Removing such a copy changes $2\sum_ib_ih_i-h^\top \Omega'h$ by
$-2b_ih_i+2h_i(\Omega'h)_i-b_ih_i^2>0$, since $h_i\le1/k$. Initially $\sum_ib_ih_i=\Psi$, so after
pruning
\begin{equation}\label{eq:parity-pruned}
  2\sum_ib_ih_i-h^\top \Omega'h\ge(1-100\delta)\Psi+\Lambda+\Gamma,\qquad
  \sum_{j\sim i}h_j\max(1,v_j/v_i)\le\sum_{j\sim i}h_j\Big(1+\frac{b_j}{b_i}\Big)\le4 .
\end{equation}
From now on, the graph is induced on the copies of positive mass, and $h$ denotes the pruned
masses. We use the kernel $\Omega_{ij}=v_iv_j$ on adjacent pairs; since $v_iv_j\le(b_i+b_j)/2$, the
bound~\eqref{eq:parity-pruned} holds with $\Omega$ in place of $\Omega'$.

\paragraph{Panels.} The \emph{class} of a copy $i$ is the integer $\tau$ with
$2^\tau\le v_i<2^{\tau+1}$. An incidence of a copy $i$ with a neighbor $j$ is \emph{eligible} if
$v_j\le q^{10}v_i$. For every copy $j$, called a \emph{center}, there is a measure $\nu_j$ on
\emph{panels}: lists $Q$ of at most $L$ neighbors of $j$, on distinct items in the fixed
physical order of the items, whose union is feasible, all of one time and of one class $\tau$,
and with eligible incidences only. Every eligible neighbor $i$ has slot marginal
$\int|\{\text{positions of }i\text{ in }Q\}|\,d\nu_j(Q)=Lh_i$; this includes $i=j$, since
neighborhoods are closed, and the rounding discards the position of the center itself
(Section~\ref{sec:parity-round}). The measure $\nu_j$ has total mass at most
$q^{10}+\sum_ih_i$, the sum over the eligible neighbors. In addition, every copy $i$ has a
\emph{singleton} panel $(i)$ of mass $Lh_i$. Put $\alpha_{jQ}=\max(1,v_j/2^\tau)$ for a panel of
class $\tau$ and let
\[
  \nu=\sum_jh_j\alpha_{jQ}\,\nu_j+\sum_iLh_i\,\mathbf 1_{(i)} ,
\]
where $\mathbf1_{(i)}$ is the unit mass at the singleton panel. Since $\alpha_{jQ}\le2\max(1,v_j/v_i)$
for a panel containing $i$, \eqref{eq:parity-pruned} shows that every copy $i$ has slot load
at most $20Lh_i$ under $\nu$. We write $\nu^0$ for the same sum with $\alpha_{jQ}$ replaced by one.
In the affine tests, the weights $h_j\alpha_{jQ}$ and the eligibility sets are frozen at the trial.

\paragraph{Keys and rows.} For every copy $i$, the tables specify a joint law of the following
experiment. Let $\tau_i$ be the class of $i$. Every panel of a center $j$ that contains $i$ has class
$\tau_i$, so $\alpha_{jQ}$ takes on these panels the common value $\alpha_j(i)=\max(1,v_j/2^{\tau_i})$. Draw
$R=U^{10}$ independent \emph{names}: a name is a center $j$ for which the incidence of $i$ with
$j$ is eligible, with probability $h_j\alpha_j(i)/20$, the singleton with probability $1/20$, and a
dummy with the remaining probability; these probabilities sum to at most one, since
$\alpha_j(i)\le2\max(1,v_j/v_i)$ and~\eqref{eq:parity-pruned} give $\sum_jh_j\alpha_j(i)\le8$. The name
$j=i$ is allowed; it yields no slot in the rounding. Given its name, each position carries a panel with the
prescribed law conditional on containing $i$, namely $\nu_j$ restricted to panels containing
$i$, weighted by the number of positions of $i$ and divided by $Lh_i$; a dummy uses the
singleton. The tables prescribe only the law of the vector of names and, for each position,
the joint law of its name and panel; the joint law of the panels at different positions is
not constrained. Forgetting names and types, the \emph{key} of $i$ is the vector of the $R$
physical lists of the items that precede $i$ in the panels. A key may be split further into
\emph{rows} $\varpi$, with probability $\vartheta_{i\varpi}$ conditional on the copy. Names and panels can be
recovered from a row by conditioning, and a split of a key is drawn given the key alone. In
an implementation, it suffices to store the name vectors, the physical lists, and the
individual conditional panel marginals.

\paragraph{Prices.} For a receiver $i$ of type $a$ and a row $\varpi$, the \emph{projection} of a
source panel $Q$ consists of its positions of time at most $t_i$ that have no arrow to $a$. A
projected slot $s$ of physical item $g$ has the \emph{price}
$\varphi_{i\varpi sQ}=p_{ag}+\mu_{i\varpi sQ}$ with an \emph{auxiliary price} $0\le\mu_{i\varpi sQ}\le1$; other
positions have price zero. The tables satisfy the \emph{price budget}
\begin{equation}\label{eq:parity-budget}
  \sum_ib_ih_i\sum_\varpi\vartheta_{i\varpi}\int\sum_s\varphi_{i\varpi sQ}\,d\nu(Q)/L\le10^5(\Lambda+\Gamma+100\delta\Psi);
\end{equation}
the part of the left side that comes from the predictions is at most $40\Gamma$ by
Lemma~\ref{lem:parity-priority} and the slot loads, since only positions without arrows
are projected. A sublist of a projected panel is \emph{red} for the row if it has at least two
positions, its total price is at least $1/4$, and its total price stays at least
$\delta^2/100$ after the removal of any single position. In particular, a single large
auxiliary price cannot make a list red.

\paragraph{Commitments and marks.} The rounding commits groups of copies, each the set of
surviving positions of a panel. When a slot is committed, it draws a row by choosing a
uniform position of the joint law conditional on the actual name and panel at that position;
every committed slot has its own such draw. A committed receiver is \emph{marked} if another
committed group is red for it, or if its actual loss is positive over the list formed by its
original panel predecessors and all other committed groups, projected as above. The output
consists of the committed slots that are not marked.

\begin{lemma}\label{lem:parity-feasible}
The output of the rounding is always a feasible family.
\end{lemma}

\begin{proof}
The rounding never commits two adjacent copies from different groups, since a commitment
deletes the neighborhoods of its group, and types over one item are adjacent, so no item
appears twice. Order the output by time and, within a group, by the physical order. Let
$i$ be an output copy of type $a$ over $f$. A predecessor in this order from another group
has time at most $t_i$ and no arrow to $a$, since otherwise it would be adjacent to $i$; so it
lies in a projected committed group. A predecessor in the same group precedes $i$ in its
original panel. By the monotonicity of the loss in the base, the loss of $f$ over its
predecessors is at most the loss tested for the mark, which is zero. By
Fact~\ref{fact:parity-loss}, the output has loss zero, so it is feasible.
\end{proof}

The \emph{unpredicted loss} of the rounding below is the expected profit of the committed
slots that are marked because their tested loss is positive although no other committed group
is red for them. Section~\ref{sec:parity-learn} obtains tables for which the unpredicted loss
is at most $\delta\Psi$ (Lemma~\ref{lem:parity-forced} and the end of
Section~\ref{sec:parity-learn}).

\subsection{Rounding}\label{sec:parity-round}

The rounding is described by rates; Section~\ref{sec:parity-impl} implements it by small
discrete steps. Sums over edges are over ordered pairs unless stated otherwise. Fix
\[
  \zeta=10^{-300},\qquad
  H_{\max}=\lceil10^{400}l\rceil,\qquad H_{\rm u}=\lceil10^{350}l\rceil .
\]

\paragraph{Scales.} A proposal of a center panel first draws a \emph{scale} $\beta=\bar B2^\eta$ with
$0\le\eta\le H_{\max}$, as follows: draw $\eta_1$ uniformly from $\{0,\dots,H_{\rm u}-1\}$, let $\eta=\eta_1+\eta_2$
where $\eta_2$ is geometric with continuation probability $1-\zeta$, and condition on $\eta\le
H_{\max}$. The removed tail has probability below $q^{-100}$, every atom $\phi_\eta$ of the scale law
is at most $2/H_{\rm u}$, and before the conditioning $\phi_\eta\le(1-\zeta)^{-\eta'}\phi_{\eta+\eta'}$ for $\eta'\ge0$.
Proposal rates are divided by $\beta$, and the slots of the panel are kept independently with
probability $\beta/L$. Singleton commitments use their stated rate, without scales.

\begin{lemma}\label{lem:parity-scales}
Fix any thinning of the slots of a panel that is independent of the scale and its coins, and
let $\varphi$ be the total price, for a fixed receiver and row, of the slots that survive it. The
mean over the scale law of $\Pr[\text{the kept slots contain a red list}]/\beta$ is at most
$10^{-340}\varphi/L$.
\end{lemma}

\begin{proof}
At scale $\beta$, the kept price has mean $\beta\varphi/L$, and the sum of products of the prices of ordered
pairs of distinct kept positions has mean at most $(\beta\varphi/L)^2$. A red list has price
$\varphi_{\rm red}\ge1/4$, and for each of its positions $s$ the others carry at least $\delta^2/100$, so its
ordered pair sum is at least $\varphi_{\rm red}\delta^2/100\ge\delta^2/400$. By Markov's inequality, the
probability of a red list is at most $\min(1,4\beta\varphi/L,400(\beta\varphi/L)^2/\delta^2)$. Divided by $\beta$,
this is at most $4\varphi/L$ on at most $3l+20$ consecutive scales, and decreases by a factor two
per scale on both sides of them. The atoms are at most $2/H_{\rm u}$, and the weights grow by at most
$(1-\zeta)^{-1}$ per scale downwards, so the two geometric tails contribute at most a constant
times $\varphi/(H_{\rm u}L)$. The total is at most $10^{-340}\varphi/L$.
\end{proof}

\paragraph{Potential.} The rounding maintains variables $z_i\in[0,Kh_i]$ on the copies, and
writes $\xi_i=v_iz_i$, $D_i=\sum_{u\sim i}\xi_u$, $\mathcal V_i=\sum_{u\sim i}\xi_uv_u$, and $\mathcal N_i$ for the
set of current neighbors of positive value. The potential is
\[
  F=2\sum_iv_i\xi_i-\sum_{i\sim u}\xi_i\xi_u-\mathcal M
  -2\sum_ib_i\Big(z_i\theta_i-h_i\int_0^{\theta_i}G(\theta)\,d\theta\Big),
  \qquad G(\theta)=(1+q^{10}\theta)^{10^{60}},
\]
where the \emph{penalty parameter} $\theta_i$ is zero while $z_i\le h_i$ and is defined by
$z_i=h_iG(\theta_i)$ above $h_i$; for $\theta_i\le1$ this stays inside the cap $Kh_i$. The
derivative of the penalty term with respect to $\xi_i$ is $2v_i\theta_i$. The \emph{debt}
$\mathcal M\ge0$ is a sum of monomials of the following kinds.

\emph{Remote terms.} For every edge with $\max(v_i,v_j)>10^{46}\min(v_i,v_j)$, called
\emph{remote}, $\mathcal M$ contains the permanent term $10^{43}\xi_i\xi_j$. Its initial value is
covered by the gain from replacing $\Omega'$ by $\Omega$, since $(b_i+b_j)/2-v_iv_j\ge0.49\max(b_i,b_j)$ on
remote edges. Remote incidences are never used by panels, in either direction.

\emph{Cubic terms.} For a nonremote incidence of a center $j$ and a slot $i\ne j$, and a
receiver $c\ne j$, the interaction is \emph{ignored} if
$\sum_{u\sim j,\,u\sim c}h_uv_u^2>K^{-3}q^{-100}(v_j^2+v_c^2)$. For every interaction that is
not ignored, $\mathcal M$ contains
\[
  T_{jic}=10^{-20}\,b_cz_cz_jz_i\int_{Q\ni i}\alpha_{jQ}\sum_\varpi\vartheta_{c\varpi}\,\varphi_{c\varpi,iQ}\,
  \frac{d\nu_j(Q)}{Lh_i},
\]
where $iQ$ denotes the position of $i$ in $Q$. The three indices of a positive term are
distinct.

\emph{Quadratic terms.} When a receiver $c$ is committed with row $\varpi$, then for every
interaction $(j,i,c)$ as above, $\mathcal M$ receives the term obtained from $T_{jic}$ by
replacing $z_c$ by one and the average over rows by its value at $\varpi$, multiplied by
$10^{-170}\min(1,v_j/v_i)$.

\emph{Linear terms.} When a group is committed that is red for a later receiver $c$ with
some probability over the rows of $c$, $\mathcal M$ receives $10^{60}b_cz_c$ times that
probability, excluding the interactions that are ignored because of their center.

Terms are only added; existing coefficients never change. If the new quadratic terms of one
commitment would exceed $b_c$ at the current values, the receiver is marked instead and the
terms are not added. At $z=h$, \eqref{eq:parity-pruned}, the price
budget~\eqref{eq:parity-budget} and the bound on the remote terms give
\begin{equation}\label{eq:parity-F0}
  F\ge(1-200\delta)\Psi .
\end{equation}

\paragraph{Stationarity.} Put $H_i=\frac12\partial_{\xi_i}\mathcal M+v_i\theta_i$. The process
ascends in single coordinates, keeping zero coordinates fixed, until
\begin{equation}\label{eq:parity-stat}
  |D_i+H_i-v_i|\le q^{-5}v_i\qquad\text{for every }i\text{ with }z_i>0 ,
\end{equation}
and it restores~\eqref{eq:parity-stat} after every step. At the cap $\theta_i=1$, the
derivative of $F$ is nonpositive. In estimates that use~\eqref{eq:parity-stat} as an identity,
we allow additive errors $O(q^{-5})$ in units of $v_i$, collected below. We put
$\gamma_i=10^{-6}+H_i/v_i\le2$ and $\mathcal Z=\sum_i\xi_iv_i^3$. Every monomial of $\mathcal M$ is a product of distinct variables with a
coefficient that does not depend on $z$, so for every copy $r$ with $z_r>0$ the monomials
containing $r$ satisfy the \emph{derivative bound}
\begin{equation}\label{eq:parity-mono}
  \sum_{T\ni r}T=\xi_r\sum_{T\ni r}\partial_{\xi_r}T\le \xi_r\,\partial_{\xi_r}\mathcal M\le2\xi_rH_r
  \le2(1+q^{-5})\xi_rv_r ,
\end{equation}
by $H_r=\frac12\partial_{\xi_r}\mathcal M+v_r\theta_r$, $D_r\ge0$ and~\eqref{eq:parity-stat}.
Similarly, $D_r\le(1+q^{-5})v_r$.

\paragraph{Proposals.} Two distinct neighbors $i,j$ are \emph{close} if
$\xi(\mathcal N_i\triangle\mathcal N_j)\le10^{-4}\max(v_i,v_j)$ and $|v_i-v_j|\le0.01\max(v_i,v_j)$, where
$\xi(\mathcal A)=\sum_{u\in\mathcal A}\xi_u$ for a set $\mathcal A$ of copies. Both orientations of a close pair are \emph{skipped} if the sum of the
current quadratic and cubic terms in which these two copies are center and slot, in either
order, exceeds $10^{42}\xi_i\xi_j$. By the derivative bound $\partial_{\xi_i}\mathcal M\le2v_i$,
the skipped neighbors of $i$ have total value at most $3\cdot10^{-42}v_i$.

A center never proposes itself: the position of $j$ in a panel of $j$ is discarded at the slot
thinning, while the original panel is retained as provenance for the keys. The loop is counted
virtually in the profit comparison, at a cost of at most $2\sum_i\xi_i^2v_i^2\le2K\mathcal Z/k\le q^{-2}\mathcal Z$
by the cap, for large $k$. A center $j$ proposes panels
of class $\tau$ at rate $4K\xi_j2^\tau\,d\nu_j$, with the scale convention above. Before the scale
thinning, every slot $i$ that is active and not skipped is kept independently with
probability $\gamma_i\xi_i/(4K2^\tau h_i)\le1$, so that the slot $i$ is proposed with rate
$\gamma_i\xi_i\xi_j$. A slot that survives both thinnings is committed together with the other
survivors; an empty outcome does nothing. In addition, a copy $i$ with $\mathcal V_i\le b_i/10$ is
committed alone at rate $100v_i\xi_i$. Committing a group sets $z$ to zero on the union of the
neighborhoods of its copies, permanently. We write $I$ for the expected rate of committed
profit before marks; all rates integrate over the proposals at the current state.

\paragraph{Rows at commitments.} For every receiver, the conditional law of its own panel
affects only its row, and its slot rate does not depend on the other slots of the panel.
Hence, for every function $0\le\Phi(\varpi)\le1$ the rate at which $\Phi$ is collected at the
commitments of $c$ is at most
\begin{equation}\label{eq:parity-keyrate}
  200v_c\xi_c\Big(\sum_\varpi\vartheta_{c\varpi}\Phi(\varpi)+100K/\sqrt R\Big).
\end{equation}
Indeed, for centers use the average over the $R$ names of $20\gamma_c\xi_j/(v_ch_j\alpha_{jQ})$ on active
eligible names and zero otherwise; its mean is at most $3$ and its standard deviation at most
$50K/\sqrt R$. The singletons contribute $2000$ times their frequency. For a nonnegative
function, the same bound holds with its maximum multiplying the error term.

\paragraph{Expenses.} For the moment we count profit after deleting only the receivers marked
for red; marks for excessive quadratic terms count as red marks. Write $T^{(2)}_{ji}$ for the
sum of the present quadratic terms with center $j$ and slot $i$, and $T^{(1)}_c$ for the sum of
the present linear terms of the receiver $c$, at the current values. The \emph{expense rate}
at a state is the sum of two rates: the rate at which newly created quadratic and linear terms
increase $\mathcal M$, evaluated at the current values of the coordinates that survive the
commitment creating them, and one quarter of the rate at which profit is removed by red marks.
The red effect of an earlier source is assigned to the commitment of the receiver, that of a
later source to the commitment of the source; interactions ignored because of their center are
treated in the paragraph on tapes below. We show that the expense rate is at most
\begin{equation}\label{eq:parity-expense}
  10^{-160}\sum T_{jic}(v_i^2+v_c^2)+10^{-145}\sum T^{(2)}_{ji}v_i^2
  +10^{-55}\sum T^{(1)}_cv_c^2+q^{-2}\mathcal Z .
\end{equation}

We derive~\eqref{eq:parity-expense} term by term. Recall that $b_c=v_c^2$, that the profit of a
committed copy $c$ is $v_c^2$, and that a mark of $c$ removes exactly this profit. Write
$\epsilon_R=100K/\sqrt R$; since $R=U^{10}$, we have $3\cdot10^4\epsilon_R\le q^{-3}$.

\emph{Earlier sources.} Let $\Phi(\varpi)$ be the indicator that some group committed before $c$ is red
for $c$ at the row $\varpi$, through an interaction that is not ignored. Each such group created
the linear term $10^{60}b_cz_c\Pr_\varpi[\text{the group is red at }\varpi]$, so by the union bound
$\sum_\varpi\vartheta_{c\varpi}\Phi(\varpi)\le T^{(1)}_c/(10^{60}b_cz_c)$. The marks of $c$ from earlier sources remove
profit $v_c^2$ each, so by~\eqref{eq:parity-keyrate} one quarter of their rate is at most
\[
  \frac{v_c^2}4\cdot200v_c\xi_c\Big(\frac{T^{(1)}_c}{10^{60}v_c^2z_c}+\epsilon_R\Big)
  =5\cdot10^{-59}\,T^{(1)}_cv_c^2+50\epsilon_R\xi_cv_c^3 .
\]

\emph{New quadratic terms and their marks.} Let $\mathcal M_c(\varpi)$ be the sum of the quadratic terms that
a commitment of $c$ with row $\varpi$ would create, at the current values, and $\Phi(\varpi)=\min(1,\mathcal M_c(\varpi)/b_c)$.
If $\mathcal M_c(\varpi)\le b_c$, the commitment increases $\mathcal M$ by $\mathcal M_c(\varpi)=b_c\Phi(\varpi)$; otherwise it
marks $c$, and one quarter of the removed profit is $v_c^2/4\le b_c\Phi(\varpi)$. Averaging over the
rows, the definition of the quadratic terms gives
$\sum_\varpi\vartheta_{c\varpi}\mathcal M_c(\varpi)=10^{-170}\sum_{j,i}\min(1,v_j/v_i)\,T_{jic}/z_c\le10^{-170}\sum_{j,i}T_{jic}/z_c$,
since $T_{jic}$ contains the factor $z_c$ and the average of $\varphi_{c\varpi,iQ}$ over $\varpi$. By~\eqref{eq:parity-keyrate}, the
contribution to the expense rate is at most
\[
  b_c\cdot200v_c\xi_c\Big(\frac{10^{-170}}{b_c z_c}\sum_{j,i}T_{jic}+\epsilon_R\Big)
  =2\cdot10^{-168}\,v_c^2\sum_{j,i}T_{jic}+200\epsilon_R\xi_cv_c^3 .
\]

\emph{Later sources.} Fix a center $j$, a panel $Q$ of class $\tau$ and a receiver $c$ with a row
$\varpi$. The panel is proposed at rate $4K\xi_j2^\tau\,d\nu_j(Q)/\beta$ at the scale $\beta$, and its slot $i$
survives the slot thinning with probability $\gamma_i\xi_i/(4K2^\tau h_i)$, independently of the scale.
By Lemma~\ref{lem:parity-scales}, applied with the slot thinning, the rate at which the kept
slots of such proposals contain a red list for $(c,\varpi)$ is at most
\[
  \sum_j\int4K\xi_j2^\tau\cdot\frac{10^{-340}}L\sum_{i\in Q}\frac{\gamma_i\xi_i}{4K2^\tau h_i}\,
  \varphi_{c\varpi,iQ}\,d\nu_j(Q)
  \le2\cdot10^{-340}\sum_{j,i}\int\xi_i\xi_j\,\varphi_{c\varpi,iQ}\,\frac{d\nu_j(Q)}{Lh_i},
\]
using $\gamma_i\le2$. Only interactions that are not ignored enter, and positions with $i=c$ or
$j=c$ do not: such a commitment deletes $c$, which therefore has no later profit and no later
linear term. A red list has at least two positions, since every position of it leaves price at
least $\delta^2/100>0$ to the others, so a singleton commitment is never red by itself.

If $c$ is not yet committed, the red event creates linear debt $10^{60}b_cz_c$ times its
probability over the rows of $c$. Averaging the last display over $\varpi$ with weights $\vartheta_{c\varpi}$
and comparing with $T_{jic}$, which has the factor
$10^{-20}b_cz_cz_jz_i\,\alpha_{jQ}$ in place of $10^{60}b_cz_c\cdot2\cdot10^{-340}\xi_i\xi_j$, the
integrand of the created linear debt is at most
\[
  \frac{2\cdot10^{-280}\xi_i\xi_j}{10^{-20}z_iz_j\alpha_{jQ}}
  =2\cdot10^{-260}\frac{v_iv_j}{\alpha_{jQ}}
\]
times that of $T_{jic}$. If $c$ is committed with row $\varpi$, one quarter of the profit removed
by the red event is $v_c^2/4$ times the rate, and the quadratic term of the pair $(j,i)$ has the
factor $10^{-170}\min(1,v_j/v_i)\,10^{-20}b_cz_jz_i\,\alpha_{jQ}$; with $b_c=v_c^2$ the ratio of the
integrands is at most
\[
  \frac{2\cdot10^{-340}v_iv_j}{4\cdot10^{-190}\,\alpha_{jQ}\min(1,v_j/v_i)}
  =5\cdot10^{-151}\frac{v_iv_j}{\alpha_{jQ}\min(1,v_j/v_i)} .
\]
Since $\alpha_{jQ}\ge\max(1,v_j/v_i)$, both $v_iv_j/\alpha_{jQ}$ and
$v_iv_j/(\alpha_{jQ}\min(1,v_j/v_i))$ are at most $v_i^2$: if $v_j\ge v_i$ use $\alpha_{jQ}\ge v_j/v_i$,
and otherwise $\min(1,v_j/v_i)=v_j/v_i$ and $\alpha_{jQ}\ge1$.

\emph{Total.} Adding the four contributions, the expense rate is at most
\[
  2\cdot10^{-168}\sum T_{jic}v_c^2+2\cdot10^{-260}\sum T_{jic}v_i^2
  +5\cdot10^{-151}\sum T^{(2)}_{ji}v_i^2+5\cdot10^{-59}\sum T^{(1)}_cv_c^2
  +250\epsilon_R\sum_c\xi_cv_c^3,
\]
which implies~\eqref{eq:parity-expense}, since $250\epsilon_R\le q^{-2}$. The interactions
ignored because of their center are treated in the paragraph on tapes below.

\paragraph{Deletions.} When a set $\mathcal A$ of copies is set to zero, the exact decrease of $F$ at
the old values is
\[
  \sum_{u\in\mathcal A}\xi_u\epsilon_u+\sum_{u,r\in\mathcal A:\,u\sim r}\xi_u\xi_r+\sum_{T\in\mathcal M}(|T\cap\mathcal A|-1)_+T,
\]
where $|T\cap\mathcal A|$ is the number of deleted factors of the monomial $T$, and $\epsilon_u$ is twice the
stationarity residual $v_u-D_u-H_u$ plus $2v_u\int_0^{\theta_u}G/G(\theta_u)$. By the
integral, $\epsilon_u\le3q^{-5}v_u+10^{-58}v_u\theta_u$. The decrease is always at most
$2\sum_{u\in\mathcal A}\xi_uv_u$, so a singleton commitment costs at most $0.2$ times its profit. For
centers, we use the budget $H_u\xi_u$ for every deleted endpoint beyond the graph pairs, and keep
the error $3q^{-5}$ separate. A monomial allows $T/2$ for each deleted factor: this saves
$T/2$ when exactly one factor is deleted, balances when two are, and lacks $T/2$ when three
are. The penalty part of $H_u$ covers the integral in $\epsilon_u$.

Inside $\mathcal N_j$, all incident terms are charged directly, including the monomials that meet a
deleted endpoint there, at most $20\mathcal V_j$ by the derivative bounds. Integrated over the
proposals this costs at most $q^{-3}\mathcal Z$: for a class with $2^\tau\le v_j$ the cost is
$O(Kq^{10}/\bar B)\sum_j\xi_jv_j\mathcal V_j$, bounded by $2v_jv_u\le v_j^2+v_u^2$ and $D_i\le2v_i$. The
remaining nonremote incidences obey the same bound with an extra factor $10^{46}$. A class
with no allowed slot is not proposed.

Outside the neighborhood of the center, for a single slot $i$ hitting the neighborhood of
$u$, count the graph pairs hit together and the allowance $H_u$ with multiplicity. Writing
$\xi_{iu}=\xi(\mathcal N_i\cap\mathcal N_u)$, four times the resulting cost minus the virtual profit is at most
\begin{equation}\label{eq:parity-edge}
  \sum_{i\sim u}\xi_i\xi_ug_i\big[4(D_i-\xi_{iu})(\xi_{iu}+H_u)-v_i^2\big].
\end{equation}
For a skipped pair $(i,u)$, the bracket is replaced by
$4(\xi_{iu}+H_u)\sum_{j\in \mathcal N_i\setminus \mathcal N_u:\,(i,j)\text{ active}}\xi_j$, since then the center lies
outside $\mathcal N_u$ and the other endpoint in $\mathcal N_i\cap \mathcal N_u$, and no profit is received on the skipped
incidence. The residual error $3q^{-5}$ integrates to at most $100q^{-5}\mathcal Z$, by
$2v_iv_u\le v_i^2+v_u^2$.

On a pair that is not skipped, put $e_{iu}=\xi_{iu}-(v_i-H_i-H_u)/2$. Averaging the bracket
times $\gamma_i$ with its reverse gives, up to $100q^{-5}\max(v_i,v_u)^2$,
\[
  -\Big(1-\frac{\gamma_i+\gamma_u}2\Big)(H_i-H_u)^2+10^{-6}(v_i-v_u)(H_u-H_i)-2\gamma_ie_{iu}^2-2\gamma_ue_{ui}^2 ,
\]
by completing the square and~\eqref{eq:parity-stat}. Write $\hat v=\max(v_i,v_u)$. Every neighbor
$u\ne i$ of a copy $i$ is of exactly one of the following kinds: remote, skipped, or
\emph{ordinary}, that is, nonremote and not skipped. An ordinary pair is \emph{good} if
$|v_i-v_u|$, $|H_i-H_u|$, $|e_{iu}|$, and $|e_{ui}|$ are at most $10^{-7}\hat v$, and \emph{bad}
otherwise; remote and skipped pairs are neither good nor bad.

\begin{lemma}\label{lem:parity-goodbad}
The averaged expression is nonpositive, and on bad pairs it is at most $-10^{-23}\hat v^2$. On a
good pair $D_i\ge0.49v_i$, $\xi_{iu}+H_u\ge0.49v_i$, and $D_i-\xi_{iu}\ge0.49v_i$.
\end{lemma}

\begin{proof}
If $\gamma_i+\gamma_u\le1.99$, then $|v_i-v_u|\le2(|e_{iu}|+|e_{ui}|)$ and Young's inequality leave at
least $0.001(H_i-H_u)^2+10^{-6}(e_{iu}^2+e_{ui}^2)$, which is at least $10^{-23}\hat v^2$ on a bad pair.
Otherwise, both $H$ values exceed $0.98$ times their $v$, and the square for the smaller $v$
has absolute argument at least $0.48\hat v$, which absorbs the possibly positive terms. The last
assertions follow from~\eqref{eq:parity-stat} and the definitions of $e_{iu}$ and $e_{ui}$.
\end{proof}

\paragraph{Hits at different scales.} For a monomial $T$ let $E(T)$ be the sum over its
factors $r$ of $v_r$ times the value of the good neighbors of $r$ that are good neighbors of
no other factor. Define
\[
  \mathcal D=\sum_{(r,u)\text{ bad}}\xi_r\xi_uv_r^2,\qquad
  \mathcal D_R=\sum_{(i,u)\text{ remote}}\xi_i\xi_u\max(v_i,v_u)^2 .
\]
We strengthen $\mathcal D$ to the ordered sum of $\xi_i\xi_u\max(v_i,v_u)^2$ over bad pairs, which
are ordinary by definition, so that every pair in this sum receives the two-orientation
comparison of Lemma~\ref{lem:parity-goodbad}; the remote pairs are accounted for separately
through $\mathcal D_R$.

\begin{lemma}\label{lem:parity-save}
After allowing for several slots per panel, four times the cost of center commitments minus
their profit is at most the skipped contribution in~\eqref{eq:parity-edge}, minus
\begin{equation}\label{eq:parity-save}
  10^{-24}\mathcal D+10^{-30}\sum_TT\,E(T),
\end{equation}
plus $q^{-2}\mathcal Z+10^{-25}\mathcal D_R$.
\end{lemma}

\begin{proof}
We use the derivative bound~\eqref{eq:parity-mono} in the form $\sum_{T\ni r}T\le2.01\xi_rv_r$,
and $D_r\le1.01v_r$. Fix a panel after the slot thinning, and count hits outside $\mathcal N_j$ only.
For an endpoint $u$, let $\Upsilon_u$ be the number of remaining slots that hit $\mathcal N_u$, divided by $L$,
and zero inside $\mathcal N_j$. Each remaining slot is kept at the scale $\beta$ with probability $\beta/L$,
independently, so the expected number of kept slots hitting $\mathcal N_u$ is $\beta\Upsilon_u$. The endpoint is
\emph{high} at the scale $\beta$ if $\beta\Upsilon_u\ge1$ and \emph{low} otherwise.

\emph{Triple hits by one slot.} On low endpoints the single-slot costs are counted as
in~\eqref{eq:parity-edge}. A single slot $i'$ can delete all three factors of a cubic monomial
$T$ with center $j'$ and receiver $c$ only if $i'\in\mathcal N_{j'}\cap\mathcal N_c$. The deletion count lacks
$T/2$ for such an event, that is $2T$ in the fourfold accounting, and the slot $i'$ is committed
at rate $\gamma_{i'}\xi_{i'}D^{\rm a}_{i'}\le2.02\xi_{i'}v_{i'}$. Since the interaction is not ignored and $\xi_{i'}\le
Kh_{i'}v_{i'}$,
\[
  \sum_{i'\in\mathcal N_{j'}\cap\mathcal N_c}\xi_{i'}v_{i'}\le K\sum_{i'\sim j',\,i'\sim c}h_{i'}v_{i'}^2
  \le K^{-2}q^{-100}(v_{j'}^2+v_c^2),
\]
and by~\eqref{eq:parity-mono}, applied to the centers and to the receivers,
$\sum_TT(v_{j'}^2+v_c^2)\le4.02\mathcal Z$. The cost of these events is therefore at most
$2\cdot2.02\cdot4.02\,q^{-100}\mathcal Z\le100q^{-100}\mathcal Z$.

\emph{Reserved savings.} When a slot deletes exactly one factor of a monomial $T$ outside
$\mathcal N_j$, the deletion count saves $T/2$, which is $2T$ in the fourfold accounting; we reserve
$10^{-22}T$ of it. If some factors lie in $\mathcal N_j$, their direct charge $20\mathcal V_j$ covers every
incident monomial twice, so it also covers the reservation. Let $u$ be a good neighbor counted
at the factor $r$ in $E(T)$, so that $(u,r)$ is a good pair. By
Lemma~\ref{lem:parity-goodbad}, the neighbors of $u$ outside $\mathcal N_r$ have value
$D_u-\xi_{ur}\ge0.49v_u$. Among them, the centers that are not active for $u$ are $u$ itself, of
value at most $Kh_uv_u\le10^{-3}v_u$, the skipped neighbors, of value at most $3\cdot10^{-42}v_u$,
and the remote neighbors, which include the ineligible ones. Call $u$ \emph{remote-heavy} if its
remote neighbors have value at least $10^{-3}v_u$. If $u$ is not remote-heavy, the active
centers outside $\mathcal N_r$ have value at least $0.487v_u\ge0.48v_r$, since $|v_u-v_r|\le10^{-7}\max(v_u,v_r)$ on a good pair. If $u$ is a skipped close neighbor of another
factor $r'$, the centers outside $\mathcal N_{r'}$ have value at most $\xi(\mathcal N_u\triangle\mathcal N_{r'})\le10^{-4}\max(v_u,v_{r'})\le1.02\cdot10^{-4}v_u$,
so we only use centers that also lie in $\mathcal N_{r'}$, losing at most $0.001v_u$. Unless $u$ is
remote-heavy or has a bad or remote edge to another factor, the slot $u$ is thus committed from
an admissible center at rate at least $10^{-6}\xi_u\cdot0.47v_r$, and each such commitment
deletes the factor $r$ alone outside the center's neighborhood, so the reserved saving accrues
at rate at least $0.47\cdot10^{-28}\,Tv_r\xi_u\ge4\cdot10^{-29}\,Tv_r\xi_u$. After the
corrections below, which are charged separately, at least $10^{-30}Tv_r\xi_u$ remains.

\emph{Exclusions.} For an excluded $u$ we subtract the claimed $10^{-30}Tv_r\xi_u$. If $u$ has a
bad or remote edge to another factor $r'$ of $T$, sum $T$ over the monomials containing $r'$, by
at most $2.01\xi_{r'}v_{r'}$; with $v_r\le1.01v_u$ and $v_{r'}v_u\le\max(v_{r'},v_u)^2$, and at most two
choices of $r'$ for each $T$, these exclusions cost at most
$2\cdot2.01\cdot1.01\cdot10^{-30}(\mathcal D+\mathcal D_R)\le5\cdot10^{-30}(\mathcal D+\mathcal D_R)$.
If $u$ is remote-heavy, then $\xi_uv_u^3\le10^3\xi_uv_u^2\sum_{r'\text{ remote}}\xi_{r'}$, and summing over
$u$ gives $\sum_{u\text{ remote-heavy}}\xi_uv_u^3\le10^3\mathcal D_R$. Summing $T$ over the
monomials containing $r$, by at most $2.01\xi_rv_r$, and using $v_r\le1.01v_u$ and $\sum_{r\sim u}\xi_r=D_u\le1.01v_u$,
these exclusions cost at most $2.01\cdot1.01^3\cdot10^{-30}\sum_{u\text{ remote-heavy}}\xi_uv_u^3
\le3\cdot10^{-27}\mathcal D_R$.

\emph{High endpoints.} A high endpoint pays all its graph pairs and every incident monomial
directly. Its deletion costs at most $\xi_uD_u+\sum_{T\ni u}T+\xi_u\epsilon_u\le(1.01+2.01+0.01)\xi_uv_u$, at
most $13\xi_uv_u\le100\xi_uv_u$ in the fourfold accounting. If some factor of a monomial is high,
a claimed single-hit saving on its low factors is charged to the low hits of that monomial: per
other factor the expected number of hits at a low endpoint is $\beta\Upsilon_u<1$, so the same constant
applies.

\emph{Several low hits.} For two low endpoints $u,r'$, the expected number of ordered pairs of
distinct kept slots hitting $\mathcal N_u$ and $\mathcal N_{r'}$ respectively is at most $\beta^2\Upsilon_u\Upsilon_{r'}$, by the
independence of the scale coins. For monomials whose endpoints are all low, if two or more
distinct slots hit the union of their neighborhoods, we charge $10T$ per ordered pair of such
slots. This covers the deficit of the deletion count, at most $2T$ in the fourfold accounting,
and every claimed saving, including repeated hits on one endpoint. For a graph pair $(u,r')$, we
charge $4\xi_u\xi_{r'}$ per such pair of slots. Using $2\Upsilon_u\Upsilon_{r'}\le\Upsilon_u^2+\Upsilon_{r'}^2$, at most nine ordered
pairs of factors per monomial, the diagonal pairs of repeated hits on one factor included, \eqref{eq:parity-mono} and $D_u\le1.01v_u$, the expected extra
cost on low endpoints is at most
\[
  \sum_{u\text{ low}}\beta^2\Upsilon_u^2\big(30\cdot2.01\xi_uv_u+4\cdot1.01\xi_uv_u\big)
  \le10^4\sum_{u\text{ low}}\xi_uv_u\beta^2\Upsilon_u^2 .
\]

\emph{Averaging over the scales.} Let $\hat\Upsilon_u$ be the probability under the scale law that $u$ is
high, and $\eta_0$ the first high scale index, or $H_{\max}+1$ if there is none. Write $\phi'_\eta$ for
the weights before the conditioning on $\eta\le H_{\max}$, and $\bar\phi=\sum_{\eta\ge\eta_0}\phi'_\eta\le
\hat\Upsilon_u+q^{-100}$. Since $\eta=\eta_1+\eta_2$ with $\eta_2$ geometric, $\phi'_\eta\le\zeta\sum_{\eta''\ge\eta}\phi'_{\eta''}$ for every
$\eta$; at the high scales $1/\beta\le\Upsilon_u2^{-(\eta-\eta_0)}$, so
\[
  \sum_{\eta\ge\eta_0}\frac{\phi'_\eta}\beta\le\Upsilon_u\sum_{\eta'\ge0}2^{-\eta'}\zeta\bar\phi=2\zeta\Upsilon_u\bar\phi .
\]
At a low scale $\eta=\eta_0-\eta'$ with $\eta'\ge1$, $\beta\Upsilon_u<2^{1-\eta'}$, so $\beta\Upsilon_u^2<2^{1-\eta'}\Upsilon_u$, while
$\phi'_\eta\le(1-\zeta)^{-\eta'}\phi'_{\eta_0}\le(1-\zeta)^{-\eta'}\zeta\bar\phi$; hence
\[
  \sum_{\eta<\eta_0}\phi'_\eta\beta\Upsilon_u^2\le2\zeta\Upsilon_u\bar\phi\sum_{\eta'\ge1}\big(2(1-\zeta)\big)^{-\eta'}\le2.01\zeta\Upsilon_u\bar\phi .
\]
Dividing by $1-q^{-100}$ for the conditioning, the mean of $\mathbf1_{\rm high}/\beta+\mathbf1_{\rm low}
\beta\Upsilon_u^2$ is at most $5\zeta\Upsilon_u(\hat\Upsilon_u+q^{-100})$. The case $\Upsilon_u=0$ is immediate.

\emph{Paying for high scales.} Integrated over the proposals, a panel at the scale $\beta$ has
rate proportional to $1/\beta$, and the expected number of its kept slots hitting $\mathcal N_u$ is $\beta\Upsilon_u$.
Hence, per unit of the unscaled panel rate, the expected number of hits at $u$ at high scales
is $\Upsilon_u\hat\Upsilon_u$, the high corrections cost at most $100\xi_uv_u$ times the mean of
$\mathbf1_{\rm high}/\beta$, and the low corrections at most $10^4\xi_uv_u$ times the mean of
$\mathbf1_{\rm low}\beta\Upsilon_u^2$; by the previous paragraph, together at most
$10^4\cdot5\zeta \xi_uv_u\Upsilon_u(\hat\Upsilon_u+q^{-100})\le2\cdot10^5\zeta \xi_uv_u\Upsilon_u(\hat\Upsilon_u+q^{-100})$. At a
high scale, the single-hit charge $4(\xi_{iu}+H_u)\xi_u$ of a hit from a slot $i$ has been saved
in~\eqref{eq:parity-edge}. On a good edge, $\xi_{iu}+H_u\ge0.49v_i\ge0.48v_u$ by
Lemma~\ref{lem:parity-goodbad}. On a skipped close edge,
$\xi_{iu}\ge D_u-\xi(\mathcal N_u\setminus \mathcal N_i)\ge D_u-0.001v_u$, so $\xi_{iu}+H_u\ge(1-q^{-5}-0.001)v_u\ge0.4v_u$
by~\eqref{eq:parity-stat}. The reservation per high hit is at most
$10^{-22}\sum_{T\ni u}T\le3\cdot10^{-22}\xi_uv_u$. On these edges, the saved charge is therefore at
least $1.5\xi_uv_u$ per hit, and $1.5\xi_uv_u\Upsilon_u\hat\Upsilon_u\ge2\cdot10^5\zeta \xi_uv_u\Upsilon_u\hat\Upsilon_u$, so the
corrections are paid except for the remainder $2\cdot10^5\zeta q^{-100}\xi_uv_u\Upsilon_u$.

On bad or remote edges, the single-hit charge is used for the savings of
Lemma~\ref{lem:parity-goodbad} and for~\eqref{eq:parity-remote}, and the reservations use good
edges only, so the corrections there are charged in full. The rate of kept hits at $u$ through
an edge $(i,u)$ is the slot rate $\gamma_i\xi_iD^{\rm a}_i\le2.02\xi_iv_i$ of $i$, which corresponds to
$\Upsilon_u$ per unit of panel rate. Since $\hat\Upsilon_u+q^{-100}\le2$, the corrections per hit are at most $4\cdot10^5\zeta \xi_uv_u$
per unit of $\Upsilon_u$, and they therefore integrate to at most
\[
  2.02\cdot4\cdot10^5\zeta\sum_{(i,u)\text{ bad or remote}}\xi_i\xi_uv_iv_u
  \le10^8\zeta(\mathcal D+\mathcal D_R),
\]
by $v_iv_u\le\max(v_i,v_u)^2$. The remainders $2\cdot10^5\zeta q^{-100}\xi_uv_u\Upsilon_u$ integrate, by
$2\xi_i\xi_uv_iv_u\le \xi_i\xi_u(v_i^2+v_u^2)$ and $D_u\le1.01v_u$, to at most
$2.02\cdot2\cdot10^5\zeta q^{-100}\cdot2.02\mathcal Z\le10^9q^{-100}\mathcal Z$.

\emph{Conclusion.} On bad pairs the averaged expression of Lemma~\ref{lem:parity-goodbad} saves
at least $10^{-23}\xi_i\xi_u\max(v_i,v_u)^2$, which summed over ordered pairs is
$10^{-23}\mathcal D$ for the strengthened $\mathcal D$; after the exclusions
$5\cdot10^{-30}\mathcal D$ and the corrections $10^8\zeta\mathcal D$, at least
$10^{-24}\mathcal D$ remains. The reserved savings leave $10^{-30}\sum_TTE(T)$. The errors
are $100q^{-100}\mathcal Z+10^9q^{-100}\mathcal Z\le q^{-2}\mathcal Z$ and
$(5\cdot10^{-30}+3\cdot10^{-27}+10^8\zeta)\mathcal D_R\le10^{-25}\mathcal D_R$.
\end{proof}

\paragraph{Using the savings.} Write $\mathcal G_r$ for the set of good neighbors of $r$,
$D^{\rm g}_r=\xi(\mathcal G_r)$, and
\[
  J_r=v_r\sum_{u:(r,u)\text{ bad or remote}}\xi_u+v_r^2\mathbf1[D^{\rm g}_r<0.01v_r],\qquad
  \mathcal J=\sum_r\xi_rv_rJ_r .
\]
Let $I_s$ be the profit rate of singleton commitments. Then $\mathcal J\le100(\mathcal D+\mathcal
D_R+I_s)$: if $D^{\rm g}_r<0.01v_r$, the good and skipped close neighbors contribute less than
$0.02v_r^2$ to $\mathcal V_r$; if singleton commitments are not available at $r$, then $\mathcal V_r\ge0.1v_r^2$,
and $v_rv_u\le\max(v_r,v_u)^2$ on the remaining neighbors. For a remote term, the good sets of
its two ends are disjoint. Let $r$ be its larger end. If $D^{\rm g}_r\ge0.01v_r$, its contribution
to $TE(T)$ is at least $10^{41}\xi_r\xi_uv_r^2$. Otherwise, $J_r\ge v_r^2$. The remote terms at $r$
contribute $10^{43}\sum_u\xi_u$, over the remote neighbors $u$ of $r$, to
$\partial_{\xi_r}\mathcal M$, and $\partial_{\xi_r}\mathcal M\le2H_r\le2(1+q^{-5})v_r$
by~\eqref{eq:parity-stat}; hence $\sum_u\xi_r\xi_uv_r^2\le3\cdot10^{-43}\xi_rv_r^3\le
3\cdot10^{-43}\xi_rv_rJ_r$, and the remote charge from such ends is at most $10^{-42}\mathcal J$. Thus
$\mathcal D_R\le2\cdot10^{-41}(\sum_{\text{remote}}TE(T)+\mathcal J)$. On a remote edge, no profit is
received, since remote incidences are never used by panels, and its contribution
to~\eqref{eq:parity-edge}, with the bracket of a pair on which no profit is received, is at most
$100\mathcal D_R$.

For a quadratic or cubic interaction with center $j$ and slot $i$, put $\hat v=\max(v_i,v_j)$ and
$\bar E(T)=E(T)+\sum_{r\in T}J_r$.

\begin{lemma}\label{lem:parity-geom}
If the center--slot pair is not close, then $\hat v^2+\mathbf1_{\text{cubic}}v_c^2\le10^{100}\bar E(T)$.
For a cubic term with a close pair, $v_c^2\le10^5\bar E(T)$. For a close pair,
$\hat v\,\xi(\mathcal G_i\triangle\mathcal G_j)\le10^5\bar E(T)$.
\end{lemma}

\begin{proof}
We first collect four facts; $T$ has the factors $j,i$, and $c$ for a cubic term.

\emph{(F1) Comparability.} If $u\in\mathcal G_r$, then $|v_r-v_u|\le10^{-7}\max(v_r,v_u)$ and
$|H_r-H_u|\le10^{-7}\max(v_r,v_u)$. Hence, if $\mathcal G_r$ and $\mathcal G_{r'}$ have a common
element $u$, then $|v_r-v_{r'}|\le2.1\cdot10^{-7}\max(v_r,v_{r'})$ and
$|H_r-H_{r'}|\le2.1\cdot10^{-7}\max(v_r,v_{r'})$, since $\max(v_r,v_u)$ and $\max(v_{r'},v_u)$ are at most
$(1+2\cdot10^{-7})\max(v_r,v_{r'})$. The factors $r,r'$ of $T$ have positive coordinates, so
\eqref{eq:parity-stat} applies at $r$ and at $r'$ (it need not apply at $u$, which may have
$z_u=0$), and $D_r-D_{r'}=(v_r-v_{r'})-(H_r-H_{r'})$ up to an error of at most $q^{-5}(v_r+v_{r'})$.
Therefore, $|D_r-D_{r'}|\le(4.2\cdot10^{-7}+2q^{-5})\max(v_r,v_{r'})\le4.3\cdot10^{-7}\max(v_r,v_{r'})$.

\emph{(F2) Neighborhoods and good sets.} Every neighbor of $r$ other than $r$ is remote,
skipped, bad, or good. Since $\xi_r\le Kh_rv_r\le10^{-9}v_r$ for large $k$, and the skipped
neighbors have value at most $3\cdot10^{-42}v_r$,
\[
  \xi(\mathcal N_r\setminus\mathcal G_r)\le J_r/v_r+1.01\cdot10^{-9}v_r ,
\]
since $v_r$ times the value of the bad and remote neighbors is at most $J_r$.

\emph{(F3) Exclusive values.} For a factor $r$ of $T$, the value of $\mathcal G_r$ outside the
good sets of the other factors is at most $E(T)/v_r$.

\emph{(F4) Overlap with the receiver.} For a cubic term,
$\xi(\mathcal G_j\cap\mathcal G_c)\le3q^{-100}v_j$. Indeed, if the intersection is nonempty, then
$v_j$ and $v_c$ agree within the factor $1+3\cdot10^{-7}$ by (F1), and so does $v_u$ for every
$u$ in the intersection, so that $v_u\ge0.99v_j$ there. The interaction is not ignored, and
$\xi_u\le Kh_uv_u$. We first sum over the intersection only, use $v_u\ge0.99v_j$ there, and then
enlarge the sum of $h_uv_u^2$ to all common neighbors:
\[
  \xi(\mathcal G_j\cap\mathcal G_c)\le K\sum_{u\in\mathcal G_j\cap\mathcal G_c}h_uv_u
  \le\frac{K}{0.99v_j}\sum_{u\sim j,\,u\sim c}h_uv_u^2\le\frac{K\cdot K^{-3}q^{-100}(v_j^2+v_c^2)}{0.99v_j}
  \le3q^{-100}v_j .
\]

\emph{A large receiver.} Suppose that $T$ is cubic and $v_c>2\hat v$. If $D^{\rm g}_c<0.01v_c$, then
$J_c\ge v_c^2$. Otherwise, by (F1) every good neighbor of $c$ has $v>1.99\hat v$, while every good
neighbor of $i$ or $j$ has $v\le1.01\hat v$, so $\mathcal G_c$ is disjoint from $\mathcal G_i\cup\mathcal
G_j$, and $E(T)\ge v_cD^{\rm g}_c\ge0.01v_c^2$. In both cases, $v_c^2\le100\bar E(T)$, and
$\hat v^2+v_c^2\le1.25v_c^2\le125\bar E(T)$. This proves the first two assertions when $v_c>2\hat v$.

\emph{First assertion.} Let the pair $(j,i)$ be not close, $v_c\le2\hat v$ if $T$ is cubic, and
suppose that $\bar E(T)<10^{-99}\hat v^2$; we derive that the pair is close, a contradiction, so that
$\hat v^2+\mathbf1_{\rm cubic}v_c^2\le5\hat v^2\le10^{100}\bar E(T)$. The incidence is nonremote, so
$v_r\ge10^{-46}\hat v$ and $v_r^2\ge10^{-92}\hat v^2$ for $r\in\{i,j\}$. Hence, $J_r\le \bar E(T)<10^{-7}v_r^2$,
which forces $D^{\rm g}_r\ge0.01v_r$ and gives $\xi(\mathcal N_r\setminus\mathcal G_r)\le1.02\cdot10^{-7}v_r$ by
(F2), and $E(T)<10^{-7}v_r^2$ gives exclusive value at most $10^{-7}v_r$ by (F3). By (F3) and
(F4),
\[
  \xi(\mathcal G_j\setminus\mathcal G_i)\le10^{-7}v_j+3q^{-100}v_j\le1.01\cdot10^{-7}v_j ,
\]
so $\xi(\mathcal G_j\cap\mathcal G_i)\ge0.01v_j-1.01\cdot10^{-7}v_j>0$. By (F1), $v_i$ and $v_j$
agree within $2.1\cdot10^{-7}\hat v$ and $D_i,D_j$ within $4.3\cdot10^{-7}\hat v$. Since
$D^{\rm g}_r\ge D_r-\xi(\mathcal N_r\setminus\mathcal G_r)$ and $D^{\rm g}_r\le D_r$,
\[
  \xi(\mathcal G_i\setminus\mathcal G_j)=D^{\rm g}_i-D^{\rm g}_j+\xi(\mathcal G_j\setminus\mathcal G_i)
  \le D_i-D_j+1.02\cdot10^{-7}\hat v+1.01\cdot10^{-7}\hat v\le7\cdot10^{-7}\hat v .
\]
Therefore, $\xi(\mathcal N_i\triangle \mathcal N_j)\le \xi(\mathcal G_i\triangle\mathcal G_j)+\xi(\mathcal N_i\setminus\mathcal
G_i)+\xi(\mathcal N_j\setminus\mathcal G_j)\le(7+1.01+2.04)\cdot10^{-7}\hat v<10^{-4}\hat v$ and
$|v_i-v_j|\le0.01\hat v$, so the pair is close.

\emph{Close pairs.} Let $(j,i)$ be close, so that $v_i,v_j\ge0.99\hat v$, and by (F2)
\[
  \xi(\mathcal G_i\triangle\mathcal G_j)\le \xi(\mathcal N_i\triangle \mathcal N_j)+\xi(\mathcal N_i\setminus\mathcal
  G_i)+\xi(\mathcal N_j\setminus\mathcal G_j)\le0.00011\hat v+1.02(J_i+J_j)/\hat v .
\]
For the second assertion, let $T$ be cubic with $v_c\le2\hat v$, the case $v_c>2\hat v$ being done. If
$D^{\rm g}_c<0.01v_c$, then $v_c^2\le J_c\le \bar E(T)$. If $\mathcal G_c$ meets neither $\mathcal G_i$ nor
$\mathcal G_j$, then $E(T)\ge v_cD^{\rm g}_c\ge0.01v_c^2$. Otherwise, $\mathcal G_c$ meets one of them,
so by (F1) $v_c$ lies within a factor $1.02$ of $\hat v$, and the exclusive value of $c$ is at least
\[
  D^{\rm g}_c-\xi(\mathcal G_c\cap\mathcal G_j)-\xi(\mathcal G_i\setminus\mathcal G_j)
  \ge0.0098\hat v-6q^{-100}\hat v-0.00011\hat v-1.02(J_i+J_j)/\hat v .
\]
If $J_i+J_j\ge0.004\hat v^2$, then $\bar E(T)\ge0.004\hat v^2\ge0.0038v_c^2$. Otherwise, the exclusive value
of $c$ is at least $0.005\hat v$, and $E(T)\ge0.005\hat vv_c\ge0.0049v_c^2$. In every case,
$v_c^2\le10^5\bar E(T)$.

For the third assertion, suppose first that $T$ is cubic and $\mathcal G_c$ meets $\mathcal
G_i$ or $\mathcal G_j$. The previous paragraph gives $\bar E(T)\ge0.0038v_c^2$ in each case, with $v_c\ge \hat v/1.02$, so $\bar E(T)\ge0.001\hat v^2$, while $\xi(\mathcal G_i\triangle\mathcal
G_j)\le D^{\rm g}_i+D^{\rm g}_j\le2.02\hat v$ by $D^{\rm g}_r\le D_r\le1.01v_r$; hence $\hat v\xi(\mathcal G_i\triangle\mathcal
G_j)\le2.02\hat v^2\le10^5\bar E(T)$. Otherwise, every element of $\mathcal G_i\setminus\mathcal G_j$ is
exclusive for $i$ and every element of $\mathcal G_j\setminus\mathcal G_i$ is exclusive for $j$,
so by (F3)
\[
  \hat v\xi(\mathcal G_i\triangle\mathcal G_j)\le \hat v\Big(\frac{E(T)}{v_i}+\frac{E(T)}{v_j}\Big)
  \le\frac{2E(T)}{0.99}\le10^5\bar E(T) .
\]
\end{proof}

For a skipped close pair $(i,u)$ in~\eqref{eq:parity-edge}, every contributing center $j$ is
active at $i$, hence bad there or in $\mathcal G_i\setminus\mathcal G_u$. The bad part costs at
most $10^{-39}\mathcal D$ by the bound on skipped values. The other part costs at most
$40\xi_i\xi_u\hat v\,\xi(\mathcal G_i\triangle\mathcal G_u)$; by the skipping threshold and
Lemma~\ref{lem:parity-geom}, both directions together cost at most
$10^{-35}\sum_TT\bar E(T)$, the sum over interactions. A close pair that is not skipped is bad, since
on a good pair $D_i-\xi_{iu}\ge0.49v_i$; hence the sum of $T\hat v^2$ over such pairs is at most
$10^{42}\mathcal D$. Finally, $\sum_TT\sum_{r\in T}J_r\le3\mathcal J$ by the derivative bounds, and
$v_c^2\le100(E(T)+J_c)$ for linear terms.

Combining, the skipped contributions and four times~\eqref{eq:parity-expense}, apart from
grid errors, cost at most
\[
  101\mathcal D_R+10^{-34}\Big(\sum_TTE(T)+3\mathcal J+\mathcal D\Big).
\]
Indeed, Lemma~\ref{lem:parity-geom} handles the interactions that are not close and the
close active ones. For skipped close pairs, there is no source expense, since the incidence is
inactive, only the cubic receiver expense, bounded by the second assertion of
Lemma~\ref{lem:parity-geom}. To compare this with the savings, note that the remote estimate
and the bound on $\mathcal J$ give $\mathcal D_R\le2\cdot10^{-41}\sum_TTE(T)+2\cdot10^{-39}(\mathcal
D+\mathcal D_R+I_s)$, hence
\begin{equation}\label{eq:parity-remote}
  \mathcal D_R\le10^{-38}\Big(\sum_TTE(T)+\mathcal D+I_s\Big),
\end{equation}
and then $\mathcal J\le101(\mathcal D+I_s)+10^{-36}\sum_TTE(T)$. The displayed cost is therefore at
most $2\cdot10^{-34}\sum_TTE(T)+4\cdot10^{-32}(\mathcal D+I_s)$. The savings of
Lemma~\ref{lem:parity-save} are $10^{-24}\mathcal D+10^{-30}\sum_TTE(T)$, and a singleton
commitment costs at most $0.2$ times its profit, so in the fourfold accounting singleton
commitments leave a margin of $0.2I_s$. The savings and this margin exceed the cost by at
least $4\mathcal W$, where
\[
  \mathcal W=10^{-32}\Big(\sum_TTE(T)+\mathcal D\Big).
\]
Consequently, if $I_0$ is the profit rate less the marks counted so far and $F'$ is the
potential after a step of duration $\Delta$,
\begin{equation}\label{eq:parity-drift}
  \E[F'-F]\ge-\Delta\big(I_0/4+11q^{-2}\mathcal Z-\mathcal W\big),
\end{equation}
allowing a numerical error of $q^{-2}\mathcal Z$ or a negligible additive rate; the term $11q^{-2}\mathcal Z$
includes the loop correction.

\paragraph{The profit controls $\mathcal Z$.} Call a center $j$ \emph{active} for a slot $i$ if $j\ne i$
and the incidence is eligible, nonremote, and not skipped, and let $D^{\rm a}_i$ be the total
value of the active centers. The slot $i$ is committed at rate $\gamma_i\xi_iD^{\rm a}_i\ge10^{-6}
\xi_iD^{\rm a}_i$, which contributes $\gamma_i\xi_iD^{\rm a}_iv_i^2$ to $I$. We claim
\begin{equation}\label{eq:parity-Z}
  \mathcal Z\le6\cdot10^9I+300\mathcal D_R\le2\cdot10^{10}I+10^{-35}\Big(\sum_TTE(T)+\mathcal D\Big),
\end{equation}
the second inequality by~\eqref{eq:parity-remote} and $I_s\le I$. Split the copies into three
sets. If $D^{\rm a}_i\ge10^{-3}v_i$, then $\xi_iv_i^3\le10^9\gamma_i\xi_iD^{\rm a}_iv_i^2$,
which is $10^9$ times the profit rate of $i$ as a slot. If $D^{\rm a}_i<10^{-3}v_i$ and
$\mathcal V_i\le b_i/10$, the singleton rate gives profit rate $100\xi_iv_i^3$. In the remaining case,
$\mathcal V_i>v_i^2/10$. The neighbors of $i$ that are not active centers are $i$ itself, of value at
most $Kh_iv_i\le10^{-3}v_i$ for large $k$, the skipped ones, of total value at most
$3\cdot10^{-42}v_i$, the remote ones, and the ineligible ones, which have $v_u>q^{10}v_i$. The
active centers with $v_u\le50v_i$ contribute less than $50v_iD^{\rm a}_i<0.05v_i^2$ to $\mathcal V_i$, and
$i$ itself and the skipped neighbors with $v_u\le50v_i$ less than $0.002v_i^2$. Let $D^{\rm
rl}_i$ be the value of the remote neighbors with $v_u<v_i$, and $\mathcal V^{\rm hi}_i$ the contribution
to $\mathcal V_i$ of the neighbors with $v_u>50v_i$; every other neighbor is one of these. Hence, either
$v_iD^{\rm rl}_i\ge0.02v_i^2$ or $\mathcal V^{\rm hi}_i\ge0.025v_i^2$. In the first case,
$\xi_iv_i^3\le50\xi_iv_i^2D^{\rm rl}_i$, and these bounds sum to at most $50\mathcal D_R$. In the
second case, $\xi_iv_i^3\le40\xi_iv_i\mathcal V^{\rm hi}_i$, and exchanging the order of summation,
\[
  \sum_i40\xi_iv_i\sum_{u\sim i,\,v_u>50v_i}\xi_uv_u\le40\sum_u\xi_uv_u\cdot\frac{v_u}{50}\,D_u
  \le0.8(1+q^{-5})\mathcal Z ,
\]
since $D_u\le(1+q^{-5})v_u$ by~\eqref{eq:parity-stat} and $H_u\ge0$. Together
$\mathcal Z\le10^9I+50\mathcal D_R+0.81\mathcal Z$, which proves~\eqref{eq:parity-Z}. Finally
\begin{equation}\label{eq:parity-marks}
  I-I_0\le(10^{-56}+q^{-3})\mathcal Z .
\end{equation}
Indeed, grouping the cubic terms by their receiver, the quadratic terms by their slot, and the linear
terms by their receiver, \eqref{eq:parity-mono} gives $\sum T_{jic}v_c^2$, $\sum T^{(2)}_{ji}v_i^2$, and
$\sum T^{(1)}_cv_c^2$ each at most $2.01\mathcal Z$. The marks counted in $I-I_0$ are the marks of the
first three contributions in the derivation of~\eqref{eq:parity-expense}, where their rate
enters with the factor $1/4$, so
\[
  I-I_0\le4\cdot2.01\,(2\cdot10^{-168}+5\cdot10^{-151}+5\cdot10^{-59})\mathcal Z+1000\epsilon_RZ ,
\]
which is at most the right side of~\eqref{eq:parity-marks}.

\paragraph{Expiration and independent tapes.} Every class has an independent
\emph{expiration clock}. The step duration satisfies $\Delta\le q^{10}/P$. At each step, a
class $\tau$ that is still live expires with probability $\Delta4^\tau/q^{10}$, which is at most one
since $4^\tau\le v_i^2\le P$ for a copy of class $\tau$, and it expires at the latest after
$\lceil q^{15}4^{-\tau}/\Delta\rceil$ steps, that is, at its \emph{horizon}
\[
  \mathcal T_\tau=\Delta\lceil q^{15}4^{-\tau}/\Delta\rceil\in\big[q^{15}4^{-\tau},\,2q^{15}4^{-\tau}\big],
\]
where the upper bound uses $\Delta\le q^{10}/P\le q^{15}4^{-\tau}$. When a class expires, its
copies are set to zero. The expected cost of the hazard is at most $10q^{-10}\E\int \mathcal Z\,dt$,
where integrals are sums times $\Delta$, by the bound $2\sum \xi_iv_i$ on deletions. A class
survives the hazard until its horizon with probability at most
$(1-\Delta4^\tau/q^{10})^{\mathcal T_\tau/\Delta}\le\exp(-q^5)$, so the forced expirations cost at most
$2K\Psi\exp(-q^5)$ in expectation, since each value is at most $Kh_i$. Clocks act after the proposal and the update of the debt and
before the re-ascent, independently of the proposal; the hazard bound uses the values before
the step, which only decrease before the re-ascent.

Each step can be realized with a fixed independent \emph{tape}. Centers are offered at their
maximum value $\xi_j=Kv_jh_j$ up to the forced expiration of the slot class, restricted to
nonremote panels or their nonremote positions, with the prescribed scale law, and the whole
original panel is kept as provenance; the tape is thinned to the actual center rate before
the slot coins. Singletons are offered at rate $100Kb_ih_i$ before thinning. Rates are
multiplied by $\Delta$, with the remaining probability for the empty proposal, and $\Delta$ is
small enough for this. A panel without nonremote positions is suppressed. The integrated
proposal measure of the original panels of class $\tau$ of a center $j$, before any thinning, is
at most $4K\cdot Kv_jh_j2^\tau\cdot \mathcal T_\tau\,\nu_j\le8K^2q^{15}2^{-\tau}v_jh_j\,\nu_j\le K^4h_j\nu_j$, because
$v_j\le2\cdot10^{46}2^\tau$ on these panels; summing over the centers, it is at most $K^4\nu^0$, and
the integrated singleton rate is at most $100Kb_ih_i\mathcal T_\tau\le800Kq^{15}h_i\le K^4h_i$, since
$b_i<4^{\tau+1}$; the factor $1/\beta$ of the scale is sampled by an
additional rejection. Hence, the expected number of raw slot occurrences of a copy before the
slot thinning is at most $20LK^4h_i$, and after the scale thinning at most $20K^4h_i$. The expected number of
proposals, over the whole tape, from centers whose interactions with a receiver $c$ are ignored
is at most $q^{-10}K^{-5}$: the sum of $h_j$ over such centers is at most $1+16K^3q^{100}$, by
summing through the common neighbors with both bounds in~\eqref{eq:parity-pruned}, and each
costs at most $K^4h_j(q^{10}+4)/\bar B$. Profit is lost to a red event of an ignored interaction
at $c$ only if the tape offers $c$ a commitment opportunity, as a slot or as a singleton, at
some step, and offers a proposal of such a center at a different step: a step offers a single
panel, and a group is never red for one of its own slots, so both events cannot come from the
same step. The tape inputs of distinct steps are independent, and both events are events of
the tape alone, before any decision. By the tape bounds above, the expected number of
commitment opportunities of $c$ is at most $20K^4h_c+K^4h_c$, so the expected number of such
pairs of steps is at most $21K^4h_c\cdot q^{-10}K^{-5}$. Weighting by the profit $b_c$ and summing
over $c$, the expected profit lost to red events of ignored interactions is at most
$21q^{-10}K^{-1}\sum_cb_ch_c\le21q^{-10}K^{-1}\Psi\le\delta\Psi$, since $\sum_cb_ch_c\le\Psi$
after the pruning.

\begin{lemma}\label{lem:parity-round}
On usable tables, the rounding returns a feasible family whose expected rounded profit is at
least $(4-2/\kappa)\Psi$.
\end{lemma}

\begin{proof}
Feasibility is Lemma~\ref{lem:parity-feasible}. Sum~\eqref{eq:parity-drift} from the initial
ascent until all variables vanish, and add the expected costs of the expirations. Since the
final potential is zero, \eqref{eq:parity-F0} shows that the expected profit $\bar I_0=\E\int I_0\,dt$
less the marks counted there satisfies
\[
  (1-200\delta)\Psi\le\frac{\bar I_0}4+12q^{-2}\E\int \mathcal Z\,dt-\E\int\mathcal W\,dt+2K\Psi e^{-q^5},
\]
up to a negligible additive error; here $11q^{-2}+10q^{-10}\le12q^{-2}$. By~\eqref{eq:parity-Z}
and~\eqref{eq:parity-marks},
$\mathcal Z\le2\cdot10^{10}I_0+2\cdot10^{10}(10^{-56}+q^{-3})\mathcal Z+10^{-35}(\sum_TTE(T)+\mathcal D)$, hence
$\mathcal Z\le2.1\cdot10^{10}I_0+1.1\cdot10^{-35}(\sum_TTE(T)+\mathcal D)$ and
$12q^{-2}\mathcal Z\le10^{12}q^{-2}I_0+\mathcal W$. Therefore
$(1-200\delta)\Psi\le(1/4+10^{12}q^{-2})\bar I_0+2K\Psi e^{-q^5}$ up to negligible error, and
$\bar I_0\ge(4-10^3\delta)\Psi$. The ignored interactions and the unpredicted loss, each at most
$\delta\Psi$, leave more than $(4-2/\kappa)\Psi$, since $\delta=1/q\le10^{-1000}/\kappa$.
\end{proof}

\subsection{Rank experiments and labels}\label{sec:parity-experiments}

The tables are justified by experiments on the hidden family $W$, of $m$ items and profit
$k\Psi$ (Section~\ref{sec:parity-setup}). These experiments are used only in the analysis. We
order $W$ by the physical order of the items.

\paragraph{Individual losses.} Fix a long finite increasing sequence of densities, each the
reciprocal of an integer and below one, with large ratios between consecutive terms, and let
$\rho$ be uniform among all terms but the last. Let $\mathcal R$ contain each member of $W$
independently with probability $\rho$. For $f\in W$ and a list $X$, put
\[
  C_f(X)=d_{\mathcal R_{<f}+X}(f).
\]
These are nondecreasing integer functions of $X$ that vanish at the empty list.

\begin{lemma}\label{lem:parity-own}
For every density and every fixed list $X$,
\begin{equation}\label{eq:parity-own}
  \E\sum_{f\in W}C_f(X)=\rho^{-1}\E\,d_X(\mathcal R)\le\mathrm{rk}(X).
\end{equation}
\end{lemma}

\begin{proof}
By the chain formula of Fact~\ref{fact:parity-loss}, $d_X(\mathcal R)=\sum_{f\in\mathcal R}C_f(X)$, and the
membership of $f$ in $\mathcal R$ is independent of $C_f(X)$, which depends only on the earlier
members; this gives the identity. Since the loss is nondecreasing in the base,
$C_f(X)\le d_{W_{<f}+X}(f)$, and these sum to $d_X(W)=\mathrm{rk}(X)+\mathrm{rk}(W)-\mathrm{rk}(W+X)\le\mathrm{rk}(X)$, as $W$ is
feasible.
\end{proof}

A \emph{finite experiment} is a random list $\mathcal X$, independent of $\rho$ and $\mathcal R$, with
$\E k|\mathcal X|=O(m)$, together with finitely many specified sublists.

\begin{lemma}\label{lem:parity-tests}
Fix finitely many finite experiments. Suppose that $\E d(\mathcal X)/m$ can be made arbitrarily small
after the densities are fixed. Then, in expectation, summed over $f\in W$ and divided by $m$,
the following quantities can be made arbitrarily small, uniformly over the experiments and
their specified sublists $X,Y$:
\begin{enumerate}[label=(\alph*)]
\item the absolute deviation of $C_f(X)$ from its conditional mean over $\mathcal R$;
\item the positive part of $C_f(X)+C_f(Y)-C_f(X\cup Y)-C_f(X\cap Y)$.
\end{enumerate}
\end{lemma}

\begin{proof}
For consecutive densities $\rho<\rho'$, adjoin to $\mathcal R$ an independent sample of $W$ of density
$\hat\rho=(\rho'-\rho)/(1-\rho)$, which gives density $\rho'$, and let $C^+_f(X)\ge0$ be the resulting increase
of $C_f(X)$. Over the densities, these expectations telescope, and their total is at most
$\E\,\mathrm{rk}(X)=O(m)$ by Lemma~\ref{lem:parity-own}; with many densities, $\E\sum_fC^+_f(X)$ is small at
a uniform density.

(a) Resample every coin of $\mathcal R$ independently with probability one half. The union of the
two samples has density at most $\rho'$, so by monotonicity in the base the expected summed
absolute change of $C_f(X)$ is at most $2\E\sum_fC^+_f(X)$. For every positive integer threshold,
the indicator that $C_f(X)$ reaches it is a function of independent bits; in the orthonormal
basis of products of standardized bits, a part of degree $\iota$ has correlation $2^{-\iota}$ under the
resampling, so the expected squared change of the indicator is at least its variance, while
for an independent copy of $\mathcal R$ the expected absolute change of an indicator is twice its
variance. Summing over thresholds and applying Jensen's inequality, the expected absolute
deviation is at most $4\E\sum_fC^+_f(X)$.

(b) Let $\mathcal Q\subseteq W$ be determined before the adjoined sample $\mathcal R'$, let $\mathcal Q'=\mathcal R'\cap\mathcal Q$ and
$A=\mathcal R\cup\mathcal Q'$. By the chain formula in physical order,
\[
  \Big|d_X(A)-\sum_{f\in\mathcal Q'}C_f(X)\Big|\le\sum_{f\in\mathcal R'}C^+_f(X)+\sum_{f\in\mathcal R}\big(C_f(X)+C^+_f(X)\big),
\]
and since each coin is independent of the corresponding term, the right side has expectation
at most $\hat\rho\E\sum_fC^+_f(X)+2\rho\E\,\mathrm{rk}(X)$. Since $A$ is feasible,
$d_X(A)=d_A(X)-d(X)$ by Fact~\ref{fact:parity-loss}; the first term is supermodular in $X$ and
$d(X)\le d(\mathcal X)$, so $d_X(A)$ violates supermodularity by at most $2d(\mathcal X)$. Let $\mathcal Q$ be the set of
members with a positive violation for $C_f$. The expected sum of the violations over $\mathcal Q'$ is
$\hat\rho$ times their expected sum over $\mathcal Q$. Applying the comparison to $X$, $Y$, $X\cup Y$, and
$X\cap Y$ and dividing by $\hat\rho$, the expected total violation is at most
$2\E d(\mathcal X)/\hat\rho+4\E\sum_fC^+_f+(\rho/\hat\rho)\,O(m)$. It is small if $\rho/\hat\rho$ is small, the number of
densities is large, and then $\E d(\mathcal X)/m$ is small.
\end{proof}

The number of such tests is bounded independently of the input, and all unions of a fixed
number of random cells of an experiment can be tested. In the algorithm, each \emph{finite
test} is an affine inequality on the tables whose validity at the witness rests on
Lemma~\ref{lem:parity-tests}; violations of the conclusions are charged as errors.

\paragraph{Small loss on the first trial.} The first table is a trial
$0\le x_g\le1$ with $\sum_gx_g=m$ and $\sum_gb_gx_g=k\Psi$; we freeze $\lambda=x/k$. For every
fixed constant $D_{\rm s}$, we can require
\begin{equation}\label{eq:parity-small}
  \E\,d(\mathrm{Pois}(D_{\rm s}\lambda))=o_k(m).
\end{equation}
Indeed, for $A\sim\mathrm{Pois}(D_{\rm s}\lambda)$ the algorithm tests the affine inequality
$\E\sum_g(x_g/k)d_A(g)\le\E\,\mathrm{rk}(A)/k+m/k$ in $x$, with the law of $A$ frozen. At the witness
$x^*=\mathbf1_W$, it holds without the slack, since $\sum_{g\in W}d_A(g)\le d_A(W)\le\mathrm{rk}(A)$ by
supermodularity. At a passing trial, greedy increments and the insertion identity bound the
left side of~\eqref{eq:parity-small} by $D_{\rm s}(D_{\rm s}+1)m/k$. Smaller intensities follow by
thinning. Tests of this kind are implemented with margins, as described in
Section~\ref{sec:parity-impl}.

\paragraph{Training.} In this paragraph and the next two, $\bar\lambda$ is any finite measure
on \emph{atoms}, which are lists of bounded length, with $k\int|Q|\,d\bar\lambda(Q)\le m$, and
$\delta_{\rm tr}\in(0,1/2)$ is a fixed tolerance. Atoms are sampled whole. We assume the small-loss
property~\eqref{eq:parity-small} for every required fixed intensity, including the mixed
experiments below. Let $N_{\rm tr}$ and $D_{\rm tr}$ be training parameters independent of the input, draw $n_{\rm tr}$
uniformly from $\{N_{\rm tr},\dots,2N_{\rm tr}-1\}$, then $\iota$ uniformly from
$\{0,\dots,n_{\rm tr}-1\}$, and let $\mathcal U\sim\mathrm{Pois}(\iota D_{\rm tr}\bar\lambda)$, the \emph{training list}.
Put
\[
  \hat C_f(X)=C_f(\mathcal U+X)-C_f(\mathcal U).
\]
For $X\sim\mathrm{Pois}(D_{\rm tr}\bar\lambda)$, split $X$ into $n_{\rm bin}$ independent \emph{bins} $X_1,\dots,X_{n_{\rm bin}}$
of intensity $(D_{\rm tr}/n_{\rm bin})\bar\lambda$.

\begin{lemma}\label{lem:parity-training}
Up to errors that can be made arbitrarily small for fixed $N_{\rm tr},n_{\rm bin}$ through finite tests,
\begin{equation}\label{eq:parity-training}
  \E\sum_f\Big(C_f(X)-\sum_{X'}\hat C_f(X')\Big)_+\le\frac{4D_{\rm tr}}{N_{\rm tr}}m,\qquad
  \E\sum_f\hat C_f(X_1)\le\frac{4D_{\rm tr}}{n_{\rm bin}}m ,
\end{equation}
where $X'$ ranges over the bins.
\end{lemma}

\begin{proof}
For a training length $\iota$, let $\mathcal B_\iota$ be the expected sum over members and bins of the
separate gains $\hat C_f(X')$. By approximate supermodularity, $\mathcal B_\iota$ is at most the expected
whole gain $C_f(\mathcal U+X)-C_f(\mathcal U)$, summed over $f$, plus a small error; by
telescoping and~\eqref{eq:parity-own}, $\sum_{\iota<2N_{\rm tr}}\mathcal B_\iota\le2N_{\rm tr}D_{\rm tr}m+o(m)$, which
gives the second bound. The whole gain dominates $C_f(X)$ up to tested errors. Each
successive bin gain in the whole gain is at most its gain over the base consisting of
$\mathcal U$, all other bins, and a fresh bin, up to a positive violation; this base is a
training list of length $\iota+1$, so these gains have expected sum $\mathcal B_{\iota+1}$. Since successive
gains also dominate separate gains up to tested errors, the expected sum of the positive
differences is at most $\mathcal B_{\iota+1}-\mathcal B_\iota+o(m)$. Averaging over $\iota$ and then over $n_{\rm tr}$, with
$\E\mathcal B_{n_{\rm tr}}\le2D_{\rm tr}m+o(m)$, proves the first bound. All tests use sublists of bounded intensity,
independent of the densities.
\end{proof}

\paragraph{Labels.} Fix $\rho$, $\mathcal U$, and a member $f$. Let $Y\sim\mathrm{Pois}(D_{\rm n}\bar\lambda)$
with $D_{\rm n}=D_{\rm tr}/N_{\rm noise}$ small, called the \emph{noise}. The member is \emph{omitted} if
$\Pr_{\mathcal R,Y}[\hat C_f(Y)>0]>\delta_{\rm tr}$; by~\eqref{eq:parity-training} this costs an arbitrarily small
expected fraction of $m$. An atom $g$ is a \emph{label} of $f$ if
$\Pr_{\mathcal R,Y}[\hat C_f(Y+g)>0]\ge1-\delta_{\rm tr}$.

\begin{lemma}\label{lem:parity-thinning}
For every $\epsilon_{\rm z}>0$ and every sufficiently small $D_{\rm b}>0$, a bin $Z\sim\mathrm{Pois}(D_{\rm b}\bar\lambda)$
with $\hat C_f(Z)>0$ contains a label of $f$, except with probability at most $\epsilon_{\rm z}D_{\rm b}$ plus errors
whose aggregate over $f$ can be made arbitrarily small.
\end{lemma}

\begin{proof}
Put $\mathcal P(Y)=\Pr_{\mathcal R}[\hat C_f(Y)>0]$, with mean $\bar{\mathcal P}\le\delta_{\rm tr}$, and expose $Z$ by thinning $Y$ with
probability $\rho_{\rm th}=D_{\rm b}/D_{\rm n}$. We show that, except with probability $\epsilon_{\rm z}D_{\rm b}$, if $Z$ contains no
label then $\E[\mathcal P(Y)\mid Z]\le1-\delta_{\rm tr}/2$. Approximate $Y$ by independent Bernoulli trials
$Y_\iota$ for each atom, with probabilities $\tilde\rho_\iota$ summing over the trials of an atom to its
intensity and $\max_\iota\tilde\rho_\iota\to0$, and write $\bar{\mathcal P}'$ for the approximating mean and
$\mathcal P^+_\iota=\E[\mathcal P\mid Y_\iota=1]-\bar{\mathcal P}'\ge0$. In the orthonormal basis of products of standardized bits,
conditioning on the thinned bits $Z_\iota$ multiplies each factor by
$\sqrt{\rho_{\rm th}(1-\tilde\rho_\iota)/(1-\rho_{\rm th}\tilde\rho_\iota)}$ in the basis of the thinned bits. Therefore
\[
  \E[\mathcal P\mid(Z_\iota)]=\bar{\mathcal P}'+\sum_\iota\mathcal P^+_\iota\frac{Z_\iota-\rho_{\rm th}\tilde\rho_\iota}{1-\rho_{\rm th}\tilde\rho_\iota}+\epsilon_{\rm rem},\qquad
  \E\epsilon_{\rm rem}^2\le\rho_{\rm th}^2,\qquad\sum_\iota\tilde\rho_\iota(\mathcal P^+_\iota)^2\le\frac14 .
\]
For the last bound, the coefficient of the standardized bit of the trial $\iota$ is
$\sqrt{\tilde\rho_\iota/(1-\tilde\rho_\iota)}\,\mathcal P^+_\iota$, and the squares of these coefficients sum to at most the variance of
$\mathcal P$, which is at most $1/4$. Let $\epsilon_{\rm cut}>0$ be a small cutoff. The part
of the sum with $\mathcal P^+_\iota\le\epsilon_{\rm cut}$ is centered and has fourth moment at most
$32\rho_{\rm th}\epsilon_{\rm cut}^2+48\rho_{\rm th}^2$ for $\rho_{\rm th}<1/2$, by expanding the independent terms. For
the terms with $\mathcal P^+_\iota>\epsilon_{\rm cut}$, the probability of two or more exposed trials is at most
$\rho_{\rm th}^2/\epsilon_{\rm cut}^4$; with at most one, the mean plus the large terms is at most $\bar{\mathcal P}'$ or the
conditional mean forced by that trial, which converges to the Poisson forced mean
$\Pr[\hat C_f(Y+g)>0]<1-\delta_{\rm tr}$ of an atom $g$ that is not a label as the number of trials grows,
uniformly on the finite set of atoms (see the next paragraph). Taking $\epsilon_{\rm cut}$ small and then $D_{\rm b}$ small, Markov's inequality with errors below
$\delta_{\rm tr}/8$ for each sum gives the claim for the Bernoulli lists.

To pass to Poisson lists, let $N_{\rm Ber}$ be the number of trials per atom, each of probability $D_{\rm n}\bar\lambda_g/N_{\rm Ber}$
for an atom $g$ of intensity $D_{\rm n}\bar\lambda_g$ in $Y$, where $\bar\lambda_g=\bar\lambda(\{g\})$. Since $\mathcal P$ depends on $Y$ only through the vector of
atom counts, the Bernoulli model gives counts $\mathrm{Bin}(N_{\rm Ber},D_{\rm n}\bar\lambda_g/N_{\rm Ber})$, independent over the
finitely many atoms, whose joint law is within total variation $\sum_g(D_{\rm n}\bar\lambda_g)^2/N_{\rm Ber}$ of the Poisson
counts; thinning is a Markov kernel on count vectors, so the joint law of the counts of $Y$ and
$Z$ is within the same distance. For every count vector of $Z$ with positive Poisson
probability, the Bernoulli conditional mean of $\mathcal P(Y)$ given that $Z$ has these counts is a ratio of joint
probabilities and therefore converges to the Poisson one; the same holds for the forced means
$\E[\mathcal P\mid Y_\iota=1]$, which equal $\E\mathcal P(Y^{(\iota)}+g)$ for a list $Y^{(\iota)}$ whose counts converge in
total variation to those of $Y$. Count vectors with some count above $c_{\rm cnt}$ have probability at
most $\sum_g(D_{\rm n}\bar\lambda_g)^{c_{\rm cnt}}/c_{\rm cnt}!$ in both models. Applying the Bernoulli statement with the threshold
$1-\delta_{\rm tr}/2$ replaced by $1-\delta_{\rm tr}/2+\epsilon_{\rm thr}$ for a small $\epsilon_{\rm thr}>0$, and letting $N_{\rm Ber}\to\infty$ on
the finitely many vectors with counts at most $c_{\rm cnt}$, the Poisson statement follows with an
additional error that tends to zero as $c_{\rm cnt}\to\infty$ and $\epsilon_{\rm thr}\to0$; the forced means of atoms
that are not labels are below $1-\delta_{\rm tr}$ and stay below $1-\delta_{\rm tr}/2-2\epsilon_{\rm thr}$ in the limit.

Since $\hat C_f$ is nondecreasing, $\mathcal P(Z)\le\E[\mathcal P(Y)\mid Z]$. The deviation tests on
$\mathcal U+Z$ and $\mathcal U$, comparing two independent draws of $\mathcal R$ and using
integrality, make the average of $\mathcal P(Z)(1-\mathcal P(Z))$ arbitrarily small, and $\mathcal P(Z)\le
2\mathcal P(Z)(1-\mathcal P(Z))/\delta_{\rm tr}$ when $\mathcal P(Z)\le1-\delta_{\rm tr}/2$. This proves the claim in expectation over the
training and the densities.
\end{proof}

Choosing $N_{\rm tr}$ large, then $N_{\rm noise}$ large, then $\epsilon_{\rm z}$ small and $n_{\rm bin}$ large, a union bound
over the bins and Lemma~\ref{lem:parity-training} give, for any fixed $D_{\rm tr},\epsilon_{\rm lab}>0$,
\begin{equation}\label{eq:parity-singleton}
  \E\sum_f\Pr\big[C_f(X)>0\text{ and }X\text{ has no label of }f\bigm|\rho,\mathcal U\big]\le\epsilon_{\rm lab}m,
  \qquad X\sim\mathrm{Pois}(D_{\rm tr}\bar\lambda),
\end{equation}
where an omitted member counts as a failure. The conditioning on $\rho$ and $\mathcal U$ leaves
$\mathcal R$ fresh.

\subsection{Witnesses and certificates}\label{sec:parity-cert}

The first table witness is $x^*=\mathbf1_W$. A trial, once frozen, need not agree with the
witness. The constructions below concern a chain of at most $U^{1000}$ successive panel
trials; the witness of each table is fixed given the earlier trials, and the sampling laws
used in tests are frozen at the trials and are never replaced by witness values.

\paragraph{The witness point.} Fix the trials of all ancestor tables. The witness of the
current table is then defined as follows: its laws, eligibility, graph, and pruning are those
determined by the ancestor \emph{trials}, while its masses are those of the ancestor
\emph{witnesses}; for instance, the types are drawn from the type witness, so that the type
totals are the witness values $y^*_a$ rather than the trial values $y_a$. We call the point at
which every ancestor table equals its witness and the current table equals this witness the
\emph{witness point}. It does not depend on the trial of the current table, and all trials of
the current table share it. Lemma~\ref{lem:parity-search} evaluates rows at the witness point.

\paragraph{Tests that involve ancestors.} Several tests involve both the current table and
ancestor tables; for instance, the label dominance and the auxiliary budget of
Section~\ref{sec:parity-learn} refer to the joint label masses of the parent outer trial.
Every test is an affine inequality jointly in the current table and its ancestors, with
coefficients that depend on frozen sampling laws and on choices made at the current trial,
such as the minimizing terms in the answer bound; each such choice yields an inequality that
holds at the witness point. What we prove for each test is that it holds at the witness
point. A failed test therefore enters the search over the current table as a \emph{joint} row,
on the current table and its ancestors, that is valid at the witness point; it is not by
itself a cut on the ancestors. Only when the search over the current table is exhausted does
Lemma~\ref{lem:parity-search}, which averages the failed rows with each trial's own values
substituted, return a row on the ancestors alone, valid at their witnesses. In particular, a
parent trial that predicts more labels than the witness accumulates may make the label
dominance fail at every trial of the current table; the resulting exhausted search returns a
valid cut on the ancestors, and no further argument is needed. Trials that pass satisfy every
test at their own values, and the bounds on the number of refinements in
Section~\ref{sec:parity-learn} use only these values.

\paragraph{Panel witnesses and mixed tests.} A \emph{type witness} assigns to every $f\in W$
a random type, given the density $\rho$ and the earlier training data, independently of fresh
predecessor coins. The predictions encode conditional probabilities of the accumulated
physical labels defined below; initially there is one type per item and no label. At a panel
trial, draw the types and the times given these data. For every center, time, and class,
partition the eligible members of $\mathcal R$ into \emph{chunks} of size $\lfloor\rho k\rfloor$, padded
with dummies, choose $L$ positions uniformly without replacement in every chunk, drop the
dummies and the empty draws, and give the panel the weight $\lfloor\rho k\rfloor/(\rho k)$; this is
possible for large $k$. Taking expectations yields measures with the properties required in
Section~\ref{sec:parity-tables}: each eligible position has weight $L/k$ given its type and
time, and the padding costs at most one per class and time. The eligibility sets, including
the pruning, are those frozen at the trial. For the joint law at a distinguished member,
use common predecessor coins, force the inclusion of the member, and sample the conditional
panels at the names independently, by including the member in its chunk and sampling $L-1$
other positions. Since the inclusion weight is constant, this gives the prescribed marginals
and does not bias the other predecessor coins. The entire joint law is multiplied by $h_i$
as a table variable, which makes all constraints affine; for instance the marginal of a name
and a panel at one position equals the name probability times the panel mass divided by $L$.
Copies that did not survive the pruning get a trivial row. At the witness, all $R$ lists of a
row are contained in $\mathcal R_{<f}$.

For every frozen list $A$, the tables must satisfy the \emph{mixed bound}
\[
  \int d_A(Q)\,d\nu(Q)\le20L\,\mathrm{rk}(A)/k .
\]
At the witness, this holds because every member has occurrence at most $20L/k$, given the
types and times, and the greedy increments of a panel $Q\subseteq W$ are at most those of
$W$ in physical order, whose sum is $d_A(W)\le\mathrm{rk}(A)$. The algorithm tests the mixed bound in
expectation, with $A$ a Poisson list of intensity $\lfloor k^{1/4}\rfloor$ times the sum of all
panel measures so far and the initial singleton measure $\lambda$; the inequalities for all
these measures are added into one, with slack $m/k$, affine also in the ancestor tables.
Insertion as in~\eqref{eq:parity-small} gives expected loss $o_k(m)$ on this \emph{mixed
experiment}, since its expected length is $O_\eps(k^{1/4}m/k)$. Hence, every fixed experiment
with finitely many independent lists of these measures, including any fixed intensities of
submask species, has the small loss required by Lemma~\ref{lem:parity-tests}: a restriction of
an atom to a submask is dominated by the full atom, and independent copies for the at most
$2^L$ masks suffice. Earlier tests need not know later measures.

\paragraph{Triggers.} Apply the training paragraph of Section~\ref{sec:parity-experiments} to
the atoms consisting of the physical singletons, with measure $\lambda$, and every nonempty
subset of every panel of $\nu$, including the full panel, each with the measure of the
original panel; provenance is retained. Let $\sigma$ be the sum of these measures before
normalization. The test intensity on $\sigma$ is $U^{20}$, the training tolerance is
$\delta_{\rm tr}=\delta/100$, and the measure $\bar\lambda$ of
Section~\ref{sec:parity-experiments} is $\sigma$, normalized so that
$k\int|Q|\,d\bar\lambda(Q)\le m$. Write $\mathcal U$ for the training list, $Y$ for its noise of
intensity $D_{\rm n}\sigma$ in unnormalized units, and $\hat C_f(X)=C_f(\mathcal U+X)-C_f(\mathcal U)$. A mask $S$
\emph{triggers} if $\Pr[\hat C_f(Y+S)>0]\ge1-\delta/100$ over the noise and fresh predecessors. Only
rows with $\Pr[\hat C_f(2Y)>0]\le\delta/100$ are used, where $2Y$ has twice the intensity; the extra
omission costs arbitrarily little by~\eqref{eq:parity-training}, for small noise. Every
physical item $g$ with $b_g\ge b_f/q^4$ and $\Pr[\hat C_f(2Y+g)>0]\ge1-\delta$ is added to the
\emph{accumulated labels} of $f$; omitted rows need no new labels. Thus, each label, at its own
stage, satisfies
\begin{equation}\label{eq:parity-real}
  \Pr\big[C_f(\mathcal U+2Y+g)-C_f(\mathcal U+2Y)\ge1\big]\ge1-2\delta .
\end{equation}
Earlier labels persist. The data that determine labels are the densities and the training
lists, not the fresh noise or the predecessor coins.

\paragraph{Two greedy lists.} For every receiver time $t_f$ in the support and every panel of
time at most $t_f$, we construct numbers $\mu_s\in[0,1]$ on its slots such that, except on
\emph{exceptional} panels, every triggering subset $S$ that contains no accumulated label
satisfies
\begin{equation}\label{eq:parity-two}
  \sum_{s\in S}\mu_s\ge0.9,\qquad\sum_{s\in S\setminus\{s'\}}\mu_s\ge\delta/2\quad(s'\in S).
\end{equation}
Prices are zero on panels whose full set does not trigger.

Fix the time, and let $\nu'$ be the restriction of $\nu$ to the panels of time at most
$t_f$. Take a bin $Z\sim\mathrm{Pois}(D_{\rm b}\nu')$ with $0<D_{\rm b}\le D_{\rm n}$ very small. For a forced panel
$Q$, consider, on its unlabelled slot indices, the function
\[
  \psi(S)=C_f\big(\mathcal U+Y+(Z+Q)[S]\big)-C_f(\mathcal U+Y),
\]
where $[S]$ keeps the positions with indices in $S$ in every panel, absent positions being
empty; the indexing is by the physical order throughout. If this nondecreasing integer
function is supermodular, form the set of indices with positive greedy increments, and
repeat in an order that puts this set first. Let $\mu_s$ be the probability that $s$ lies in
the union of the two sets, the union being empty when supermodularity fails. Each of the two
sets meets every subset $S$ with $\psi(S)>0$, since by supermodularity the greedy increments
on $S$ sum to at least $\psi(S)$: the increment of $s\in S$ over its whole prefix is at least
its increment over the members of $S$ in that prefix, and the latter increments sum to
$\psi(S)$. Suppose that the first set meets such an $S$ only in $s'$ and that $\psi(\{s'\})=0$.
In the second order, $s'$ precedes every member of $S\setminus\{s'\}$, so the same comparison shows
that the greedy increments of the members of $S\setminus\{s'\}$ sum to at least
$\psi(S)-\psi(\{s'\})=\psi(S)>0$, and the second set meets $S\setminus\{s'\}$.

A triggering subset has $\psi(S)>0$ with probability at least $1-2\delta/100$, by monotonicity
and the omission test. For an unlabelled $s'$, the singleton has $\psi(\{s'\})>0$ with
probability at most $1-\delta$, since $Y+Z$ is dominated by the doubled noise. This
proves~\eqref{eq:parity-two} unless supermodularity fails with probability above $\delta/10$;
such panels are exceptional. Their expected $\nu'$ mass, summed over $f$, is arbitrarily
small in units of $m$: test supermodularity on all unions of slot indices in an unforced bin,
including the common base. By insertion, the integrated failure is at most $1/D_{\rm b}$ times the
expectation of the failure indicator times the number of fully triggering panels in the bin.
This number has a uniformly bounded second moment, since the $\nu'$ mass of triggering panels
is at most $1/D_{\rm n}$ on every row that is not omitted, by the first-degree bound of
Lemma~\ref{lem:parity-thinning} applied to $Y$: the forced means of triggering atoms exceed the
mean by at least $1/2$, and the bound $\sum_\iota\tilde\rho_\iota(\mathcal P^+_\iota)^2\le1/4$ passes to the Poisson limit. Cauchy--Schwarz and the finite tests conclude. The same first-degree argument for
the doubled noise bounds the $\lambda$ mass of the new labels of a member by a constant
depending on the training parameters.

\paragraph{Gains over a common base.} The capacity and price-budget comparisons below add
gains of $C_f$ that are measured over different bases. We make this precise once. Consider a
finite experiment consisting of a list $A$ and independent bins $Z_1,\dots,Z_{N_{\rm b}}$, all of whose
lists are panels or physical singletons. A \emph{cell} of a bin $Z_\iota$ is the sublist of its
positions with a given slot index $s\in\{1,\dots,L\}$ in its original panels, or the sublist
of its dummy singleton panels; a bin of physical singletons is a single cell. For $S$ a set of cells, we write $Z_\iota[S]$. The \emph{specified
sublists} are the lists $A'+\sum_{\iota\in\mathcal Y}Z_\iota[S_\iota]$, where $A'$ is $A$ or one of the
finitely many stage bases contained in $A$ as sublists, $\mathcal Y\subseteq\{1,\dots,N_{\rm b}\}$, and
each $S_\iota$ is a set of cells; for fixed $N_{\rm b}$ and $L$ there are finitely many of them, and
they do not depend on $\rho$, on $\mathcal R$, or on the labels. For specified sublists $X,X'$, let
\[
  \mathrm{viol}_f(X,X')=\big(C_f(X)+C_f(X')-C_f(X\cup X')-C_f(X\cap X')\big)_+ .
\]
The experiment has $\E k|\mathcal X|=O(m)$, with a constant depending only on $N_{\rm b}$, the bin intensities, and the
training parameters, and $\E d(\mathcal X)=o(m)$ by the mixed experiments. By
Lemma~\ref{lem:parity-tests}(b), applied to all pairs of specified sublists, whose number
$N_{\rm sp}$ depends only on $N_{\rm b}$, $L$, and the number of stages, the tolerances can be chosen,
after $N_{\rm b}$, such that $\E\sum_f\mathrm{viol}_f(X,X')\le\epsilon_{\rm viol}m/N_{\rm sp}$ for every pair.
Then any rule that selects pairs, depending on the labels or on the outcomes, selects a set of
pairs whose violations have expected sum at most $\epsilon_{\rm viol}m$, since it is at most the sum over
all pairs. This is what we mean by \emph{up to tested violations}. Three consequences follow,
each with an additive violation of a specified pair; $C_f$ is nondecreasing in its argument.

\begin{enumerate}[label=(\roman*)]
\item \emph{Change of base.} If $A_0$ is a stage base contained in $A$ and $X$ is a union of
cells of a bin, then, since $(A_0+X)\cup A=A+X$ and $(A_0+X)\cap A=A_0$,
\[
  C_f(A_0+X)-C_f(A_0)\le C_f(A+X)-C_f(A)+\mathrm{viol}_f(A_0+X,A).
\]
\item \emph{Adding cells of one bin.} If $X_1,\dots,X_{N_{\rm c}}$ are disjoint unions of cells of a bin,
then, by induction on $N_{\rm c}$,
\[
  \sum_{\iota=1}^{N_{\rm c}}\big(C_f(A+X_\iota)-C_f(A)\big)\le C_f(A+X_1+\dots+X_{N_{\rm c}})-C_f(A)
  +\sum_{\iota=2}^{N_{\rm c}}\mathrm{viol}_f(A+X_1+\dots+X_{\iota-1},A+X_\iota).
\]
\item \emph{Adding bins.} Let $B_\iota=A+Z_1+\dots+Z_{\iota-1}$, and let $X^{(\iota)}$ be a union of cells
of $Z_\iota$. Since $C_f(B_\iota+X^{(\iota)})\le C_f(B_\iota+Z_\iota)=C_f(B_{\iota+1})$,
\[
  \sum_{\iota=1}^{N_{\rm b}}\big(C_f(A+X^{(\iota)})-C_f(A)\big)\le C_f(B_{N_{\rm b}+1})-C_f(A)
  +\sum_{\iota=1}^{N_{\rm b}}\mathrm{viol}_f(A+X^{(\iota)},B_\iota).
\]
\end{enumerate}
In every application, at most $2L+3$ pairs are selected per bin, and a bin without
credited occurrences contributes no violation, since its union of credited cells is empty.

\paragraph{Common capacity.} Only an aggregate bound on the labels is required. A \emph{profit
level} is the set of items with a given rounded profit $b_g$; since $v_g\in[1,\sqrt P]$ is a
multiple of $q^{-4}$, there are at most $q^4\sqrt P$ profit levels. Use fresh singleton lists
restricted in turn to each profit level, with intensity $D_{\rm c}\lambda$ there for
a large constant $D_{\rm c}$, divided into many independent bins, and use as the common base $A$ the
concatenation of the training lists and doubled noises of all stages, with fresh noises. Each
bin containing a label whose increment succeeds in~\eqref{eq:parity-real} gives at least one
unit of loss over this base, up to tested violations. Indeed, let the label $g$ occur in the
cell $X$ of the bin, and let $A_0$ be the training list and doubled noise of the label's stage,
a sublist of $A$ with the law used in~\eqref{eq:parity-real}. By monotonicity of $C_f$,
$C_f(A_0+X)-C_f(A_0)\ge C_f(A_0+g)-C_f(A_0)\ge1$ on success, and by~(i) the gain of $X$ over $A$
is at least this, up to a violation. A bin with two or more occurrences of labels is a collision,
charged below, and~(iii) adds the gains of the other bins to at most $C_f(A+\text{bins})-C_f(A)$. Collisions of
labels cost at most the number of colliding pairs per member, which is negligible by the
bound on the label mass and the large number of bins. Writing $n_g$ for the number of members
with accumulated label $g$, Lemma~\ref{lem:parity-own} gives for each profit level $\mathcal C$
\[
  (1-2\delta)D_{\rm c}\sum_{g\in\mathcal C}\lambda_g\E n_g\le D_{\rm c}k\lambda(\mathcal C)+\E k|A|+o(m).
\]
Multiply the inequality for a level $\mathcal C$ by $b_{\mathcal C}/((1-2\delta)kD_{\rm c})$, where
$b_{\mathcal C}$ is its common profit, and sum over the levels. Since
$\sum_gb_g\lambda_g=\sum_gb_gx_g/k=\Psi$, this gives
\[
  \sum_gb_g\lambda_g\E n_g/k\le\frac{\Psi}{1-2\delta}+\frac{q^4\sqrt P\,P}{(1-2\delta)k}
  \Big(\frac{\E k|A|}{D_{\rm c}}+o(m)\Big).
\]
The expected length $\E k|A|$ is at most a multiple of $m$ that depends only on the training
parameters, and $m/k\le\Psi$; taking $D_{\rm c}$ large after the training parameters, and then $k$
large, gives the capacity bound~\eqref{eq:parity-capacity} with $1+5\delta$ in place of
$1+10\delta$. The tests require
independence from the density, which holds for the unconditioned lists and bases, and the
choice of labels only selects among tested unions. The same argument applies to the labels of
earlier stages alone.

\paragraph{The price budget.} Fix a receiver time $t_f$. Fill the panel measure restricted
to the times at most $t_f$ with temporary dummy singleton panels, so that every item $g$ has
exactly $20L\lambda_g\pi_{b_g}(t')$ occurrences at each source time $t'\le t_f$; this is
possible by the slot bound. The filled measure $\bar\nu$ gives every item $g$ exactly
$20L\lambda_g\pi_{b_g}(\le t_f)$ occurrences, where $\pi_b(\le t)=\sum_{t'\le t}\pi_b(t')$. Take $N_{\rm b}$ independent bins of
intensity $D_{\rm b}\bar\nu$, with $N_{\rm b}D_{\rm b}=D_{\rm c}$, and use the common base $A$ of the capacity paragraph,
including $\mathcal U+Y$. In every bin, we credit two kinds of gains for $f$.

\emph{Labels.} Each occurrence of an accumulated label of $f$ in a bin is credited one unit if
its increment succeeds in~\eqref{eq:parity-real}, which happens with probability at least
$1-2\delta$; positions are split by slot index, dummy panels included.

\emph{Greedy credits.} For an occurrence of an original fully triggering panel $Q$ in a bin
$Z'$, the bin is $Z+Q$ with $Z$ the other occurrences, and by the Poisson insertion identity
the pair $(Q,Z)$ is distributed as a forced panel drawn from $D_{\rm b}\bar\nu$ together with an
independent bin. This is exactly the law used to define $\psi$ and the prices $\mu_s$ in the
two-list construction. Let $S$ be the full unlabelled index set of $Q$ and $S_1,S_2$ the two
greedy sets, both empty when supermodularity fails. The \emph{greedy credit} of the occurrence
is $\frac12|S_1\cup S_2|$; by the definition of $\mu_s$ its expectation is $\frac12\sum_s\mu_s$.
It is at most $L/2$, since $S_1\cup S_2\subseteq S$ and $|S|\le L$, and it is at most $\psi(S)$:
when supermodularity holds, $\psi(S)$ is at least the number of positive greedy increments in
either order, since these increments are positive integers, and hence at least
$\frac12|S_1\cup S_2|$. The value $\psi(S)$ is a gain over the common base: it equals
$C_f(A_0+Z'[S])-C_f(A_0)$ for the stage base $A_0=\mathcal U+Y$, and $Z'[S]$ is a union of cells of the
bin, so~(i) bounds it by $C_f(A+Z'[S])-C_f(A)$ up to a violation.

To add the two kinds of gains, the greedy credit of a bin is discarded if two fully triggering
original panels occur in it, or if another panel of the bin supplies a labelled position. This
loses a negligible expectation. The credit is at most $L/2\le L$ per triggering panel; on a row that
is not omitted the $\bar\nu$ mass of fully triggering panels is at most $1/D_{\rm n}$, and the $\lambda$
mass of the accumulated labels is at most a constant $c_{\rm lab}$ depending on the training
parameters, by the first-degree bound for the doubled noise. Hence, the discarded credit has
expectation at most $L\,N_{\rm b}(D_{\rm b}/D_{\rm n})D_{\rm b}(1/D_{\rm n}+20Lc_{\rm lab})=LD_{\rm c}D_{\rm b}(1/D_{\rm n})(1/D_{\rm n}+20Lc_{\rm lab})$, which tends to
zero as $D_{\rm b}\to0$ for fixed $D_{\rm c}$. The labelled positions of the triggering panel have their own
indices, disjoint from the credited cells. In bins without greedy credit, collisions of labels
from different panels cost at most the expected number of colliding pairs, which also tends to
zero with $D_{\rm b}$, and within one panel the indices are distinct. All comparisons are between specified sublists, and the dummy panels form their own cells,
so the comparison below holds up to tested violations in the sense of the paragraph on gains
over a common base; no test on a single designated occurrence in a long random list is needed.

\emph{Comparison.} In a bin with credits, the credited cells are the cell set $S$ of the
greedy credit and the cells of the credited label occurrences, which are disjoint after the
discarding rules. By~(i), every credit is at most the gain of its cells over $A$, by~(ii) the
credits of the bin are at most the gain over $A$ of the union of its credited cells, and
by~(iii) the credited gains of all bins together are at most the gain
$C_f(A+\text{bins})-C_f(A)$ of the concatenation of the bins over $A$, up to tested violations
of total expectation at most $\epsilon_{\rm viol}m$. By
Lemma~\ref{lem:parity-own}, this gain, summed over the members, has expectation at most
$\E\,\mathrm{rk}(A+\text{bins})\le\E k|A|+k\,D_{\rm c}\sum_g20L\lambda_g\pi_{b_g}(\le t_f)$. The labels contribute in
expectation at least $(1-2\delta)D_{\rm c}\sum_g20L\lambda_g\pi_{b_g}(\le t_f)\E n_g$, and the greedy credits at
least $\frac12D_{\rm c}\E\sum_f\int\sum_s\mu_s\,d\nu'$. Dividing by $D_{\rm c}L$, with zero auxiliary prices
at times outside the support,
\begin{equation}\label{eq:parity-time-budget}
  \frac12\E\sum_f\int\sum_s\mu_s\,d\nu'/L\le20\sum_g\lambda_g\pi_{b_g}(\le t_f)\big[k-(1-2\delta)\E n_g\big]
  +\E k|A|/(D_{\rm c}L)+o(m).
\end{equation}

\emph{Summing over times.} Multiply~\eqref{eq:parity-time-budget} by $4\omega_{t_f}$ and sum
over the receiver times. The bracket need not be nonnegative for every item, so we group the
items by profit level. On a profit level $\mathcal C$, the law of the time $t_g$ depends only on
the common profit $b_{\mathcal C}$, so $\pi_{b_g}=\pi_{b_{\mathcal C}}$ on $\mathcal C$, and the right side
of~\eqref{eq:parity-time-budget} is $20\sum_{\mathcal C}\pi_{b_{\mathcal C}}(\le t_f)\Sigma_{\mathcal C}$
plus the error terms, where $\Sigma_{\mathcal C}=\sum_{g\in\mathcal C}\lambda_g[k-(1-2\delta)\E
n_g]$. The inequality of the capacity paragraph for the level $\mathcal C$
gives $\Sigma_{\mathcal C}\ge-\epsilon_{\mathcal C}$, where $\epsilon_{\mathcal C}=(\E k|A|+o(m))/D_{\rm c}$;
for a fixed $D_{\rm c}$ this error is of order $m$, not $o(m)$, and it is controlled below by the choice
of $D_{\rm c}$. Since $b\pi_b(t)\le2\omega_t$ (Lemma~\ref{lem:parity-priority}), after multiplication by
$4\omega_{t_f}$ the left side of~\eqref{eq:parity-time-budget} is at least the auxiliary budget at
the time $t_f$ weighted by $b_f\pi_{b_f}(t_f)$, and summing over $t_f$ gives the weighted
auxiliary budget. On the right side, $\sum_t4\omega_t\pi_{b_{\mathcal C}}(\le t)=4\,\E\sum_{t\ge
t_g}\omega_t\le12b_{\mathcal C}$ for $g\in\mathcal C$, by Lemma~\ref{lem:parity-priority}, so a
level with $\Sigma_{\mathcal C}\ge0$ contributes at most $240b_{\mathcal C}\Sigma_{\mathcal C}$, and a level
with $\Sigma_{\mathcal C}<0$ contributes at most $0\le240b_{\mathcal C}\Sigma_{\mathcal
C}+240b_{\mathcal C}\epsilon_{\mathcal C}$. The error terms of~\eqref{eq:parity-time-budget}
contribute at most $4q^6(100lP+1)\big(\E k|A|/D_{\rm c}+o(m)\big)$, since there are fewer than $q^6$
times and $\omega_t\le100lP+1$. Summing over the at most $q^4\sqrt P$ levels, with
$b_{\mathcal C}\le P$, and dividing by $k$, the weighted auxiliary budget is at most
\[
  240\sum_gb_g\lambda_g\big[1-(1-2\delta)\E n_g/k\big]
  +\frac{10^3q^{10}l\,P^{3/2}}k\Big(\frac{\E k|A|}{D_{\rm c}}+o(m)\Big).
\]
The expected length $\E k|A|$ is at most $C_{\rm tr}m$ for a constant $C_{\rm tr}$ that depends
only on the training parameters, and $m/k\le\Psi$; taking $D_{\rm c}$ large after $P$ and the
training parameters, and then $k$ large, makes the last term an arbitrarily small multiple of
$\Psi$. In the first term,
\[
  \sum_gb_g\lambda_g\big[1-(1-2\delta)\E n_g/k\big]
  \le(1+10\delta)\Psi-\sum_gb_g\lambda_g\E n_g/k ,
\]
where the inequality uses
$\sum_gb_g\lambda_g\E n_g/k\le(1+5\delta)\Psi$ from the capacity bound. Here $\lambda$ and $\nu$,
both in~\eqref{eq:parity-time-budget} and in $\Lambda$, are the frozen trial values; the
filling above uses the trial slot bound on the frozen $\nu$, and the capacity bound holds for
the frozen $\lambda$. This gives the auxiliary part of~\eqref{eq:parity-budget}, with
$\Lambda$ computed from the earlier predictions, at the witness point: there the parent
predictions satisfy $\sum_ay^*_ap^*_{ag}=\E n^{\rm old}_g$, the expected number of earlier
accumulated labels, and $\E n^{\rm old}_g\le\E n_g$ since labels only accumulate. Only these
totals are used. As explained at the beginning of this
section, this is the required form of validity. The comparison is unconditional over training and densities, and no bound on the
number of members using one label is needed.

\paragraph{Uniform safety of the triggers.} Consider a Poisson list of panels of intensity
$U^{10}\nu^0$. We claim that, except with arbitrarily small probability averaged over a
uniform member of $W$, the training and fresh predecessors, every choice of one nontriggering
submask per occurrence (the empty submask allowed), at times up to a supported receiver time,
has zero $C_f$ on its concatenation. Failures include any use of an exceptional panel
in~\eqref{eq:parity-two} and omitted members.

Fix a receiver time. For a member $f$ that is not omitted, let $\nu^{\rm tr}_f$ be the $\nu$ mass of
the panels of time at most $t_f$ whose full set triggers for $f$, and put $\nu^{\rm tr}_f=0$ for an
omitted member; omitted members are failures of the claim anyway, and the two-list certificate
and the first-degree bounds below are available only on members that are not omitted. We first
bound $\E\sum_f\nu^{\rm tr}_f\le150Lm$. On a member that is not omitted, a nonexceptional such panel either contains an accumulated label of $f$ or, by~\eqref{eq:parity-two} applied to its
full set, has $\sum_s\mu_s\ge0.9$. The panels of the first kind have mass at most
$\sum_g20L\lambda_g\mathbf1[g\text{ is a label of }f]$ by the slot bound, and summed over the
members this is $20L\sum_g\lambda_gn_g$, of expectation at most $40Lm+o(m)$ by the capacity
comparison without weights. The panels of the second kind have mass at most
$\int\sum_s\mu_s\,d\nu'/0.9$, and by~\eqref{eq:parity-time-budget}, whose right side is at most
$20\sum_g\lambda_gk+o(m)=20m+o(m)$, their expected total is at most $45Lm+o(m)$.

Let $\epsilon_{\rm safe}>0$ be the desired error. By Markov's inequality, a uniform member has
$\nu^{\rm tr}_f>c_{\rm pan}=150L/\epsilon_{\rm safe}$ with probability at most $\epsilon_{\rm safe}$. Given $\nu^{\rm tr}_f\le c_{\rm pan}$, the number
of occurrences of fully triggering panels in a list $\Pi\sim\mathrm{Pois}(U^{10}\nu^0)$ is
Poisson with mean at most $U^{10}c_{\rm pan}$, since $\nu^0\le\nu$, so it exceeds $c_{\rm occ}=U^{10}c_{\rm pan}/\epsilon_{\rm safe}$
with probability at most $\epsilon_{\rm safe}$. Assume both bounds.

Given the hidden data, form the \emph{replacement list} $\Pi'$: replace every occurrence in
$\Pi$ whose full set triggers by an independent uniformly random submask, replaced by the empty
submask if it triggers, and keep the other occurrences whole. Suppose that some permitted
choice, one nontriggering submask per occurrence, has positive $C_f$. With probability at least
$2^{-Lc_{\rm occ}}$, the replacement chooses exactly these submasks at the at most $c_{\rm occ}$ triggering
occurrences, and at the other occurrences $\Pi'$ keeps the whole panel, which contains the
chosen submask; by monotonicity $C_f(\Pi')>0$. Hence, the probability that some permitted choice
fails is at most $2^{Lc_{\rm occ}}\Pr[C_f(\Pi')>0]$, plus the exceptional events.

By the marking property, the counts of the species of $\Pi'$, a species being a panel with a
nontriggering submask, are independent Poisson variables, and the mean of each is at most
$U^{10}$ times the measure of the original panel. They are therefore dominated by the counts of
the nontriggering species in $X\sim\mathrm{Pois}(U^{20}\sigma)$, the test list of the training
paragraph, and $C_f(\Pi')$ is stochastically at most $C_f(X_{\rm nt})$, where $X_{\rm nt}$ keeps
the nontriggering species of $X$. By independence of the Poisson counts, $X_{\rm nt}$ has the
law of $X$ conditioned on the event $\mathcal E$ that $X$ has no triggering species, so
\[
  \Pr[C_f(X_{\rm nt})>0]\le\Pr\big[C_f(X)>0\text{ and }X\text{ has no label of }f\big]
  \big/\Pr[\mathcal E],
\]
since the triggering species are exactly the labels of the training paragraph with tolerance
$\delta/100$. To bound $\Pr[\mathcal E]=\exp(-U^{20}\sigma_f)$ from below, where $\sigma_f$ is the
$\sigma$ mass of the triggering species at all times, again for members that are not omitted,
apply the argument of the first paragraph
to all panels, using unrestricted new physical labels for this estimate only: the capacity
comparison holds verbatim without the profit restriction, the two-list construction on all
panels uses the same noise, and a triggering physical singleton is an unrestricted label.
Since a triggering submask implies a triggering full panel, $\sigma_f\le2^L\nu^{\rm all}_f+\lambda(\text{labels of }f)$,
where $\nu^{\rm all}_f$ is the full-trigger mass at all times, and $\E\sum_f\sigma_f\le2^{L+8}Lm$. By
Markov's inequality, outside another exception of probability $\epsilon_{\rm safe}$ we have
$\sigma_f\le c_{\rm sp}=2^{L+8}L/\epsilon_{\rm safe}$, and then $\Pr[\mathcal E]\ge\exp(-U^{20}c_{\rm sp})$.

Altogether, averaged over a uniform member, the probability that some permitted choice fails
is at most
\[
  4\epsilon_{\rm safe}+\Pr[\text{exceptional or omitted}]+2^{Lc_{\rm occ}}e^{U^{20}c_{\rm sp}}\,\epsilon_{\rm lab}
\]
by~\eqref{eq:parity-singleton} with the measure $\sigma$ and intensity $U^{20}$. The constants
$c_{\rm occ},c_{\rm sp}$ depend only on $\epsilon_{\rm safe}$, $U$, and $L$, so choosing the error $\epsilon_{\rm lab}$
in~\eqref{eq:parity-singleton} after them, and the later bin and test errors after the
training, makes the total at most $5\epsilon_{\rm safe}$. This proves the claim, simultaneously for all
times by a finite union bound.

All these choices can be made uniformly along the chain: fix the required safety errors, then
the training constants and noise denominators, then the large total bin intensities, the small
bin sizes, and the test tolerances, then the list of densities, and finally $k$. All estimates
used to choose constants are effective, since each integer can be increased until its
displayed error bound is small enough, and the algorithm never enumerates the densities.

\subsection{Learning by short batches}\label{sec:parity-learn}

We describe the search with exact equalities; Section~\ref{sec:parity-impl} treats precision.
All conditional tables store masses, including joint masses with individual labels and with
auxiliary prices, the latter as first moments; conditional means are obtained by division
only at a frozen trial. Physical items and types are distinguished throughout.

\paragraph{Outer and inner trials.} An \emph{outer trial} gives $y_a$ and $y_ap_{ag}$ subject
to the constraints of Section~\ref{sec:parity-tables} and to the totals of the parent; its graph
is then frozen. Next, the algorithm obtains a panel and joint table and checks the mixed test.
Then it obtains a table that assigns to every key, trivial keys included, conditional means of
the new accumulated labels and of the auxiliary prices of Section~\ref{sec:parity-cert}, in
mass units $h_i\vartheta_{i\varpi}$; copies removed by the pruning are included with their unpruned mass and
zero auxiliary prices. The physical labels on each parent, summed over keys and times and
multiplied by $k$, must dominate the earlier joint label masses $y_ap_{ag}$ of the parent, and
the aggregate
bound~\eqref{eq:parity-capacity} with $1+10\delta$ is enforced for the new labels as well.
Auxiliary prices are indexed by the physical ordered list and the source time, with separate
positions, irrespective of types and centers; this is valid because the forced-bin construction
depends on the forced panel only through its physical list and time. Among the auxiliary prices,
only source-panel coordinates in the support of the frozen panel table and permitted times are
used; the labels themselves cover every key. The auxiliary part
of~\eqref{eq:parity-budget} is enforced with right side $10^4(\Lambda+100\delta\Psi)$, using all
earlier positions, even those with arrows; this is an affine test, since the source law is
frozen and $\Lambda$ uses the parent masses. Both the dominance and this test are affine in the
new table and the parent masses jointly, and they hold at the witness point of
Section~\ref{sec:parity-cert}. For the dominance, both sides are joint masses under the same
type-witness law: for every parent type $a$, the left side is $\E[\mathbf1(\text{type }a)\,
n_g]/k$ summed over keys and times, and the right side is $\E[\mathbf1(\text{type }a)\,
n^{\rm old}_g]/k$, because types are drawn given the density and the earlier training with the
predecessor coins integrated out, and labels do not depend on the predecessor coins. Labels at
a stage contain the earlier labels member by member, so $n_g\ge n^{\rm old}_g$ in every
realization, which gives the dominance. The witness passes the budget with $\Lambda$ computed
from the parent witness, as shown in Section~\ref{sec:parity-cert}. This is the validity
required by the elimination of failed tables (Section~\ref{sec:parity-cert}). The graph uses the old predictions $p_{ag}$ together
with the new row means of the auxiliary prices.

A row can later \emph{split}, preserving all its moments and keeping the graph and the panel
laws. Its total mass, conditional on the key, is independent of the name and of the typed
realization in the rounding. At the witness, the split may depend on the hidden information
that generated the key; the algorithm uses only its distribution given the physical key. A
return to the outer search splits each type according to the rows, forgets the source tables,
and uses the new label conditionals; child type masses and joint labels are $k$ times the row
masses and joint labels. This is valid at the witness: draw a fresh hypothetical time, joint key,
and row given the member and the hidden data, integrating out the predecessor coins. The next
panel construction uses fresh coins. Labels depend only on the density and the training, so
their conditional probabilities have the required meaning. Panel witnesses need not agree with
the frozen panel trial.

\paragraph{Progress.} Normalize receiver rows by multiplying their masses by $b_i/\Psi$, which
gives total mass one, and write $\E_{\rm row}$ for averages in these units. For a physical label
vector $p$, put $\|p\|^2=\sum_g\lambda_gp_g^2$, and for auxiliary vectors
$\|\mu\|^2=\int\sum_s\mu_{sQ}^2\,d\nu^0(Q)/L$; these laws stay fixed during the respective
refinements, and $\lambda$ does not change even across outer refinements. By the linear
budgets, the total second moment of labels is at most $2q^4$ and that of auxiliary prices at
most $10^6$; for labels, use $b_i\le q^4b_g$ on allowed entries, and for prices that $\nu$
dominates $\nu^0$. Whenever
\[
  \E_{\rm row}\|p_{\rm row}-p_{\rm parent}\|^2>U^{-200},
\]
the algorithm returns to the outer search with these children. Expanding squares, the outer
second moment then increases by at least this amount, since the cross term with the old
predictions is nonnegative by the aggregate dominance on every type and physical coordinate.
Hence, at most $4q^4U^{200}$ such refinements occur. Within one panel trial, every row split gains
in second moment exactly the mean squared change, summed over the two vectors.

\paragraph{A forced occurrence.} For a row of zero mass, or a copy removed by the pruning, the
experiment below is empty. For every other row, consider the following experiment, with all
quantities frozen at its trial. Recover the joint name vector and the individual panels
conditional on the key, distinguish a uniform position, and force a proposal of this name and
panel in which the distinguished slot survives the scale thinning; for a singleton, force a
singleton opportunity. A dummy, the name $j=i$, or an ineligible incidence gives the empty
experiment. The
step is uniform up to the forced expiration of the class of the receiver slot. For centers,
conditioned on the survival, the scale law is the original one, because of the divisor $\beta$;
the other scale coins are independent. Run the actual simulation, replacing only the proposal
of that step by this opportunity; apply all acceptance rules and use the specified row for the
slot if it is accepted, with fresh other random bits. The \emph{output event} requires
acceptance of that slot, no other red group for it, and positive loss over the distinguished
predecessor list and the projected other commitments.

\begin{lemma}\label{lem:parity-forced}
The expected unpredicted loss in the rounding is at most $U\Psi$ times the row average of the
probability of the output event.
\end{lemma}

\begin{proof}
Sum over the opportunities before acceptance. For one eligible name, the total mass of
opportunities at $i$ up to its forced expiration is at most $K^4h_ih_j$ for a center $j$ and
$K^4h_i$ for a singleton, by the tape construction and the scale marginal. After multiplication
by $20K^4$, the name law dominates the corresponding factor, with the correct conditional panel,
row, and uniform step. Independence of the other steps gives the claim. The forced experiment is
simulated even if an expiration would prevent the commitment.
\end{proof}

\paragraph{Batches and histories.} Partition the tape, without the forced opportunity, into
$\bar D=\lceil U^{60}\rceil$ consecutive deterministic intervals, so that the expected panel
measure before thinning is at most $(U/\bar D)\nu^0$ in each interval and $U\nu^0$ in total.
This is possible by partitioning according to the sum of the maximal intensity multipliers, one
per slot class and each ending at its forced horizon $\mathcal T_\tau\le2q^{15}4^{-\tau}$: by the computation in
the paragraph on tapes, each integrates to at most $K^4$, there are fewer than $q^6$ classes, and
the mesh $\Delta$ is fine enough. The forced step is processed
at its place in its interval with the other step coins, and its name, panel, position, step,
and special scale coins are sampled once at the root. All tape inputs, including the coins
that implement later decisions, are independent between intervals, and fixed random seeds are
interpreted for the current state.

In every interval, at most $\bar J=\lceil U^3\rceil$ \emph{attempts} start from the same state. An
attempt simulates the interval and queries a single hidden bit: does any of its projected
committed groups, other than the distinguished group, trigger? For this query, red groups are
replaced by empty ones, and at the witness the actual trigger test is used, not the price
estimate. On acceptance, the process advances with the simulated state; otherwise the attempt
is discarded. Besides an advance on a zero answer, a retry is allowed on either answer, and the
experiment aborts when the attempts run out. The choices of advancing are made below, after
the answer table is seen.

A \emph{history table} is organized as follows. At every node, an independent \emph{menu} of
$\bar m$ equiprobable samples of the next input is supplied, either the special draw at the root or
the tape of an interval; a new menu is used for every history, independent of the hidden data.
There are branches for both answers and, on zero, for both continuation choices. For each
sample, the two answer masses sum to the incoming mass divided by $\bar m$, and likewise for every
joint moment; at the root sample and at continuation choices the masses are copied, and division
by $\bar m$ happens only at sampling. Predictions at a node are normalized by the node mass, zero if
undefined. At a sample whose projected nonred lists are $S$, the mass of answer one is bounded
by the incoming moments divided by $\bar m$, applied to the following linear upper bound, summed
over the lists:
\[
  \sum_{s\in S}p_g^{\rm node}+\min\Big\{2\sum_{s\in S}\mu^{\rm node}_{sQ},\;
  \min_{s'\in S}\frac2\delta\sum_{s\in S\setminus\{s'\}}\mu^{\rm node}_{sQ}\Big\},
\]
where empty lists cost zero and the predictions are those before sampling. The minimizing terms
are chosen at the trial. The bound follows from~\eqref{eq:parity-two} and a union bound, with
the convention that in a hidden realization the answer is zero on omitted members and
exceptional panels are ignored in answering; they are counted as possible failures in the
terminal test.

The \emph{terminal test} requires the normalized mass of the successful terminal histories that
exhibit the output event to be at most $U^{-10}$. Here a history is successful if every
interval advanced on zero, and every path of retry and advance choices is counted, without
continuation coin factors; this is an affine inequality on the history table.

We show that the witness passes the terminal test. At the witness, sample the hidden data
conditionally on the physical row, and use the given menus and the true answers. Every
distinguished list drawn from the key is covered by the original predecessor coins: all lists of
a row are contained in $\mathcal R_{<f}$, so adding a distinguished list to the base of $C_f$ does not
change the loss. Fix a pattern, that is, the attempt indices that advance in every interval and
the answers. The menus are independent of the hidden data, and every menu sample is an
independent copy of the tape of its interval, so, averaged over the menus, the inputs selected
by the pattern are independent draws of the tapes of the successive intervals, before any
decision of the simulation. Each step of a tape offers at most one panel, of probability at most
its rate times $\Delta$, so by Le Cam's inequality the counts of the panels offered at that step
are within total variation twice the square of the total step probability of independent
Poisson counts with the same means; summed over the steps, the error is at most twice the largest
step probability times the integrated rate, which tends to zero with $\Delta$. By the tape bounds,
the integrated measure of the offered panels is at most $U\nu^0$, so on the coupling event the
panels offered by the advanced tapes, other than the forced one, form a sublist of a list
$\Pi\sim\mathrm{Pois}(U^{10}\nu^0)$, obtained by adding independent occurrences.

On the event that the pattern ends in a successful history exhibiting the output event, every
advanced committed group other than the distinguished one is a nontriggering, or exceptional,
submask of an occurrence of $\Pi$, projected to the times at most the receiver time, and the
distinguished slot has positive loss over the distinguished predecessor list and these groups.
By the previous paragraph, $C_f$ is then positive on a concatenation of one nontriggering
submask per occurrence of $\Pi$, the unused occurrences receiving the empty submask, unless an
exceptional panel or an omitted member is involved. This is a failure of the uniform safety of
Section~\ref{sec:parity-cert}, which concerns every such choice simultaneously and therefore
covers the adaptive choices of the simulation. A split row may reveal information about the
predecessor sample; we therefore sum over the rows first. Weighted by the witness row marginals,
the sum over the rows of the conditional probabilities of the output event is the probability of
the same event in the unconditioned experiment, in which the predecessor coins are fresh and the
safety event applies to a dominating independent list. The normalized receiver weights
$b_f/\Psi$ differ from the uniform weights $1/m$ by at most a factor $2P$. There are at most
$4^{2\bar D\bar J+2}$ patterns, and we choose the safety error, and the error of the Poisson coupling,
so that the expected left side of the terminal test at the witness is below $U^{-10}/10$. No
union bound over the menu indices is needed, since these are averaged.

\paragraph{Menu accuracy.} The following properties suffice, with errors $U^{-200}$ or smaller.
First, the terminal test holds at the witness, and the \emph{nominal} output probability, with
one uniform attempt in every interval and always advancing regardless of the answers, is
approximated in normalized trial average within $U^{-10}$; for the nominal process take the
zero-advance child and disregard the bit. For either assertion, an average over a fixed pattern
is concentrated by conditioning down the sample tree: at each node the true conditional
continuation probabilities of the fresh independent samples lie in $[0,1]$, also after averaging
over the conditional hidden law of the witness for that fixed prefix. Hoeffding's inequality,
a union bound, and backward replacement lose at most the error per node times the depth; for a
fixed pattern this is the integration of a bounded leaf indicator with independent draws at
each depth, including the prescribed answer conditions. Prefixes of zero witness probability
are ignored. The hidden law at the starting rows is fixed before the menus are drawn, and the
witness flow at later nodes is induced by the realized menus and the true answers. The error
per node is taken below $U^{-210}4^{-3\bar D\bar J}$.

Second, for all nonnegative weights at most $10L$ on physical time-stamped panels, the sample
mean of their sum over the other opportunities of a batch is at most the integral against
$(U/\bar D)\nu^0$ plus $U^{-200}$, and the analogous sum of products over ordered pairs of
distinct occurrences is at most the square of this integral plus $U^{-200}$. Upper proposals
are used, not state-dependent acceptances. These hold simultaneously once all individual counts
and ordered pair counts are estimated within $U^{-220}(N+2)^{-10L}$, since there are at most $q^6(N+2)^{2L}$ physical panels; the expectation bound uses
the independence of steps. The count in one tape can be truncated at $O_\eps((N+2)^2)$, with an
error below the indicated accuracy by the exponential moment at one, its mean being $O_\eps(N)$,
before Hoeffding's inequality is applied; equivalently, larger counts abort. In particular, the
menu size does not depend in its input exponent on the number of refined types. These
estimates hold with the forced step omitted in an interval, by conditioning on the root input.

\paragraph{Following the answers.} On a menu sample let $\mathfrak p$ be the conditional probability of
answer zero in the trial flow, the answer mass divided by the sample mass. On zero, the process
advances with probability $\min(1,\delta/(4\mathfrak p))$, arbitrary if $\mathfrak p=0$, and otherwise retries.
This induces a probability distribution on the paths of the table, and along a random path the
conditional moment vector, the joint moments of a node divided by its mass, is a martingale. At a
sampling node, every sample receives the mass and the moments divided by $\bar m$, so the conditional
moments do not change. At an answer node, the masses $\mathfrak m_0+\mathfrak m_1=\mathfrak m$ and the moment vectors
$\mathbf M_0+\mathbf M_1=\mathbf M$ split, and the path moves to the answers zero and one with probabilities
$\mathfrak m_0/\mathfrak m$ and $\mathfrak m_1/\mathfrak m$, so the expected conditional moment is
$(\mathfrak m_0/\mathfrak m)(\mathbf M_0/\mathfrak m_0)+(\mathfrak m_1/\mathfrak m)(\mathbf M_1/\mathfrak m_1)=\mathbf M/\mathfrak m$. At a continuation node, both children carry
copies of the mass and the moments, so the conditional moments are the same whichever choice is
made. Stopped paths are padded by identical states.

The terminal conditional vectors are used as the child split if the mean squared change from the
starting rows exceeds $U^{-150}$. The child of a terminal history $\mathcal H$, aborted histories
included, receives the terminal mass and moments of $\mathcal H$ multiplied by the product $\varsigma_{\mathcal H}$ of
the frozen continuation probabilities along $\mathcal H$. These children conserve the parent moments
exactly: by induction from the leaves, at a continuation node with probabilities $\varsigma$ and $1-\varsigma$
the two children contribute $\varsigma\mathbf M+(1-\varsigma)\mathbf M=\mathbf M$, at an answer node the
contributions add to $\mathbf M_0+\mathbf M_1$, and at a sampling node to $\bar m\cdot\mathbf
M/\bar m$. The witness flow satisfies the same flow equations, with its true answers, so the same
multipliers define a split of the witness row whose children conserve its moments, even though
the continuation choices of the trial need not be those suggested by the witness conditionals.
Child indices use only the sample numbers, the answers, and the branch bits. Hence, there are at
most $10^8q^4U^{150}$ such splits per panel trial, and the search may first return
to the outer search by the label rule above, at any depth of the search.

\begin{lemma}\label{lem:parity-advance}
Suppose that neither split is taken. Then, except on paths of total probability below $U^{-5}$,
every attempt has $\mathfrak p\ge\delta/4$.
\end{lemma}

\begin{proof}
At every attempt depth, the expected sum of squared distances from the starting auxiliary
predictions and the graph label predictions is at most $4U^{-150}$, by conditional Jensen and
the outer test. Ignore the paths on which the conditional load
$\int\sum_s(p_g^{\rm node}+\mu^{\rm node}_{sQ})\,d\nu^0(Q)$ ever exceeds $U^{10}$; its mean at the
start is at most $10^8q^4L$ by the label and price budgets and the slot bounds, so by the maximal
inequality for nonnegative martingales, stopped at the first crossing, this costs at most
$10^8q^4L/U^{10}$.

The probability that some sampled panel has a sum of absolute prediction differences on its
positions greater than $\delta^2/1000$ is bounded through the first menu estimate on the sum of
squared differences, Cauchy--Schwarz on at most $L$ positions, and Markov's inequality; per
attempt, averaged over the nodes at that depth, it is at most
$10^6L\delta^{-4}\big((U/\bar D)100LU^{-150}+U^{-200}\big)$, since $\nu^0$ has loads at most
$20L\lambda_g$ and squared distances carry the normalization $1/L$. On a panel without such a
discrepancy, each nonred list costs at most $1-\delta/2$ in the answer bound: if its total
graph price is below $1/4$, use the first alternative; otherwise some position leaves price
less than $\delta^2/100$ after its removal, its graph label probability is at most $1-\delta$,
and the second alternative at this position applies, which includes the case of one position.
For the sum of the costs to exceed $1-\delta/4$, the sum over ordered pairs from different
opportunities of products of costs must exceed $\delta/10$, after subtracting the diagonal.
Each cost is at most twice the full conditional panel load, so by the second menu estimate this
has probability per attempt at most $40\big((U^{11}/\bar D)^2+U^{-200}\big)/\delta$ up to the
stopping threshold. Summing both estimates over the $\bar D\bar J$ attempts proves the lemma.
\end{proof}

\paragraph{What the terminal test controls.} Lemma~\ref{lem:parity-advance} and the argument
below concern the trial flow, not the witness flow. Two features of the table make the terminal
test of a passing trial control the nominal output probability. First, whether a terminal history
exhibits the output event is decided by the history itself: by the menu samples chosen along it,
the simulation state that they determine and the distinguished data, and not by the answer masses
recorded in the table; so the left side of the terminal test is a linear function of the masses
of the terminal histories, with coefficients computed by the algorithm. Second, at every sample
the masses of the two answers sum to the incoming mass divided by $\bar m$, so the only freedom of
the trial is the split of each sample mass between the answers, and the answer bound caps the
mass of answer one. If a trial put mass zero on every answer one, the normalized masses of its
successful terminal histories along each pattern would be the menu-empirical probabilities of the
corresponding simulated paths, and the terminal test would bound the menu-empirical nominal
output probability directly. Mass moved to answer one leaves the successful histories only to
the extent that the answer bound permits, and Lemma~\ref{lem:parity-advance} shows that this
extent is small on all but a small fraction of the paths.

Couple the advances with independent indicators of probability $\delta/4$ given each sample,
agreeing unless the conditional probability is deficient, by drawing a common uniform coin for
the advance first and then the conditional answer. Under independent indicators, the probability
of running out of attempts is at most $\bar D(1-\delta/4)^{\bar J}$. For this comparison, the nominal
process may use different retry children according to the sampled answer. To justify the
nominal approximation with such choices, accuracy is required at every menu for the true
nominal continuation probability as a function of the input there, evaluated after advancing
with that input from the fixed simulation state; the same Hoeffding argument applies. Backward
induction for the independent indicators, counting exhaustion separately, gives the nominal
probability up to the depth times the menu error, because on a retry the simulation state is
unchanged whichever child is visited; so the adaptive retry choices do not bias the comparison.
Actual advanced paths have their output event bounded by the terminal inequality, since their
continuation coin factors are at most one. Combining the estimates bounds the nominal output
event by $U^{-3}$ in normalized average, and by Lemma~\ref{lem:parity-forced} the rounding has
unpredicted loss at most $U\cdot U^{-3}\Psi\le\delta\Psi$, as used in
Lemma~\ref{lem:parity-round}.

A failed test always yields an affine inequality on the present and ancestor tables, with the
choices of minimizing positions, menus, sampling laws of the algorithmic experiments, and path
coefficients frozen at the indicated trials; the algorithm never needs the hidden bits. If all
tests pass, the bounded gains proved above force termination with usable tables.

\subsection{Finite implementation and the degree}\label{sec:parity-impl}

An accuracy-dependent depth of nested tables could lead to a degree exponential in
$1/\eps$, so we give the implementation in detail. Put $\bar N=N+2$, $\mathcal L=U^{1000}$, and
$\Xi=\bar N^{U^{2000}}$. All bounds below hold for sufficiently large $k$, so that $\bar N$ dominates the
fixed accuracy-dependent constants. All loops have hard caps, and on overflow the best verified
answer so far is returned. For every guess, an integer $m\le N$ and a rounded profit $k\Psi\le Pm$
that is a multiple of $q^{-8}$, the entire search is run and feasibility is checked explicitly; the probability bound is needed only at
the correct guess.

\paragraph{Tables and sizes.} The menu size is $\bar m=\bar N^{100L}$, which suffices for the menu
estimates even with a union bound over $\Xi^{10^8\mathcal L^3}$ trials or entries, since the exponents
in Hoeffding's inequality after the truncation, at the indicated accuracies, exceed $\bar N^2$. A
separate history table follows each frozen row trial; on a split, its affine child expressions
are copied into a new table, which enforces equality with them. All variables lie in boxes
$[0,\bar N^5]$, except the physical masses in $[0,1]$; these contain all witness entries by the
marginal bounds. The chain of tables has length below $\mathcal L$ by the progress bounds of
Section~\ref{sec:parity-learn}, even allowing a factor two in the gains and a constant number of
tables per refinement.

Each outer refinement appends to a type a time, $R$ physical lists of length at most $L$, and at
most $10^8q^4U^{150}+2$ history paths of length at most $2\bar D\bar J+2$ over an alphabet of size
$10\bar m$. A type therefore needs fewer than $U^{600}$ indices from an alphabet of size $\bar N^2$,
delimiters included, over the whole chain. A joint table can include $R$ full typed panels and
the center names, a row index, a physical source panel, a position, a history, and a label. The
sum of the dimensions and of the numbers of explicit marginal constraints at one trial is below
$\Xi$, including all name vectors and menu nodes; minima are separated by their minimizing
terms. Infeasible panels are removed by checking their unions. Only physical lists enter the
type refinements, so the number of input powers in a type description grows additively. The
masks, exponentially many in $L$, cost only an accuracy factor. The labels, the actual training,
and the hidden experiments are never computed.

\paragraph{Precision of the affine tests.} Raw variables are used in all linear tests, with the
violation tolerance $\chi_0=\Xi^{-1000\mathcal L}$, equalities being tested in both directions. Sampling
laws, graphs, and coefficients are computed from \emph{adjusted} trials as follows, which avoids
any lower bound on positive conditional masses. At depth $\Theta$, the first table having depth one,
the total absolute adjustment is at most $\Xi^{100\Theta}\chi_0$. A child equation uses the raw parent
and fixed coefficients from adjusted trials. All primitive coefficients have absolute value below
$\Xi^5$: mass units differ by factors at most $k$, $P$, and $1/\Psi$, name and history transition
weights are probabilities, rate constants in the tests depend only on the accuracy, and all
affine comparisons of prices and energies use frozen measures; conditional predictions are used
only as frozen numbers in $[0,1]$. A change of ancestors therefore changes an affine row by at
most $\Xi^{10}$ times the previous total bound, and sums of discrepancies over entries cost
another factor $\Xi^2$.

The adjustments are the following. Adjust $x$ to the prescribed total within its box, at a
negligible profit error. Restore the type masses on each item to these totals and clip the
joint labels to their type mass, using all type indices including those of zero mass. At the
pruning, drop also every copy with $h_i<\Xi^{-4}$, losing at most $2P\Xi^{-3}$ in the initial
value; these copies get trivial keys. For each panel request, remove panel mass to clear any
excess marginal and fill deficits by singleton panels, which are available on all eligible
neighbors; the total change is at most $2+L$ times the sum of the initial marginal errors. This
gives the exact slot bounds, and the panel total bound can use one extra unit. Restore the masses
of the name vectors first, reducing or adding mass in each name vector, with singleton panels at
eligible positions for additions. Then restore the joint marginal of each position with its name
and panel by changing only that position, on slices of mass moved from surplus to deficit within
a given name; this preserves the name vector and the other positions, and the total change is at
most the sum of the discrepancies of the position marginals after the first adjustment. These
operations act on the full joint table before keys are formed. No constraint links the positions
beyond the stated marginals, so all prescribed distributions used by the algorithm are exact for
the adjusted data. For row refinements, restore the key total and clip all moment entries to the
mass; in the initial price table, the totals come from the joint law, and in later splits they can
be restored within each old row, or by key with the same summed error estimate.

In histories, the transition probabilities are read by normalizing the two answer masses of a
sample, with answer zero if their sum vanishes. The adjusted root masses are propagated with
uniform menus and these transitions, copied on continuation branches, and joint moments are
replaced by propagated masses times the original clipped conditionals, zero where undefined. At
every depth of the history, the total mass error is at most twice the previous one plus the sum of the original
equation errors there, since sample probabilities sum to one and the branching into two
continuations copies at most twice. The depth factor $2^{2\bar D\bar J+3}$ is below $\Xi$, and even
multiplied by the number of coordinates of a moment vector the changes stay within the stated
allowance. These estimates prove the allowance by induction, each repair using at most ten
successive factors $\Xi^5$ beyond the incoming bound $\Xi^{12}$, the depth factor included. All
remaining inequalities and moment conservations are tested with total additive discrepancy below
$\Xi^{-100}$, which leaves a margin even after another factor $\Xi^{50}$; in particular the small
errors in profit, capacity, and auxiliary budget are absorbed in the displayed slack, allowing an
additive $\Xi^{-90}$ in~\eqref{eq:parity-budget} and in the lower bound on $\Lambda$. Mixed rank
tests use the adjusted frozen laws but raw affine variables.

The conditional estimates remain valid. Violations of the answer bounds, summed in mass units,
are charged directly in the coupling: the deficient advance probability is at most the excess in
the probability of answer one plus the deficiency allowed by the prediction calculation.
Conservation errors of joint moments propagate by summation, with path probabilities at most one,
also when stopped at the load threshold; hence the stopping bound for the load has additive error
at most $\Xi^{-80}$, by summing the linear load identities on the stopped tree. Second moments are
expanded around the starting vector, whose entries are at most one in absolute value; conditional
Jensen from any intermediate cut to the leaves holds up to twice the summed moment errors times the
coordinate weights, by expanding each square around the vector on that cut. Child masses obtained
by the frozen continuation multipliers have the same errors after repair. The map sending a joint
moment and a mass, the moment between zero and the mass, to the square of the moment divided by
the mass, extended by zero, is Lipschitz with partial derivatives bounded by two, so the small
changes of child masses and joint moments change the energy by at most $\Xi^{-80}$; this also
applies to the outer dominance comparison. These bounds permit halving the progress gains and
doubling the small probability errors. All graph choices, including thresholds and red lists, are
made anew on the adjusted data, with no continuity claimed for these choices.

\paragraph{Sampling and grids.} Rank tests use slack $m/(2k)$ before numerical errors instead of the
slack $m/k$. Each coefficient and right side is estimated from $\Xi^{100}$ independent samples to
error $\Xi^{-20}$; all sampled quantities are bounded by $\Xi^6$, since a rank is at most the size
of the ground set and a panel has at most $L$ slots, and Hoeffding's inequality gives failure at
most $\exp(-\Xi^2)$ per estimate. For Poisson means, each mean is split into $\lceil\Xi^{100}\rceil$
equal Bernoulli probabilities rounded down to a dyadic grid finer than $\Xi^{-200}$; the total
coupling error per experiment is below $\Xi^{-80}$, by the sum of twice the squared probabilities
and the rounding errors. Ranks are computed by greedy insertion, skipping duplicate elements. Thus
the mixed and singleton tests at passing trials have their stated bounds, and they hold at the
witness on the accurate event.

The rounding uses $\Delta=\Xi^{-20}$, which is below $q^{10}/P$ for large $k$, and the grid $z_i/h_i=\iota/\Xi^{40}$ up to one, followed by
$G(\iota/\Xi^{40})$ for $0\le\iota\le\Xi^{40}$. At a positive coordinate that violates~\eqref{eq:parity-stat},
the process moves one grid step in the direction of the derivative. All debt terms other than
loops are multilinear without repeated indices, and the only changes of a coordinate's own
derivative come from the graph diagonal and the penalty; in units of $v_i$ they are below
$\Xi^{-30}$, by the derivative bound of $G$ and $h_i\le1$. Hence, every move gains at least
$q^{-5}b_i$ times the absolute change of the coordinate, which is at least $\Xi^{-46}$ on surviving
copies. The potential stays below $\Xi^{40}$ in absolute value, even away from stationarity: at
most $\Xi^{22}$ steps contribute at most $L$ sets of new terms each, each coefficient uses at most
the ratio $1/h_i\le\Xi^4$ and sums over at most $\Xi^3$ indices, and the other factors are bounded by
accuracy constants or the boxes; directly, the panel integral divided by $Lh_i$ is at most
$2q^{10}$ by the exact marginals. Fewer than $\Xi^{90}$ moves per step suffice. All proposal rates
together are below $\Xi^4$, so the step probabilities fit and the Poisson coupling error is below
$\Xi^{-10}$. Every categorical random choice is made by cumulative intervals with a dyadic uniform
number on the coarsest grid finer than $\Xi^{-500}$. One simulation needs fewer than $\Xi^{150}$
draws, with at most $\Xi^{22}$ outcomes each, the uniform forced step ranging over at most
$\Xi^{22}$ steps, so the total variation error is below $\Xi^{150+22-500}\le\Xi^{-300}$, also
for fixed patterns of menus along one path. This suffices for the safety of the witness, the menu
estimates, and the expected output, since all fixed pattern counts are eventually below $\Xi$. Menu
concentration is applied to the implemented independent samples, charging the sampling errors to
their means. Enough independent seed bits are generated for a fixed upper bound on the number of
calls per step, so that tapes are independent of their starting states.

\paragraph{Eliminating a failed table.} For fixed ancestor trials, all trials of a table share
the witness point of Section~\ref{sec:parity-cert}. A fresh menu is sampled after the row trial is fixed and before the history search, and
the witness history is defined with that menu; rank and menu accuracy are needed only at the
trials actually visited. A failed explicit test supplies an affine joint row on the table and its
ancestors, valid at the witness point and violated by more than $\chi_0$; an exhausted
descendant search returns, by the lemma below, a row on its ancestors, which is again a joint
row for the parent table, with the tolerance halved
at each elimination: at depth $\Theta$ the required violation is $\chi=\chi_0/2^{\mathcal L-\Theta}$, so a child
gives at least this much. Squared norms of primitive normals and squared box diameters are below
$\Xi^{20}$, and elimination only averages normals on ancestors.

\begin{lemma}\label{lem:parity-search}
Fix the ancestor trials, and let $(\mathbf A^*,\mathbf y^*)$ be the witness point, where $\mathbf A^*$ denotes the
ancestor witnesses and $\mathbf y^*$ the witness of the table; $\mathbf y^*$ is common to all trials of the
table. Let rows $\mathbf a_\iota(\text{ancestors})+\mathbf v_\iota\cdot\mathbf y\le0$ be returned at the trials $\mathbf y_\iota$
of the table, each valid at $(\mathbf A^*,\mathbf y^*)$ and violated at its trial by more than $\chi$. Starting at zero, let $\mathbf y_{\iota+1}$ be the
projection of $\mathbf y_\iota-\varrho\mathbf v_\iota$ to the box, with $\varrho=\chi/(8\Xi^{40})$, rounded inside the
box to a dyadic grid finer than $\Xi^{-3000\mathcal L}$. After $N_{\rm it}=\lceil16\Xi^{20}/(\varrho\chi)\rceil$
trials, the average of the rows, with each own trial substituted and the right side increased by
$\chi/4$, is a row on the ancestors alone that is valid at $\mathbf A^*$ and violated at the ancestor trials by
more than $\chi/2$.
\end{lemma}

\begin{proof}
The rounding increases the squared distance to any point of the box by at most $\varrho\chi/8$.
By~\eqref{eq:box} with these perturbations, for the witness $\mathbf y^*$,
\[
  \frac1{N_{\rm it}}\sum_\iota\mathbf v_\iota\cdot(\mathbf y_\iota-\mathbf y^*)\le\frac{\Xi^{20}}{2N_{\rm it}\varrho}+\frac{\varrho\Xi^{40}}2+\frac\chi{16}
  <\frac\chi4 .
\]
Since each row holds at $(\mathbf A^*,\mathbf y^*)$, the averaged row with the right side increased by $\chi/4$
holds there, and since each is violated by more than $\chi$ at its own trial, the average is
violated by more than $3\chi/4$.
\end{proof}

At the root, such a constant inequality is impossible. Hence, at the correct guess and on the
accurate event, the algorithm reaches usable tables. A refinement overflow is treated as a failure
for the other guesses.

\paragraph{Bit counts.} There are at most $\Xi^{3000\mathcal L}$ trials per table for a fixed prefix, and
fewer than $\Xi^{10^5\mathcal L^2}$ visited nodes, including guesses and repetitions. The union bound for
the accurate events is below $0.01$ for large $k$, conditionally on the earlier choices. Apart
from the cost of rational arithmetic, the number of elementary operations per node is below
$\Xi^{1000}$: even scanning whole tables per index and per ascent move in all menu simulations uses
fewer than $\Xi^{200}$, rank samples and Bernoulli splits use fewer than $\Xi^{210}$ positions, and
naive repeated rank tests and scans use fewer than $\Xi^{500}$ operations. Every rebuilt query is
charged all its element insertions, including the contraction of Lemma~\ref{lem:parity-weights},
plus its independence test; these costs and the generation of random bits fit the same bound.

Rational numbers are kept as reduced fractions, with common denominators in additive passes. Raw
trial grids have $O(\mathcal L\log\Xi)$ bits per entry. All repairs of masses before conditioning use a
common denominator for the table and the targets, since removals and transfers use only
comparisons and additions. Fixed name products have at most $R$ factors. In histories, all answer
ratios are read from raw entries, and path products have at most $2\bar D\bar J+2$ factors, as do the
frozen path weights after the advance probabilities are computed. Sums over paths use the product
of the denominators of their terms. One layer of sums, products, and quotients on at most $\Xi^{10}$
entries of length $N_{\rm bit}$ gives length at most $\Xi^{12}(1+N_{\rm bit})$, and the constructions take fewer
than $100$ such layers per table: normalization, path products, summation, advance ratios, and new
path products are separate layers, not iterated rational updates down the tree. In the graph, the
values are recomputed from the grid indices, additions of debt are stored as their original terms,
with clipping deciding whether they are included, and derivatives are recomputed from these
terms; no earlier derivative or accumulated potential value becomes a factor of a new coefficient.
Primitive quantities therefore have fewer than $\Xi^{5000\mathcal L}$ bits. Returned coefficients and
constants are sums over the visited subtree of primitive terms times grid substitutions and
averaging weights along a path, tolerance adjustments included; a substitution is linear and never
multiplies two returned coefficients. Length below $\Xi^{10^6\mathcal L^2}$ therefore suffices, also for
intermediate products and the projections. School arithmetic and Euclidean reduction, even at the
fourth power of the bit length and with address work, fit in $\Xi^{10^8\mathcal L^3}$, which is below
$\bar N^{q^{10^{415}}}$. These caps are imposed on all guesses, and the construction of the fixed
parameters takes time depending only on $\eps$.

\begin{proof}[Proof of Proposition~\ref{prop:parity-bounded}]
At the correct guess, on the accurate event, the search reaches usable tables, and by
Lemma~\ref{lem:parity-round} the rounding returns a feasible family of expected rounded profit at
least $(4-2/\kappa)\Psi$. Since even the unrounded optimum is at most $(1+5q^{-4})k\Psi$,
the rounded profit is at least $(4-3/\kappa)\Psi$ with probability at least $1/(2\kappa k)$. The
algorithm runs the rounding $20\kappa k$ times independently on the final tables and returns the
most profitable verified output, or the empty family on failure. With probability at least
$1-e^{-10}$, some run succeeds, and its profit is at least
$(4-3/\kappa)(1-2q^{-4})\OPT/k\ge(4-4/\kappa)\OPT/k$ after accounting for the rounding of the profits.
Together with the accurate event, the success probability exceeds $2/3$. Feasibility holds on every
run by Lemma~\ref{lem:parity-feasible} and the explicit checks, and the running time is bounded
above.
\end{proof}

By Lemma~\ref{lem:parity-weights}, this completes the proof of Theorem~\ref{thm:parity-main}.

\begin{remark}\label{rem:parity-degree}
The degree in Theorem~\ref{thm:parity-main} can be reduced to $\tilde O(\log^2(1/\eps))$,
more precisely to $(\log(2/\eps))^{2+o(1)}$, still independently of $k$. The details will
appear in a companion paper.
\end{remark}

\section{An approximation scheme for weighted matroid parity}\label{sec:parity-ptas}

In this section, we consider the weighted version of \prob{Matroid $k$-Parity}
(Section~\ref{sec:oracle-lower}) for $k=2$. The input is a matroid $M$ on a ground set $E$, given by an
independence oracle that accepts arbitrary subsets of $E$, together with a partition $\mathcal
P$ of $E$ into $n$ \emph{pairs} and a nonnegative rational weight $w(p)$ for every
pair $p\in\mathcal P$, encoded in binary as a quotient of two integers. The \emph{input
length} $N$ is the total encoding length of the weights and of the list of the pairs. A \emph{family} is a subset $S\subseteq\mathcal P$; we write $\bigcup
S\subseteq E$ for the set of its elements and $w(S)=\sum_{p\in S}w(p)$. A family is
\emph{feasible} if $\bigcup S$ is independent in $M$, and $\OPT$ denotes the largest weight
of a feasible family.

For unit weights, this is Lawler's matroid parity problem. It contains matching and matroid
intersection, and it requires exponentially many independence queries to solve
exactly~\cite{JensenK82,Lovasz80}. Lee, Sviridenko, and Vondr\'ak~\cite{LeeSV10} showed that
local search with exchanges of bounded size is a PTAS for unit weights, and asked whether the
same holds with weights; Soto~\cite{Soto14} gave a PTAS for weighted instances on strongly
base orderable matroids. For linear matroids and unit weights, Hamada and
Iwata~\cite{HamadaI26} showed that exchanges inserting $\lceil1/\eps\rceil$ pairs suffice. We
give a deterministic PTAS for every matroid, with weights, whose degree is linear in
$1/\eps$; by known lower bounds, which we prove in Section~\ref{sec:parity-unit} for
completeness, this degree is optimal up to a constant factor.

\begin{theorem}\label{thm:parity-ptas}
Let $\nu\ge1$ be an integer. There is a deterministic algorithm for weighted \prob{Matroid
$2$-Parity} with an independence oracle that returns a feasible family $A$ with
$w(A)\ge\OPT/(1+1/\nu)$. On an input with $n$ pairs and of length $N$, it makes at most
$(n+1)^{2\nu}$ independence queries and $O((N+2)^{2\nu+5})$ further bit operations. Starting from the empty family, it changes its current family at
most $n$ times, each time deleting $s-1$ pairs and inserting $s$ pairs for some $1\le s\le\nu$.
\end{theorem}

With $\nu=\lceil1/\eps\rceil$, the algorithm returns a feasible family of weight at least
$\OPT/(1+\eps)$, and for $0<\eps\le1$, both the number of queries and the number of bit
operations are bounded by polynomials of degree $O(1/\eps)$ in the input length.

\paragraph{$2$-Matchoids.} The algorithm applies to weighted $2$-\prob{Matchoid} by the
standard reduction~\cite{LeeSV10}: each item becomes the pair of its copies in the direct sum
of the given matroids, padded by free elements if it lies in fewer than two of them. Every query
of the algorithm concerns a family $(A\setminus T_{\rm out})\cup T_{\rm in}$ with $A$ feasible
(Section~\ref{sec:parity-sweep}), so it suffices to test independence in the at most
$2|T_{\rm in}|\le2\nu$ given matroids that contain an item of $T_{\rm in}$. Hence, the number
of queries grows by a factor of at most $2\nu$, which does not depend on $n$.

The analysis rests on an interpolation property of matroid parity
(Lemma~\ref{lem:parity-interpolate}): for feasible families $A$ and $B$ with $|A|<|B|$, some
probability distribution on feasible families of size $|A|+1$ has the marginals
$(1-\zeta)\mathbf 1_A+\zeta\mathbf 1_B$ with $\zeta=1/(|B|-|A|)$. We derive it from a theorem
of Kobayashi, Murota, and Tanaka on M-convex functions on jump systems, from which we deduce
that the minimum cost of a feasible family is a convex function of its size. With unit weights, the
interpolation property shows directly that a family admitting no exchange that inserts at
most $\nu$ pairs and deletes one fewer is a $(1+1/\nu)$-approximation
(Section~\ref{sec:parity-unit}). With weights, an exchange of many pairs may carry most of the
gain, and we change when we look for exchanges instead. The algorithm lowers a common price
$\lambda$ from the largest weight to $0$ and maintains a family that is exactly optimal for the
scores $w(p)-\lambda+\sigma(p)$, where the bonus $\sigma(p)$ grows at rate $1/\nu$, relative to
the decrease of the price, while $p$ is selected. Since selected pairs gain faster, a family
of one more pair can overtake the current one only if it deletes fewer than $\nu$ of its pairs,
and the interpolation property reduces all larger competitors to these. When a pair is
selected for the first time, the price is at most its weight, so its bonus never exceeds a
$1/\nu$ fraction of its weight.

\subsection{M-convex functions on jump systems}\label{sec:parity-jump}

Let $V$ be a finite set and let $\chi_v\in\Z^V$ denote the unit vector of $v\in V$. For
$x,y\in\Z^V$, let $\|x-y\|_1=\sum_v|x(v)-y(v)|$, and let $[x,y]$ be the set of integer points
$x'$ with $\min(x(v),y(v))\le x'(v)\le\max(x(v),y(v))$ for all $v$. A vector $\alpha$ is an
\emph{$(x,y)$-increment} if $\alpha=\pm\chi_v$ for some $v\in V$ and $x+\alpha\in[x,y]$;
equivalently, $\alpha$ moves one coordinate of $x$ one step towards $y$, so that
$\|x+\alpha-y\|_1=\|x-y\|_1-1$. A nonempty finite set $\mathcal J\subseteq\Z^V$ is a
\emph{constant-parity jump system} if for all $x,y\in\mathcal J$ and every $(x,y)$-increment $\alpha$
there is an $(x+\alpha,y)$-increment $\beta$ with $x+\alpha+\beta\in\mathcal J$ and
$y-\alpha-\beta\in\mathcal J$; by a theorem of Geelen this agrees with the usual definition
(see~\cite[Theorem~1]{KobayashiMT06report}).

Let $f\colon\Z^V\to\mathbb R\cup\{+\infty\}$ have a nonempty finite set $\operatorname{dom}
f=\{x:f(x)<+\infty\}$. Following Murota~\cite{Murota06}, $f$ is \emph{M-convex} if it
satisfies the exchange axiom
\begin{quote}
(MJ-EXC) for all $x,y\in\operatorname{dom}f$ and every $(x,y)$-increment $\alpha$ there is an
$(x+\alpha,y)$-increment $\beta$ such that
\(
  f(x)+f(y)\ge f(x+\alpha+\beta)+f(y-\alpha-\beta).
\)
\end{quote}
The inequality includes the requirement that $x+\alpha+\beta$ and $y-\alpha-\beta$ lie in
$\operatorname{dom}f$, so $\operatorname{dom}f$ is a constant-parity jump system. In
particular, $\|x-y\|_1$ is even for all $x,y\in\operatorname{dom}f$: if $\|x-y\|_1=1$, the
only $(x,y)$-increment $\alpha$ gives $x+\alpha=y$, and no $(y,y)$-increment $\beta$ exists;
and otherwise $x+\alpha+\beta\in\operatorname{dom}f$ is closer to $y$ by exactly $2$, so
induction on $\|x-y\|_1$ applies. Hence, $\sum_vx(v)-\sum_vy(v)$ is even.

Let $\pi=\{V_1,\dots,V_q\}$ be a partition of $V$. The \emph{aggregation} of $f$ with respect
to $\pi$ is the function $\tilde f\colon\Z^q\to\mathbb R\cup\{\pm\infty\}$ given by
\[
  \tilde f(\xi_1,\dots,\xi_q)=\inf\Big\{f(x):x\in\Z^V,\ \textstyle\sum_{v\in V_i}x(v)=\xi_i
  \text{ for } i=1,\dots,q\Big\}.
\]

\begin{theorem}[{Kobayashi, Murota, and Tanaka~\cite[Theorem~11]{KobayashiMT06report}; see
also~\cite{KobayashiMT07}}]\label{thm:kmt}
If $f$ is M-convex and $\tilde f>-\infty$, then the aggregation $\tilde f$ is M-convex.
\end{theorem}

We also use two elementary operations. Let $R\subseteq V$ and let $\psi\colon\Z^V\to\Z^V$ be
the involution that replaces $x(v)$ by $1-x(v)$ for $v\in R$. Then $f\circ\psi$ is
M-convex whenever $f$ is: $\psi$ preserves $\ell_1$-distances, and $\alpha$ is an
$(x,y)$-increment if and only if $\psi(x+\alpha)-\psi(x)$ is a $(\psi x,\psi y)$-increment,
with $\psi(x+\alpha+\beta)=\psi(x)+\alpha'+\beta'$ and
$\psi(y-\alpha-\beta)=\psi(y)-\alpha'-\beta'$ for the corresponding increments
$\alpha',\beta'$. Second, let $V=V'\cup V''$ be a partition and $\bar x\in\Z^{V''}$, and define
$g(y)=f(y,\bar x)$ for $y\in\Z^{V'}$. If $f$ is M-convex and $\operatorname{dom}g\ne\emptyset$,
then $g$ is M-convex: for $y,y'\in\operatorname{dom}g$ the points $(y,\bar x)$ and $(y',\bar x)$ agree
on $V''$, so no $((y,\bar x),(y',\bar x))$-increment and no $((y,\bar x)+\alpha,(y',\bar x))$-increment changes a
coordinate in $V''$, and (MJ-EXC) for $f$ yields (MJ-EXC) for $g$.

\subsection{Interpolation}\label{sec:parity-interpolation}

For a vector $\omega\in\mathbb R^{\mathcal P}$ and a family $S$, write
$\omega(S)=\sum_{p\in S}\omega(p)$, and let $\mathbf 1_S\in\{0,1\}^{\mathcal P}$ be the
incidence vector of $S$; we use the same notation for the other vectors in $\mathbb
R^{\mathcal P}$ below. Every subfamily of a feasible family is feasible. For a feasible family
$A$ and an integer $\nu\ge1$, a \emph{$\nu$-move} from $A$ is a feasible family $A'$ with
$|A'|=|A|+1$ and $|A'\setminus A|\le\nu$; it inserts the at most $\nu$ pairs of $A'\setminus
A$ and deletes the $|A'\setminus A|-1$ pairs of $A\setminus A'$. Exchanges of this kind are
those of the local search of Lee, Sviridenko, and Vondr\'ak~\cite{LeeSV10}. We call $A$
\emph{$\nu$-stable} if no $\nu$-move from $A$ exists. More generally, every feasible family
$A'$ with $|A'|>|A|$ and $|A'\setminus A|\le\nu$ contains a $\nu$-move from $A$: since
$|A'\setminus A|=|A'|-|A\cap A'|\ge|A\setminus A'|+1$, the family consisting of $A\cap A'$ and
any $|A\setminus A'|+1$ pairs of $A'\setminus A$ is feasible, has size $|A|+1$, and inserts at
most $\nu$ pairs. Hence, $A$ is $\nu$-stable if and only if no such family $A'$ exists.

\begin{lemma}\label{lem:parity-interpolate}
Let $A$ and $B$ be feasible families with $|A|<|B|$, and let $\theta$ be an integer with
$|A|\le\theta\le|B|$. Put $\zeta=(\theta-|A|)/(|B|-|A|)$. Then there is a probability
distribution on feasible families of size $\theta$ under which every pair $p$ belongs to the
random family with probability $(1-\zeta)\mathbf 1_A(p)+\zeta\mathbf 1_B(p)$.
\end{lemma}

\begin{proof}
If $\theta=|A|$, the point mass on $A$ is the required distribution, so let $\theta>|A|$. Let
$\omega\in\mathbb R^{\mathcal P}$ be an arbitrary cost vector; everything until the last
paragraph of this proof holds for every such $\omega$. For integers $0\le\theta'\le|B|$, let $\Upsilon(\theta')$ be the
minimum of $\omega(S)$ over feasible families $S$ with $|S|=\theta'$; such families exist,
since every subfamily of $B$ is feasible. We first show that
\begin{equation}\label{eq:parity-convex}
  2\Upsilon(\theta')\le\Upsilon(\theta'-1)+\Upsilon(\theta'+1)\qquad(0<\theta'<|B|).
\end{equation}

\emph{A basis function.} Let $E^\circ$ be a set of $2|B|$ new \emph{dummy} elements, and let
$M^\circ$ be the matroid on $E\cup E^\circ$ whose independent sets are the sets $I$ with
$|I|\le2|B|$ and $I\cap E$ independent in $M$; it is the truncation to rank $2|B|$ of the
direct sum of $M$ and the free matroid on $E^\circ$. Its rank is $2|B|$, since $E^\circ$ is
independent in it, so its bases are the sets $I$ of size $2|B|$ with $I\cap E$ independent in $M$.
Every independent set $\hat I$ of $M$ with $|\hat I|\le2|B|$ is $I\cap E$ for such a basis,
obtained by adding $2|B|-|\hat I|$ dummies. Identify subsets of $E\cup E^\circ$ with incidence vectors, and
define $f^\circ(x)=\sum_{e\in x\cap E}\omega(p_e)/2$ if $x$ is a basis of $M^\circ$ and
$f^\circ(x)=+\infty$ otherwise, where $p_e$ is the pair containing $e$.

\emph{$f^\circ$ is M-convex.} Let $I,I'$ be bases and $\alpha$ an $(I,I')$-increment. Suppose
first that $\alpha$ removes an element $e\in I\setminus I'$. The set $I'+e$ contains a unique
circuit $C$, and $e\in C$. If $C-e\subseteq\cl_{M^\circ}(I-e)$, then $e\in\cl_{M^\circ}(I-e)$, contradicting the
independence of $I$; so some $e'\in C-e$ lies outside $\cl_{M^\circ}(I-e)$, and then $e'\in I'\setminus
I$. The set $I-e+e'$ is independent of size $2|B|$, hence a basis, and $I'+e-e'$ is a basis
because it avoids the unique circuit of $I'+e$. The increment $\beta=\chi_{e'}$ is an
$(I-e,I')$-increment, $I+\alpha+\beta=I-e+e'$, and $I'-\alpha-\beta=I'+e-e'$. Since $f^\circ$ is
the restriction of a linear function to its domain, $f^\circ(I)+f^\circ(I')=f^\circ(I-e+e')+
f^\circ(I'+e-e')$. If instead $\alpha$ adds an element $e\in I'\setminus I$, the same argument
with the roles of $I$ and $I'$ exchanged gives $e'\in I\setminus I'$ such that $I'-e+e'$ and
$I+e-e'$ are bases, and $\beta=-\chi_{e'}$ is an $(I+e,I')$-increment. Hence, (MJ-EXC) holds.

\emph{Aggregation.} For every pair $p\in\mathcal P$, write $p=\{a_p,b_p\}$, let
$R=\{b_p:p\in\mathcal P\}$, and let $\psi$ flip the coordinates in $R$ as in
Section~\ref{sec:parity-jump}; then $f^\circ\circ\psi$ is M-convex. Aggregate it with respect to the
partition of $E\cup E^\circ$ into the pairs of $\mathcal P$ and the set $E^\circ$. Since
$\operatorname{dom}f^\circ$ is finite, the aggregation $\tilde f$ is M-convex by
Theorem~\ref{thm:kmt}. For a pair $p$, the aggregated coordinate of $\psi(x)$ is
$x(a_p)+1-x(b_p)$, which equals $1$ if and only if $x$ contains both or neither element of
$p$. Fixing these coordinates to $1$ for all pairs leaves the function $\hat f(\xi)$ of the
single coordinate $\xi=|x\cap E^\circ|$, which is the minimum of $f^\circ(x)$ over bases $x$ of
$M^\circ$ with $x\cap E=\bigcup S$ for a family $S$ and with $|x\cap E^\circ|=\xi$. For such a
basis, $S$ is feasible, $2|S|+\xi=2|B|$, and $f^\circ(x)=\omega(S)$; conversely, every feasible
family $S$ with $|S|\le|B|$ arises from a basis in this way. Hence $\hat f(2|B|-2\theta')=
\Upsilon(\theta')$ for integers $0\le\theta'\le|B|$, and $\hat f$ is $+\infty$ at all other
points: a basis contains at most $2|B|$ elements of $E$, and $\xi=2|B|-2|S|$ is even. Thus,
the domain of $\hat f$ is $\{0,2,\dots,2|B|\}$. Since $\hat f(2|B|)=\omega(\emptyset)=0$, the
domain of $\hat f$ is nonempty, so $\hat f$ is M-convex.

For $0<\theta'<|B|$, apply (MJ-EXC) to $\hat f$ at the points $\xi=2|B|-2\theta'-2$ and
$\xi'=2|B|-2\theta'+2$. The only $(\xi,\xi')$-increment is $+1$, and the only
$(\xi+1,\xi')$-increment is again $+1$, so (MJ-EXC) gives $\hat f(\xi)+\hat f(\xi')\ge2\hat
f(\xi+2)$, which is~\eqref{eq:parity-convex}.

\emph{Convex hull.} By~\eqref{eq:parity-convex}, the differences $\Upsilon(\theta'+1)-\Upsilon(\theta')$
are nondecreasing in $\theta'$. Hence, the average of the first $\theta-|A|$ differences
after $|A|$ is at most the average of all $|B|-|A|$ of them, that is,
\[
  \Upsilon(\theta)\le(1-\zeta)\Upsilon(|A|)+\zeta\Upsilon(|B|)\le(1-\zeta)\,\omega(A)+\zeta\,\omega(B)
  =\omega\cdot\varpi,\qquad \varpi=(1-\zeta)\mathbf 1_A+\zeta\mathbf 1_B.
\]
Let $\mathcal K$ be the convex hull of the incidence vectors of the feasible families of size
$\theta$, a nonempty polytope. If $\varpi\notin\mathcal K$, a separating hyperplane gives
$\omega\in\mathbb R^{\mathcal P}$ such that $\omega\cdot\varpi$ is smaller than the minimum of the
linear function $\omega$ over $\mathcal K$, which is attained at a vertex and equals $\Upsilon(\theta)$,
contradicting the inequality above, which holds for every $\omega$ and in particular for this one. Hence, $\varpi\in\mathcal K$, and the
coefficients of a convex combination give the required distribution.
\end{proof}

\begin{lemma}\label{lem:parity-moves}
Let $A$ and $B$ be feasible families with $|A|<|B|$, and let $\nu\ge1$ be an integer. Then there are at
least $(|B|-|A|)-|A\setminus B|/\nu$ distinct $\nu$-moves $A'$ from $A$, each with
$A\cap B\subseteq A'\subseteq A\cup B$.
\end{lemma}

\begin{proof}
Apply Lemma~\ref{lem:parity-interpolate} with $\theta=|A|+1$, so that $\zeta=1/(|B|-|A|)$, and
let $A'$ be the random family. Pairs of $A\cap B$ belong to $A'$ with probability $1$, and
pairs outside $A\cup B$ with probability $0$, so every family in the support lies between
$A\cap B$ and $A\cup B$. Every pair of $B\setminus A$ belongs to $A'$ with probability $\zeta$,
and every pair of $A\setminus B$ is missing from $A'$ with probability $\zeta$. Since
$|A'|=|A|+1$, each family in the support contains a pair of $B\setminus A$, so it has
probability at most $\zeta$. The number $\ell_{\rm del}=|A\setminus A'|$ of deleted pairs satisfies
$\E \ell_{\rm del}=\zeta|A\setminus B|$, and $A'$ inserts $\ell_{\rm del}+1$ pairs. By Markov's
inequality, $\Pr[\ell_{\rm del}\ge\nu]\le\zeta|A\setminus B|/\nu$. If $\ell_{\rm mv}$ families of the
support insert at most $\nu$ pairs, then $\ell_{\rm mv}\zeta\ge\Pr[\ell_{\rm del}\le\nu-1]\ge
1-\zeta|A\setminus B|/\nu$, and multiplying by $|B|-|A|=1/\zeta$
gives the claim. Each of these families is a $\nu$-move.
\end{proof}

\subsection{The price sweep}\label{sec:parity-sweep}

Fix an integer $\nu\ge1$. The algorithm is driven by the following lemma, which determines how
long a family stays optimal when the scores of its pairs increase slightly faster than those of
the other pairs.

\begin{lemma}\label{lem:parity-tie}
Let $c\in\mathbb R^{\mathcal P}$, and let $A$ be a feasible family with $c(A)\ge c(S)$ for
every feasible family $S$. Let $\kappa\in\mathbb R^{\mathcal P}$ be given by $\kappa(p)=1+1/\nu$
for $p\in A$ and $\kappa(p)=1$ for $p\notin A$. For every $\nu$-move $A'$ from $A$, let
$\delta(A')=|A\setminus A'|$ and
\[
  h(A')=\frac{c(A)-c(A')}{1-\delta(A')/\nu},
\]
and let $h^\ast$ be the minimum of $h(A')$ over all $\nu$-moves $A'$ from $A$, or $+\infty$ if
there is none. Then, for every real number $u$ with $0\le u\le h^\ast$, the family $A$
maximizes $c+u\kappa$ over all feasible families. If $h^\ast<+\infty$, then every $\nu$-move
$A'$ from $A$ with $h(A')=h^\ast$ also maximizes $c+h^\ast\kappa$.
\end{lemma}

\begin{proof}
A $\nu$-move $A'$ satisfies $\delta(A')=|A'\setminus A|-1\le\nu-1$, so the denominator in
$h(A')$ is positive, and $h(A')\ge0$ because $c(A)\ge c(A')$; thus $h^\ast\ge0$. For every
family $S$, we have $\kappa(S)=|S|+|S\cap A|/\nu$, and hence, for every feasible family $B$,
\begin{equation}\label{eq:parity-rate}
  \kappa(B)-\kappa(A)=|B|-|A|-|A\setminus B|/\nu .
\end{equation}
Fix $u$ with $0\le u\le h^\ast$, and write $c_u=c+u\kappa$. Let $B$ be a feasible family; we
show that $c_u(B)\le c_u(A)$, distinguishing three cases.

If $|B|\le|A|$, then~\eqref{eq:parity-rate} gives $\kappa(B)\le\kappa(A)$, and together with
$c(B)\le c(A)$ and $u\ge0$ this gives $c_u(B)\le c_u(A)$.

Let $|B|=|A|+1$. If $|A\setminus B|\ge\nu$, then $\kappa(B)-\kappa(A)=1-|A\setminus
B|/\nu\le0$, and we conclude as before. Otherwise, $|B\setminus A|=|A\setminus B|+1\le\nu$, so
$B$ is a $\nu$-move from $A$ with $\delta(B)=|A\setminus B|$, and by the definition of $h(B)$,
\[
  c_u(B)-c_u(A)=-\big(1-\delta(B)/\nu\big)h(B)+u\big(1-\delta(B)/\nu\big)
  =\big(1-\delta(B)/\nu\big)\big(u-h(B)\big)\le0,
\]
since $u\le h^\ast\le h(B)$.

Let $|B|\ge|A|+2$. Apply Lemma~\ref{lem:parity-interpolate} with $\theta=|A|+1$, and let $A'$
be the random feasible family of size $|A|+1$, so that $\E\mathbf 1_{A'}=(1-\zeta)\mathbf
1_A+\zeta\mathbf 1_B$ with $\zeta=1/(|B|-|A|)$. Since $c_u(S)$ is a linear function of
$\mathbf 1_S$,
\[
  \E\,c_u(A')-c_u(A)=\zeta\big(c_u(B)-c_u(A)\big).
\]
By the previous case, $c_u(A')\le c_u(A)$ for every family $A'$ in the support, so the left
side is at most $0$, and $\zeta>0$ gives $c_u(B)\le c_u(A)$.

Thus, $A$ maximizes $c_u$. If $h^\ast<+\infty$ and $A'$ is a $\nu$-move with
$h(A')=h^\ast$, the computation in the second case with $u=h^\ast$ gives
$c_{h^\ast}(A')=c_{h^\ast}(A)$, so $A'$ maximizes $c_{h^\ast}$ as well.
\end{proof}

\paragraph{The algorithm.} Let $W$ be the largest weight of a pair, or $0$ if $n=0$. The
algorithm maintains a \emph{price} $\lambda\ge0$, \emph{bonuses} $\sigma(p)\ge0$ for
$p\in\mathcal P$, and a feasible family $A$; the \emph{scores} are
$c(p)=w(p)-\lambda+\sigma(p)$. It maintains the invariant
\begin{quote}
(Inv) $c(A)\ge c(S)$ for every feasible family $S$.
\end{quote}
Initially, $\lambda=W$, $\sigma=0$, and $A=\emptyset$; then every score is at most $0$, so
every family has score at most $0=c(\emptyset)$, and (Inv) holds. Whenever $\lambda=0$, the
algorithm stops and returns $A$. While $\lambda>0$, it performs an \emph{iteration}: it computes $h^\ast$ as in Lemma~\ref{lem:parity-tie}
for the current $c$ and $A$, records the first $\nu$-move $A^\ast$ from $A$, in a fixed order,
with $h(A^\ast)=h^\ast$ if $h^\ast<+\infty$, puts $u=\min(\lambda,h^\ast)$, replaces $\lambda$ by $\lambda-u$,
and replaces $\sigma(p)$ by $\sigma(p)+u/\nu$ for every $p\in A$. If now $\lambda>0$, then
$u=h^\ast$ is finite, and the algorithm replaces $A$ by the recorded move $A^\ast$; otherwise,
it stops.

\begin{proof}[Proof of Theorem~\ref{thm:parity-ptas}: correctness]
In an iteration, the update changes every score $c(p)$ by $u$ if $p\notin A$ and by
$u+u/\nu$ if $p\in A$, so the new scores are $c+u\kappa$ with $\kappa$ as in
Lemma~\ref{lem:parity-tie}. Since $0\le u\le h^\ast$, the lemma shows that $A$ satisfies (Inv)
for the new scores, and if the algorithm moves to the recorded $\nu$-move $A^\ast$, then
$h(A^\ast)=h^\ast=u$, and the lemma shows that $A^\ast$ does. Hence, (Inv) holds throughout. Every iteration that does not stop
increases $|A|$ by one, and $|A|\le n$, so there are at most $n+1$ iterations, and the family
changes at most $n$ times, each time by a $\nu$-move, which deletes $s-1$ pairs and inserts
$s\le\nu$ pairs.

We show that $0\le\sigma(p)\le w(p)/\nu$ for every pair $p$ at all times. The bonus of $p$
increases only in iterations that start with $p\in A$, and then by $u/\nu$, where $u$ is the
decrease of the price in the same iteration. If $p$ never belongs to $A$, then $\sigma(p)=0$.
Otherwise, consider the first iteration at whose end $p\in A$. Since $A$ is empty initially, $p$
is inserted at the end of this iteration, after the update of the price and the bonuses, so
$\sigma(p)=0$ at this moment; let $\lambda_0$ be the price at this moment. By (Inv) and since
$A\setminus\{p\}$ is feasible, $c(p)=c(A)-c(A\setminus\{p\})\ge0$, that is,
$w(p)-\lambda_0\ge0$. All later increases of $\sigma(p)$ add up to at most $1/\nu$ times the
total later decrease of the price, which is at most $\lambda_0$ because the price stays
nonnegative. Hence, $\sigma(p)\le\lambda_0/\nu\le w(p)/\nu$.

When the algorithm stops, $\lambda=0$, so the scores are $w^+=w+\sigma$, and $w(p)\le w^+(p)\le
(1+1/\nu)w(p)$ for every pair $p$. Let $B$ be a feasible family with $w(B)=\OPT$. By (Inv),
\[
  \OPT=w(B)\le w^+(B)\le w^+(A)\le(1+1/\nu)\,w(A).
\]
This also holds if $W=0$, when $\OPT=0$.
\end{proof}

\paragraph{Implementation.} To compute $h^\ast$, an iteration enumerates the \emph{candidates}
$(T_{\rm out},T_{\rm in})$ with $T_{\rm out}\subseteq A$, $T_{\rm in}\subseteq\mathcal
P\setminus A$, $|T_{\rm in}|=s$, and $|T_{\rm out}|=s-1$ for some $1\le s\le\min(\nu,n-|A|,|A|+1)$, each
listed in increasing order, and for each
of them queries the independence of $\bigcup A'$ for $A'=(A\setminus T_{\rm out})\cup T_{\rm
in}$; the feasible families among these are exactly the $\nu$-moves from $A$.

\begin{proof}[Proof of Theorem~\ref{thm:parity-ptas}: cost]
Fix an order of $\mathcal P$ and a padding symbol $\square\notin\mathcal P$, and map
$(T_{\rm out},T_{\rm in})$ to the string of length $2\nu-1$ that lists $T_{\rm out}$ in
increasing order, then $T_{\rm in}$ in increasing order, and then $2\nu-2s$ copies of $\square$.
This map is injective, since $s$ is determined by the number of symbols other than $\square$,
which is $2s-1$. Hence, an iteration makes at most $(n+1)^{2\nu-1}$ queries, and with at most
$n+1$ iterations, the algorithm makes at most $(n+1)^{2\nu}$ queries.

The input lists the $2n$ elements, so $n\le N$. Every weight is given as a quotient of two
integers; let $D_0$ be the product of the denominators, which has at most $N$ bits; computing $D_0$
and the numerators $D_0w(p)$ takes $O(n)$ multiplications and exact divisions of integers
of $O(N)$ bits. The
algorithm keeps $\lambda$ and all $\sigma(p)$ as integer multiples of $1/D$ for a common
denominator $D$, initially $D=D_0$, so that all scores are multiples of $1/D$ as well. For a
$\nu$-move $A'$, write $c(A)-c(A')=m(A')/D$ with an integer $m(A')\ge0$; then
$h(A')=\nu\,m(A')/(D(\nu-\delta(A')))$, and two such quotients, or one of them and $\lambda$,
are compared by cross-multiplication. If an iteration moves to the recorded move $A^\ast$, then $u=h(A^\ast)$, where $m(A^\ast)$ and
$\delta(A^\ast)$ are computed before the update, so $u/\nu=m(A^\ast)/(D(\nu-\delta(A^\ast)))$ and
$u$ are integer multiples of $1/(D(\nu-\delta(A^\ast)))$, and the algorithm multiplies $D$ by
$\nu-\delta(A^\ast)\le\nu$; in the last iteration, $u$ is the old price, and it multiplies $D$
by $\nu$. Whenever $D$ is multiplied by a factor, all stored numerators, namely those of
$\lambda$, of the bonuses, and of the weights, are multiplied by the same factor. Hence, $D\le D_0\nu^{n+1}$ throughout. Since
$0\le\lambda\le W\le2^N$ and $0\le\sigma(p)\le W$, every integer that the algorithm stores or
compares, including the numerators $D\,c(S)$ of the scores of families and the products formed
in the comparisons, has absolute value at most $((n+2)(1+W)D(1+\nu))^{O(1)}$, hence
$\ell_{\rm bit}=O((N+2)\log(2\nu))$ bits, since $n\le N$, $W\le2^N$, and $D\le2^N\nu^{N+1}$. An arithmetic
operation or comparison on such integers takes $O(\ell_{\rm bit}^2)$ bit operations.

For one candidate $(T_{\rm out},T_{\rm in})$, advancing the enumeration, writing down the
$O(n)$ elements of the query set, and computing $m(A')=D\,c(T_{\rm out})-D\,c(T_{\rm in})$ from
the stored numerators of the pair scores together with $\delta(A')=s-1$ take $O(n)$ operations
on integers of $O(\ell_{\rm bit})$ bits and on indices of $O(\log(n+2))$ bits; note that $s\le n$. The
remaining work of an iteration, namely computing the pair scores, updating $h^\ast$, $\lambda$,
$\sigma$, $D$ and $A$, including the rescaling of the numerators, takes $O(n)$ such operations
per iteration. Hence, the
number of bit operations is at most a constant times
\[
  (n+1)^{2\nu}(N+2)^{3}\log^2(2\nu)\le(N+1)^{2\nu}(N+2)^{3}(2\nu)^2.
\]
Finally, $(N+1)^{2\nu}=(N+2)^{2\nu}(1-1/(N+2))^{2\nu}\le(N+2)^{2\nu}\exp(-2\nu/(N+2))$, and
$(2\nu)^2\exp(-2\nu/(N+2))\le4(N+2)^2$, because $z^2\exp(-z)\le4/\exp(2)<4$ for all real
$z\ge0$. So the number of bit operations is $O((N+2)^{2\nu+5})$.
\end{proof}

\subsection{Unit weights}\label{sec:parity-unit}

In this subsection, all weights are $1$, so that $\OPT$ is the largest size of a feasible
family. Theorem~\ref{thm:parity-ptas} applies, but for unit weights the plain local search of
Lee, Sviridenko, and Vondr\'ak~\cite{LeeSV10} with $\nu$-moves already achieves the same ratio,
and the ratio is tight for it. We also prove, for completeness, the known lower bound on the
number of queries.

\begin{theorem}\label{thm:parity-unit}
Let $\nu\ge1$ be an integer, and consider unweighted \prob{Matroid $2$-Parity} with $n$ pairs.
\begin{enumerate}
\item[(a)] Every $\nu$-stable feasible family $A$ satisfies $\OPT\le(1+1/\nu)|A|$. For every
$\nu$, there is an instance whose matroid is a partition matroid, with a $\nu$-stable feasible
family $A$ such that $\OPT=(1+1/\nu)|A|$. Local search with $\nu$-moves finds a $\nu$-stable
feasible family, or an optimal one, using at most $(n+1)^{2\nu}$ independence queries and
$O((n+2)^{2\nu+1}\log(n+2))$ further bit operations.
\item[(b)] Let $\eps>0$ and $\nu=\lceil1/\eps\rceil$, and let $n\ge\nu$. Every randomized
algorithm that, on every instance with $n$ pairs, returns a feasible family of size at least
$\OPT/(1+\eps)$ with probability at least $2/3$ makes at least $\frac23\binom n\nu-1$
independence queries on some instance with $n$ pairs, for some outcome of its random bits.
\end{enumerate}
\end{theorem}

Part~(b) is restated in the introduction as Theorem~\ref{thm:parity-unit-intro}. Hamada and
Iwata~\cite{HamadaI26} proved the bound of part~(a) for linear matroids, by a
linear-algebraic argument. Part~(b) is a straightforward consequence of the classical
constructions of Lov\'asz~\cite{Lovasz80} and of Jensen and Korte~\cite{JensenK82}; Huang and
Ward~\cite{HuangW23} record that, for fixed $\nu$ and as $n\to\infty$, finding $\nu$ pairs with
independent union requires $\Omega(n^\nu)$ queries on such instances. We do not claim part~(b)
as new and include its proof for completeness.

\begin{proof}[Proof of Theorem~\ref{thm:parity-unit}(a): the bound and tightness]
Let $A$ be $\nu$-stable and let $B$ be a feasible family with $|B|=\OPT$. If $|B|>|A|$, then
Lemma~\ref{lem:parity-moves} gives at least $(|B|-|A|)-|A\setminus B|/\nu$ $\nu$-moves from
$A$; since there are none, $|B|-|A|\le|A\setminus B|/\nu\le|A|/\nu$. In either case,
$\OPT\le(1+1/\nu)|A|$.

For tightness, take the path with vertices $0,1,\dots,2\nu+1$ and edges $\{i-1,i\}$ for
$1\le i\le2\nu+1$. The ground set consists of the $4\nu+2$ incidences $(i,i-1)$ and $(i,i)$,
the pair of the edge $\{i-1,i\}$ is $\{(i,i-1),(i,i)\}$, and $M$ is the partition matroid in
which a set is independent if it contains at most one incidence at every vertex; here
$(i,i-1)$ is an incidence at the vertex $i-1$ and $(i,i)$ one at the vertex $i$. A family is feasible if and only if its edges form
a matching. The family $A$ of the edges $\{i-1,i\}$ with $i$ even is a matching of size $\nu$. A
matching of size $\nu+1$ covers all $2\nu+2$ vertices, so it contains $\{0,1\}$, the only edge
at $0$, hence not $\{1,2\}$, and so it contains $\{2,3\}$, the only remaining edge at $2$;
continuing, it consists of the $\nu+1$ edges $\{i-1,i\}$ with $i$ odd. Thus,
$\OPT=\nu+1$, and the only feasible family of size $\nu+1$ inserts $\nu+1$ pairs into $A$, so
$A$ is $\nu$-stable with $\OPT=(1+1/\nu)|A|$.
\end{proof}

\begin{proof}[Proof of Theorem~\ref{thm:parity-unit}(a): the search]
If $n=0$, return the empty family. Otherwise, let $\nu'=\min(\nu,n)$. Starting from
$A=\emptyset$, repeat the following scan: enumerate, in a fixed order, all lists consisting
of $\iota$ distinct pairs outside $A$ followed by $\iota-1$ distinct pairs of $A$, for
$1\le\iota\le\nu'$; for each list, query the independence of the union of the family $A'$
obtained by inserting the first $\iota$ pairs and deleting the others, and if it is
independent, replace $A$ by $A'$ and start a new scan. If a scan finds no such list, return
$A$.

Every family $A'$ found is a $\nu'$-move, so $|A|$ increases with every completed scan
except the last; as $|A|\le n$, there are at most $n+1$ scans. A scan enumerates at most
$\sum_{\iota=1}^{\nu'}n^{2\iota-1}\le(n+1)^{2\nu'-1}$ lists, where the inequality compares
the sum with terms of the binomial expansion; so there are at most
$(n+1)^{2\nu'}\le(n+1)^{2\nu}$ queries. As in the rest of this section, we count bit operations, and an access to an array of
$O(n+2)$ entries costs $O(\log(n+2))$ bit operations for the address arithmetic. Keep a bit
array marking the pairs of $A$. A list has $2\iota-1\le2\nu'-1<2n$ entries, since
$\iota\le\nu'\le n$, and each entry is a pair index of $O(\log(n+2))$ bits. Advancing the
enumeration to the next list, checking that its entries are distinct and lie on the correct
sides of $A$ (with a second bit array that is set and then cleared), and writing down the
$O(n)$ elements of the query set take $O(n+2)$ array accesses and comparisons of indices,
hence $O((n+2)\log(n+2))$ bit operations per list. So the bit operations number $O((n+2)^{2\nu+1}\log(n+2))$.

The returned family $A$ is $\nu'$-stable. If $\nu'=\nu$, part~(a) gives $|A|\ge\OPT/(1+1/\nu)$.
If $\nu'=n<\nu$, then $A$ is optimal: if $|A|=n$, this is clear, and otherwise part~(a) gives
$\OPT\le|A|+|A|/n<|A|+1$, so $\OPT\le|A|$ because $\OPT$ is an integer.
\end{proof}

\paragraph{The oracle lower bound.} We now prove part~(b). Let $E$ consist of $n$ pairs and
put $\nu=\lceil1/\eps\rceil\le n$. Call a set of $2\nu$ elements \emph{full} if it is the
union of $\nu$ pairs. For a family $H_\star$ of $\nu$ pairs, let $\mathcal M_{H_\star}$ be
the set system on $E$ consisting of all sets of size less than $2\nu$, all sets of size
$2\nu$ that are not full, and the set $\bigcup H_\star$; let $\mathcal M_\emptyset$ consist
only of the sets of the first two kinds.

\emph{These are matroids.} Each system is closed under taking subsets, since every proper
subset of a set of size $2\nu$ has size less than $2\nu$. Let $I,I'$ be members with
$|I|<|I'|$. If $|I|<2\nu-1$, then $I+e$ is a member for every $e\in I'\setminus I$. Otherwise,
$|I|=2\nu-1$ and $|I'|=2\nu$. If $I'\setminus I$ has a single element $e$, then $I\subseteq I'$
and $I+e=I'$ is a member. If $I'\setminus I$ contains two elements $e\ne e'$, the sets $I+e$ and
$I+e'$ are distinct and share the $2\nu-1$ elements of $I$; two distinct full sets share at
most $2\nu-2$ elements, since they differ in at least one pair. So at most one of $I+e$ and
$I+e'$ is full, and if one of them is not a member, the other is a member. Hence both
systems satisfy the augmentation axiom, and they are the independent sets of matroids.

\emph{Optimal families.} In $\mathcal M_\emptyset$, the feasible families have at most
$\nu-1$ pairs. In $\mathcal M_{H_\star}$, the only feasible family of $\nu$ pairs is
$H_\star$, and no family of more than $\nu$ pairs is feasible, so $\OPT=\nu$. Every other
feasible family has at most $\nu-1$ pairs, and $\nu-1<\nu/(1+\eps)$, because $\nu-1<1/\eps$
gives $(\nu-1)(1+\eps)<\nu$. Hence, an algorithm succeeds on $\mathcal M_{H_\star}$ only if it
returns $H_\star$.

\begin{proof}[Proof of Theorem~\ref{thm:parity-unit}(b)]
Consider an algorithm as in part~(b), and let $\ell_{\rm q}$ be the largest number of queries it
makes on an instance $\mathcal M_{H_\star}$, over all families $H_\star$ of $\nu$ pairs and
all outcomes of its random bits; if there is no largest number, there is nothing to prove.
Fix an outcome $\varsigma$ of the random bits, and run the algorithm with $\varsigma$ on
$\mathcal M_\emptyset$ until it halts or is about to make its $(\ell_{\rm q}+1)$-st query. Let
$\mathcal Q_\varsigma$ be the set of at most $\ell_{\rm q}$ queried sets, and let $S_\varsigma$
be the output if the run halts. Suppose that $\bigcup H_\star\notin\mathcal Q_\varsigma$. The
oracles of $\mathcal M_\emptyset$ and $\mathcal M_{H_\star}$ answer differently only on
$\bigcup H_\star$, so the run with $\varsigma$ on $\mathcal M_{H_\star}$ performs the same
computation as the run above, step by step, for as long as the latter lasts. The run on
$\mathcal M_{H_\star}$ makes at most $\ell_{\rm q}$ queries, so it is never about to make an
$(\ell_{\rm q}+1)$-st query. Hence, either both runs compute forever, and the algorithm fails on
$\mathcal M_{H_\star}$, or the run above halts and both runs return $S_\varsigma$. Hence,
with the bits $\varsigma$, the algorithm succeeds on $\mathcal M_{H_\star}$ only if
$\bigcup H_\star\in\mathcal Q_\varsigma$ or $H_\star=S_\varsigma$, which holds for at most
$\ell_{\rm q}+1$ families $H_\star$.

Now choose $H_\star$ uniformly among the $\binom n\nu$ families of $\nu$ pairs, independently of
the random bits. By the previous paragraph, the probability of success is at most
$(\ell_{\rm q}+1)/\binom n\nu$ for every fixed $\varsigma$, hence also on average over
$\varsigma$. Since the algorithm succeeds with probability at least $2/3$ on every
$\mathcal M_{H_\star}$, we get $\ell_{\rm q}\ge\frac23\binom n\nu-1$.
\end{proof}

\begin{remark}\label{rem:parity-eptas}
For fixed $\eps$, the bound of part~(b) is $\Omega(n^{\lceil1/\eps\rceil})$, while
Theorem~\ref{thm:parity-ptas} with $\nu=\lceil1/\eps\rceil$ uses at most
$(n+1)^{2\lceil1/\eps\rceil}$ queries, also with weights. So the degree of the best polynomial
bound on the number of queries of an approximation scheme is between $\lceil1/\eps\rceil$ and
$2\lceil1/\eps\rceil$, with or without weights, hence $\Theta(1/\eps)$ as $\eps\to0$. In
particular, \prob{Matroid Parity} with an independence oracle has no EPTAS, that is, no
approximation scheme whose number of queries is at most a function of $\eps$ times a
polynomial in $n$ of a fixed degree, even with unit weights and even if the algorithm is
randomized: for $\eps$ with $\lceil1/\eps\rceil$ larger than that degree, such a scheme would
contradict part~(b) for large $n$. As with part~(b), these lower bounds follow easily from the
classical constructions~\cite{Lovasz80,JensenK82,HuangW23}, and we do not claim them as new.
\end{remark}

\section{Hardness of approximation}\label{sec:hardness}

\begin{theorem}\label{thm:hardness}
For every $\eps>0$, there is $k_0$ such that for every $k\ge k_0$, the following holds.
There is a randomized polynomial-time reduction that maps a \prob{3-SAT} formula $\varphi$
to an instance $H$ of unweighted \kDM{} and rationals $\theta_{\mathrm{yes}},\theta_{\mathrm{no}}$ with
$\theta_{\mathrm{yes}}/\theta_{\mathrm{no}}>k/(4+\eps)$, such that
\begin{itemize}
\item if $\varphi$ is satisfiable, then $\nu(H)\ge \theta_{\mathrm{yes}}$ with probability at least
$2/3$;
\item if $\varphi$ is unsatisfiable, then $\nu(H)\le \theta_{\mathrm{no}}$ with probability at least
$2/3$.
\end{itemize}
Consequently, unless $\NP\subseteq\BPP$, no polynomial-time algorithm approximates
unweighted \kDM{} within a factor of $k/(4+\eps)$.
\end{theorem}

The other problems contain unweighted \kDM{} as a special case: \kSP{} and the weighted
versions directly, \prob{Maximum Weight Independent Set} in $K_{1,k+1}$-free graphs through
the conflict graph (Section~\ref{sec:clawfree}), and $k$-\prob{Matroid Intersection} because
the edges of a $k$-partite hypergraph form a matching exactly when, for each part, no two of
them share a vertex of that part, which is independence in a partition matroid.

\begin{corollary}\label{cor:hardness}
For every $\eps>0$ and every sufficiently large $k$, unless $\NP\subseteq\BPP$, there is
no polynomial-time $k/(4+\eps)$-approximation algorithm for unweighted or weighted \kSP,
for weighted \kDM, for \prob{Maximum Weight Independent Set} in $K_{1,k+1}$-free graphs,
or for $k$-\prob{Matroid Intersection}.
\end{corollary}

As observed in~\cite{LeeST25,MinzerZ26}, hardness for \kDM{} also transfers to
$k$-\prob{Matchoid} and \prob{Matroid $k$-Parity}. For $k$-\prob{Matroid Intersection},
$k$-\prob{Matchoid}, and \prob{Matroid $k$-Parity}, Theorems~\ref{thm:matchoid}
and~\ref{thm:parity} show that the factor is tight, and
Section~\ref{sec:oracle-lower} shows that it remains optimal for algorithms with unbounded
computation and polynomially many independence queries.

The proof follows the outline in Section~\ref{sec:intro}: Section~\ref{sec:sampling}
reduces the degree of a $2$-CSP to $d$ while keeping a gap of about $d/2$, and
Section~\ref{sec:encoding} encodes the result as an instance of \kDM{} with $k\approx2d$.

\subsection{The source problem}

A \emph{bipartite $2$-CSP} $\Psi$ consists of disjoint sets $Y_1,Y_2$ of variables, a finite
alphabet $\Sigma$, and a list $T$ of tests. Each test $C\in T$ has a variable $u_C\in
Y_1$, a variable $v_C\in Y_2$, and a relation $\Pi_C\subseteq\Sigma\times\Sigma$; the
list may contain repeated tests. A labeling $\sigma\colon Y_1\cup Y_2\to\Sigma$ satisfies
$C$ if $(\sigma(u_C),\sigma(v_C))\in\Pi_C$, and $\val(\Psi)$ is the largest
fraction of the tests satisfied by a labeling. The \emph{degree} of a variable is the number
of tests that contain it, and $\Psi$ is \emph{fully regular} if all variables have the same
degree.

\begin{theorem}[Minzer and Zheng~{\cite[Theorem~6.5]{MinzerZ26}}]\label{thm:mz}
For all $\eps,\delta>0$ and every sufficiently large $R$, it is NP-hard to distinguish
fully regular bipartite $2$-CSPs $\Psi$ with alphabet size $R$ and $\val(\Psi)\ge1-\delta$
from those with $\val(\Psi)\le R^{-(1-\eps)}$.
\end{theorem}

Theorem~6.5 of~\cite{MinzerZ26} is stated for fully regular $r$-partite $r$-CSPs of every
arity $r$, with soundness $R^{-(1-\eps)(r-1)}$; Theorem~\ref{thm:mz} is the case $r=2$. The
$2$-CSP hardness itself goes back to~\cite{MinzerZ24}; our contribution is the reduction
from it to \kDM. We apply Theorem~\ref{thm:mz} only with alphabet sizes that are powers of
two.

In a fully regular instance with positive degree, $|Y_1|=|Y_2|$, because every test has one
variable on each side. Hence, with $Y=Y_1\cup Y_2$, a uniformly random test contains a given
variable with probability exactly $2/|Y|$.

\subsection{Sampling a sparse subinstance}\label{sec:sampling}

The sampling step adapts the sampling and pruning argument of Lee, Svensson, and
Thiery~\cite{LeeST25}; the difference is that we choose the degree $d$ much smaller than the
alphabet. Below, $\mathrm e$ denotes Euler's number.

\begin{lemma}\label{lem:sampling}
Let $0<\eta\le1/24$, let $d$ and $R$ be integers with $\mathrm e\,d<R^{2\eta}$, and let
$\Psi$ be a fully regular bipartite $2$-CSP with variable set $Y$ and alphabet size at most
$R$. Draw $M=|Y|d/2$ tests (an integer, since $|Y|$ is even) of $\Psi$ independently and uniformly at random, and then, as
long as some variable has degree greater than $d$, delete one sampled test containing such a
variable. Let $\Psi'$ be the resulting instance, in which every variable has degree at most
$d$.
\begin{enumerate}[label=(\alph*)]
\item If $\val(\Psi)\ge1-\eta^2$, then with probability at least $1-\eta-2/(\eta\sqrt d)$
some labeling satisfies at least $(1-\eta)M$ tests of $\Psi'$.
\item If $\val(\Psi)\le R^{-(1-\eta)}$, then with probability at least $1-R^{-\eta/2}$ no
labeling satisfies more than $(1+4\eta)|Y|$ tests of $\Psi'$.
\end{enumerate}
\end{lemma}
\begin{proof}
(a) Fix a labeling $\sigma$ that satisfies a $(1-\eta^2)$-fraction of the tests of $\Psi$.
The expected number of sampled tests that $\sigma$ violates is at most $\eta^2M$. The degree
of a variable in the sample is binomially distributed with $M$ trials and success
probability $2/|Y|$, so it has mean $d$ and variance at most $d$, and its expected excess
over $d$ is at most $\sqrt d$. Each deletion decreases the total excess
$\sum_v\max(0,\deg(v)-d)$ by at least one, so the expected number of deleted tests is at most
$|Y|\sqrt d=2M/\sqrt d$. By Markov's inequality, the probability that more than $\eta M$
tests are violated or deleted is at most $(\eta^2+2/\sqrt d)/\eta$.

(b) Let $t_0=\lfloor(1+4\eta)|Y|\rfloor+1$; we may assume $t_0\le M$. For a fixed labeling
and a fixed set of $t_0$ positions in the sample, the probability that the labeling satisfies
the tests at all these positions is at most $R^{-(1-\eta)t_0}$, by independence. There are at
most $R^{|Y|}$ labelings and $\binom M{t_0}\le(\mathrm eM/t_0)^{t_0}\le(\mathrm ed)^{t_0}$ sets of
positions, where we used $t_0>|Y|$. Since $\mathrm ed<R^{2\eta}$, the probability that some
labeling satisfies $t_0$ sampled tests is at most
\[
  R^{|Y|}\,\big(\mathrm e d\,R^{-(1-\eta)}\big)^{t_0}\ \le\ R^{\,|Y|-(1-3\eta)t_0}\ \le\
  R^{\,|Y|-(1-3\eta)(1+4\eta)|Y|}\ \le\ R^{-\eta|Y|/2},
\]
where the last step uses $(1-3\eta)(1+4\eta)\ge1+\eta/2$ for $\eta\le1/24$. Deleting tests
does not increase the number of satisfied tests.
\end{proof}

\subsection{Encoding agreement with few parts}\label{sec:encoding}

To turn a sparse $2$-CSP into a hypergraph, we give the tests of each variable distinct
identifiers from an abelian group $\mathcal G$ of order at least $d$, and we let the labels
be elements of an abelian group $\mathcal X$. Edges of two different tests at a common
variable should intersect exactly when the labels differ. The following notion lets a few
coordinates detect every difference of labels.

\begin{definition}
Let $\mathcal X$ and $\mathcal G$ be finite abelian groups. A list $\lambda_1,\dots,\lambda_\Lambda$
of homomorphisms from $\mathcal X$ to $\mathcal G$ is \emph{covering} if for every
$\upsilon\in\mathcal X\setminus\{0\}$ and every $g\in\mathcal G\setminus\{0\}$ there is an
index $i$ with $\lambda_i(\upsilon)=g$.
\end{definition}

A single nonzero $\upsilon$ must reach $|\mathcal G|-1$ values, so $\Lambda\ge|\mathcal G|-1$.
Lemma~\ref{lem:covering} below shows that $\Lambda$ close to $|\mathcal G|$ is possible even
when $|\mathcal X|$ is a large power of $|\mathcal G|$.

\begin{lemma}\label{lem:encoding}
Let $\Psi$ be a bipartite $2$-CSP whose alphabet is a subset of a finite abelian group
$\mathcal X$ and in which every variable has degree at most $|\mathcal G|$, and let
$\lambda_1,\dots,\lambda_\Lambda\colon\mathcal X\to\mathcal G$ be a covering list. There is a
$(2\Lambda+1)$-partite hypergraph $H_\Psi$, in which every edge has exactly one vertex in each
part and which can be computed in time polynomial in $|T|$, $|\mathcal X|$,
$|\mathcal G|$, and $\Lambda$, such that $\nu(H_\Psi)$ equals the largest number of tests of
$\Psi$ satisfied by a labeling.
\end{lemma}
\begin{proof}
For every variable $v$, give the tests containing $v$ distinct identifiers
$\iota(v,C)\in\mathcal G$. The hypergraph has a \emph{test part}, with vertex set $T$,
and for $j\in\{1,2\}$ and $i\in\{1,\dots,\Lambda\}$ a part $(j,i)$ with vertex set
$Y_j\times\mathcal G$. For every test $C$ and every pair $(\alpha,\beta)\in\Pi_C$,
there is one edge. It consists of the vertex $C$ in the test part and, for every $i$, the
vertex $(u_C,\iota(u_C,C)+\lambda_i(\alpha))$ in part $(1,i)$ and the vertex
$(v_C,\iota(v_C,C)+\lambda_i(\beta))$ in part $(2,i)$.

Two edges of the same test meet in the test part. Consider edges of distinct tests
$C\ne C'$, with label pairs $(\alpha,\beta)$ and $(\alpha',\beta')$. In a part $(1,i)$,
they meet if and only if $u_C=u_{C'}=u$ and
$\lambda_i(\alpha-\alpha')=\iota(u,C')-\iota(u,C)$. The right-hand side is nonzero.
Hence, the edges never meet there if $\alpha=\alpha'$, and if $\alpha\ne\alpha'$ the
covering property gives an $i$ for which they meet. The same holds for the parts $(2,i)$.
Thus, two edges of distinct tests are disjoint if and only if they assign the same label to
every variable they share.

Consequently, a matching consists of edges of distinct tests whose labels are consistent,
and any labeling that extends these labels satisfies all of these tests. Conversely, for a
labeling $\sigma$, the edges with label pair $(\sigma(u_C),\sigma(v_C))$, one for each
satisfied test $C$, form a matching.
\end{proof}

In our construction, the labels are $\F_p$-affine maps $f\colon\F_q\to\F_q$, and $\mathcal G=\F_q^2$. Every nonzero element of $\F_q^2$ lies on a line through
the origin, of the form $\F_q(1,\xi)$ or $\F_q(0,1)$. For the difference $f$ of two labels, the
vector $(f(\xi),\xi f(\xi))$ and its nonzero multiples cover the line $\F_q(1,\xi)$ whenever
$f(\xi)\ne0$. A zero $\xi$ of $f$ needs another map. On each coset of a one-dimensional
$\F_p$-subspace, $f$ coincides with an $\F_q$-affine function, and from the slope and the
intercept of this function one can read off its zero; this gives one additional map per
coset.

\begin{lemma}\label{lem:covering}
Let $p$ be a prime power, $m\ge1$, and $q=p^m$. Let $\mathcal X$ be the additive group of
$\F_p$-affine maps $f\colon\F_q\to\F_q$, that is, maps $f(y)=\pi(y)+f(0)$ with $\pi$
$\F_p$-linear, and let $\mathcal G=\F_q^2$. Then $|\mathcal X|=q^{m+1}$, and there is a
covering list of homomorphisms from $\mathcal X$ to $\mathcal G$ of length
\[
  \Lambda=\Big(q+\frac{mq}{p}+m+1\Big)(q-1)\ \le\ \Big(1+\frac{2m+1}{p}\Big)|\mathcal G| .
\]
\end{lemma}
\begin{proof}
Fix a basis $\omega_1,\dots,\omega_m$ of $\F_q$ over $\F_p$. A map $f$ is determined by
$\pi(\omega_1),\dots,\pi(\omega_m)$ and $f(0)$, so $|\mathcal X|=q^{m+1}$. For each $j$, fix a set
$\mathcal R_j$ of representatives of the cosets of $\F_p\omega_j$ in $\F_q$, so $|\mathcal
R_j|=q/p$. For $f\in\mathcal X$, let $a_j(f)=\pi(\omega_j)/\omega_j$ and $c_{j,\zeta}(f)=f(\zeta)-a_j(f)\,\zeta$.
The list consists of the maps $f\mapsto b\,\Upsilon(f)$ for every
$b\in\F_q\setminus\{0\}$ and every $\Upsilon$ among the following:
\begin{enumerate}[label=(\roman*)]
\item $\Upsilon(f)=(f(\xi),\,\xi f(\xi))$ for each $\xi\in\F_q$;
\item $\Upsilon(f)=(a_j(f),\,-c_{j,\zeta}(f))$ for each $j$ and each $\zeta\in\mathcal R_j$;
\item $\Upsilon(f)=(0,\pi(\omega_j))$ for each $j$, and $\Upsilon(f)=(0,f(0))$.
\end{enumerate}
All these maps are additive in $f$, and there are $(q+mq/p+m+1)(q-1)$ of them. The
inequality for $\Lambda$ follows from $q\ge p$.

Let $f\ne0$. Every nonzero element of $\mathcal G$ is a nonzero multiple of $(0,1)$ or of
$(1,\xi)$ for some $\xi\in\F_q$. Since the list is closed under multiplication by nonzero
scalars, it suffices to find, for each of these directions, a map $\Upsilon$ such that $\Upsilon(f)$
is a nonzero vector in that direction. For the direction $(0,1)$, we use (iii): $\pi(\omega_j)\ne0$
for some $j$, or $f(0)\ne0$. For the direction $(1,\xi)$ with $f(\xi)\ne0$, we use (i).
Suppose now that $f(\xi)=0$. Then $\pi\ne0$, since otherwise $f$ would be a constant with a
zero. Choose $j$ with $\pi(\omega_j)\ne0$ and write $\xi=\zeta+s\omega_j$ with $\zeta\in\mathcal R_j$
and $s\in\F_p$. Since $\pi$ is $\F_p$-linear,
\[
  0=f(\xi)=f(\zeta)+s\,\pi(\omega_j)=f(\zeta)+a_j(f)(\xi-\zeta)=a_j(f)\,\xi+c_{j,\zeta}(f),
\]
so the map in (ii) gives $(a_j(f),-c_{j,\zeta}(f))=a_j(f)\,(1,\xi)$ with $a_j(f)\ne0$.
\end{proof}

Thus, $|\mathcal X|=|\mathcal G|^{(m+1)/2}$ can be an arbitrarily large fixed power of
$|\mathcal G|$, while
$\Lambda/|\mathcal G|\to1$ as $p\to\infty$ with $m$ fixed.

\subsection{Proof of Theorem~\ref{thm:hardness}}

Given $\eps>0$, choose a rational $\eta\in(0,1/24]$ such that $(1-\eta)/(1+4\eta)>4/(4+\eps/2)$, and
an integer $m$ with $3/(m+1)\le\eta$. For a prime $p$, let $q=p^m$, let $\Lambda(p)$ be the length
in Lemma~\ref{lem:covering}, and let $\mathrm{rk}(p)=2\Lambda(p)+1$. Then
$\mathrm{rk}(p)=(2+o(1))\,p^{2m}$ as $p\to\infty$.

Given $k$, let $p$ be the largest prime with $\mathrm{rk}(p)\le k$, and let $p'$ be the next
prime. By the prime number theorem $p'/p\to1$, so $k<\mathrm{rk}(p')=(1+o(1))\,\mathrm{rk}(p)$ and
hence $2q^2\ge(1-o(1))\,k$ as $k\to\infty$. We take $k_0$ so large that the finitely many
lower bounds on $p$ required below hold.

Let $\mathcal X$ and $\mathcal G$ be as in Lemma~\ref{lem:covering}, let
$d=q^2=|\mathcal G|$, and let $R$ be the largest power of two with $R\le|\mathcal
X|=q^{m+1}$. Then $R>q^{m+1}/2$, so $R^{3/(m+1)}>q^3/8>\mathrm ed$ once $q>8\mathrm e$, and
hence $\mathrm ed<R^{3/(m+1)}\le R^{\eta}\le R^{2\eta}$. Given $\varphi$,
apply Theorem~\ref{thm:mz} with $\eta$ in place of $\eps$, with $\delta=\eta^2$, and with
alphabet size $R$, obtaining a fully regular bipartite
$2$-CSP $\Psi$ whose alphabet we identify with a subset of $\mathcal X$. Apply
Lemma~\ref{lem:sampling} to obtain $\Psi'$, and then Lemma~\ref{lem:encoding} with the list
of Lemma~\ref{lem:covering}, obtaining a $(2\Lambda+1)$-partite hypergraph. Finally, add $k-2\Lambda-1$
new parts and give every edge its own new vertex in each of them. This does not change which
pairs of edges intersect, so the result $H$ is an instance of \kDM{} with
$\nu(H)=\nu(H_{\Psi'})$.

Let $\theta_{\mathrm{yes}}=(1-\eta)|Y|d/2$ and $\theta_{\mathrm{no}}=(1+4\eta)|Y|$. If $\varphi$ is
satisfiable, then $\val(\Psi)\ge1-\eta^2$, and $\nu(H)\ge \theta_{\mathrm{yes}}$ with probability
at least $1-\eta-2/(\eta\sqrt d)$. If $\varphi$ is unsatisfiable, then $\val(\Psi)\le
R^{-(1-\eta)}$, and $\nu(H)\le \theta_{\mathrm{no}}$ with probability at least $1-R^{-\eta/2}$.
For large $p$, both probabilities exceed $3/4$.\footnote{The sample is drawn with fair coins
by rejection sampling. Stopping each draw after $O(\log M)$ unsuccessful trials, and
outputting an empty hypergraph if this happens, makes the running time polynomial in the
worst case and changes each probability by at most $1/12$.} Finally,
\[
  \frac{\theta_{\mathrm{yes}}}{\theta_{\mathrm{no}}}=\frac{1-\eta}{1+4\eta}\cdot\frac d2\ \ge\
  \frac{1-\eta}{1+4\eta}\cdot\frac{(1-o(1))\,k}{4}\ >\ \frac{k}{4+\eps}
\]
for all sufficiently large $k$. For fixed $k$, the parameters $p,q,m,R$ are constants, the
CSP $\Psi$ has size polynomial in $|\varphi|$, and $H$ has at most $MR^2$ edges, so the
reduction runs in polynomial time.

An algorithm with ratio $k/(4+\eps)$, run on $H$, would distinguish $\nu(H)\ge
\theta_{\mathrm{yes}}$ from $\nu(H)\le \theta_{\mathrm{no}}$. Together with the reduction, this would
decide \prob{3-SAT} with two-sided error, so $\NP\subseteq\BPP$.
\qed

\section{A lower bound for independence oracles}\label{sec:oracle-lower}

The hardness result of Section~\ref{sec:hardness} assumes $\NP\not\subseteq\BPP$ and
applies to algorithms with polynomial running time. For the matroid problems, a second kind of
limitation is natural: an algorithm that sees the matroids only through independence queries
may be unable to locate a good solution even with unbounded computation, as in the
exponential lower bounds of Lov\'asz~\cite{Lovasz80} and of Jensen and Korte~\cite{JensenK82}
for matroid matching. In this section, we show that, in this model, the constant $1/4$ of
Theorems~\ref{thm:matchoid} and~\ref{thm:parity} is optimal for every polynomial number of queries, without any
complexity assumption.

In \prob{Matroid $k$-Parity}, the input is a matroid $\mathcal M$, given by an independence oracle, whose
ground set is partitioned into \emph{blocks} of size $k$. A feasible solution is a set of blocks
whose union is independent in $\mathcal M$, and its value is the number of blocks; queries may contain
arbitrary subsets of the ground set, including parts of blocks. For $k$-\prob{Matroid
Intersection} and $k$-\prob{Matchoid}, we use the definitions of Section~\ref{sec:prelim}, and
we let $n$ denote the number of items, or of blocks.

\begin{theorem}\label{thm:oracle-lower}
For every $\xi>0$, there is $k_0$ such that for every $k\ge k_0$, the following holds for each
of unweighted $k$-\prob{Matroid Intersection}, $k$-\prob{Matchoid}, and \prob{Matroid
$k$-Parity}. Let $\mathcal A$ be a randomized algorithm, with unbounded computation, whose
expected number of independence queries on every instance with $n$ items is at most $Q(n)$
for a polynomial $Q$. Then there are instances with arbitrarily large $n$ on which
\[
  \Pr\Big[\mathcal A\text{ returns a feasible set of size at least }\frac{(4+\xi)\OPT}k\Big]
  \;=\;o(1)\qquad(n\to\infty).
\]
If $\mathcal A$ always returns a feasible set, then on the same instances its expected output
size is less than $(4+\xi)\OPT/k$ for all large $n$.
\end{theorem}

Since unit weights are a special case, the theorem applies equally to the weighted problems.
Together with Theorems~\ref{thm:matchoid} and~\ref{thm:parity}, it shows that
$(1/4+o(1))k$ is the best ratio achievable with polynomially many independence queries for
$k$-\prob{Matroid Intersection}, $k$-\prob{Matchoid}, and \prob{Matroid $k$-Parity}, with or
without weights. The polynomial $Q$ may depend on $k$ and
$\xi$, and the algorithm knows the construction below except for one hidden parameter.

\paragraph{Overview.} The instances follow the template of Section~\ref{sec:hardness}: a
bipartite $2$-CSP of degree $d$ is encoded by about $2d$ partition matroids, which force the
selected tests to be distinct and their labels consistent, so that a feasible set is the set of
tests satisfied by a labeling. In Section~\ref{sec:hardness}, the soundness of the CSP limits
the number of satisfied tests. Here the CSP has perfect completeness and no useful soundness:
it is a test with a planted solution for every value of a hidden \emph{secret}, and a
labeling can satisfy many tests in a way that is consistent with many secrets. One additional
matroid, built as in the work of Balcan and Harvey~\cite{BalcanH18}, has small rank on the
tests that are satisfied with a fixed polynomial pattern and full rank on the pattern of the
secret; a polynomial number of queries cannot find the secret among superpolynomially many
candidates. The CSP is a variant of the line-versus-point test, and the soundness that we need
is a counting statement: every labeling satisfies, up to a few tests that follow listed
patterns, at most $(c+1+\eta)S$ tests when each side has $S$ variables of degree $d$, where
$c$ and $\eta$ can be taken arbitrarily close to $1$ and $0$. The two terms account for one
unit of charge at each endpoint of a satisfied test. Charging
one unit at the right endpoint is the usual frequency argument. To charge almost one unit at
the left endpoint as well, the left answer is a vector in a space of dimension $t$, and the
right question forgets a uniformly random plane of it. The few frequent left labels are
separated by a random plane, so they are still determined by their images; a rare label is
determined only up to the $q^2$ vectors of a coset, which is cheap compared with its small
frequency. Together the two cases lose a factor $c=t/(t-8)$ in the exponent, which tends to
$1$ as $t$ grows.

\subsection{A projection test}\label{sec:proj-test}

Fix a finite field $\mathbb K$ of order $q$ and integers $m\ge3$ and $t\ge32$. Let
$X=\mathbb K^m$ with coordinates $x_1,\dots,x_m$, whose points we write as $x=(z,x')$ with
$z=x_1\in\mathbb K$ and $x'=(x_2,\dots,x_m)\in\mathbb K^{m-1}$. A \emph{transversal line} is a map $\ell_{a,a'}\colon\mathbb K\to X$,
$z\mapsto(z,a+za')$, for $a,a'\in\mathbb K^{m-1}$; let $\mathcal L$ be the set of the
$|\mathcal L|=q^{2(m-1)}$ transversal lines. For every fixed $z\in\mathbb K$, if $\ell\in\mathcal L$
is uniformly random, then the point $\ell(z)$ is uniform in $X$, since $a+za'$ is uniform for
uniform $a$. Let $\mathcal P$ be the set of polynomials of total
degree at most $2$ on $X$. Two distinct members of $\mathcal P$ agree on at most a $2/q$
fraction of $X$, by the Schwartz--Zippel lemma, and the restriction $z\mapsto P(\ell(z))$ of
$P\in\mathcal P$ to a transversal line is a univariate polynomial of degree at most $2$. The
\emph{secrets} are the polynomials $P=\sum_{2\le\iota<\kappa\le m}\beta_{\iota\kappa}x_\iota
x_\kappa$ with $\beta_{\iota\kappa}\in\mathbb K$, which do not involve $x_1$; we write $\mathcal S$ for their set, of size $q^{\binom{m-1}{2}}$.

Enumerate the ordered triples of linearly independent vectors of $\mathbb K^t$ as
$(U_i,V_i,W_i)$, $i\in[h]$. For each $i$, extend the triple to a basis of $\mathbb K^t$ and let
$U_i^*,V_i^*,W_i^*$ be the coordinate functionals of $U_i,V_i,W_i$ in this basis. For $z\in\mathbb K$,
let
\[
  D_{i,z}=\operatorname{span}(V_i-zU_i,\ W_i-z^2U_i),\qquad
  \chi_{i,z}=U_i^*+z\,V_i^*+z^2W_i^* .
\]
The space $D_{i,z}$ has dimension $2$, because $U_i,V_i,W_i$ are independent, and
$\chi_{i,z}$ vanishes on $D_{i,z}$, so it is defined on the cosets of $D_{i,z}$.

\paragraph{Questions and answers.} A \emph{left question} is a tuple
$\mathbf T=(T_1,\dots,T_h)\in\mathcal L^h$, and a left answer is a vector $y\in\mathbb K^t$. A
\emph{context} is a pair $C=(i,\mathbf T_{-i})$ of an index $i\in[h]$ and a tuple of $h-1$
transversal lines, indexed by $[h]\setminus\{i\}$; there are $\Gamma=h|\mathcal L|^{h-1}$ contexts. A
\emph{right question} is a pair $(C,x)$ of a context and a point $x\in X$, and a right answer
to it is a coset of $D_{i,z}$, where $z$ is the first coordinate of $x$. A random
\emph{query pair} is drawn by choosing $\mathbf T$ uniformly from $\mathcal L^h$ and,
independently, $i\in[h]$ and $z\in\mathbb K$ uniformly; its left question is $\mathbf T$ and
its right question is $((i,\mathbf T_{-i}),T_i(z))$. Each of the two questions is uniformly
distributed, on $B_L=|\mathcal L|^h$ and $B_R=\Gamma q^m$ values respectively. A pair of answers
$(y,R)$ \emph{succeeds} if $R=y+D_{i,z}$, and then its \emph{scalar} is
$\chi_{i,z}(y)=\chi_{i,z}(R)$.

\paragraph{Planted answers.} Let $P$ be a secret. For a left question $\mathbf T$, write
$P(T_j(z))=P_{j,0}+P_{j,1}z+P_{j,2}z^2$ and answer
\[
  y_P(\mathbf T)=\sum_{j=1}^h\big(P_{j,0}U_j+P_{j,1}V_j+P_{j,2}W_j\big).
\]
For a context $C=(i,\mathbf T_{-i})$, let $y_{P,C}$ be the same sum over $j\ne i$, which
depends only on $P$ and $C$, and answer the right question $(C,x)$ by
$R_P(C,x)=y_{P,C}+P(x)U_i+D_{i,z}$. Since
$y_P(\mathbf T)-y_{P,C}-P(T_i(z))U_i=P_{i,1}(V_i-zU_i)+P_{i,2}(W_i-z^2U_i)\in D_{i,z}$, every
query pair succeeds under the planted answers, with scalar
\begin{equation}\label{eq:planted-scalar}
  P_C(x)=P(x)+\chi_{i,z}(y_{P,C}),
\end{equation}
where we used $U_i^*(U_i)=1$ and $V_i^*(U_i)=W_i^*(U_i)=0$. For a fixed context, the term
$\chi_{i,z}(y_{P,C})$ is a polynomial of degree at most $2$ in the first coordinate $z$ of $x$,
so $P_C\in\mathcal P$. Moreover, $P\mapsto P_C$ is injective for every $C$. Indeed, for secrets
$P,P'$,
\[
  P_C(x)-P'_C(x)=(P-P')(x')+\chi_{i,z}(y_{P,C}-y_{P',C}),
\]
where the second term depends only on $z$. If this vanishes for all $x$, then $(P-P')(x')$ does
not depend on $x'$; since $P-P'$ is a polynomial of degree at most $2<q$ in $x'$ without
constant term, $P=P'$.

\subsection{The sampled instance of the test}\label{sec:proj-sample}

Fix an integer $d\ge256$. Give every left question $B_R$ \emph{clones} and every right
question $B_L$ clones, so that each side has $S=B_LB_R$ clones. Draw $M=dS$ independent
\emph{tests}: each test is a random query pair together with a clone of its left question and
a clone of its right question, which, given the query pair, are drawn independently and
uniformly among the clones of the two questions. This is a bipartite
$2$-CSP in the sense of Section~\ref{sec:hardness} whose variables are the clones, in which
the clones of one question may receive different labels, and in which a test is satisfied by
a pair of answers that succeeds. Every clone lies in a binomial number of tests with mean
$d$.

\paragraph{Profiles.} A \emph{labeling} assigns to some clones an answer to their
question; it is \emph{full} if it labels all clones. The \emph{profile} of a full labeling
records, for every question and every answer, the number of clones of the question that
receive the answer. A labeling is \emph{dominated} by a profile if, for every question and
answer, the number of its clones that receive the answer is at most the count of the
profile. There are at most $q^t$ answers per question, so the number of profiles is at
most
\[
  (1+\max\{B_L,B_R\})^{q^t(B_L+B_R)}=\exp(o(S))\qquad(m\to\infty),
\]
since $\min\{B_L,B_R\}\ge |\mathcal L|^{h-1}$ grows exponentially in $m$ while $\log\max\{B_L,B_R\}=O(m)$
for fixed $q$ and $t$. The \emph{frequency} of an answer at a question is its count
divided by the number of clones of the question.

\paragraph{List decoding.} Let $\delta=q^{-1/6}$. For a
context $C$ and a profile, let $p^C_x$ be the distribution of $\chi_{i,z}(R)$ when $R$ is an
answer to $(C,x)$ drawn according to its frequencies. We use the following theorem of Dao,
Kominers, Thaler, and Zheng~\cite{DaoKTZ26} on the line-versus-point test, in the case of
degree~$2$. In it, the \emph{acceptance} of a point table $\varphi$ and a line table $(g_L)_L$ is
$\Pr_{x,L}[g_L(x)=\varphi(x)]$, where $x$ is a uniform point and $L$ is a uniform affine line
through $x$; equivalently, $L$ is a uniform affine line and $x$ a uniform point of $L$. A
\emph{degree-$2$ line table} assigns to every affine line $L$ a polynomial $g_L$ of degree at
most $2$ in an affine parameterization of $L$ (the choice of parameterization does not
matter).

\begin{theorem}[{\cite[Theorem~1.1]{DaoKTZ26}}]\label{thm:dktz}
There is an absolute constant $K_0>0$ with the following property. Let $\F_q$ be a finite
field and $m'\ge2$. For every point table $\varphi\colon\F_q^{m'}\to\F_q$ and every
degree-$2$ line table $(g_L)_L$, there is a polynomial $P$ of total degree at most $2$ with
$\Pr_x[P(x)=\varphi(x)]\ge\Pr_{x,L}[g_L(x)=\varphi(x)]-K_0(2/q)^{1/3}$.
\end{theorem}

\begin{lemma}\label{lem:list}
If $q$ is larger than an absolute constant and $m$ is larger than a constant depending on
$q$, then for every family $(p_x)_{x\in X}$ of probability distributions on $\mathbb K$
there is a list $\mathcal F^\circ\subseteq\mathcal P$ of fewer than $4/\delta$ polynomials such that
the \emph{residual} measures $p^\circ_x$, obtained from $p_x$ by deleting the mass of the
values $P(x)$, $P\in\mathcal F^\circ$, satisfy
\begin{equation}\label{eq:residual-small}
  \E_{\ell\in\mathcal L}\ \max_{g}\ \E_{z\in\mathbb K}\,p^\circ_{\ell(z)}\big(g(z)\big)\ \le\ \delta ,
\end{equation}
where $g$ ranges over the univariate polynomials of degree at most $2$.
\end{lemma}
\begin{proof}
Start with the empty list. While~\eqref{eq:residual-small} fails, we find $P\in\mathcal P$ with
$\E_xp^\circ_x(P(x))>\delta/4$ and add it to the list. This deletes more than $\delta/4$ of
the average residual mass, which is initially $1$, so the process stops after fewer than
$4/\delta$ additions.

For every $\ell\in\mathcal L$, fix a maximizer $g_\ell$ in~\eqref{eq:residual-small}. Let
$\tilde p_x$ be $p^\circ_x$ plus the deleted mass $1-p^\circ_x(\mathbb K)$ spread uniformly over
$\mathbb K$, and draw $\varphi(x)$ from $\tilde p_x$ independently for all $x$. Then
$\E_\varphi\,\E_{\ell,z}\mathbf 1[\varphi(\ell(z))=g_\ell(z)]>\delta$, so with probability at least $\delta/2$
the transversal acceptance $\Pr_{\ell,z}[\varphi(\ell(z))=g_\ell(z)]$ is at least $\delta/2$. By
Hoeffding's inequality and a union bound over the $q^{\binom{m+2}{2}}$ members of $\mathcal P$,
with probability at least $1-q^{\binom{m+2}{2}}\exp(-q^m\delta^2/50)>1-\delta/2$ every
$P\in\mathcal P$ satisfies $\Pr_x[\varphi(x)=P(x)]\le\E_x\tilde p_x(P(x))+\delta/10$. Fix $\varphi$ with both
properties. Let $g_L$ be $g_\ell$ on every transversal line, in its parameterization by $z$, and
arbitrary of degree at most $2$ on the other lines. A uniform affine line is transversal with
probability $q^{m-1}(q-1)/(q^m-1)\ge1-1/q$, and conditioned on this event it is a uniform
transversal line; a uniform point on it is $\ell(z)$ for uniform $z\in\mathbb K$. Theorem~\ref{thm:dktz} therefore gives
$P\in\mathcal P$ with $\Pr_x[\varphi(x)=P(x)]\ge(1-1/q)\delta/2-K_0(2/q)^{1/3}$. Since
$\tilde p_x\le p^\circ_x+1/q$ pointwise,
\[
  \E_xp^\circ_x(P(x))\ \ge\ \Big(1-\frac1{q}\Big)\frac\delta2-K_0\Big(\frac2{q}\Big)^{1/3}
  -\frac\delta{10}-\frac1{q}\ >\ \frac\delta4,
\]
because $\delta=q^{-1/6}$ is much larger than $q^{-1/3}$.
\end{proof}

For every profile and every context $C$, we fix once and for all a list
$\mathcal F^\circ_C$ given by Lemma~\ref{lem:list} for the distributions $p^C_x$. The lists
depend only on the profile, not on the sampled tests. A test succeeds under a labeling if both
of its clones are labeled and their answers succeed; it is a \emph{residual success} with respect
to a profile if, in addition, its scalar differs from $P(x)$ for all $P\in\mathcal
F^\circ_C$, where $C$ and $x$ form its right question.

\subsection{Counting residual successes}\label{sec:proj-count}

Fix a profile and let $\tau=\eta/50$, where $\eta\in(0,1/10)$ is the parameter of
Lemma~\ref{lem:residual-count} below. At every question, order the answers by decreasing
frequency, breaking ties by a fixed order. The answer of rank $j\ge1$ gets the
\emph{bin} $u=\tau\lfloor\log_{q}(j)/\tau\rfloor$. A bin $u$ at a question contains at most
$q^{u+\tau}$ answers, each of frequency at most $q^{-u}$, because the answer of rank $j$
has frequency at most $1/j$. All bins lie in $[0,t]$, so there are at most
$1+t/\tau$ of them. Let $c=t/(t-8)$.

\begin{lemma}\label{lem:one-test}
Let $q$ be larger than an absolute constant and $m$ as in Lemma~\ref{lem:list}. Fix a
profile, a labeling $\sigma$ dominated by it, and bins $u,v$. For a single random test, the
probability that it is a residual success under $\sigma$ whose left answer has bin $u$ and whose
right answer has bin $v$ is at most $2\min\{\delta,q^{-u/c},q^{-v}\}$.
\end{lemma}
\begin{proof}
Given the query pair, the two clones of the test are independent and uniform among the clones
of their questions, and the number of clones of a question with a given answer under $\sigma$
is at most the profile count. Hence, for every fixed query pair, every fixed left clone, and
every fixed answer $R$, the right clone receives $R$ with probability at most the frequency of
$R$; and symmetrically on the left.

\emph{The bound $q^{-v}$.} Condition on the query pair and the left clone. If its answer is
$y$, the event requires the right clone to receive $y+D_{i,z}$, an answer in bin $v$, which
has frequency at most $q^{-v}$.

\emph{The bound $\delta$.} Condition on the context $C$ and on the line $T_i$; then
$\mathbf T$ is determined and $z$ is still uniform. The answer $y$ of the left clone has a law
that does not depend on $z$, and given $y$, the event requires the right clone of $(C,T_i(z))$ to
receive an answer with the residual scalar $\chi_{i,z}(y)$. Its probability is at most the
residual mass $p^\circ_{T_i(z)}(\chi_{i,z}(y))$ of the list $\mathcal F^\circ_C$. Since
$z\mapsto\chi_{i,z}(y)$ is a polynomial of degree at most $2$, averaging over $z$ and then over
$y$ gives at most $\max_g\E_zp^\circ_{T_i(z)}(g(z))$. Given $C$, the line $T_i$ is uniform in
$\mathcal L$, so~\eqref{eq:residual-small} bounds the probability by $\delta$.

\emph{The bound $2q^{-u/c}$.} Suppose first that $u\ge t/4$. Condition on the query pair and
the right clone, with answer $R$. The event requires the left answer to lie in the coset $R$,
which contains $q^2$ vectors, each of frequency at most $q^{-u}$ if it lies in bin $u$. The
probability is at most $q^{2-u}\le q^{-u/c}$, since $u(1-1/c)=8u/t\ge2$. Suppose now that
$u<t/4$, and condition on $\mathbf T$. The bin $u$ at $\mathbf T$ is a set of at most
$q^{u+\tau}$ vectors. Given $\mathbf T$, the index $i$ and the point $z$ are uniform and
independent, and the triple $(U_i,V_i,W_i)$ is uniform among the ordered independent triples.
Fix $z$. For $g\in\mathrm{GL}(\mathbb K^t)$, the plane defined by the triple
$(gU_i,gV_i,gW_i)$ is $gD_{i,z}$, and $g$ maps the uniform distribution on triples to itself;
hence the law of $D_{i,z}$ is invariant under $\mathrm{GL}(\mathbb K^t)$, which acts
transitively on the planes, so $D_{i,z}$ is a uniform plane. A fixed nonzero vector lies in a
uniform plane with probability $(q^2-1)/(q^t-1)\le q^{2-t}$. Hence, two distinct vectors of the
bin differ by an element of $D_{i,z}$ with probability at most $q^{2u+2\tau+2-t}\le q^{-u}$,
because $3u+2\tau+2-t<3t/4+3-t<0$ for $t\ge32$. This event depends only on $\mathbf T$, $i$, and
$z$. If it does not occur, then for every right answer $R$ at most one vector of the bin lies
in $R$, and the left clone, which is uniform given $\mathbf T$, $i$, $z$, and the right clone,
receives it with probability at most $q^{-u}$. The total is at most $2q^{-u}\le2q^{-u/c}$.
\end{proof}

\begin{lemma}\label{lem:residual-count}
Let $\eta\in(0,1/10)$, let $q\ge d^{A}$ with $A\ge100/\eta$, and let
$J=\lceil(c+1+\eta)S\rceil$. If $d$ is larger than a constant depending on $t$ and $\eta$, then
with probability $1-o(1)$ as $m\to\infty$, no full labeling has $J$ tests that are residual
successes with respect to its own profile.
\end{lemma}
\begin{proof}
Suppose that a full labeling $\sigma$ has a set of $J$ residual successes. Among its subsets,
choose a set $F$ of tests that maximizes $|F|-c|Y_L|-|Y_R|$, where $Y_L$ and $Y_R$ are the sets of left
and right clones that lie in tests of $F$. Taking all $J$ tests, and $|Y_L|,|Y_R|\le S$, shows that
this maximum is at least $\eta S$. We claim that there are numbers $\lambda_f,\mu_f\ge0$ with
$\lambda_f+\mu_f\le1$ for $f\in F$ such that every clone in $Y_L$ receives $\sum\lambda_f=c$ over
the tests $f\in F$ containing it and every clone in $Y_R$ receives $\sum\mu_f=1$. Consider the
network in which a source sends capacity $1$ to every test of $F$, every test sends unbounded
capacity to its two clones, and every clone of $Y_L$ (of $Y_R$) sends capacity $c$ (capacity $1$) to
a sink. By the max-flow min-cut theorem, a flow saturating all clone capacities exists unless
some set $Y_L'\cup Y_R'$ of clones, with $Y_L'\subseteq Y_L$ and $Y_R'\subseteq Y_R$, is incident to fewer than
$c|Y_L'|+|Y_R'|$ distinct tests of $F$. In that
case, deleting these tests from $F$ removes the clones of $Y_L'\cup Y_R'$ and possibly others, and
increases $|F|-c|Y_L|-|Y_R|$, contradicting maximality. Hence, the flow exists, and its unused
source capacity is $\sum_f(1-\lambda_f-\mu_f)=|F|-c|Y_L|-|Y_R|\ge\eta S$.

We bound the probability of this situation by a union bound over the following data: the
profile of $\sigma$; for every clone, whether it lies in $Y_L\cup Y_R$ and, if so, the bin of its
answer; the restriction of $\sigma$ to $Y_L\cup Y_R$; the set $F$, as a set of at most $J$ positions
in the sequence of $M$ sampled tests, and the bins of the two answers at each of these
positions. The flow shows that the data admit numbers $\lambda_f,\mu_f\ge0$ with
$\lambda_f+\mu_f\le1$ such that, for every bin $u$, the sum of $\lambda_f$ over the tests of $F$ with
left bin $u$ equals $c$ times the number of clones of $Y_L$ with bin $u$, the analogous identity
holds for the right side with $\mu_f$ and $1$, and $\sum_f(1-\lambda_f-\mu_f)\ge\eta S$. We fix such
numbers as a function of the data alone, and we discard data that admit none. For fixed
data, the event to bound is that the tests at the positions of $F$ are residual successes of the
given partial labeling with the given bins; it does not refer to the maximality of $F$. The
partial labeling is dominated by the profile, and the tests at distinct positions are
independent, so by Lemma~\ref{lem:one-test}, writing $u_f,v_f$ for the bins of the test $f$, the probability that
all tests of $F$ are residual successes with these bins is at most
\[
  \prod_{f\in F}2\,q^{-\lambda_fu_f/c}\,q^{-\mu_fv_f}\,\delta^{1-\lambda_f-\mu_f}
  \ \le\ 2^J\,q^{-\sum_{w\in Y_L}u(w)-\sum_{w\in Y_R}v(w)}\,q^{-\eta S/6},
\]
where $u(w)$ and $v(w)$ are the bins of the clones, and where we used that a minimum is at most
any weighted geometric mean of its terms. The number of restrictions of $\sigma$ with the
given bins is at most $q^{\sum_{Y_L}u(w)+\sum_{Y_R}v(w)+2\tau S}$, and the bin sums cancel. The
remaining data number at most
\[
  \exp(o(S))\,(2+t/\tau)^{2S}\,(1+t/\tau)^{2J}\sum_{j=0}^{J}\binom Mj
  \ \le\ \exp(o(S))\,(2+t/\tau)^{2S}\,(\mathrm ed(1+t/\tau)^2)^{J},
\]
using $\sum_{j\le J}\binom Mj\le(\mathrm eM/J)^J$ for $J\le M$, and $M/J\le d$. Since $c\le4/3$
and $\eta<1/10$, $J\le3S$ for large $S$. Hence, the logarithm to base $q$ of the total
probability is at most
\[
  S\Big(\frac{2\ln(2+t/\tau)+3\ln(2\mathrm ed(1+t/\tau)^2)}{\ln q}+2\tau-\frac\eta6\Big)+o(S)
  \ \le\ S\Big(\frac{3.5}A+\frac\eta{25}-\frac\eta6\Big)+o(S)\ \le\ -\frac{\eta S}{12}+o(S)
\]
when $d$, and hence $q\ge d^A$, is large enough in terms of $t$ and $\eta$, since
$t/\tau=50t/\eta$. This tends to
$-\infty$ as $m\to\infty$.
\end{proof}

\subsection{Hidden matroids}\label{sec:proj-hidden}

For a context $C$, let $\mathcal T_C$ be the set of sampled tests whose right question has
context $C$, let $N_C=|\mathcal T_C|$, and for a test $f$ let $x(f)$ be the point of its right
question. The \emph{context ground set} is $\Omega_C=\mathcal T_C\times\mathbb K$, and for
$P\in\mathcal P$ its \emph{graph} is $G_P=\{(f,P(x(f))):f\in\mathcal T_C\}$, a set of $N_C$
elements. For $I\subseteq\mathcal P$, let $G_I=\bigcup_{P\in I}G_P$.

\begin{lemma}\label{lem:union-matroid}
Let $\alpha\ge0$ and positive integers $r\le N_C$ and $b$ satisfy $br\ge2N_C$ and
$2b\alpha N_C\le r/4$, and suppose that $|G_P\cap G_{P'}|\le\alpha N_C$ for all distinct
$P,P'\in\mathcal P$. For $\mathcal D\subseteq\mathcal P$, let $\mathcal I_{\mathcal D}$ be the family
of sets $Z\subseteq\Omega_C$ with $|Z|\le N_C$ and
\[
  |Z\cap G_I|\ \le\ \theta(I):=|G_I|-(N_C-r)|I|\qquad\text{for all }I\subseteq\mathcal D\text{ with }|I|\le2b .
\]
Then $\mathcal I_{\mathcal D}$ is the family of independent sets of a matroid, in which every
$G_P$ with $P\in\mathcal D$ has rank at most $r$ and every $G_P$ with $P\notin\mathcal D$ is
independent. Moreover, for every $Z\subseteq\Omega_C$ there are fewer than $b$ polynomials
$\hat P\in\mathcal P$ with $Z\in\mathcal I_{\mathcal P\setminus\{\hat P\}}\setminus\mathcal I_{\mathcal P}$.
\end{lemma}
\begin{proof}
For $|I|<2b$ and $P\notin I$, we have $\theta(I\cup\{P\})-\theta(I)=|G_P\setminus G_I|-N_C+r\ge
r-|I|\alpha N_C\ge3r/4$. Since $\theta(\emptyset)=0$, it follows that $\theta(I)\ge3r|I|/4$, and
$\theta(I)\ge3rb/4>N_C$ when $b\le|I|\le2b$; so these constraints hold strictly for every
set of size at most $N_C$.

The family $\mathcal I_{\mathcal D}$ contains $\emptyset$ and is closed under subsets. For the
exchange property, let $Z,Z'\in\mathcal I_{\mathcal D}$ with $|Z'|>|Z|$. The \emph{slack}
$\Delta(I)=\theta(I)-|Z\cap G_I|=|G_I\setminus Z|-(N_C-r)|I|$ is a coverage function minus a modular
one, hence submodular in $I$, and $\Delta\ge0$ on the families of size at most $2b$. Call such
a family \emph{tight} if $\Delta(I)=0$; tight families have fewer than $b$ elements. If $I_1,I_2$
are tight, then $|I_1\cup I_2|<2b$ and $\Delta(I_1\cup I_2)+\Delta(I_1\cap
I_2)\le0$, so $I_1\cup I_2$ is tight. Let $I_*$ be the union of all tight families, which is
tight ($\emptyset$ is tight). Then $|Z'\cap G_{I_*}|\le\theta(I_*)=|Z\cap G_{I_*}|$, so $Z'\setminus
Z$ has an element $\omega\notin G_{I_*}$. The set $Z\cup\{\omega\}$ has size at most $N_C$, and
for every $I$ with $\omega\in G_I$ the family $I$ is not tight, so $\Delta(I)\ge1$ and the
constraint of $I$ still holds. Hence, $Z\cup\{\omega\}\in\mathcal I_{\mathcal D}$.

For $P\in\mathcal D$, the constraint of $\{P\}$ gives $|Z\cap G_P|\le\theta(\{P\})=r$. For
$P\notin\mathcal D$, the set $G_P$ has $N_C$ elements and $|G_P\cap G_I|\le|I|\alpha N_C\le
3r|I|/4\le\theta(I)$ for every $I\subseteq\mathcal D$ with $|I|\le 2b$.

Finally, let $Z\in\mathcal I_{\mathcal P\setminus\{\hat P\}}\setminus\mathcal I_{\mathcal P}$. Then
$|Z|\le N_C$ and some $I\ni \hat P$ with $|I|\le2b$ has $|Z\cap G_I|>\theta(I)$, while the family
$I'=I\setminus\{\hat P\}$ satisfies $|Z\cap G_{I'}|\le\theta(I')$. Subtracting,
$|Z\cap G_{\hat P}|\ge|Z\cap G_I|-|Z\cap G_{I'}|>\theta(I)-\theta(I')\ge3r/4$. If $b$ polynomials $\hat P$ had
this property, then the union of the sets $Z\cap G_{\hat P}$ would have more than
$3rb/4-\binom{b}{2}\alpha N_C\ge3rb/4-rb/16\ge11N_C/8$ elements, which is impossible since
$|Z|\le N_C$.
\end{proof}

This is a variant of the matroid construction of Balcan and Harvey~\cite{BalcanH18}.

\subsection{The instances}\label{sec:proj-instances}

\paragraph{Parameters.} Given $\xi>0$, fix an integer $t\ge32$ and rationals
$\eta\in(0,1/10)$ and $\zeta\in(0,1)$ such that, with $c=t/(t-8)$,
\begin{equation}\label{eq:oracle-ratio}
  \frac{2(c+1+1.01\eta)}{1-\zeta}\ <\ 4+\xi ,
\end{equation}
which is possible because $c\to1$ as $t\to\infty$. Let $\tau=\eta/50$, $A=\lceil100/\eta\rceil$,
and $m_1=2(A+1)t$. Given $k$, let $d=\lfloor(1-\zeta)k/2\rfloor$, let $q$ be the least power of
two with $q\ge d^A$, and let $\mathbb K$ be the field of order $q$. Finally, let $s$ be the
least prime with $s^{2m_1}\ge d$. We assume that $k$, and hence $d$, is larger than a constant
depending on $\xi$; the dimension $m$ is the parameter that tends to infinity.

\paragraph{The sample.} Draw the tests of Section~\ref{sec:proj-sample}. We claim that, for
large $m$, with positive probability the following hold: (i) the conclusion of
Lemma~\ref{lem:residual-count}; (ii) every context $C$ has $N_C\ge M/(2\Gamma)$; (iii)
$|G_P\cap G_{P'}|\le3N_C/q$ for every context and all distinct $P,P'\in\mathcal P$; (iv) the
\emph{excess} $\sum_w(\deg w-d)^+$ over all clones $w$ is at most $8S\sqrt d$. Indeed, (i) holds
with probability $1-o(1)$. The number of tests with a given context is binomial with mean
$M/\Gamma=d|\mathcal L|^hq^m$, which grows exponentially faster in $m$ than $\Gamma$, so (ii) holds with
probability $1-o(1)$ by Chernoff bounds. Given the contexts of all tests, their points are
independent and uniform in $X$; two distinct polynomials agree on a fraction at most $2/q$ of
$X$, so by Hoeffding's inequality and (ii) a fixed pair violates (iii) with probability at most
$\exp(-2N_C/q^2)$, and the union bound over $\Gamma q^{2\binom{m+2}{2}}$ triples is $o(1)$.
Every degree is binomial with mean $d$ and variance at most $d$, so the expected excess is at
most $2S\sqrt d$ and (iv) fails with probability at most $1/4$. Fix such a sample. Then delete
tests that contain a clone of degree larger than $d$, one at a time, until every clone has
degree at most $d$. Each deletion lowers the excess by at least $1$, so the number $M'$ of
remaining tests satisfies $M'\ge M-8S\sqrt d=(1-8/\sqrt d)M$. The sets $\mathcal T_C$, $N_C$, the
graphs, and the lists keep their definitions in terms of the full sample.

\paragraph{Matroids.} Fix a secret $P$. The items are the pairs $(f,y)$ of a remaining test $f$
and a vector $y\in\mathbb K^t$; such an item stands for the left answer $y$ and the right answer
$y+D_{i,z}$ of $f$, which succeed. There are $n=q^tM'$ items. The instance has the
following matroids on the items.
\begin{itemize}
\item \emph{Public matroids.} Let $\mathcal X$ and $\mathcal G$ be the groups of
Lemma~\ref{lem:covering}, applied with the prime $s$ in place of $p$ and $m_1$ in place of $m$,
so that $|\mathcal G|=s^{2m_1}\ge d$ and $|\mathcal X|=|\mathcal G|^{(m_1+1)/2}\ge
d^{(A+1)t}\ge q^t$, since $q<2d^A\le d^{A+1}$. Every question has at most $q^t$ answers; for
every question fix an injection of its answers into $\mathcal X$, and label each clone through
the injection of its question. The proof of Lemma~\ref{lem:encoding} compares two labels only
when they are labels of the same variable, so it applies to these question-dependent
identifications. The remaining tests form a bipartite
$2$-CSP $\Psi$ of degree at most $d\le|\mathcal G|$ whose relations are the successful pairs of
answers, and its items are exactly the edges of the hypergraph $H_\Psi$ of
Lemma~\ref{lem:encoding}. Each of the $2\Lambda+1$ parts of $H_\Psi$ defines a partition matroid,
in which a set of edges is independent if no two of them share a vertex of the part. By the
proof of Lemma~\ref{lem:encoding}, a set of items is independent in all of them if and only if
its tests are distinct and its answers are consistent, that is, no clone receives two
different answers.
\item \emph{The hidden matroid.} For every context $C$ let $r_C=\lfloor\eps_0N_C\rfloor$, with
$\eps_0=\eta\delta/(400d)$, and $b_C=\lceil2N_C/r_C\rceil$, and let $\mathcal M_C$ be the matroid of
Lemma~\ref{lem:union-matroid} on $\Omega_C$ with $\mathcal D=\mathcal P\setminus\{P_C\}$ and
$\alpha=3/q$. An item $(f,y)$ whose test has right question $(C,x)$ and point $x=(z,x')$ is
mapped to $\pi(f,y)=(f,\chi_{i,z}(y))\in\Omega_C$. A set of items is independent in the hidden
matroid if $\pi$ is injective on it and its image is independent in the direct sum of the
matroids $\mathcal M_C$.
\end{itemize}
The hidden family is a matroid: if $Z,Z'$ are independent and $|Z'|>|Z|$, the exchange property
of the direct sum gives $\omega\in\pi(Z')\setminus\pi(Z)$ with $\pi(Z)\cup\{\omega\}$ independent,
and the item of $Z'$ mapped to $\omega$ can be added to $Z$. The hypotheses of
Lemma~\ref{lem:union-matroid} hold: $b_Cr_C\ge2N_C$; $b_C\le3N_C/r_C$ and $r_C\ge\eps_0N_C/2$ by
(ii); and $2b_C\alpha N_C\le r_C/4$ follows from $\alpha\le\eps_0^2/96$, which holds for large $d$
because $\alpha/\eps_0^2=O(d^2q^{1/3}/(\eta^2q))$ and $q\ge d^A$ with $A>3$. Moreover
$b_C\le 4/\eps_0+1$ is bounded independently of $m$.

The number of matroids is $2\Lambda+2$, and by Lemma~\ref{lem:covering} and the prime number
theorem, $2\Lambda+2\le2(1+(2m_1+1)/s)s^{2m_1}+2=(2+o(1))d\le k$ for large $k$; we add free
matroids to obtain exactly $k$ matroids on the items. This is an instance of unweighted
$k$-\prob{Matroid Intersection}. The \emph{base instance} is defined in the same way with
$\mathcal D=\mathcal P$ in every context; it does not depend on the secret.

\begin{lemma}\label{lem:oracle-optima}
For every secret, the instance has $\OPT=M'$. Every feasible set of the base instance has at most
$J^*=J+\eta S/100$ items, where $J=\lceil(c+1+\eta)S\rceil$.
\end{lemma}
\begin{proof}
A feasible set has at most one item per test, so $\OPT\le M'$. Under the planted answers of the
secret $P$, every remaining test $f$ has an item $(f,y_P(\mathbf T))$; these $M'$ items have
distinct tests and consistent answers, and by~\eqref{eq:planted-scalar} their images in a
context $C$ are distinct and lie in $G_{P_C}$, which is independent in $\mathcal M_C$ by
Lemma~\ref{lem:union-matroid}. Hence, $\OPT=M'$.

Let $Z$ be feasible in the base instance. Its answers are consistent, so they extend to a full
labeling $\sigma$, under which every test of $Z$ succeeds with the scalar of its item. Consider
the lists of the profile of $\sigma$. In a context $C$, the items of $Z$ whose scalar equals
$P(x)$ for some $P\in\mathcal F^\circ_C$ have images in the union of fewer than $4/\delta$ graphs
$G_P$, each of rank at most $r_C$ in $\mathcal M_C$, so there are at most $4r_C/\delta\le\eta N_C/(100d)$ of
them. Summed over the contexts, these are at most $\eta M/(100d)=\eta S/100$ items. The other items of
$Z$ are residual successes of $\sigma$, so by property (i) there are fewer than $J$ of them.
\end{proof}

\subsection{Proof of Theorem~\ref{thm:oracle-lower}}

Let $M'$ and $J^*$ be as above, for large $k$ and $m$. By the choice of $d$ and
by~\eqref{eq:oracle-ratio},
\[
  \frac{kJ^*}{M'}\ \le\ \frac kd\cdot\frac{c+1+1.01\eta+1/S}{1-8/\sqrt d}\ <\ 4+\xi-\gamma
\]
for some $\gamma>0$ that depends on $\xi$ and $k$ but not on $m$, once $k$ is larger than a
constant depending on $\xi$.

\paragraph{$k$-Matroid Intersection.} First let $\mathcal A$ make at most $Q(n)$ queries on
every run. Fix its random coins, and run it on the base instance. Let $Z_1,\dots,Z_\varrho$,
$\varrho\le Q(n)$, be the queries, and let $Z_{\varrho+1}$ be its output; in the analysis we also
treat $Z_{\varrho+1}$ as a query to the hidden matroid, made on the output. The public matroids are the
same for all secrets. A query to the hidden matroid has the same answer for a secret $P$ as for
the base unless the image of the query is independent in $\bigoplus_C\mathcal M_C$ for $P$ but
not for the base; this requires a context $C$ whose component of the image lies in $\mathcal
I_{\mathcal P\setminus\{P_C\}}\setminus\mathcal I_{\mathcal P}$. By Lemma~\ref{lem:union-matroid},
fewer than $b_C$ values of $P_C$, and hence, since $P\mapsto P_C$ is injective, fewer than $b_C$
secrets, have this property for each $C$. Hence, all but at most $(Q(n)+1)\sum_Cb_C$ secrets give
the same answers to $Z_1,\dots,Z_{\varrho+1}$ as the base. For such a secret, $\mathcal A$ makes the
same queries and returns $Z_{\varrho+1}$, which is feasible for the secret if and only if it is
feasible for the base, and then has at most $J^*$ items. Averaging over the coins and over a
uniformly random secret,
\[
  \E_P\Pr\big[\mathcal A\text{ returns a feasible set with more than $J^*$ items on }P\big]\
  \le\ \frac{(Q(n)+1)\,\Gamma\max_Cb_C}{|\mathcal S|}.
\]
For fixed $k$ and $\xi$, $\Gamma\le M$, $\log n=O(m)$, and $\max_Cb_C=O(1)$, while $\log|\mathcal S|=\binom{m-1}{2}\log q$; so the right-hand side tends to $0$ as $m\to\infty$. For every $m$, choose
a secret $P_m$ that attains at most the average. On these instances, $\OPT=M'$, and a feasible set
of size at least $(4+\xi)M'/k>J^*$ is returned with probability $o(1)$. If $\mathcal A$ always
returns a feasible set, its expected output size on $P_m$ is at most $J^*+o(M')<(4+\xi)M'/k$ for
large $m$, because $J^*<(4+\xi-\gamma)M'/k$.

If the bound $Q(n)$ holds only for the expected number of queries on every instance, let
$\mathcal A'$ run $\mathcal A$ and stop it, returning the empty set, once it has made
$n(Q(n)+1)$ queries. By Markov's inequality, on every instance $\mathcal A'$ and $\mathcal A$
have the same output except with probability at most $1/n$. Applying the previous argument to
$\mathcal A'$, whose number of queries is bounded by a polynomial, gives instances on which both
conclusions hold for $\mathcal A$, since the outputs differ with probability $o(1)$ and feasible
outputs have at most $M'$ items.

\paragraph{$k$-Matchoid.} An instance of $k$-\prob{Matroid Intersection} is a $k$-matchoid with
the same feasible sets and oracles.

\paragraph{Matroid $k$-Parity.} Given an instance $\mathcal M_1,\dots,\mathcal M_k$ of $k$-\prob{Matroid
Intersection} on items $E$, let $\mathcal M^\oplus$ be the direct sum of copies of $\mathcal M_1,\dots,\mathcal M_k$ on
$E\times\{1\}$, \dots, $E\times\{k\}$, and let the block of $e\in E$ be
$\{e\}\times\{1,\dots,k\}$. A set of blocks has an independent union if and only if the
corresponding set of items is independent in every $\mathcal M_j$, so feasible solutions and their sizes
correspond. A query $Z\subseteq E\times\{1,\dots,k\}$ to $\mathcal M^\oplus$ is answered by the $k$ queries
$\{e:(e,j)\in Z\}$ to $\mathcal M_j$. An algorithm for \prob{Matroid $k$-Parity} with at most $Q(n)$
expected queries on instances with $n$ blocks thus yields an algorithm for $k$-\prob{Matroid
Intersection} with at most $kQ(n)$ expected queries and the same output distribution, and the
instances obtained above for the latter give instances for the former.
\qed

\section*{Acknowledgments}
The proofs of the main results were found with the assistance of AI models. The
algorithms and the hardness reduction were first obtained by GPT-6.2 Astra and GPT-6.3 Astra, and the proof
of the hardness result was checked independently by Claude Opus 5.5. The paper was
written with the assistance of Claude Opus 5.5.

\bibliographystyle{plainnat}
\bibliography{refs}

\begin{thebibliography}{78}
\providecommand{\natexlab}[1]{#1}
\providecommand{\url}[1]{\texttt{#1}}
\expandafter\ifx\csname urlstyle\endcsname\relax
  \providecommand{\doi}[1]{doi: #1}\else
  \providecommand{\doi}{doi: \begingroup \urlstyle{rm}\Url}\fi

\bibitem[Alon et~al.(1995)Alon, Yuster, and Zwick]{AlonYZ95}
Noga Alon, Raphael Yuster, and Uri Zwick.
\newblock Color-coding.
\newblock \emph{Journal of the {ACM}}, 42\penalty0 (4):\penalty0 844--856,
  1995.

\bibitem[Arora et~al.(2012)Arora, Hazan, and Kale]{AroraHK12}
Sanjeev Arora, Elad Hazan, and Satyen Kale.
\newblock The multiplicative weights update method: a meta-algorithm and
  applications.
\newblock \emph{Theory of Computing}, 8\penalty0 (1):\penalty0 121--164, 2012.

\bibitem[Baker(1994)]{Baker94}
Brenda~S. Baker.
\newblock Approximation algorithms for {NP}-complete problems on planar graphs.
\newblock \emph{Journal of the {ACM}}, 41\penalty0 (1):\penalty0 153--180,
  1994.

\bibitem[Balcan and Harvey(2018)]{BalcanH18}
Maria-Florina Balcan and Nicholas J.~A. Harvey.
\newblock Submodular functions: Learnability, structure, and optimization.
\newblock \emph{SIAM Journal on Computing}, 47\penalty0 (3):\penalty0 703--754,
  2018.
\newblock \doi{10.1137/120888909}.
\newblock Preliminary version in STOC 2011.

\bibitem[Berman(2000{\natexlab{a}})]{Berman00}
Piotr Berman.
\newblock A $d/2$ approximation for maximum weight independent set in $d$-claw
  free graphs.
\newblock In \emph{Proceedings of the 7th Scandinavian Workshop on Algorithm
  Theory (SWAT)}, volume 1851 of \emph{Lecture Notes in Computer Science},
  pages 214--219. Springer, 2000{\natexlab{a}}.
\newblock \doi{10.1007/3-540-44985-X_19}.

\bibitem[Berman(2000{\natexlab{b}})]{Berman00NJC}
Piotr Berman.
\newblock A $d/2$ approximation for maximum weight independent set in $d$-claw
  free graphs.
\newblock \emph{Nordic Journal of Computing}, 7\penalty0 (3):\penalty0
  178--184, 2000{\natexlab{b}}.

\bibitem[Blikstad et~al.(2023)Blikstad, Mukhopadhyay, Nanongkai, and
  Tu]{BlikstadMNT23}
Joakim Blikstad, Sagnik Mukhopadhyay, Danupon Nanongkai, and Ta-Wei Tu.
\newblock Fast algorithms via dynamic-oracle matroids.
\newblock In \emph{Proceedings of the 55th Annual {ACM} Symposium on Theory of
  Computing ({STOC})}, pages 1229--1242, 2023.
\newblock \doi{10.1145/3564246.3585219}.

\bibitem[Bonnet et~al.(2018)Bonnet, Bousquet, Charbit, Thomass{\'e}, and
  Watrigant]{BonnetBCTW18}
{\'E}douard Bonnet, Nicolas Bousquet, Pierre Charbit, St{\'e}phan Thomass{\'e},
  and R{\'e}mi Watrigant.
\newblock Parameterized complexity of independent set in {H}-free graphs.
\newblock In \emph{Proceedings of the 13th International Symposium on
  Parameterized and Exact Computation ({IPEC})}, volume 115 of \emph{LIPIcs},
  pages 17:1--17:13, 2018.

\bibitem[Carr et~al.(2000)Carr, Fleischer, Leung, and Phillips]{CarrFLP00}
Robert~D. Carr, Lisa~K. Fleischer, Vitus~J. Leung, and Cynthia~A. Phillips.
\newblock Strengthening integrality gaps for capacitated network design and
  covering problems.
\newblock In \emph{Proceedings of the 11th Annual {ACM-SIAM} Symposium on
  Discrete Algorithms ({SODA})}, pages 106--115, 2000.

\bibitem[Chan and Lau(2012)]{ChanL12}
Yuk~Hei Chan and Lap~Chi Lau.
\newblock On linear and semidefinite programming relaxations for hypergraph
  matching.
\newblock \emph{Mathematical Programming}, 135\penalty0 (1--2):\penalty0
  123--148, 2012.
\newblock \doi{10.1007/s10107-011-0451-5}.

\bibitem[Chandra and Halld{\'o}rsson(2001)]{ChandraH01}
Barun Chandra and Magn{\'u}s~M. Halld{\'o}rsson.
\newblock Greedy local improvement and weighted set packing approximation.
\newblock \emph{Journal of Algorithms}, 39\penalty0 (2):\penalty0 223--240,
  2001.
\newblock \doi{10.1006/jagm.2000.1155}.

\bibitem[Chekuri et~al.(2015)Chekuri, Gupta, and Quanrud]{ChekuriGQ15}
Chandra Chekuri, Shalmoli Gupta, and Kent Quanrud.
\newblock Streaming algorithms for submodular function maximization.
\newblock In \emph{Proceedings of the 42nd International Colloquium on
  Automata, Languages, and Programming (ICALP)}, 2015.

\bibitem[Cong and Zhao(2026)]{CongZ26}
Yu~Cong and Yajie Zhao.
\newblock Integrality-gap bounds for weighted matchoids and matroid
  intersection, 2026.
\newblock Preprint, September 2026.

\bibitem[Cygan(2013)]{Cygan13}
Marek Cygan.
\newblock Improved approximation for 3-dimensional matching via bounded
  pathwidth local search.
\newblock In \emph{Proceedings of the 54th Annual IEEE Symposium on Foundations
  of Computer Science (FOCS)}, pages 509--518, 2013.
\newblock \doi{10.1109/FOCS.2013.61}.

\bibitem[Cygan et~al.(2013)Cygan, Grandoni, and Mastrolilli]{CyganGM13}
Marek Cygan, Fabrizio Grandoni, and Monaldo Mastrolilli.
\newblock How to sell hyperedges: The hypermatching assignment problem.
\newblock In \emph{Proceedings of the 24th Annual ACM-SIAM Symposium on
  Discrete Algorithms (SODA)}, pages 342--351, 2013.
\newblock \doi{10.1137/1.9781611973105.25}.

\bibitem[Dao et~al.(2026)Dao, Kominers, Thaler, and Zheng]{DaoKTZ26}
Quang Dao, Scott~Duke Kominers, Justin Thaler, and Kai~Zhe Zheng.
\newblock Cube-root soundness is optimal for the line--versus--point test.
\newblock Technical Report TR26-147, Electronic Colloquium on Computational
  Complexity (ECCC), 2026.
\newblock URL \url{https://eccc.weizmann.ac.il/report/2026/147/}.

\bibitem[Dietzfelbinger et~al.(1997)Dietzfelbinger, Hagerup, Katajainen, and
  Penttonen]{DietzfelbingerHKP97}
Martin Dietzfelbinger, Torben Hagerup, Jyrki Katajainen, and Martti Penttonen.
\newblock A reliable randomized algorithm for the closest-pair problem.
\newblock \emph{Journal of Algorithms}, 25\penalty0 (1):\penalty0 19--51, 1997.
\newblock \doi{10.1006/jagm.1997.0873}.

\bibitem[Edmonds(1965)]{Edmonds65}
Jack Edmonds.
\newblock Maximum matching and a polyhedron with 0,1-vertices.
\newblock \emph{Journal of Research of the National Bureau of Standards,
  Section B}, 69:\penalty0 125--130, 1965.

\bibitem[Edmonds(1970)]{Edmonds70}
Jack Edmonds.
\newblock Submodular functions, matroids, and certain polyhedra.
\newblock In \emph{Combinatorial Structures and Their Applications}, pages
  69--87. Gordon and Breach, 1970.

\bibitem[Edmonds(1971)]{Edmonds71}
Jack Edmonds.
\newblock Matroids and the greedy algorithm.
\newblock \emph{Mathematical Programming}, 1:\penalty0 127--136, 1971.

\bibitem[Faenza et~al.(2014)Faenza, Oriolo, and Stauffer]{FaenzaOS14}
Yuri Faenza, Gianpaolo Oriolo, and Gautier Stauffer.
\newblock Solving the weighted stable set problem in claw-free graphs via
  decomposition.
\newblock \emph{Journal of the ACM}, 61\penalty0 (4):\penalty0 20:1--20:41,
  2014.
\newblock \doi{10.1145/2629600}.

\bibitem[Feldman and Ward(2026)]{FeldmanW26}
Moran Feldman and Justin Ward.
\newblock Submodular maximization over a matroid $k$-intersection:
  Multiplicative improvement over greedy, 2026.
\newblock Preprint, February 2026.

\bibitem[Feldman et~al.(2011)Feldman, Naor, Schwartz, and Ward]{FeldmanNSW11}
Moran Feldman, Joseph~(Seffi) Naor, Roy Schwartz, and Justin Ward.
\newblock Improved approximations for $k$-exchange systems.
\newblock In \emph{Proceedings of the 19th Annual European Symposium on
  Algorithms (ESA)}, 2011.

\bibitem[Feldman et~al.(2018)Feldman, Karbasi, and Kazemi]{FeldmanKK18}
Moran Feldman, Amin Karbasi, and Ehsan Kazemi.
\newblock Do less, get more: Streaming submodular maximization with
  subsampling.
\newblock In \emph{Advances in Neural Information Processing Systems 31
  (NeurIPS)}, 2018.

\bibitem[Fisher et~al.(1978)Fisher, Nemhauser, and Wolsey]{FisherNW78}
Marshall~L. Fisher, George~L. Nemhauser, and Laurence~A. Wolsey.
\newblock An analysis of approximations for maximizing submodular set
  functions---{II}.
\newblock \emph{Mathematical Programming Study}, 8:\penalty0 73--87, 1978.

\bibitem[F{\"u}redi et~al.(1993)F{\"u}redi, Kahn, and Seymour]{FurediKS93}
Zolt{\'a}n F{\"u}redi, Jeff Kahn, and Paul~D. Seymour.
\newblock On the fractional matching polytope of a hypergraph.
\newblock \emph{Combinatorica}, 13\penalty0 (2):\penalty0 167--180, 1993.
\newblock \doi{10.1007/BF01303202}.

\bibitem[F{\"u}rer and Yu(2014)]{FurerY14}
Martin F{\"u}rer and Huiwen Yu.
\newblock Approximating the $k$-set packing problem by local improvements.
\newblock In \emph{Proceedings of the 3rd International Symposium on
  Combinatorial Optimization (ISCO)}, volume 8596 of \emph{Lecture Notes in
  Computer Science}, pages 408--420. Springer, 2014.
\newblock \doi{10.1007/978-3-319-09174-7_35}.

\bibitem[Halld{\'o}rsson(1995)]{Halldorsson95}
Magn{\'u}s~M. Halld{\'o}rsson.
\newblock Approximating discrete collections via local improvements.
\newblock In \emph{Proceedings of the 6th Annual ACM-SIAM Symposium on Discrete
  Algorithms (SODA)}, pages 160--169, 1995.

\bibitem[Hamada and Iwata(2026)]{HamadaI26}
Kou Hamada and Satoru Iwata.
\newblock A shortest augmenting path algorithm for linear matroid parity.
\newblock arXiv:2610.03030, 2026.

\bibitem[Hazan et~al.(2003)Hazan, Safra, and Schwartz]{HazanSS03}
Elad Hazan, Shmuel Safra, and Oded Schwartz.
\newblock On the complexity of approximating $k$-dimensional matching.
\newblock In \emph{Approximation, Randomization, and Combinatorial
  Optimization: Algorithms and Techniques (APPROX-RANDOM)}, volume 2764 of
  \emph{Lecture Notes in Computer Science}, pages 83--97. Springer, 2003.
\newblock \doi{10.1007/978-3-540-45198-3_8}.

\bibitem[Hazan et~al.(2006)Hazan, Safra, and Schwartz]{HazanSS06}
Elad Hazan, Shmuel Safra, and Oded Schwartz.
\newblock On the complexity of approximating $k$-set packing.
\newblock \emph{Computational Complexity}, 15\penalty0 (1):\penalty0 20--39,
  2006.
\newblock \doi{10.1007/s00037-006-0205-6}.

\bibitem[Hochbaum and Maass(1985)]{HochbaumM85}
Dorit~S. Hochbaum and Wolfgang Maass.
\newblock Approximation schemes for covering and packing problems in image
  processing and {VLSI}.
\newblock \emph{Journal of the {ACM}}, 32\penalty0 (1):\penalty0 130--136,
  1985.

\bibitem[Hoeffding(1963)]{Hoeffding63}
Wassily Hoeffding.
\newblock Probability inequalities for sums of bounded random variables.
\newblock \emph{Journal of the American Statistical Association}, 58\penalty0
  (301):\penalty0 13--30, 1963.
\newblock \doi{10.1080/01621459.1963.10500830}.

\bibitem[Huang and Ward(2023)]{HuangW23}
Chien-Chung Huang and Justin Ward.
\newblock {FPT}-algorithms for the $\ell$-matchoid problem with a coverage
  objective.
\newblock \emph{SIAM Journal on Discrete Mathematics}, 37\penalty0
  (2):\penalty0 1053--1078, 2023.
\newblock \doi{10.1137/21M1442267}.

\bibitem[Hurkens and Schrijver(1989)]{HurkensS89}
Cor A.~J. Hurkens and Alexander Schrijver.
\newblock On the size of systems of sets every $t$ of which have an {SDR}, with
  an application to the worst-case ratio of heuristics for packing problems.
\newblock \emph{SIAM Journal on Discrete Mathematics}, 2\penalty0 (1):\penalty0
  68--72, 1989.
\newblock \doi{10.1137/0402008}.

\bibitem[Jenkyns(1974)]{Jenkyns74}
Thomas~A. Jenkyns.
\newblock \emph{Matchoids: A Generalization of Matchings and Matroids}.
\newblock PhD thesis, University of Waterloo, 1974.

\bibitem[Jenkyns(1976)]{Jenkyns76}
Thomas~A. Jenkyns.
\newblock The efficacy of the ``greedy'' algorithm.
\newblock In \emph{Proceedings of the 7th Southeastern Conference on
  Combinatorics, Graph Theory and Computing}, 1976.

\bibitem[Jensen and Korte(1982)]{JensenK82}
Per~M. Jensen and Bernhard Korte.
\newblock Complexity of matroid property algorithms.
\newblock \emph{SIAM Journal on Computing}, 11\penalty0 (1):\penalty0 184--190,
  1982.

\bibitem[Kann(1991)]{Kann91}
Viggo Kann.
\newblock Maximum bounded 3-dimensional matching is {MAX SNP}-complete.
\newblock \emph{Information Processing Letters}, 37\penalty0 (1):\penalty0
  27--35, 1991.
\newblock \doi{10.1016/0020-0190(91)90246-E}.

\bibitem[Karp(1972)]{Karp72}
Richard~M. Karp.
\newblock Reducibility among combinatorial problems.
\newblock In Raymond~E. Miller and James~W. Thatcher, editors, \emph{Complexity
  of Computer Computations}, pages 85--103. Plenum Press, New York, 1972.
\newblock \doi{10.1007/978-1-4684-2001-2_9}.

\bibitem[Kobayashi et~al.(2006)Kobayashi, Murota, and
  Tanaka]{KobayashiMT06report}
Yusuke Kobayashi, Kazuo Murota, and Ken'ichiro Tanaka.
\newblock Operations on {M}-convex functions on jump systems.
\newblock Mathematical Engineering Technical Report METR 2006-13, Department of
  Mathematical Informatics, University of Tokyo, 2006.

\bibitem[Kobayashi et~al.(2007)Kobayashi, Murota, and Tanaka]{KobayashiMT07}
Yusuke Kobayashi, Kazuo Murota, and Ken'ichiro Tanaka.
\newblock Operations on {M}-convex functions on jump systems.
\newblock \emph{SIAM Journal on Discrete Mathematics}, 21\penalty0
  (1):\penalty0 107--129, 2007.
\newblock \doi{10.1137/060652841}.
\newblock Preliminary version as Mathematical Engineering Technical Report METR
  2006-13, University of Tokyo.

\bibitem[Korte and Hausmann(1978)]{KorteH78}
Bernhard Korte and Dirk Hausmann.
\newblock An analysis of the greedy heuristic for independence systems.
\newblock \emph{Annals of Discrete Mathematics}, 2:\penalty0 65--74, 1978.

\bibitem[Lau et~al.(2011)Lau, Ravi, and Singh]{LauRS11}
Lap~Chi Lau, R.~Ravi, and Mohit Singh.
\newblock \emph{Iterative Methods in Combinatorial Optimization}.
\newblock Cambridge University Press, 2011.

\bibitem[Lawler(1975)]{Lawler75}
Eugene~L. Lawler.
\newblock Matroid intersection algorithms.
\newblock \emph{Mathematical Programming}, 9:\penalty0 31--56, 1975.

\bibitem[Lee and Manurangsi(2024)]{LeeM24}
Euiwoong Lee and Pasin Manurangsi.
\newblock Hardness of approximating bounded-degree max 2-{CSP} and independent
  set on $k$-claw-free graphs.
\newblock In \emph{Proceedings of the 15th Innovations in Theoretical Computer
  Science Conference (ITCS)}, volume 287 of \emph{LIPIcs}, pages 71:1--71:17.
  Schloss Dagstuhl -- Leibniz-Zentrum f{\"u}r Informatik, 2024.
\newblock \doi{10.4230/LIPIcs.ITCS.2024.71}.

\bibitem[Lee et~al.(2025)Lee, Svensson, and Thiery]{LeeST25}
Euiwoong Lee, Ola Svensson, and Theophile Thiery.
\newblock Asymptotically optimal hardness for $k$-set packing and $k$-matroid
  intersection.
\newblock In \emph{Proceedings of the 57th Annual ACM Symposium on Theory of
  Computing (STOC)}, pages 54--61, 2025.
\newblock \doi{10.1145/3717823.3718142}.

\bibitem[Lee et~al.(2010)Lee, Sviridenko, and Vondr{\'a}k]{LeeSV09}
Jon Lee, Maxim Sviridenko, and Jan Vondr{\'a}k.
\newblock Submodular maximization over multiple matroids via generalized
  exchange properties.
\newblock \emph{Mathematics of Operations Research}, 35\penalty0 (4):\penalty0
  795--806, 2010.
\newblock Preliminary version in APPROX 2009.

\bibitem[Lee et~al.(2013)Lee, Sviridenko, and Vondr{\'a}k]{LeeSV10}
Jon Lee, Maxim Sviridenko, and Jan Vondr{\'a}k.
\newblock Matroid matching: The power of local search.
\newblock \emph{SIAM Journal on Computing}, 42\penalty0 (1):\penalty0 357--379,
  2013.
\newblock Preliminary version in STOC 2010.

\bibitem[Linhares et~al.(2020)Linhares, Olver, Swamy, and
  Zenklusen]{LinharesOSZ20}
Andr{\'e} Linhares, Neil Olver, Chaitanya Swamy, and Rico Zenklusen.
\newblock Approximate multi-matroid intersection via iterative refinement.
\newblock \emph{Mathematical Programming}, 183:\penalty0 397--418, 2020.

\bibitem[Lov{\'a}sz(1980)]{Lovasz80}
L{\'a}szl{\'o} Lov{\'a}sz.
\newblock Matroid matching and some applications.
\newblock \emph{Journal of Combinatorial Theory, Series B}, 28\penalty0
  (2):\penalty0 208--236, 1980.

\bibitem[Lov{\'a}sz(1981)]{Lovasz81}
L{\'a}szl{\'o} Lov{\'a}sz.
\newblock The matroid matching problem.
\newblock In \emph{Algebraic Methods in Graph Theory}, volume~25 of
  \emph{Colloquia Mathematica Societatis J{\'a}nos Bolyai}, pages 495--517.
  North-Holland, 1981.

\bibitem[Lov{\'a}sz and Plummer(1986)]{LovaszP86}
L{\'a}szl{\'o} Lov{\'a}sz and Michael~D. Plummer.
\newblock \emph{Matching Theory}, volume~29 of \emph{Annals of Discrete
  Mathematics}.
\newblock North-Holland, 1986.

\bibitem[MacRury et~al.(2026)MacRury, Nuti, and Vondr{\'a}k]{MacRuryNV26}
Calum MacRury, Pranav Nuti, and Jan Vondr{\'a}k.
\newblock Prophet inequalities and online contention resolution for matchoids,
  2026.
\newblock Preprint, September 2026.

\bibitem[Minty(1980)]{Minty80}
George~J. Minty.
\newblock On maximal independent sets of vertices in claw-free graphs.
\newblock \emph{Journal of Combinatorial Theory, Series B}, 28\penalty0
  (3):\penalty0 284--304, 1980.
\newblock \doi{10.1016/0095-8956(80)90074-X}.

\bibitem[Minzer and Zheng(2024)]{MinzerZ24}
Dor Minzer and Kai~Zhe Zheng.
\newblock Near optimal alphabet-soundness tradeoff {PCPs}.
\newblock In \emph{Proceedings of the 56th Annual ACM Symposium on Theory of
  Computing (STOC)}, pages 15--23, 2024.
\newblock \doi{10.1145/3618260.3649606}.

\bibitem[Minzer and Zheng(2026)]{MinzerZ26}
Dor Minzer and Kai~Zhe Zheng.
\newblock Near optimal hardness of approximating $k$-{CSP}.
\newblock In \emph{Proceedings of the 58th Annual ACM Symposium on Theory of
  Computing (STOC)}, pages 72--83, 2026.
\newblock \doi{10.1145/3798129.3800728}.

\bibitem[Murota(2006)]{Murota06}
Kazuo Murota.
\newblock {M}-convex functions on jump systems: A general framework for
  minsquare graph factor problem.
\newblock \emph{SIAM Journal on Discrete Mathematics}, 20\penalty0
  (1):\penalty0 213--226, 2006.

\bibitem[Naor et~al.(1995)Naor, Schulman, and Srinivasan]{NaorSS95}
Moni Naor, Leonard~J. Schulman, and Aravind Srinivasan.
\newblock Splitters and near-optimal derandomization.
\newblock In \emph{Proceedings of the 36th Annual {IEEE} Symposium on
  Foundations of Computer Science ({FOCS})}, pages 182--191, 1995.

\bibitem[Neuwohner(2021)]{Neuwohner21}
Meike Neuwohner.
\newblock An improved approximation algorithm for the maximum weight
  independent set problem in $d$-claw free graphs.
\newblock In \emph{Proceedings of the 38th International Symposium on
  Theoretical Aspects of Computer Science (STACS)}, volume 187 of
  \emph{LIPIcs}, pages 53:1--53:20. Schloss Dagstuhl -- Leibniz-Zentrum f{\"u}r
  Informatik, 2021.
\newblock \doi{10.4230/LIPIcs.STACS.2021.53}.

\bibitem[Neuwohner(2023)]{Neuwohner23}
Meike Neuwohner.
\newblock Passing the limits of pure local search for weighted $k$-set packing.
\newblock In \emph{Proceedings of the 2023 Annual ACM-SIAM Symposium on
  Discrete Algorithms (SODA)}, pages 1090--1137, 2023.
\newblock \doi{10.1137/1.9781611977554.ch41}.

\bibitem[Neuwohner(2024)]{Neuwohner24MP}
Meike Neuwohner.
\newblock The limits of local search for weighted $k$-set packing.
\newblock \emph{Mathematical Programming}, 206\penalty0 (1--2):\penalty0
  389--427, 2024.
\newblock \doi{10.1007/s10107-023-02026-3}.
\newblock Published online October 2023.

\bibitem[Rado(1957)]{Rado57}
Richard Rado.
\newblock Note on independence functions.
\newblock \emph{Proceedings of the London Mathematical Society}, s3-7\penalty0
  (1):\penalty0 300--320, 1957.

\bibitem[Sbihi(1980)]{Sbihi80}
Najiba Sbihi.
\newblock Algorithme de recherche d'un stable de cardinalit{\'e} maximum dans
  un graphe sans {\'e}toile.
\newblock \emph{Discrete Mathematics}, 29\penalty0 (1):\penalty0 53--76, 1980.
\newblock \doi{10.1016/0012-365X(90)90287-R}.

\bibitem[Singer and Thiery(2025)]{SingerT25}
Neta Singer and Theophile Thiery.
\newblock Better approximation for weighted $k$-matroid intersection.
\newblock In \emph{Proceedings of the 57th Annual ACM Symposium on Theory of
  Computing (STOC)}, pages 1142--1153, 2025.
\newblock \doi{10.1145/3717823.3718219}.

\bibitem[Singer and Thiery(2026)]{SingerT26}
Neta Singer and Theophile Thiery.
\newblock Submodular maximization over many matroids via ordered local search,
  2026.
\newblock To appear in SODA 2027.

\bibitem[Soto(2014)]{Soto14}
Jos{\'e}~A. Soto.
\newblock A simple {PTAS} for weighted matroid matching on strongly base
  orderable matroids.
\newblock \emph{Discrete Applied Mathematics}, 164:\penalty0 406--412, 2014.
\newblock \doi{10.1016/j.dam.2012.10.019}.
\newblock Preliminary version in LAGOS 2011.

\bibitem[Sviridenko and Ward(2013)]{SviridenkoW13}
Maxim Sviridenko and Justin Ward.
\newblock Large neighborhood local search for the maximum set packing problem.
\newblock In \emph{Proceedings of the 40th International Colloquium on
  Automata, Languages, and Programming (ICALP), Part I}, volume 7965 of
  \emph{Lecture Notes in Computer Science}, pages 792--803. Springer, 2013.
\newblock \doi{10.1007/978-3-642-39206-1_67}.

\bibitem[Taziki and Zenklusen(2026)]{TazikiZ26}
Mehrshad Taziki and Rico Zenklusen.
\newblock Improved approximation for weighted $k$-set packing via a simple
  two-phase approach, 2026.
\newblock Preprint, November 2026.

\bibitem[Thiery and Ward(2023)]{ThieryW23}
Theophile Thiery and Justin Ward.
\newblock An improved approximation for maximum weighted $k$-set packing.
\newblock In \emph{Proceedings of the 2023 Annual ACM-SIAM Symposium on
  Discrete Algorithms (SODA)}, pages 1138--1162, 2023.
\newblock \doi{10.1137/1.9781611977554.ch42}.

\bibitem[Thorup(2015)]{Thorup15}
Mikkel Thorup.
\newblock High speed hashing for integers and strings, 2015.
\newblock arXiv:1504.06804.

\bibitem[Tong and Xu(2026)]{TongX26}
Weitian Tong and Yao Xu.
\newblock Breaking the $\sqrt{3}$ barrier for maximum weighted 3-set packing,
  2026.
\newblock Preprint, October 2026.

\bibitem[Trevisan(2001)]{Trevisan01}
Luca Trevisan.
\newblock Non-approximability results for optimization problems on bounded
  degree instances.
\newblock In \emph{Proceedings of the 33rd Annual ACM Symposium on Theory of
  Computing (STOC)}, pages 453--461, 2001.
\newblock \doi{10.1145/380752.380839}.

\bibitem[Vose(1991)]{Vose91}
Michael~D. Vose.
\newblock A linear algorithm for generating random numbers with a given
  distribution.
\newblock \emph{IEEE Transactions on Software Engineering}, 17\penalty0
  (9):\penalty0 972--975, 1991.
\newblock \doi{10.1109/32.92917}.

\bibitem[Walker(1977)]{Walker77}
Alastair~J. Walker.
\newblock An efficient method for generating discrete random variables with
  general distributions.
\newblock \emph{ACM Transactions on Mathematical Software}, 3\penalty0
  (3):\penalty0 253--256, 1977.
\newblock \doi{10.1145/355744.355749}.

\bibitem[Wang et~al.(2026)Wang, Yu, and Yu]{WangYY26}
Changjun Wang, Daorong Yu, and Wei Yu.
\newblock A $(3/2+\varepsilon)$-approximation for weighted 3-set packing, 2026.
\newblock Preprint, November 2026.

\bibitem[Ward(2012)]{Ward12}
Justin Ward.
\newblock A $(k+3)/2$-approximation algorithm for monotone submodular $k$-set
  packing and general $k$-exchange systems.
\newblock In \emph{Proceedings of the 29th International Symposium on
  Theoretical Aspects of Computer Science (STACS)}, pages 42--53, 2012.

\bibitem[Whitney(1935)]{Whitney35}
Hassler Whitney.
\newblock On the abstract properties of linear dependence.
\newblock \emph{American Journal of Mathematics}, 57\penalty0 (3):\penalty0
  509--533, 1935.

\end{thebibliography}

\end{document}